\documentclass[preprint,3p]{elsarticle}
\usepackage{booktabs}

\usepackage{amssymb}

\usepackage{upgreek}
\usepackage{graphicx}
\usepackage{pifont}
\usepackage{amsmath}
\usepackage{bm}
\usepackage{xcolor}
\usepackage{color}
\usepackage{soul}
\usepackage{csquotes}
\usepackage{booktabs}
\usepackage{tabularx}
\usepackage{array}

\newcolumntype{L}[1]{>{\raggedright\arraybackslash}p{#1}}
\newcolumntype{Y}{>{\raggedright\arraybackslash}X}
\usepackage{subfig}
\usepackage{mathtools}
\usepackage{enumitem}
\usepackage{tikz}
\usetikzlibrary{arrows.meta,positioning,calc,shapes.geometric,fit,backgrounds,matrix,decorations.pathreplacing}
\usepackage[most]{tcolorbox}
\usepackage{framed}
\colorlet{shadecolor}{gray!25}

\usepackage[most]{tcolorbox}
\usepackage{microtype}
\usepackage{float}
\usepackage{multirow}
\usepackage{mathtools}
\usepackage{makecell}
\usepackage{adjustbox}

\DeclarePairedDelimiter\ket{\lvert}{\rangle}
\DeclarePairedDelimiter\bra{\langle}{\lvert}

\newcommand{\bigO}{\mathcal{O}}

\newcommand{\Rey}{\mathrm{Re}}

\newtcolorbox{definitionbox}[1]{breakable,colback=gray!2!white,colframe=gray!55!black,title={Definition: #1},arc=2mm,boxrule=0.6pt}
\newtcolorbox{caveatbox}[1]{breakable,colback=orange!3!white,colframe=orange!70!black,title={Caveat: #1},arc=2mm,boxrule=0.6pt}
\newtcolorbox{scopebox}[1]{enhanced,colback=blue!2!white,colframe=blue!55!black,title={Scope: #1},arc=2mm,boxrule=0.6pt}
\newtcolorbox{takeawaybox}[1]{breakable,colback=green!2!white,colframe=green!45!black,title={Takeaways: #1},arc=2mm,boxrule=0.6pt}
\newtcolorbox{bridgebox}[1]{colback=purple!2!white,colframe=purple!55!black,title={Bridge: #1},arc=2mm,boxrule=0.6pt}
\newtcolorbox{resultbox}[1]{breakable,colback=red!2!white,colframe=red!55!black,title={Result: #1},arc=2mm,boxrule=0.6pt}
\newtcolorbox{highlightbox}[1]{breakable,colback=yellow!4!white,colframe=yellow!55!black,title={Highlights: #1},arc=2mm,boxrule=0.6pt,fontupper=\small}
\newtcolorbox{examplebox}[1]{breakable,colback=cyan!2!white,colframe=cyan!55!black,title={Example: #1},arc=2mm,boxrule=0.6pt}

\definecolor{FlowInk}{HTML}{2B3A42}
\definecolor{FlowBlue}{HTML}{2F5D7C}
\definecolor{FlowSlate}{HTML}{EAF0F5}
\definecolor{FlowGold}{HTML}{F7F0DD}
\definecolor{FlowGreen}{HTML}{EAF4EA}
\definecolor{FlowPurple}{HTML}{F1ECF7}
\definecolor{FlowOrange}{HTML}{F8EDE6}
\tikzset{
  flowbox/.style={draw=FlowBlue,line width=0.75pt,rounded corners=3pt,fill=white,align=center,inner sep=5.5pt,minimum height=0.95cm,font=\small},
  flowboxA/.style={flowbox,fill=FlowSlate},
  flowboxB/.style={flowbox,fill=FlowGold},
  flowboxC/.style={flowbox,fill=FlowGreen},
  flowboxQ/.style={flowbox,draw=FlowBlue!85!black,fill=FlowPurple},
  flowboxWarn/.style={flowbox,draw=orange!70!black,fill=FlowOrange},
  flowarrow/.style={-{Latex[length=2.4mm,width=1.6mm]},line width=0.7pt,draw=FlowInk!85}
}

\journal{Physics Reports}

\begin{document}

\begin{frontmatter}

\title{Quantum Computing for Fluid Turbulence}
\author[label1]{Sachin S. Bharadwaj}
\author[label2]{Jörg Schumacher}
\author[label1,label3,label4]{Katepalli R. Sreenivasan} 
\author[label5,label6]{Sauro Succi}
\affiliation[label1]{organization={Department of Mechanical and Aerospace Engineering, New York University},
            city={New York},
            postcode={11201}, 
            state={NY},
            country={USA}}

\affiliation[label2]{organization={Institute of Thermodynamics and Fluid Mechanics},
             addressline={Technische Universität Ilmenau, P.O.Box 100565},
             city={Ilmenau},
             postcode={D-98684},
             country={Germany}}

\affiliation[label3]{organization={Department of Physics and Courant Institute of Mathematical Sciences},
             addressline={New York University},
             city={New York City},
             postcode={10012},
             state={NY},
             country={USA}}

\affiliation[label4]{organization={Center for Space Science},
             addressline={New York University Abu Dhabi},
             city={Abu Dhabi},
             postcode={129188},
             country={United Arab Emirates}}
            
\affiliation[label5]{organization={Center for Life Nano Science@La Sapienza, Instituto Italiano di Tecnologia},
            city={Rome},
            postcode={00161}, 
            country={Italy}}
            
\affiliation[label6]{organization={Instituto per le Applicazioni del Calcolo CNR},
            addressline={Via dei Taurini 19}, 
            city={Rome},
            postcode={00185}, 
            country={Italy}}
            
\begin{abstract}
High fidelity simulation of fluid flows has a far-reaching impact in many applications. It includes the resolution of some long-standing and fundamental questions in the theory of turbulence. However, the computational resources required for such efforts are extensive. Here, we explore the possibility of employing the recent paradigm of quantum computing to simulate fluid turbulence. The lure of this new paradigm is the potentially exponential advantage in memory and speed, in comparison with classical computing. Quantum computing has recently witnessed considerable uptick in excitement. In this work, we give a succinct discussion of the progress made so far, with focus on fluid flows, accompanied by a list of challenges that require sustained efforts for progress. Quantum computing of fluid flows has a promising future, but the inherently nonlinear and dissipative nature of flows (in contrast to the linear and unitary nature of quantum mechanics) requires serious efforts towards resolving various bottlenecks. Also required is a synthesis of the progress made on theoretical, algorithmic and hardware fronts. In this paper, we consider these aspects and present certain critical details that have not yet attracted adequate attention. This article is intended to guide ongoing efforts for solving nonlinear problems on quantum computers, while also serving as a good starting point for entrants to the field. The article concludes with a perspective on the status of the field as a whole. 

\end{abstract}




\end{frontmatter}
\tableofcontents

\newpage

\section{Why quantum computing of fluids?}
\label{sec:Intro}

\subsection{Introduction}
Fluid flows are ubiquitous, underpinning many aspects of nature and technology. They mix substances; transport fluid mass, particles, and bubbles; remove heat; enhance chemical reactions; trigger phase changes; and generate magnetic fields in celestial bodies. Even at the continuum level, well removed from atomistic scales, fluid flows involve multiple interacting physical processes and a broad range of spatial and temporal scales. Most flows of practical and scientific interest are turbulent, characterized by irregular, chaotic, and nonlinear dynamics across a continuous spectrum of scales.

Our goal is to help establish the field of Quantum Computational Fluid Dynamics (QCFD), especially for turbulent flows. Although several perspective articles have appeared on the subject~\cite{Bharadwaj2020,Succi2023a,Succi2024,Bharadwaj2025_a,li2025,Tennie2025}, as well as on neighboring fields such as weather and climate prediction \cite{Tennie2023,Schwabe2025} and plasma physics \cite{Dodin2021,Yang2025}, none matches the breadth of coverage intended here. We examine the challenges and opportunities in simulating fluid flows, in whole or in part, using quantum-computing algorithms. Quantum computers are themselves many-particle quantum systems that perform computations through their dynamical evolution. Accordingly, we address not only the widely recognized difficulties of QCFD but also the progress made toward overcoming them, including a brief discussion of the technologies of quantum computers.

Historically, controlled laboratory experiments and analytical models have been central to understanding the physics of turbulence. Beginning in the late 1960s and early 1970s~\cite{Orszag1972,Moin1998,Karniadakis1993}, advances in computing introduced a third major tool for investigating and modeling turbulent flows. Computational methods have since become indispensable to consolidating our understanding of turbulence; see, for example, refs.~\cite{Ishihara2009,Schumacher2014,Iyer2019,Buaria2019}. This development gave rise to the field of computational fluid dynamics (CFD). More recently, quantum computing has opened new possibilities for processing information and modeling physical processes~\cite{Preskill2018,Deutsch2020}. A working understanding of QCFD is therefore increasingly important for researchers seeking to advance fluid-dynamics simulations. This article aims to provide the necessary background, serving both as an entry point for newcomers and as a resource for researchers already familiar with one or more aspects of the subject. We begin with a brief review of the essential concepts of CFD.
\begin{figure*}[htpb!]
    \centering
    \includegraphics[scale=0.45]{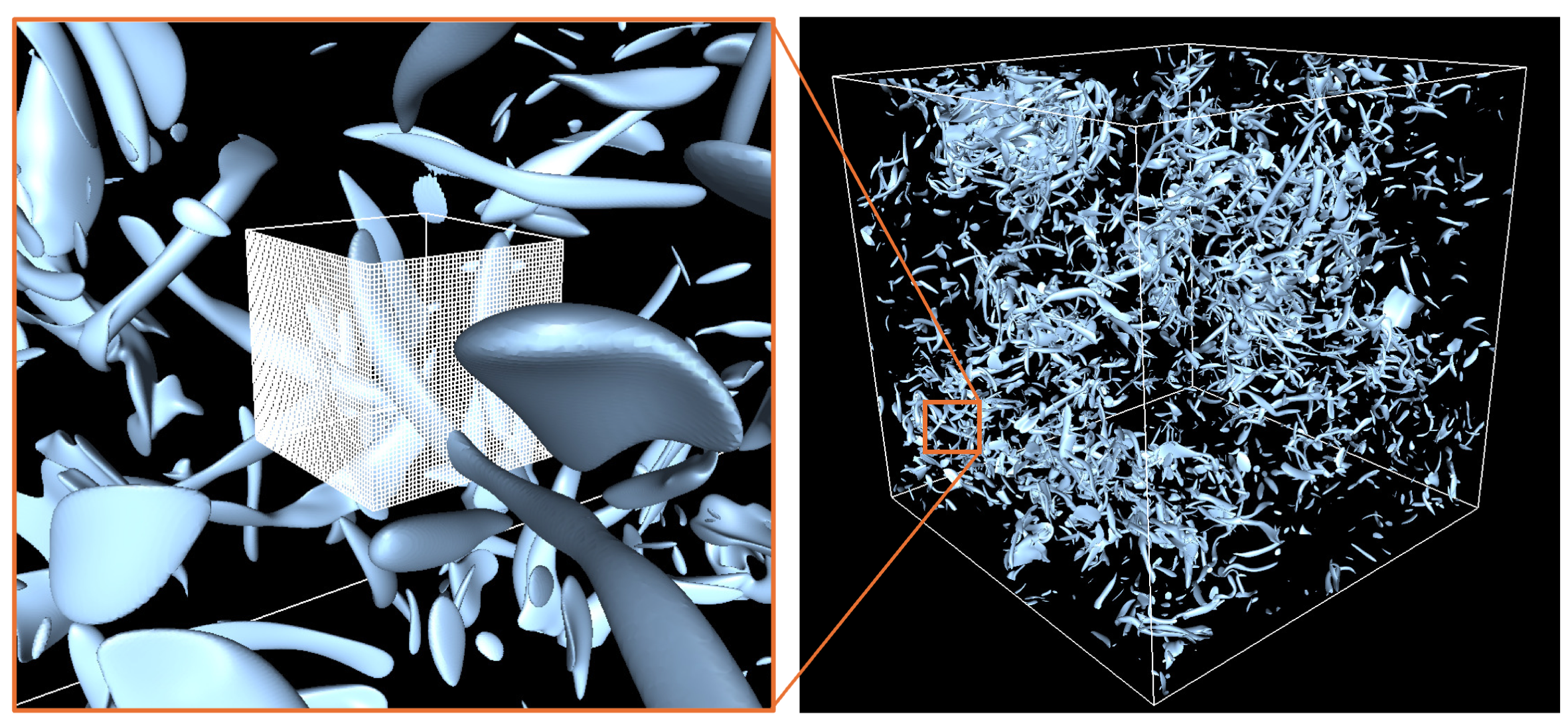}
    \caption{Fluid turbulence. Isosurfaces of the squared vorticity $\omega^2$ at the isolevel of $10 \langle {\bm \omega}^2\rangle$ from Direct Numerical Simulation (DNS) of the Navier-Stokes equations in a domain of volume $V$ with periodic boundary conditions in all three space directions. The vorticity $\bm\omega =\nabla \times {\bm u}$, where $\bm u$ is the velocity field. The full computational domain is shown to the right. On the left is the zoom of the small orange box shown in the right panel. The nested mesh in the left figure indicates the grid resolution of the DNS with $2048^3$ mesh points for a volume $V=(2\pi)^3$. The grid spacing is a third of the Kolmogorov dissipation scale, $\Delta x=\eta_K/3$. Adapted from refs.~\cite{Schumacher2007,Schumacher2008}.}
    \label{fig:Fig1}
\end{figure*}

\subsection{A primer on CFD}
Figure \ref{fig:Fig1} shows the complexity of a numerical simulation of a turbulent fluid flow by displaying high-amplitude vorticity regions. Many features are observed on different spatial scales. It is worth noting that the present example is considered within a relatively simple flow domain, a cubic volume with periodic boundary conditions. If, instead, the flow were to be enclosed in a complex-shaped container and coupled to other physical processes that evolve simultaneously, it is nearly impossible today to describe all the features with sufficient resolution. Boundary layers will form on the flow walls, requiring particularly demanding numerical resolution, promoting the formation of coherent structures. For many purposes, not all scales need to be described or even understood. Thus, available numerical models come at different coarse-grained levels of description, which we summarize in Table~\ref{tab:level}. The coarser the numerical description of the processes, the more the scales and dynamical features that fall below the resolution threshold. These unresolved scales have to be modeled and parametrized. This property of requiring many coupled degrees of freedom is the result of the nonlinear character of turbulent fluid dynamics, to which we will return while discussing the equations of fluid motion.       
\begin{table}[t]
\centering
\caption{Overview of the different levels of numerical modeling fluid flows. The field variable at the gas-kinetic level is the distribution function $f({\bm x}, {\bm v},t)$ in the 7-dimensional space, spanned by spatial and velocity coordinates and time. The field variable at the continuum level is the vector velocity field ${\bm u}({\bm x},t)$. BGK stands for Bhatnagar, Gross \& Krook \cite{Bhatnagar1954}, who proposed a commonly used relaxation scheme to mimic molecular collision effects.}
\label{tab:level}
\small
\setlength{\tabcolsep}{4pt}
\renewcommand{\arraystretch}{1.18}
\begin{tabularx}{\textwidth}{@{}L{0.18\textwidth} L{0.21\textwidth} L{0.16\textwidth} L{0.41\textwidth}@{}}
\toprule
Description Level &
Equation &
Field Variable &
Numerical Approach \\
\midrule
Gas-kinetic level  &
Boltzmann equation &
$f({\bm x}, {\bm v},t)$ &
Direct Simulation Monte Carlo (DSMC) \\
Mesoscopic scales  &
 &
 &
Discrete Velocity Method (DVM) \\
 &
 &
 &
Deterministic Spectral Methods \\
 &
 &
 &
Lattice Boltzmann Method (LBM) \\

\addlinespace[0.5em]

Continuum level &
Navier-Stokes equation &
${\bm u}({\bm x},t)$ &
Direct Numerical Simulation (DNS) \\
Macroscopic scales &
&
&
Large Eddy Simulation (LES) \\
&
&
&
Reynolds-Averaged Navier-Stokes (RANS) \\
\bottomrule
\end{tabularx}
\end{table}

\vspace{0.2cm}
\noindent
As seen in Table \ref{tab:level}, we discuss several levels of fluid dynamical descriptions:
\begin{itemize}
\item The gas-kinetic level still captures the ``atomic or molecular granularity" of flowing matter. This means that interatomic or intermolecular collisions have to be captured and the fluid particles are considered a statistical ensemble. The range of scales is termed mesoscopic; in a regular Newtonian fluid this includes scales $\ell$ typically below $\ell\sim 1\mu$m. At the core of this description is the distribution function $f({\bm x}, {\bm v},t)$. The dynamics of $f$ is given by the Boltzmann equation discussed below. Here, we simply note that macroscopic fields in the continuum description are moments of $f$; for example, the macroscopic mass density and velocity fields follow as zeroth- and first-order moments of $f$ as 
\begin{equation}
\rho({\bm x},t) = \int_V f({\bm x}, {\bm v},t)\, d^3v \quad \mbox{and} \quad
\rho{\bm u}({\bm x},t) = \int_V {\bm v} f({\bm x}, {\bm v},t)\, d^3v\,.
\label{eq:moments}
\end{equation}
Of crucial importance is the momentum-flux tensor
\begin{equation}
{\bm P({\bm x},t}) = \int f({\bm x}, {\bm v},t) {\bm v}\otimes {\bm v}\, d {\bm v}
\end{equation}
whose equilibrium component delivers, in the continuum description, the inertial term $\rho {\bm u}\otimes {\bm u}$ plus the pressure $p \mathbb{I}$, while the non equilibrium part gives
rise to the dissipative tensor.

\item The continuum level of flowing matter is found for scales larger than mesoscopic ones, typically $\ell > 1\mu$m, although there can and do exist crossovers between mesoscopic and macroscopic descriptions, whose range depends on the density of the fluid. Mass density and velocity fields (together with pressure and temperature fields) are the field variables at this level of description. Their dynamics follows the Navier-Stokes equations, which are also given below.
\end{itemize}
For completeness, we will now compactly summarize the equations of fluid motion which arise in both levels of description (see Table \ref{tab:level} again):  
\begin{itemize}
\item On the gas-kinetic level, this is the Boltzmann equation \cite{Reif2009}, which describes the dynamics of the distribution function $f({\bm x},{\bm v},t)$, and is given by
\begin{equation}
\frac{\partial f}{\partial t} + {\bm v}\cdot{\bm \nabla} f + \frac{\bm F}{m}\cdot {\bm \nabla}_{\bm v}f= \left(\frac{\partial f}{\partial t}\right)_{\rm coll}\,.  
\label{Boltzmann0}
\end{equation}
The second and third terms on the left hand side of \eqref{Boltzmann0} stand for the advection of $f$ with respect to the spatial and velocity coordinates, respectively. Here, ${\bm F}$ and $m$ denote external forces, such as the electromagnetic ones, and $m$ is the particle mass. The physical complexity of this equation is contained primarily in the collision term on the right hand side of \eqref{Boltzmann0}. Following Bhatnagar, Gross and Krook (BGK) \cite{Bhatnagar1954}, the simplest approach is given by the relaxation term
\begin{equation}
\left(\frac{\partial f}{\partial t}\right)_{\rm coll} = \frac{f^{\rm eq}-f({\bm x},{\bm v},t)}{\tau_{\rm rel}}. 
\label{BGK}
\end{equation}
This suggests a relaxation of $f$ to an equilibrium distribution $f^{\rm eq}$, which is the Maxwell distribution in many cases \cite{Reif2009}. The collision-free Boltzmann equation, which is termed the Vlassov equation, plays an important role in neighboring research field of plasma physics, in particular for space and fusion plasmas \cite{Bertrand2019}. 
\item At the continuum level, fluid flow equations arise as differential balances of mass density $\rho$, momentum density $\rho {\bm u}$ and internal energy density $\rho e$ \cite{Landau1987}
\begin{align}
\frac{\partial \rho}{\partial t} + {\bm \nabla}\cdot(\rho {\bm u})&= 0\,,
\label{eq:mass}\\
\frac{\partial (\rho {\bm u})}{\partial t} + \nabla\cdot(\rho {\bm u} \otimes {\bm u}) &=-{\bm \nabla} p +{\bm \nabla} \cdot \hat{\tau} + \rho {\bm \xi} \,,
\label{eq:mom}\\
\frac{\partial (\rho e)}{\partial t} + \nabla\cdot(\rho e {\bm u}) &= -p ({\bm \nabla} \cdot {\bm u}) + {\bm \nabla}(k {\bm \nabla} T) + {\hat \tau}: \hat{S} \,,
\label{eq:ener}
\end{align}
which are supplemented by an equation of state for an ideal gas that connects pressure $p$, temperature $T$, and mass density $\rho$ via $p = \rho R T$. Here, $e=c_v T$ with the specific heat at constant volume $c_v$ and $k$ is the thermal conductivity. The equation of state is that of an ideal gas with the specific gas constant $R=c_p-c_v$. The term ${\bm \xi}$ is an external forcing of the flow. The viscous stress and rate-of-strain tensor fields are defined as $\hat{\tau} = 2\mu \hat{S} - (2/3)\mu ({\bm \nabla}\cdot {\bm u})\mathbb{I}$ and ${\hat S} =  ({\bm \nabla \bm u} +({\bm \nabla \bm u})^T)/2$, respectively; $\mu$ is the dynamic viscosity. Equations \eqref{eq:mom} for the three velocity components are the most general form of the Navier-Stokes equations. For the incompressible case with ${\bm \nabla} \cdot {\bm u} = 0$, it simplifies to
\begin{align}
        \frac{\partial{\bm u}}{\partial t} + {\bm u}\cdot {\bm \nabla} {\bm u} = \frac{1}{\rm Re} {\bm \nabla}^{2} {\bm u} -  {\bm \nabla} p + {\bm \xi}\,.
\label{eq:incompressibility}
\end{align}
Equation \eqref{eq:incompressibility}, along with the condition of incompressibility condition, forms the Navier Stokes equations, given here in dimensionless form with the Reynolds number ${\rm Re} = {\bar{U}}L/\nu$,  ${\bar{U}}$ being the characteristic velocity, $\nu=\mu/\rho$ the kinematic viscosity and $L$ the characteristic length of the fluid flow problem at hand. In a nutshell, ${\rm Re}$ compares the magnitude of nonlinear advection (second term on the left hand side of \eqref{eq:incompressibility}) to the friction term, which is the second term on the right hand side of \eqref{eq:incompressibility}. For ${\rm Re}\gg 1$, the fluid motion is typically turbulent. A property of turbulence is that the viscous term does not vanish even when $Re$ is very large.

\item A scalar concentration field $c({\bm x},t)$ is stirred by the velocity field ${\bm u}$ and subject to molecular diffusion \cite{Dimotakis2005,Iyer2018,Goetzfried2019} with a diffusion constant $D$ that is described at the macroscopic level by an advection-diffusion equation, which is linear in the concentration field:
\begin{align}
        \frac{\partial c}{\partial t} + {\bm u}\cdot {\bm \nabla} c &= \frac{1}{\rm Pe} {\bm \nabla}^{2} c + q\,,
\label{eq:ade}
\end{align}
with a source term $q({\bm x},t)$. The P\'{e}clet number ${\rm Pe}= {\bar{U}}L/D$ relates advection to diffusion. For ${\rm Pe}\gg 1$ the stirring of scalar concentration iso-levels dominates over diffusion. Such an example is shown in Fig.~\ref{fig:Fig1}. A third parameter relates momentum diffusion $\nu$ to molecular scalar diffusion $D$, the ratio ${\rm Sc}=\nu/D$ being the Schmidt number (or Prandtl number when the scalar is temperature). The scalar field $c$ is {\em passive} if it does not feed back to ${\bm u}$; it is {\em active} if it couples back to ${\bm u}$, such as the scalar temperature field $T({\bm x},t)$ via buoyancy forces ${\bm f}\propto T{\bm e}_z$ in Eq.~\eqref{eq:incompressibility}. 
\end{itemize}
In this review on quantum computing, we will be concerned mostly with problems that are described by the incompressible Navier-Stokes and the passive scalar transport equations, \eqref{eq:incompressibility} and \eqref{eq:ade}. For concreteness and clarity of discussion, we will often consider two one-dimensional examples:
\begin{itemize}
\item  {\em The advection-diffusion equation} given by
\begin{equation}
        \frac{\partial c}{\partial t} + u\frac{\partial c}{\partial x} = \frac{1}{\rm Pe} \frac{\partial^2 c}{\partial x^2} + q\,,
\label{eq:scalar2}
\end{equation}
which is linear in the concentration field. In its simplest version, the advection velocity ${\bm u}={\rm const}$ or has a simple structure such as periodicity.
\item {\em The Burgers equation} given by  
\begin{equation}
    \frac{\partial u}{\partial t} + u\frac{\partial u}{\partial x} = \frac{1}{\rm Re}\frac{\partial^{2} u}{\partial x^{2}} + \xi\,,
    \label{eq:Burgers1d}
\end{equation}
which is nonlinear and dissipative. In comparison with the Navier Stokes equations, the pressure gradient is absent here; cf.~Eq.~\eqref{eq:incompressibility}. Note that the one-dimensional Burgers flow is also compressible (since $\partial u/\partial x\ne 0$) and can develop shocks by the nonlinearity of the dynamics term, $u(\partial u/\partial x)$.  
\end{itemize}
Aside from the dimensionality (which could be quite important), the nature of nonlinearity is the same for Burgers and Navier Stokes equations, so the implications of this work could extend to a wide class of problems relevant to astrophysics---well beyond standard fluid mechanics. Clearly, all levels of description require initial and boundary conditions for the problems to be mathematically well-posed. We will briefly describe below how the fluid flow equations are solved numerically on classical computers. 

We first consider the Boltzmann equation \eqref{Boltzmann}, whose analytical solutions usually focus attention on simplifying or modeling the collision term. Putting it to zero will produce either a free molecular flow or the equilibrium Maxwellian distribution. Further theoretical methods are based on Chapman-Enskog expansions around the equilibrium solution. Direct simulations using Monte-Carlo methods, especially those following the procedures of Bird \cite{Bird1970} are often used, especially for simulating hypersonic flows. The simplified form of the collision term is often the BGK form \cite{Bhatnagar1954}.  
\begin{figure*}[htpb!]
    \centering
    \includegraphics[scale=0.45]{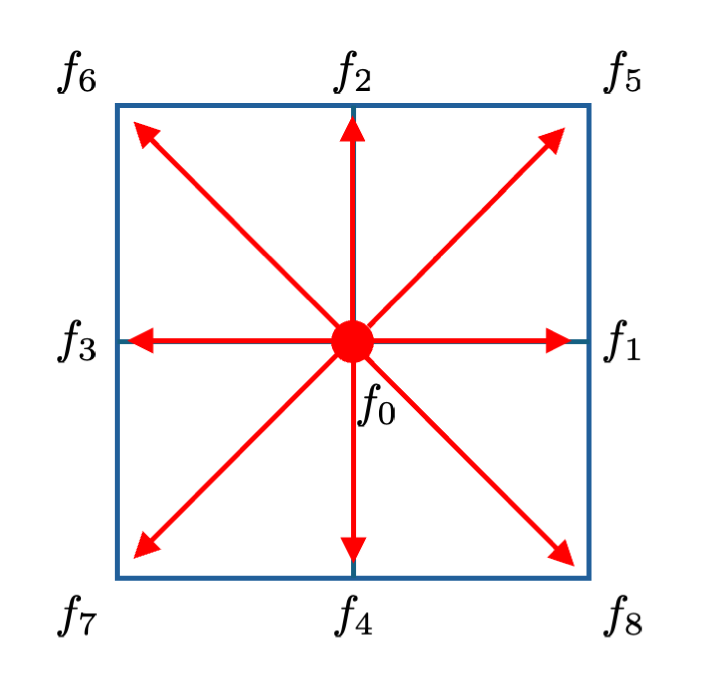}
    \caption{Sketch of the discrete space directions to update the distribution function $f$ in a two-dimensional lattice Boltzmann method.}
    \label{fig:Fig3}
\end{figure*}

An important invention is the discrete form of the Boltzmann equation. First, the second advection term is neglected in Eq.~\eqref{Boltzmann}, i.e., no dependence on ${\bm v}$. Secondly, as in various other simulation methods, the BGK approximation \eqref{BGK} is used for the collision term. Third, we restrict the dynamics of $f({\bm x},t)$ in space to a number of discrete directions ${\bm e}_i$, as illustrated in Fig.~\ref{fig:Fig3} for the two-dimensional case. This results in the following simplified dynamics of the particle distribution:
\begin{equation}
\frac{\partial f}{\partial t} + {\bm v}\cdot{\bm \nabla} f = -\frac{f-f^{\rm eq}}{\tau_{\rm rel}} \;\;\longrightarrow \;\; f_i({\bm x}+{\bm e}_i\Delta x, t+\Delta t)=f_i({\bm x},t)-\frac{f_i-f_i^{\rm eq}}{\tau_{\rm rel}}\,,  
\label{Boltzmann}
\end{equation}
with $i=1,...,n_d$ with $n_d = \{2, 9, 27\}$ for dimensions $d=1,2,3$. This is the basic concept of the {\em lattice Boltzmann method} (LBM) \cite{Chen1998,Succi2001}.

A variety of numerical methods exists for solving the macroscopic fluid flow equations \cite{Ferziger1999}, depending on the specific fluid flow system---for example, whether the flow is compressible or incompressible. We illustrate only the simplest methods, those that will be adapted in the quantum algorithms to be discussed later in this paper. One of them is based on {\em finite difference methods} (FDM), which approximate derivatives with respect to time and space by difference quotients. The order of the accuracy of the finite difference approximation depends on the number of grid point used. Equation  \eqref{eq:scalar2} becomes, for one dimension with $q=0$ and a constant advection velocity $u={\rm const},$ 
\begin{equation}
\frac{\partial c}{\partial t} + u \frac{\partial c}{\partial x} = \frac{1}{\rm Pe} \frac{\partial^2 c}{\partial x^2} \;\;\longrightarrow\;\; c_i^{n+1}=c_i^n-\frac{u\Delta t}{2\Delta x}(c^n_{i+1}-c_{i-1}^n)
+ \frac{\Delta t}{{\rm Pe} (\Delta x)^2}(c_{i+1}^n-2c_i^n+c_{i-1}^n)\,,  
\label{FDM}
\end{equation}
 when the explicit Euler method is used. We discretize $c(x,t)$ by $c_i^n$ with spatial grid index $i$ and the time step index $n$.   

Next to FDM, {\em spectral} and {\em pseudo-spectral methods} are popular, in particular for incompressible turbulence for a simple geometry of volume $V$. The starting point is an expansion of the turbulence fields, such as ${\bm u}$, $T$, and $c$, in series of orthogonal basis functions of the underlying Hilbert space $L_2(V)$, which satisfy the boundary conditions. The original partial differential equation is thus converted into an (infinite) system of ordinary differential equations by successive projection of the original equations on each of the subspaces spanned by an individual basis vector. For one dimension, $\xi=0$, and periodic boundary conditions along a length $L$, the Burgers equation  \eqref{eq:Burgers1d} becomes    
\begin{equation}
    \frac{\partial u}{\partial t} + u\frac{\partial u}{\partial x} = \frac{1}{\rm Re}\frac{\partial^{2} u}{\partial x^{2}} \;\;\longrightarrow\;\;
    \frac{d u_k}{dt} = -\frac{ik}{2}  \sum_q u_q u_{k-q} - \frac{k^2}{\rm Re} u_k\,.
    \label{PS}
\end{equation}
We have used a Fourier series expansion $u(x,t)=\sum_k u_k(t) \exp (ikx)$ which turns the nonlinear advection into a convolution sum with wavenumbers $k=\pm 2\pi n/L$ and $n\in \mathbb{Z}$. The expansion series has to be truncated to a finite sum depending on the resolution adopted. While the linear dissipation term is easily evaluated in wavenumber space, the convolution sum would require $N^2$ operations for an expansion to $N$. This is improved by a fast Fourier transformation (FFT) back into physical space, where products can be evaluated more accurately \cite{Pope2000}. This switching between the best-suited two ``worlds" is the core idea of the pseudo-spectral method \cite{Orszag1972}. Further details are provided in Section 8 when discussing the derivation of Galerkin models. 

Turbulent processes are either computationally resolved or modeled or parametrized. This process proceeds mostly at the following three levels of description:  
\begin{itemize}
\item {\em Direct numerical simulations} (DNS) resolve all scales and dynamics of the turbulent flow from the largest scale $L$ ($\sim$ a correlation scale within the fluid volume) to the smallest scale, $\eta_K$, below which viscous dissipation dominates the fluid dynamics. Usually, no modeling or parametrization of the remaining scales is required. Box 1 illustrates why this tool cannot be used for computing all practical flows.

\begin{shaded}
\label{Box:Example0}
\begin{center}
{\bf Box 1: Supercomputer simulation of isotropic turbulence}
\end{center}
\vspace{0.2cm}

\noindent
We consider the three-dimensional simulation of homogeneous, isotropic turbulence (HIT) \cite{Frisch1994}. The typical numerical setup is a cubic box $V$ of side length $L$ with periodic boundary conditions in all three space directions; see Fig.~\ref{fig:Fig1} again. The Navier-Stokes equations are solved using a pseudo-spectral method. In direct numerical simulations (DNS), we choose an $N$ such that even the smallest length scales in the flow are resolved adequately \cite{Yeung2018}. In a typical simulation, the large-scale $L$ and the Kolmogorov dissipation length $\eta_K=(\nu^3/\langle\epsilon\rangle)^{1/4}$ form the scale range; $\nu$ is the kinematic viscosity and $\langle\epsilon\rangle = 2\nu \langle S_{ij}S_{ij}\rangle$ is the mean kinetic energy transfer rate from scale $L$ to $\eta_K$, perhaps as a cascade via intermediate scales. A conventional estimate shows that $L/\eta_K$ grows with Reynolds number according to $L/\eta_K\sim {\rm Re}^{3/4}$, leading to spatial grid size 
\begin{equation}
N^3=\left(\frac{L}{\eta_K}\right)^3\sim {\rm Re}^{9/4}\,.
\label{eq:Re}
\end{equation}
One should also keep in mind that the time step of the numerical integration scheme decreases with $Re$. One might think that the number of integration time steps $N_t$ scales as $N_t=\left(\frac{T_0}{\tau_K}\right)\sim {\rm Re}^{1/2}$, where $T_0 = L/U$ is the large-eddy turnover time ($U$ being a characteristic large scale velocity), but a more suitable estimate is the time taken by the large-scale velocity to traverse $\eta_K$. This yields
\begin{equation}
N_t \sim {\rm Re}^{3/4},
\label{eq:Re1}
\end{equation}
yielding a basic complexity estimate, $C_T$, for advancing the fully developed turbulent flow of $Re$ by $T_0$, to be  
\begin{equation}
C_T=N_t N^3\sim {\rm Re}^{3}\,.
\label{eq:Re1}
\end{equation}
It becomes immediately clear that a DNS of the flow around an aircraft wing (${\rm Re} \gtrsim 10^6$) or of atmospheric turbulence (${\rm Re} \sim 10^8$) is still out of reach, despite the fact that the most recent turbulence simulations have advanced tremendously. Two examples are the DNS of HIT 
with $N=32,768$ on the Frontier system (No. 3 in the Top500 list \cite{Top500} in November 2026) at Oak Ridge National Laboratory (USA) \cite{Yeung2025} and $N=24,576$ on the Fugaku system (No. 9 in the Top500 list \cite{Top500} in November 2026) at the RIKEN Center for Computational Science (Japan) \cite{Kaneda2025}. Practical turbulence applications often require the resolution of thin layers near the domain boundaries and simulations over several $T_0$ (sometimes hundreds or thousands of $T_0$, as in the case of two-dimensional convection) to obtain converged statistics. Both features increase computational costs significantly. Thus the DNS of high-Reynolds-number turbulent flows remains a challenge for classical digital computing on even the most powerful computers.     
\end{shaded}

\item {\em Large-eddy simulations} (LES) resolve only those that are large than a filter width $\Delta$. In the simplest case, this results in

\begin{equation}
{\bm u}({\bm x},t)=\tilde{\bm u}({\bm x},t) + {\bm u}_{\rm SGS}({\bm x},t) \quad \text{with}\quad \tilde{\bm u}({\bm x},t)=\frac{1}{\Delta^3}\int_V G\left(\frac{{\bm x}-{\bm y}}{\Delta}\right) {\bm u}({\bm y},t) d^3y\,,
\label{eq:LES}
\end{equation}
In the case of incompressible Navier-Stokes flow, the coarse grid equation is given by 
\begin{align}
        \frac{\partial \tilde{\bm u}}{\partial t} + \tilde{\bm u}\cdot {\bm \nabla} \tilde{\bm u} = \frac{1}{\rm Re} {\bm \nabla}^{2} \tilde{\bm u} -  {\bm \nabla} \tilde{p} + \tilde{\bm \xi} - {\bm \nabla} \cdot \hat{\tau}_{\rm SGS}\,,
\label{eq:LES1}
\end{align}
with the subgrid-scale (SGS) stress tensor $\hat{\tau}_{\rm SGS}=\widetilde{{\bm u}\otimes {\bm u}}-\tilde{\bm u}\otimes \tilde{\bm u}$.
The equation is not closed, caused by the nonlinearity of the Navier-Stokes dynamics, which results in an additional stress of the small-scales on the resolved ones. The divergence of the subgrid-scale (SGS) stress tensor has to be modeled by the coarse-grid fields \cite{Pope2000,Rodriguez2019}. This is the {\em closure problem} in turbulence modeling.    

\item {\em Reynolds-averaged  Navier-Stokes equations} (RANS) decompose the turbulence fields into a mean flow and fluctuations about this mean, termed the Reynolds decomposition of the fields, as 
\begin{equation}
{\bm u}({\bm x},t)=\langle{\bm u}({\bm x})\rangle + {\bm u}'({\bm x},t)\,,
\label{eq:RANS}
\end{equation}
where $\langle\cdot\rangle$ can be an ensemble or time average. We then have
\begin{align}
        \langle {\bm u}\rangle\cdot {\bm \nabla} \langle {\bm u}\rangle = \frac{1}{\rm Re} {\bm \nabla}^{2} \langle {\bm u}\rangle -  {\bm \nabla} \langle p\rangle  + \langle {\bm \xi}\rangle - {\bm \nabla}\cdot \langle {\bm u}'\otimes {\bm u}'\rangle\,.
\label{eq:RANS1}
\end{align}
The time dependence here has been eliminated because of the time averaging procedure. Ensemble averaging can leave the time dependence in tact. One can include time dependence particularly when time dependence of the averaged fields is slow. These are known as unsteady RANS models. The last term on the right hand side of Eq.~\eqref{eq:RANS1} is a divergence of the Reynolds stress tensor. This term has to be modeled by large-scale fields \cite{Pope2000}, similar in spirit to the LES approach. Figure~\ref{fig:Fig3a} illustrates a jet flow computed by the above three methods.
\end{itemize}
\begin{figure*}[htpb!]
    \centering
    \includegraphics[scale=0.5]{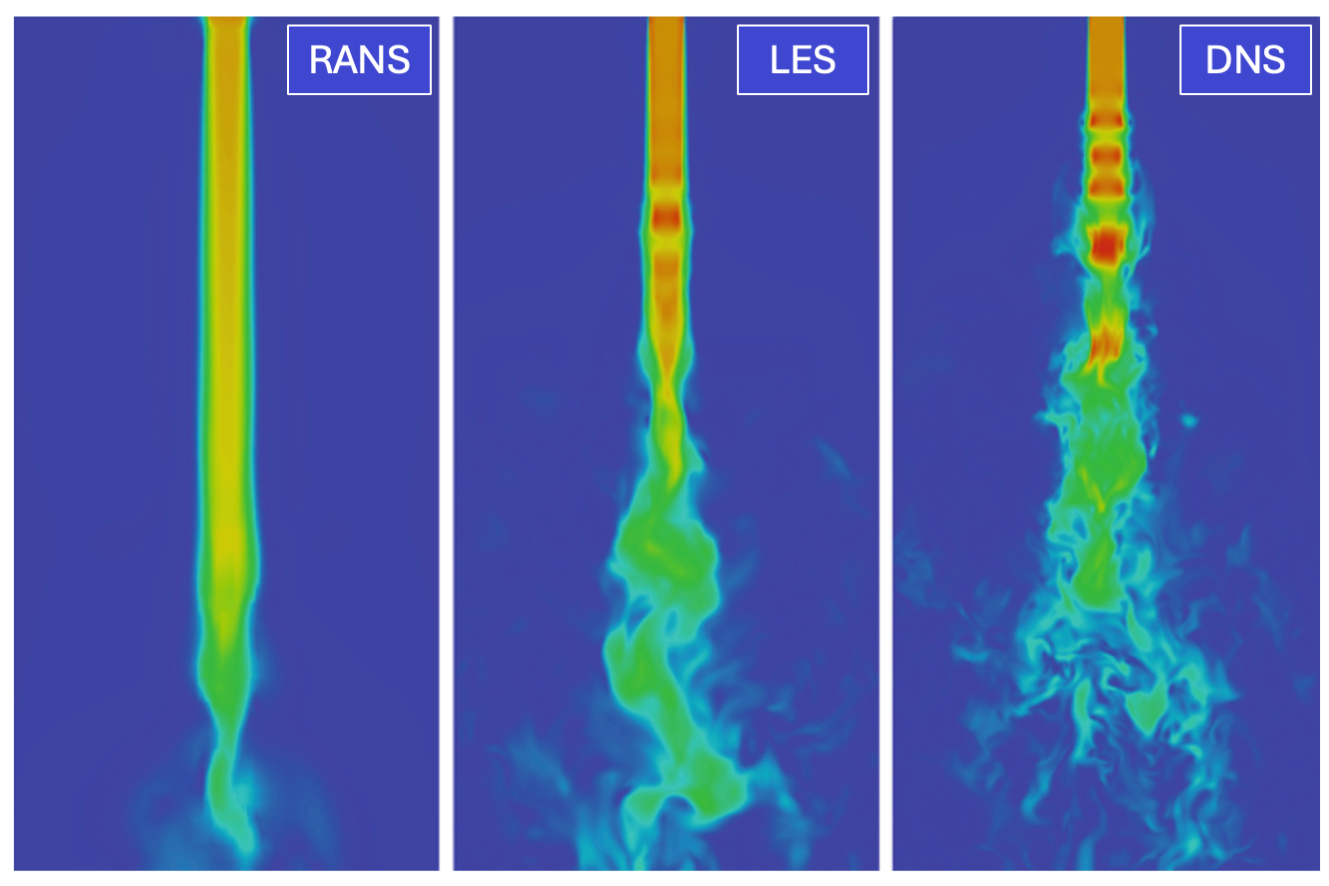}
    \caption{Classical numerical methods for fluid flows. Snapshots of a turbulent jet flow at the RANS, LES, and DNS levels of numerical modeling. An increasing number of small-scale features are observable when an increasing number of scales is resolved in the numerical method. The figure is adapted from ref.~\cite{Rodriguez2019}.}
    \label{fig:Fig3a}
\end{figure*}
This concludes our primer on (classical) computational fluid dynamics. We will now move on to quantum computing.

\subsection{Can quantum computing usher in a new era of fluid dynamic simulations?}

\begin{figure*}[htpb!]
    \centering
    \subfloat[]{\includegraphics[trim={0.8cm 0.2cm 0.6cm 0.2cm},clip=true,scale=0.34]{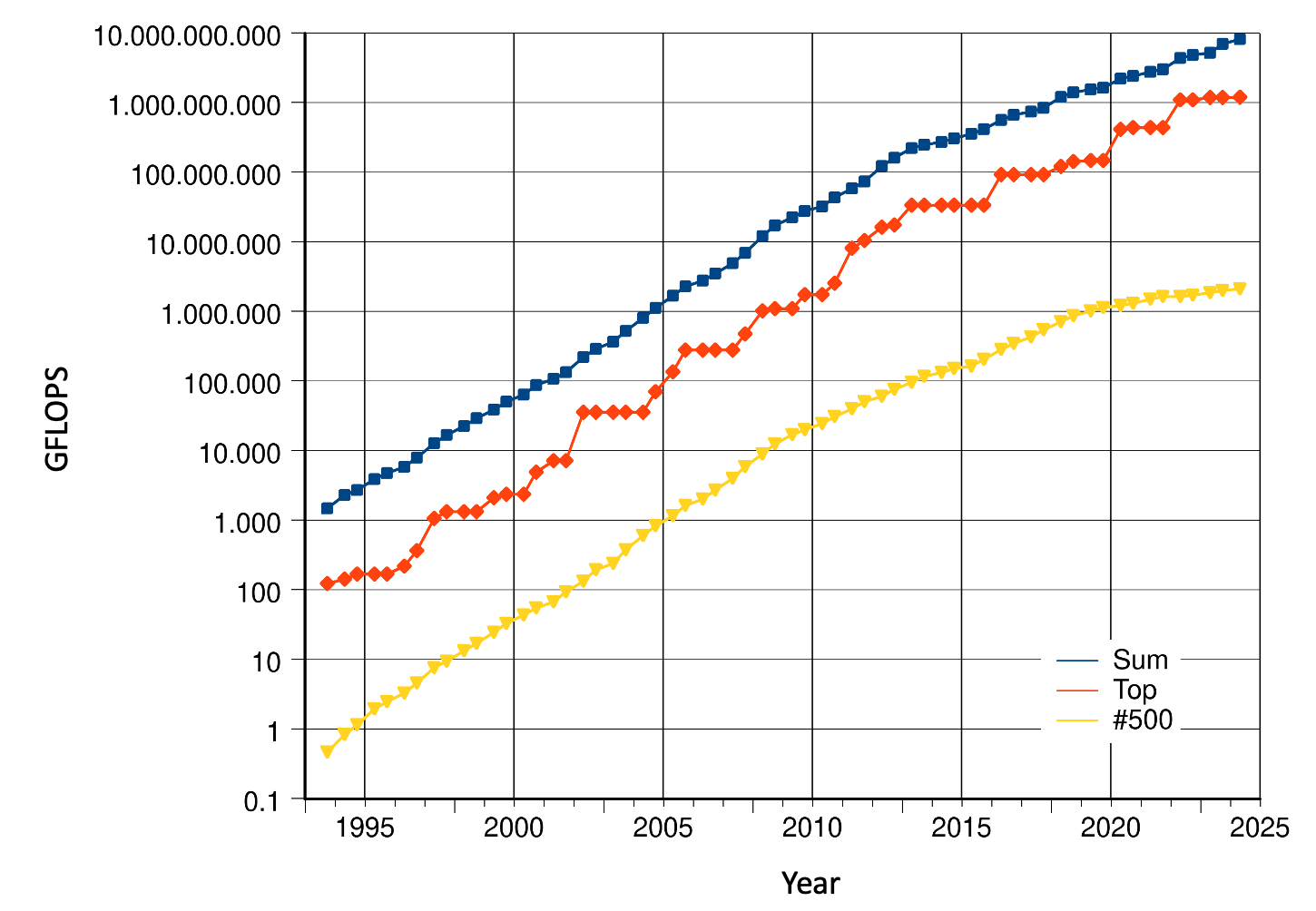}}
    \subfloat[]{\includegraphics[trim={-0.2cm 0cm 0cm 0.2cm},clip=true,scale=0.53]{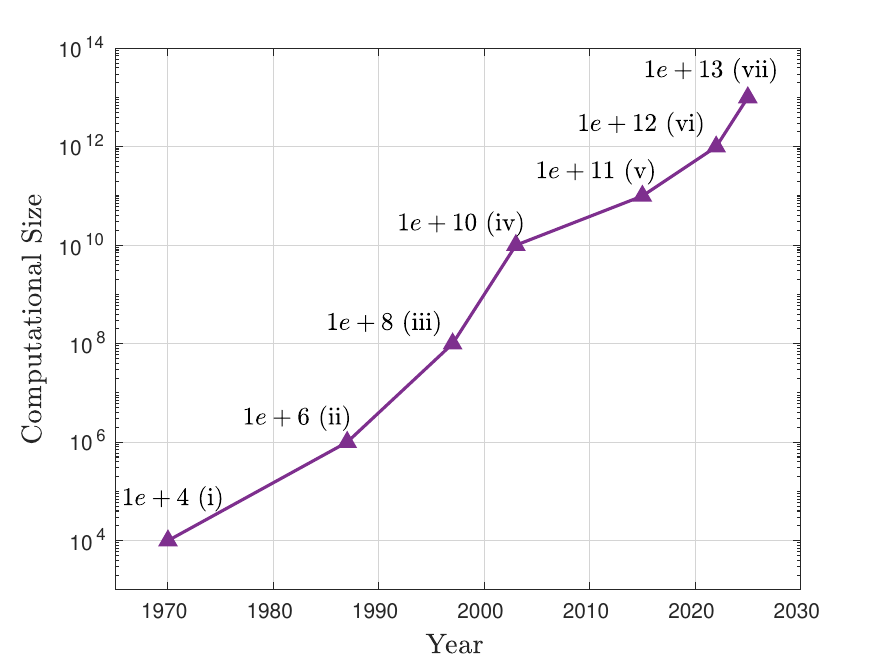}}
    \caption{(a) Increase of the computing power expressed in Giga Floating Point Operations (GFLOPS) versus year for the last 20 years. Data are taken from the TOP500 list \cite{Top500} of the worldwide fastest supercomputers which is released twice a year on the basis of a package of linear algebra problems from the LINPACK software library. The yellow data points stand for the computing power of no. 500 in the list, the red for no. 1. Blue symbols stand for the cumulative computing power of the 500 fastest supercomputer. The figure is adapted from Wikipedia. (b) Corresponding time evolution of the computational grid sizes of direct numerical simulations of three-dimensional isotropic box turbulence. The 7 grid sizes reach from $ 32^{3}$ all the way up to $32000^{3}$ points represented by labels (i)-(vii), which stand for the 7 refs.~\cite{Orszag1972,Kida1987,Yeung1997,Kaneda2003,Yeung2015,Ravikumar2019,Yeung2025}, respectively.}
    \label{fig:top500}
\end{figure*}

Figure \ref{fig:top500} displays the growth of the computational power over the past 20 years, see ref.  \cite{Top500} from November 2025. The computing power is measured in floating point operations per second (FLOPS). We have now exceeded the ExaFLOP scale, corresponding to $10^{18}$ operations per second. The power law growth of the total computing power in the Top500 list is a manifestation of Moore's law, which, in a nutshell, states that the number of transistors that can be integrated on a chip doubles every 2 years. The curve displays, interestingly, a change of the exponent after 2015, most probably caused by the growing limitations of integrating more elementary units on chips. Furthermore, the high-density packing of computer chips requires new means of cooling circuits, and raises pressing demands on the energy consumption of supercomputer devices.  A Green500 list of the most energy-efficient supercomputers is published since 2013 in parallel to the Top500 \cite{Top500}. This list measures FLOPS per watt.  

We see that new computing paradigms in comparison to the von Neumann architecture \cite{Neumann1945} might be necessary to address the \enquote{curse of dimensionality} in classical simulations of fluid flows and the energy consumption requirements of data processing. Leaving aside the route of neuromorphic computing, the emerging paradigm of quantum computing (QC) and the related quantum computing technology show a promise to overcome the slowdown in computing power growth. One reason is the exponentially increasing encoding capability for quantum bits---in short {\em qubits}, which is the smallest quantum information unit \cite{Nielsen2010}. Specifically, the supercomputing example in Box 1 with a computational grid of $N^3=32768^3=2^{45}$ would require, in principle, only 45 noise-free qubits of a quantum computer (which we will introduce in more detail in Section 2) are sufficient to store a snapshot of one velocity field component. Many algorithmic and technological hurdles still have to be considered before QC reaches maturity, starting with the reliable and fault-tolerant quantum technology to new ways of designing quantum algorithms for solving physical model equations and for data processing. Currently, the computing capabilities and energy consumption of quantum computers are open questions to be understood \cite{Chen2023}. We will touch this point in brief again in the final section.   

In this article, we focus on the value of QC for computational fluid dynamics (CFD). QC performs mathematical operations following the {\em linear} laws of quantum mechanics, which endow such computers with potentially radical advantages of speed and memory \cite{Nielsen2010}. This is termed the {\em quantum advantage}. How to apply linear quantum physics to solve nonlinear problems more efficiently than classical computing technology? In this review, we will provide an extensive overview of possible directions to address this fundamental question. Several directions have now been explored to varying extents; advances have already been made in the last few years, and the frontiers of QC are being pushed forward constantly \cite{Preskill2018,Deutsch2020}. These advances require a review from the perspective of applications and a critical assessment of the potential capabilities of this new computing paradigm of Quantum Computational Fluid Dynamics (QCFD) for solving complex nonlinear problems. The fundamental objective here is to take stock of the impending challenges, lessons learned, and the progress made, to identify critical focus areas that constitute a road-map for QCFD, over the next five years and beyond. This is our motivation. 

At this point, we wish to mention previous perspective papers on this subject \cite{Bharadwaj2020,Succi2023a,Tennie2025}. We also call attention to details and caveats that generally go unnoticed but are critical to realizing actual flow simulations on a real quantum computer. It is our hope that this article would help guide ongoing efforts and future advances, while also serving as a good starting point for entrants to the field. Data generation and processing on quantum computers found their way into fluid dynamics via two major routes:
\begin{itemize}
\item Numerical methods and algorithms based on the laws of quantum mechanics to solve the underlying ordinary or partial differential equations of fluid motion, which are mostly nonlinear as we have seen in the primer on CFD. This defines QCFD. 
\item Data-driven reduced-order modeling, processing or classification of fluid flows by Quantum Machine Learning (QML) \cite{Biamonte2017}, which brings together the two research fields of machine learning and quantum computing that appear distinct at a first glance. 
\end{itemize}
We keep as background reference the phenomenon of fluid turbulence, especially given its computational demands, but will also refer to other nonlinear dynamical systems.  We point to existing reviews on the subject, including our own \cite{Bharadwaj2020,Succi2023a,Itani2025}, which discuss fluid dynamics and turbulence \cite{Tennie2025}, but also neighboring fields such as weather and climate prediction \cite{Tennie2023,Schwabe2025} or plasma physics \cite{Dodin2021,Yang2025}.   

The manuscript is organized as follows. First, we give in Section~2 a quick introduction to the foundations of quantum computing and the relevant parts of quantum mechanics. Section 3 discusses the differences between classical and quantum computing, in particular how to handle nonlinearity and dissipation. We present the hardware platforms for quantum computing in Section~4. Section 5, the longest section of the review, summarizes the major directions of quantum algorithms for solving fluid flow equations on a quantum computer with a focus linear methods. Section 6 turns to embeddings of nonlinear fluid dynamics in quantum algorithms. Many of the algorithms in both sections are {\em hybrid} algorithms---in the sense that several steps, such as an optimization of a cost function, are performed classically. The challenges that are connected with encoding of classical data and their readout are also discussed in these sections. In Section~7, we discuss the lessons to be learned from quantum-inspired methods, while Section~8 includes a summary of quantum machine learning algorithms to build nonlinear reduced order fluid flow models or learn data distributions. Section 9 concludes with a summary of quantum advantage to be had in computing fluid flows and a perspective on the prospects for quantum computing of fluid flows.

\section{What is different about quantum computing?}
The storage and processing of information in accordance with the rules of quantum mechanics opens doors to potentially lucrative computational advantages of QC as well as unfavorable bottlenecks. Three core concepts of QC are: (1) data encoding, (2) quantum parallelism, and (3) entanglement. They make QC fundamentally different from classical computing, as outlined below. The foundation of quantum mechanics are set up in 4 axioms on the definitions of quantum states and physical observables, the meaning of the measurement of a quantum system, and the time evolution of a quantum state. Detailed discussions are found in standard textbooks such as the one by Nielsen and Chuang \cite{Nielsen2010}. We will use the bra-ket notation due to Paul Dirac, where a \enquote{ket} vector $\ket{\psi}$ is a (column) vector with complex components $\psi_k$ and \enquote{bra} $\bra{\psi}$ vector is a transposed (row) vector with conjugate complex entries $\psi_k^*$. The discussion in this review will be mainly on the so-called qubit-based QC. From a mathematical point of view this framework boils down to linear algebra in finite-dimensional vector spaces over $\mathbb{C}$. We will not detail a second framework of {\em photonic quantum computing} in which quantum information can be represented by electromagnetic fields in the continuous variable formulation \cite{Romero2025}.

\subsection{Quantum states and information encoding} 
A single classical bit, the elementary information unit on a classical computer, can take only two discrete values, namely $0$ or $1$. The corresponding fundamental element in quantum systems is a qubit, which is a vector in the the Hilbert space ${\cal H}=\mathbb{C}^2$, represented by the basic states (0,1) or (1,0), corresponding to the up or down spin states of an electron, for example. Any single qubit is a unit vector in the same Hilbert space, but the superposition property of quantum mechanics states that it can assume an infinite number of possible states made up of the linear combination of the two basis states, as 
\begin{equation}
|q_1\rangle=c_0|0\rangle+c_1|1\rangle=c_0
\left(
\begin{array}{c}
1 \\ 0\\
\end{array}\right)
+c_1
\left(
\begin{array}{c}
0 \\ 1\\
\end{array}\right)\,, \label{eq:ket}
\end{equation}
with $c_0, c_1\in \mathbb{C}$ and $\sqrt{|c_0|^2+|c_1|^2}=1$. The latter property comes from the Born rule which states, in rough terms, that the qubit, when measured by an observer, will be found in one of the two basic each states, each with a probability that sums up to unity. Here we have represented the quantum state $q_1$ in the ket notation in which the basic states are $|0\rangle$ and $c_1|1\rangle$. The right hand side explains the meaning of this notation. 

To sum up, quantum states are vectors in a Hilbert space. This is the {\em first axiom of quantum mechanics}. A Hilbert space ${\cal H}$ is a complete linear space dressed with an inner product $\langle \phi|\psi\rangle$, where $\phi$ and $\psi$ are any two quantum states. The vectors $|0\rangle$ and $|1\rangle$ are the basis vectors of $\mathbb{C}^2$. The quantum state $\ket{q_1}$ describes a discrete two-level system which can be (with a certain probability) in one state or another. A two-qubit state vector is the tensor product of two single-qubit vectors, 
\begin{equation}
|q_2\rangle=|q_1\rangle\otimes |q_1^{\prime}\rangle \in \mathbb{C}^2\otimes \mathbb{C}^2\,.
\end{equation}
The basis of this tensor product space is given by 4 vectors: $|0\rangle=|0\rangle\otimes |0\rangle = \ket{00}$, $|1\rangle=|0\rangle\otimes |1\rangle = \ket{01}$, $|2\rangle=|1\rangle\otimes |0\rangle = \ket{10}$, and $|3\rangle=|1\rangle\otimes |1\rangle = \ket{11}$. A generalization to an $n$-qubit quantum state is given by
\begin{equation}
   \ket{\Psi} = \sum\limits_{k=0}^{2^n-1} c_k \ket{k} \in \underbrace{\mathbb{C}^2\otimes \dots \otimes \mathbb{C}^2}_{n} \hspace*{1em} \text{with} \hspace*{1em} \sum\limits_{k=0}^{2^n-1} |c_k|^2 = 1\,.
   \label{eq:state}
\end{equation}
Here, $\ket{k}$ is the $k$-th basis vector. In QC this expansion defines a {\em quantum register} with a dimension of $2^n$; the underlying Hilbert space for $n$ qubits has the same dimension. A quantum state $\ket{\Psi}$ is called {\em fully separable} if it can be written as a tensor product of individual qubits,
\begin{equation}
   \ket{\Psi} = \overset{n}{\underset{i=1}{\bigotimes}} \,\ket{q_i} \,,
\end{equation}
where $\ket{q_i}$ are given by Eq.~\eqref{eq:ket}. It is called {\em separable} if a tensor product decomposition of $\ket{\Psi}$ into blocks is possible if at least one multi-qubit quantum state $\ket{q_i}$ is not fully separable. Multi-qubit quantum states which are not separable are called {\em entangled}, this being a unique property of quantum physics that does not have its counterpart in classical physics. An $n$-qubit quantum state is called {\em fully entangled} if there is no separable subspace of qubits. We will come back to more details on entanglement later in this section.

\subsubsection{Encoding schemes of classical data into qubits}
\label{subsec:qubits}
The first important step is that of {\em physical encoding of (classical) data} in a form understandable to a quantum computer---from bits to qubits. The information we intend to store---which in the present case could be a velocity field component or a scalar field value---can be encoded in one of two ways: 
\begin{itemize}
\item {\em Amplitude encoding} by loading the data in the complex coefficients $c_k$ of Eq.~\eqref{eq:state}.   
\item {\em State encoding} by loading the data as binary values corresponding to the standard bases of the Hilbert space, such as $|0\rangle,|1\rangle,|01\rangle,|11\rangle \dots$. 
\end{itemize}
Although the former encoding seems to be a popular choice given the access to a continuous range of complex numbers, both methods find their applications. For most of this review, we will discuss amplitude encoding. While a $n$-bit classical register encodes information in $n$ coefficients, a $n$-qubit quantum register can take $2^n$ coefficients. This leads to significantly enhanced encoding capabilities, which we mentioned in Subsection 1.2. Recall that 45 qubits would be enough to store a real scalar field on $N^3=32768^3$ grid points. We keep in mind that current near-term quantum computers have now up to a thousand qubits. However, simulating a fluid flow problem on a quantum computer needs a far larger number of qubits than those required to store the fields of interest. This is in part because many qubits are necessary to render one qubit reliable. These {\em ancillary qubits} (in short ancillas) are necessary also to perform certain algorithm-specific operations or to collect information for a subsequent measurement or minimization of errors. Successful algorithms require the total number of qubits (denoted as the {\em qubit complexity}) to be small; in order to attain the exponential advantage in terms of memory one needs to have logarithmic complexity in the problem size. 

\subsubsection{Physical observables} 
The second major point concerns physically observable quantities---or observables for brevity. Examples are the momentum ${\bm p}$, the position ${\bm x}$, the spin ${\bm s}$, or the total energy. 
An axiom of quantum mechanics is that observables are expressed as self-adjoint or Hermitian linear operators $A: {\cal H}\to {\cal H} : \ket{\psi} \mapsto A \ket{\psi}$ with $A=A^{\dagger}$. Self-adjoint operators have a very convenient spectral representation: the eigenvalues $\lambda_n$ are real and the corresponding eigenvectors $\ket{\phi_n}$ are orthogonal. That is,
\begin{equation}
   A\ket{\phi_k} = \lambda_k \ket{\phi_k} \quad \mbox{with} \quad \langle\phi_k|\phi_m\rangle=\delta_{km} \quad k,m=0,...,2^n-1\,.
   \label{eq:eig}
\end{equation}
The eigenbasis of the observable $A$ can be taken as a basis for ${\cal H}$---that is, compared to \eqref{eq:state}, 
\begin{equation}
   \ket{\Psi} = \underbrace{\sum_{k=0}^{2^n-1} \ket{\phi_k} \bra{\phi_k}}_{=\mathbb{I}} \Psi\rangle             = \sum_{k=0}^{2^n-1} \langle \phi_k|\Psi\rangle \ket{\phi_k} 
              = \sum_{k=0}^{2^n-1} \tilde{c}_k \ket{\phi_k}\,,
\end{equation}
with $\mathbb{I}$ as the identity operator. The outer product relation $\sum_k \ket{\phi_k}\bra{\phi_k}=\mathbb{I}$ expresses the completeness of the eigenbasis of the underlying Hilbert space, i.e., every element $\ket{\Psi}\in {\cal H}$ can be expressed as a linear combination of these basis vectors. Observables become complex $2^n\times 2^n$ matrices in a Hilbert space for a $n$-qubit register. Of particular importance are the matrix components of the spin vector ${\bm s}$, an internal degree of freedom of elementary quantum particles (such as electrons), which is given by
\begin{equation}
{\bm s}= \frac{\hbar}{2} 
\left(
\begin{array}{c}
\sigma_x \\ \sigma_y\\ \sigma_z \\
\end{array}\right) \;\;\; \mbox{with}\;\;\;
\sigma_x=X=\left(
\begin{array}{rr}
0 & 1 \\ 1 & 0\\
\end{array}\right)
,\;\; 
\sigma_y=Y=\left(
\begin{array}{rr}
0 & -i \\ i & 0\\
\end{array}\right)
,\;\; 
\sigma_z=Z=\left(
\begin{array}{rr}
1 & 0 \\ 0 & -1\\
\end{array}\right), 
\label{eq:pauli}
\end{equation}
with $\hbar=h/2\pi$ where $h$ is Planck's constant. The three components of ${\bm s}$ are the Pauli matrices $\sigma_k$ with $\sigma_k=\sigma_k^{\dagger}$ and $\sigma_k^2=\mathbb{I}$ (which are thus also unitary $2\times 2$ matrices). The eigenbasis of $\sigma_z$ is $|0\rangle$ for eigenvalue +1 and $|1\rangle$ for -1. Exactly this eigenbasis is the standard basis of a quantum computer; correspondingly the observable is extended to $\sigma_z\otimes\dots\otimes\sigma_z$ for a quantum register consisting of $n$ qubits. 

One specific observable is the {\em density operator}, which for the simplest case of a pure quantum state $|\Psi\rangle$ is given by the outer product $\rho=|\Psi\rangle\langle\Psi|$. The self-adjoint $\rho$ satisfies $\rho^2=\mathbb{I}$ in pure quantum state case, it can be expressed as a linear combination of $\{\mathbb{I},\sigma_i\}$ for the single qubit case as 
\begin{equation}
   \ket{q_1} = \cos\frac{\theta}{2} |0\rangle+e^{i\phi} \sin\frac{\theta}{2}|1\rangle \;\;\Rightarrow \;\; \rho = \frac{1}{2}(\mathbb{I}+\cos(\phi)\sin(\theta) X +\sin(\phi)\sin(\theta) Y+ \cos(\theta) Z)\,.
\end{equation}
Identity and Pauli matrices form a basis to express any $\rho=|q_1\rangle\langle q_1|$. The expectation value of an observable $A$ in the $n$-qubit quantum state $\ket{\Psi}$ or the corresponding density operator $\rho=\ket{\Psi}\bra{\Psi}$ can be calculated as 
\begin{equation}
   \langle A\rangle_{\Psi} = \langle \Psi|A|\Psi\rangle = \sum_{k=0}^{2^n-1} \lambda_k |\langle \Psi|\phi_k\rangle|^2={\rm Tr} (\rho A)\,,
\end{equation}
where we used \eqref{eq:eig}. The last term uses the trace operation, the sum of the diagonal elements. The expectation value of an observable is connected to the eigenvalues; the term $|\langle\Psi|\phi_k\rangle|^2=P_k^2$ is the square of projection $P_k$ on the ray or eigenspace for $\lambda_k$. The (pure point) spectrum of eigenvalues of $A$ will play a central role in the measurement, which we will discuss next.

\subsubsection{Measurement process} 

In QC data are obtained by a measurement. Am important axiom of quantum mechanics determines the meaning of a measurement of an observable $A$. A measurement is a random projection on one of the $2^n$ eigenvalues $\lambda_k$ of $A$. As a result, the $n$-qubit quantum system $|\Psi\rangle$ collapsed into the normalized eigenstate 
\begin{equation}
\frac{P_k|\Psi\rangle}{\sqrt{\langle \Psi|P_k|\Psi\rangle}}=\frac{\tilde{c}_k}{|\tilde{c}_k|} \ket{\phi_k}\,.
\end{equation}
When the measurement is repeated once more for an identically prepared $|\Psi\rangle$ a different outcome results, namely a random projection on another eigenstate of $A$. 

We now recall from Subsection 2.1.2 that the eigenbasis of the Pauli matrix $Z$ (or $\sigma_z$) is identical to the standard basis $\{\ket{0},\ket{1}\}$ in which any quantum algorithm is typically started for each qubit on a quantum device. Thus, when repeating this procedure $N_s$ times ($N_s$ the number of shots) in a quantum algorithm, one can probe the expansion coefficients $c_k$ of Eq.~\eqref{eq:state}, not the complex numbers (with phases), but the probability amplitudes $|c_k|^2$ for $k=1,...,2^n$.

\subsection{Quantum parallelism}
\label{subsec:parallelism}
The next concept of {\em quantum parallelism} deals with the actual processing of the stored information. It determines the time evolution of a quantum state in a closed quantum system. This evolution is linear and reversible, thus realized by unitary transformations $U$ such that
\begin{equation}
\ket{\Psi(t)} = U(t) \ket{\Psi(0)} \quad \mbox{with} \quad U^{-1}(t)=U^{\dagger}(t)\,.
\label{eq:uni1}
\end{equation}
Following the Schrödinger picture, this unitary time evolution is realized by the equation of motion for a quantum system that carries his name:
\begin{equation}
i\hbar\frac{\partial \ket{\Psi(t)}}{\partial t} = H\ket{\Psi(t)}\,.
\label{eq:uni2}
\end{equation}
The Hamiltonian operator $H=T+V$ is self-adjoint, i.e. $H=H^{\dagger}$, and represents the total energy of the quantum system. The Schrödinger equation \eqref{eq:uni2} can be solved formally by 
\begin{equation}
\ket{\Psi(t)} = \exp\left(-\frac{i}{\hbar}Ht\right) \ket{\Psi(0)}\,.
\label{eq:uni3}
\end{equation}
Compared with \eqref{eq:uni1}, we immediately see that the matrix exponential in \eqref{eq:uni3} satisfies $U(-t)=U^{-1}=U^{\dagger}$ since the Hamilton operator is self-adjoint. It is important to stress once again that the quantum system has to be closed, i.e., isolated from the environment. This is certainly a strong idealization, which is hard to reach in real quantum computers even though the device is cooled to fractions of a milli-kelvin.

A quantum algorithm is composed of a quantum circuit that acts on $n$ qubits (or the quantum register) to perform a specific numerical operation, and it consists of a sequence of single- and two-qubit gates along each qubit; these are elementary unitary transformations.  
The quantum parallelism comes as a consequence, the unitary operator $U$ acts on all components of the quantum state vector at the same time in parallel:
\begin{equation}
U \ket{\Psi} = \sum_{k=0}^{2^n-1} U [c_k \ket{k}]\,.
\label{eq:uni4}
\end{equation}
This indicates the inherently parallelized nature of quantum gates and circuits, which can simultaneously operate in an exponentially large vector space. Quantum algorithms that efficiently utilize this property---known as time complexity---exhibit an exponential speed-up. Some popular instances of this property, relevant to numerical fluid flow simulations, could be the Quantum Fourier Transform (QFT) \cite{Nielsen2010} or the Harrow-Hassidim-Lloyd algorithm for solving linear systems of equations \cite{Harrow2009}. For a problem of size $N=2^n$, both algorithms perform their respective tasks in $O(\log(N))$ operations, whereas their classical counterparts take at least $O(N)$ operations, allowing an exponential speed-up in the scaling of asymptotic complexity. 

\subsection{Entanglement}
\label{subsec:entanglement}
Another important concept native to quantum computers is {\em quantum entanglement}, a property that has no classical analogue. Entanglement in a multi-body quantum system (or multi-qubit quantum register) induces an interaction between the individual components (or qubits), such that an individual cannot be described independently of the others. Let us briefly explain the consequences for a three-qubit case. Starting point are three qubits $\ket{q_A}\in {\cal H}_A$, $\ket{q_B}\in {\cal H}_B$, and $\ket{q_C}\in {\cal H}_C$. As already mentioned, a tensor product state $\ket{\Psi}=\ket{q_A}\otimes \ket{q_B}\otimes \ket{q_c} \in {\cal H}$ with ${\cal H}={\cal H}_A\otimes {\cal H}_B\otimes {\cal H}_C$ is (fully) separable if
\begin{equation}
\ket{\Psi} = \sum_{i=0}^{1} \sum_{j=0}^{1} \sum_{k=0}^{1} c_i^{(A)} c_j^{(B)} c_k^{(C)} \ket{i}\otimes \ket{j}\otimes \ket{k}\,.
\label{eq:ent1}
\end{equation}
It is fully entangled if the coefficients $c_{ijk}$ cannot be written as a product $c_i^{(A)}c_j^{(B)}c_i^{(C)}$, i.e.,
\begin{equation}
\ket{\Psi} = \sum_{i=0}^{1} \sum_{j=0}^{1} \sum_{k=0}^{1} c_{ijk} \ket{i}\otimes \ket{j}\otimes \ket{k}\,.
\label{eq:ent1}
\end{equation}
For the fully separable case, we have 8 complex coefficients (dim(${\cal H}$)=8), i.e., 16 real parameters. Three normalization constraints for the quantum states in the subspaces of ${\cal H}$ and three undetermined phases leave us with 10 real parameters. The fully entangled case obeys again 16 real parameters following from the 8 complex coefficients. However, this time only one normalization constraint and one undetermined phase have to be considered. This leaves us with 14 parameters. Consequently, the entangled state lives in a higher-dimensional state space as the separable one. Entangled states explore the full dimensionality of ${\cal H}={\cal H}_A\otimes {\cal H}_B\otimes {\cal H}_C$. In a maximally entangled state nothing is known about the individual subsystems. 
If one can devise ways to use entanglement for exploring nonlinear and nonlocal transformations and observables such as velocity correlation functions, quantum setting becomes natural for flow computations \cite{Gourianov2022}.

We point out that entanglement is a consequence of the tensor-product structure of composite systems, and not a signature of nonlinearity. It may appear nonlinear because some of the entanglement measures such as entropy are nonlinear, and also because the spread of entanglement of an evolving composite quantum system may resemble the growth of nonlinearly evolving interaction among various modes.

\subsection{Fundamental quantum algorithmic building blocks}
\subsubsection{Basic unitary gates}

A quantum algorithm on a quantum device is a sequence of elementary single- and two-qubit transformations $U_M U_{M-1} \dots U_0\ket{\Psi}$, which start with $U_0$ and end with $U_M$. These elementary unitary transformations are performed by {\em quantum gates}. The following classes of quantum gates exist:
\begin{itemize}
\item {\em Single-qubit Pauli gates $X$, $Y$, $Z$}: The Pauli matrices are not only self-adjoint, but also unitary matrices and thus used for very specific qubit manipulations. The $X$-gate causes a qubit-flip, the $Y$-gate a combined qubit- and phase-flip, and the $Z$-gate a phase flip which can be verified when $\ket{0}$ and $\ket{1}$ are plugged into the matrices in \eqref{eq:pauli}.
\item {\em Single-qubit Hadamard gate $H$}: This gate creates a uniform superposition state of the basis states and is given by
\begin{equation}
H=\frac{1}{\sqrt{2}} 
\left(
\begin{array}{rr}
1 & 1 \\ 1 &-1\\
\end{array}\right) \;\;\; \mbox{such that}\;\;\; H\ket{0}= \frac{1}{\sqrt{2}} (\ket{0}+\ket{1})\,. 
\label{eq:Hadamard}
\end{equation}
\item {\em Single-quibt rotation gates $R_X$, $R_Y$, $R_z$}: The rotation gates are the central single-qubit gates, given as
\begin{equation}
R_X(\theta)=\exp\left(-i\frac{\theta}{2}X\right)\,,\quad 
R_Y(\theta)=\exp\left(-i\frac{\theta}{2}Y\right)\,,\quad 
R_Z(\theta)=\exp\left(-i\frac{\theta}{2}Z\right)\,, 
\label{eq:Rot}
\end{equation}
with the rotation angle $\theta$. If an observable satisfies $A^2=\mathbb{I}$, which is the case for the Pauli matrices $X$, $Y$, and $Z$, one can simplify matrix exponentials \eqref{eq:Rot} to
\begin{equation}
\exp\left(-i\theta A\right) = \cos(\theta) \mathbb{I}+ i \sin(\theta) A\,.\label{eq:Rot1}
\end{equation}
\item {\em Two-qubit controlled unitary gates C$U$}: This class of gates performs a unitary transformation $U$ on a target qubit $\ket{q_2}$ once the control qubit $\ket{q_1}$ is in a particular state, e.g. $\ket{1}$. C$U$ gates thus connect two qubits and are represented by (complex) $4\times 4$ matrices. The most prominent two-qubit gates is the controlled NOT or controlled X gate (in short CNOT or C$X$), which operates as follows:
\begin{equation}
\mbox{CNOT}\, (\ket{q_0}\otimes \ket{q_1})=\ket{q_0}\otimes (\ket{q_0}\oplus\ket{q_1})\,. 
\label{eq:cnot}
\end{equation}
Here, $\oplus$ stands for an addition $q_0+q_1$ modulo 1 with $q_0, q_1={0,1}$; thus for $q_0=1$ the qubit $\ket{q_1}$ is flipped. C-$U$ gates create entanglement between qubits.
\end{itemize}
It can be shown, that (least number of) sets of universal quantum gates exist, which can represent any $n$-qubit quantum circuit. This characterizes a {\em universal quantum computer}. One such set contains $\{H, \sqrt{Z}, \sqrt[4]{Z}, \text{C-NOT}\}$; see \cite{Nielsen2010} for details on the constructive proof. Thus several further gates exist, such as two-qubit SWAP gates or three-qubit Toffoli gates, the latter of which are also known as CCNOT or CC$X$ gates. 
\vspace{0.2cm}

\begin{figure*}[htpb!]
    \centering
    \includegraphics[scale=0.24]{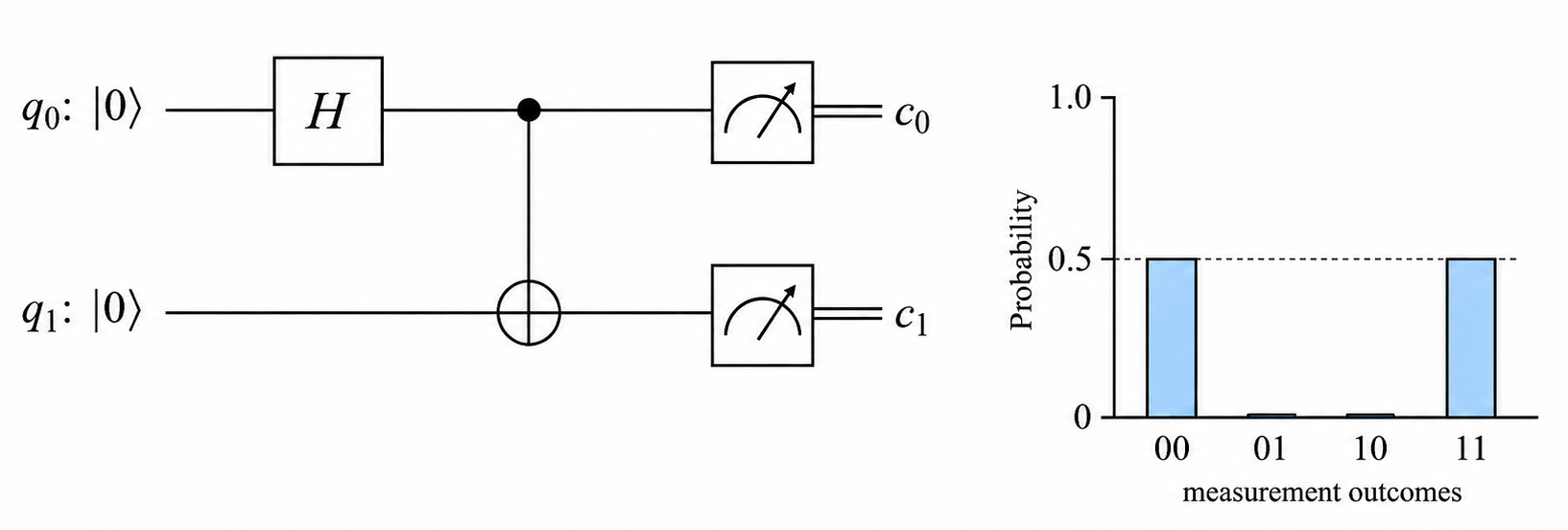}
    \caption{Quantum circuit for the creation of a maximally entangled two-qubit Bell state. The circuit consists of a Hadamard and a controlled NOT gate. The measurement is stored in classical bits $c_0, c_1 = \{0,1\}$. To the right is the histogram of the probabilities of the 4 eigenstates of the $Z$ observable. A single measurement stands for a collapse on one of these 4 states. The histogram is obtained by many repeated runs of identically prepared initial states. The Bell state is given by $|q_2\rangle=\frac{1}{\sqrt{2}}(|0\rangle \otimes |0\rangle+|1\rangle \otimes |1\rangle)$.}
    \label{fig:Bell}
\end{figure*}

\subsubsection{Quantum circuits}
A quantum circuit is the analogue of a classical logic circuit. Mathematically, 
\begin{equation}
 |\psi_{out} \rangle = U |\psi_{in} \rangle   
\end{equation}
where $U$ is the unitary matrix built from the action of a sequence of elementary gates of the type described above. This can be represented as
\begin{equation}
 U = U_iU_{i-1}U_{i-2}...U_1   
\end{equation}
where each $U_i$ is a unitary matrix built from one of the gates discussed above. Quantum circuits are practical realizations of this representation. For example, Pauli gates introduce qubit and phase flips, a Hadamard gate performs a superposition, a rotation gate rotates a qubit on the Bloch sphere, and a CNOT gate, to restate what has been stated above, transforms a quantum state
\begin{equation}
 a|00 \rangle + b|01 \rangle + c|10\rangle + d|11\rangle \;\;\longrightarrow\;\;  
 a|00 \rangle + b|01 \rangle + c|11 \rangle + d|10 \rangle\,, 
\end{equation}
where $|00\rangle$ is a short notation for $|0\rangle\otimes |0\rangle$ and so on. For example, the circuit shown in Fig.~\ref{fig:Bell} applies a Hadamard gate to qubit $q_0 = |0\rangle$ and a CNOT gate with $q_0$ control and $q_1 = |0\rangle$ target. Each horizontal line represents one qubit, and a vertical line indicates a connection between two qubits, i.e., entanglement. Sometimes a box for the gate spans multiple qubits. The meter sign represents a measurement of the quantum state.

\subsubsection{Once again -- the measurement problem}
In quantum mechanics, there is an unresolved mismatch between the unitary evolution of a quantum state according to the Schr\"odinger equation, which is linear, continuous and reversible, and the act of measurement of the quantum state, which is non-unitary, probabilistic and irreversible. This enormously important dichotomy has been discussed in theories under multiple or very different frameworks, but their multiplicity is a likely indication that the final word on it has not been said. Quantum computing does not resolve this problem, but it adopts the pragmatic attitude that this paradox is a reflection of the qubit interaction with the environment and that the outcome of measurement is classical with probabilities determined according to Born's rule: That is, whenever a measurement is made, the wavefunction collapses to one of the eigenstates of the measured observable with a certain probability. For example, if
\begin{equation}
|\psi\rangle = c_1 |0 \rangle + c_2 |1 \rangle,
\end{equation}
a measurement of $\psi$ produces $|0\rangle$ with the probability $c_1^2$ and $|1\rangle$ with the probability $c_2^2$. One has to make many repeated measurements (of initially identically prepared quantum states) to obtain a statistically meaningful measurement. See Fig.~\ref{fig:Bell} again. To make the review self-contained, we now summarize some fundamental algorithms from which more complex structures can be constructed. A first-time reader may skip the rest of this section and return to it later. 

\subsubsection{Quantum Fourier transform}
The quantum Fourier transformation (QFT) is the quantum analogue of the discrete Fourier transformation (DFT) which converts a signal or physical quantity from the physical into wavenumber or frequency or Fourier space and vice versa. The following unitary matrix $U$ is used for the (classical) discrete Fourier transformation
\begin{align}
U = \frac{1}{\sqrt{N}} \begin{bmatrix} 1 & 1 & 1 & \dots & 1  \\
1 & \omega_N & \omega_N^2 & \ldots & \omega_N^{(N-1)} \\
1 & \omega_N^2 & \omega_N^4 & \ldots & \omega_N^{2(N-1)} \\
\vdots & \vdots &\vdots & \ddots & \vdots \\
1 & \omega_N^{(N-1)} & \omega_N^{2(N-1)} & \ldots & \omega_N^{(N-1)^2} \\
\end{bmatrix} 
\end{align}
with the frequencies 
\begin{align}
 \omega_N = \exp\left(i \frac{2 \pi}{N}\right)\,.
\end{align}
Here, $n$ is again the number of qubits and $N=2^n$. Then $x_j$ and $y_k$, which are the components of a $2^n$-dimensional vector, can be found as follows
\begin{align}
x_j = \sum_{k=0}^{N-1} U_{jk} y_k \quad\text{and}\quad y_j =\sum_{k=0}^{N-1} U_{jk}^\dagger x_k\,,
\end{align}
with $j, k=0,\dots, N-1=2^n-1$ and $x_j, y_k \in \mathbb{C}$. Furthermore $U^{\dagger}=U^{-1}$. The transformation is norm-preserving, so that the Parseval theorem holds 
\begin{align}
\sum_{i=0}^{N-1} x_i x_i^{\ast} = \sum_{j=0}^{N-1} y_j y_j^{\ast}\,,
\end{align}
where the asterisk stands for the complex conjugate. In QFT, the quantum analog of DFT, we start with the following two expansions in the standard orthonormal bases $|j\rangle$ and $|k\rangle$. Thus,
\begin{align}
|x\rangle = \sum_{j=0}^{N-1} x_j |j\rangle \quad \mbox{and} \quad  |y\rangle = \sum_{k=0}^{N-1} y_k |k\rangle\,.
\end{align}
The algorithm is described in detail in ref.~\cite{Nielsen2010}. Due to the superposition principle, the algorithm has to be explained for a specific basis vector only. 
\begin{align}
{\rm QFT}(|j\rangle) \to& \frac{1}{2^{n/2}}\sum_{k=0}^{2^n-1} \exp\left(i \frac{2\pi jk}{N}\right) |k\rangle
=  \frac{1}{2^{n/2}} \bigotimes_{l=1}^n \left[ |0\rangle + \exp(i 2\pi j 2^{-l})\, |1\rangle\right]\,.
\end{align}
The implementation in a quantum circuit is realized by Hadamard gates $H$ and conditional rotation gates $R_k$, which are given by 
\begin{align*}
R_k = 
\left( 
\begin{array}{cc}
1 & 0\\
0 & \exp(i 2\pi/2^k)\\
\end{array}\right)\,. 
\end{align*}
The inverse QFT follows canonically and is denoted by QFT$^{\dagger}$. In Box 2, we give a small QFT example for 3 qubits.

\begin{shaded}
\label{Box:Example1}
\begin{center}
{\bf Box 2: Quantum Fourier transformation for 3 qubits}
\end{center}
\vspace{0.2cm}

\noindent
We apply a Quantum Fourier transformation (QFT) to a 3-qubit quantum state $|\Psi_{\rm start}\rangle = |000\rangle=|0\rangle\otimes |0\rangle\otimes |0\rangle$, which is an element of the 8-dimensional Hilbert space ${\cal H}=[\mathbb{C}^2]^{\otimes 3}$. This corresponds to an 8-component column vector of the form $[1, 0, 0, 0, 0, 0, 0, 0]^T$. The circuit diagram for this algorithm looks as follows: 

\vspace{0.2cm}
\begin{center}
\includegraphics[scale=1.05]{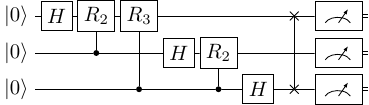}
\end{center}

\noindent
The algorithm has to be repeated $N_{\rm shot}$ times to obtain sufficiently converged probabilities $p_1$ to $p_8$. Here, $p_k$ is the probability to measure the observable $Z$ in eigenstate $|k\rangle$, which is the $k$-th standard basis vector of ${\cal H}$. In the example, the quantum state after QFT application is a uniform superposition state, which is given by
\begin{equation*}
|\Psi_{\rm end}\rangle = \frac{1}{\sqrt{8}}\sum_{k=0}^{2^3-1} |k\rangle\,.
\end{equation*}
\end{shaded}

\subsubsection{Hamiltonian simulation}
The objective of the Hamiltonian simulation algorithm is to reproduce the time-evolution of a quantum state evolving under a Hamiltonian $H$, through a series of quantum gates (unitary operations). To do this, we begin by considering the solution to \eqref{eq:uni2} which provides the unitary time-propagator $U(t)$ that produces $|\Psi(t)\rangle = U|\Psi(0)\rangle$. This unitary can then be further decomposed into an efficient quantum circuit with easy-to-implement quantum operations. Given any coherent, unitary transformation on a quantum state can be recast as a Hamiltonian simulation problem, this algorithm forms a cornerstone, with a wide range of applications. Given the access to an efficient preparation of the matrix $H$, there are several decomposition methods such as the Suzuki-Trotter product formulas also know as Trotterization, block-encoding (Linear Combination of Unitaries), Quantum Singular Value Transformations (QSVT), density matrix methods, and others, for implementing the Hamiltonian simulation. For the purposes of this review, we briefly discuss the first two approaches:

\begin{itemize}
\item The {\em Suzuki-Trotter decomposition} \cite{Nielsen2010}, also known as product formulas, is straightforward approach to decompose a given Hamiltonian into smaller terms as $H=\sum_{k=1}^{K}H_{k}$, that are sparser (acting on a smaller subspace of the system) and easier (efficient) to implement as a quantum circuit $U(t)$. The state is evolved in small $N_t$ steps under the action of each of these smaller Hamiltonians, whose effects are then combined to recover the action of the full Hamiltonian simulation up to a time $t$, with an error $\varepsilon$ such that, $\|U(t)-e^{-iHt/\hbar}\|\leq \varepsilon$. Consider the simple case, where $H = H_{1}+H_{2}$, then standard Trotter decomposition accurate up to first-order in $\tau$-steps with $\Delta t = t/N_t$ is given by (setting $\hbar=1$),
\begin{equation}
     e^{i(H_{1}+H_{2})\Delta t} = e^{iH_{1}\Delta t}e^{iH_{2}\Delta t}+ \mathcal{O}\big(\Delta t^{2}\big) .
    \label{eq:Trotter1}
\end{equation}
Although the above relation is exact when $\lim \Delta t\rightarrow 0$, it is important to note that in the general case $e^{-iHt} \neq \Pi_{k=1}^{K}e^{-iH_{k}t}$, due to the non-commutativity of the component Hamiltonian terms, $[H_{k},H_{k'}]\neq0$. To see this more clearly and to build higher order Trotter approximations, we invoke the Baker-Campbell-Hausdorff (BCH) formula \cite{Nielsen2010} relating to the product of operator exponentials,
\begin{equation}
    e^{H_{1}}e^{H_{2}} = e^{H_{1}+H_{2}-\frac{1}{2}[H_{1},H_{2}]-\frac{1}{12}[H_{1},[H_{1},H_{2}]]+\cdots}.
    \label{eq:BCH}
\end{equation}
The second order approximation, also known as {\em Strang splitting}, follows 
\begin{equation}
    e^{i(H_{1}+H_{2})\Delta t} =  e^{iH_{1}\Delta t/2}e^{iH_{2}\Delta t}e^{iH_{1}\Delta t/2}+ \mathcal{O}\big(\Delta t^{3}\big)\,.
    \label{eq:Trotter2}
\end{equation}
Recent efforts \cite{Childs2021a,Chen2026} analyze the structure of commutators more accurately to provide tight error bounds on Trotter product formulas, showing that they can provide comparable performance to other approaches for Hamiltonian simulation. Finally, we mention here that Hamiltonian simulations using Strang splitting were used to simulate advection-diffusion processes in two-dimensional shear flows in ref. \cite{Pfeffer2025}. In the next point, we explore another approach called block-encoding, that can be used to perform not only Hamiltonian simulation, but also apply more generic matrix operators on quantum states.

\item Quantun algorithms based on {\em Block Encoding} and {\em Linear Combination of Unitaries} evolve a quantum state $|\Psi\rangle$, in order to perform a specific unitary transformation $U$, giving $U|\Psi\rangle$. However, in applications such as fluid mechanics, these operators are typically non-unitary. To this end, \textit{block encoding} offers a way forward to apply a general, non-unitary matrix $A$, as a set of unitary operations. Here, one encodes the (normalized) target matrix $A/\alpha$ ($\alpha\ge \|A\|$ and $\alpha>0$) as one of the diagonal blocks in a larger unitary matrix as ($\star$ stands for unspecified parts),
\begin{equation}
    U = \begin{pmatrix}
        A ~~~~\star\\
        \star ~~~~\star
    \end{pmatrix}.
    \label{eq:Block Encoding 1}
\end{equation}
This applies the matrix $A/\alpha$ on the target state, with a probability proportional to the subspace. Mathematically, we define a $(\alpha,n,\varepsilon)$-block encoding as an operator $U$, that uses $n$ ancilla qubits, to apply the normalized operator $A/\alpha$ on the target subspace approximately, tolerating an error $\varepsilon$ as 
\begin{equation}
\left\|(\langle 0^{n}|\otimes I)\,U\,(|0^{n}\rangle\otimes I) - \frac{1}{\alpha}A\right\| \le \frac{\varepsilon}{\alpha}
\quad \text{with}\quad \alpha>0\,.
    \label{eq:Block Encoding 2}
\end{equation} 
To immediately see the possibility of an embedding given in Eq.~\eqref{eq:Block Encoding 1}, consider the following dilation of a given hermitian matrix\footnote{Note: A general non-hermitian matrix $A$ can be dilated into a hermitian form, by simply setting $\tilde{A} = \begin{pmatrix}
    0 ~~~~ A\\
    A^{\dagger} ~~~ 0
\end{pmatrix}$}
$\tilde{A}$ with $\|A\|\leq 1$, 
\begin{equation}
    U = \begin{pmatrix}
        \tilde{A} &\sqrt{\mathbb{I}-\tilde{A}^{2}}\\
        \sqrt{\mathbb{I}-\tilde{A}^{2}}  &\tilde{A}
    \end{pmatrix}.
\end{equation}
Although this creates a unitary block encoding, efficiently implementing such a dilation is nontrivial because it requires realizing nonlinear matrix functions, such as $\sqrt{\mathbb{I}-\tilde{A}^{2}}$, and certain specific conditions on the structure of the input matrix. One of the practical methods to efficiently implement a unitary block encoding is known as the Linear Combination of Unitaries (LCU). As the name suggests, this method proceeds by expressing the matrix $A$ as a weighted-sum of efficiently implementable unitary operators $U_{i}$,
\begin{equation}
    A = \sum_{i=0}^{N-1}\alpha_{i}U_{i}.
\end{equation}
For instance, the Pauli operators ($\mathbb{I}, X, Y,Z$) that form a complete set of orthonormal bases can be used to construct an LCU, by computing the corresponding coefficients $\alpha_{i}$. This may be extended to approximate up to a tolerance $\varepsilon$ functions of input matrices, $\|f(A)-\sum_{i=0}^{N-1}\alpha_{i}U_{i}\|\leq \varepsilon$. 
\end{itemize}

The standard circuit implementation of an LCU proceeds with a PREP-SELECT-PREP$^{\dagger}$ construction is outlined in detail in the Box 3.

\begin{shaded}
\label{Box:Example2}
\begin{center}
{\bf Box 3: Linear combination of unitaries}
\end{center}
\vspace{0.2cm}

\noindent
We apply LCU block-encoding of a matrix $A$ that maps a $n$-qubit target state $|\psi\rangle=\sum_{i=0}^{N-1}u_{i}|i\rangle$. Consider an LCU decomposition requiring four unitaries ($K=4$), $\{U_{0},U_{1},U_{2},U_{3}\}$, such that $\|A-\sum_{k=0}^{3}\alpha_{k}U_{k}\|\leq \varepsilon$, up to an accuracy $\varepsilon$. The quantum circuit corresponding to this LCU is shown below and requires two registers -- (i) Register 1: An ancillary register with $n_{a}=\log K$ qubits (here $n_{a}=2$), and (ii) Register 2: an n-qubit target register to store $|\psi\rangle$.  

\vspace{0.1cm}
\begin{center}
\includegraphics[scale=0.28]{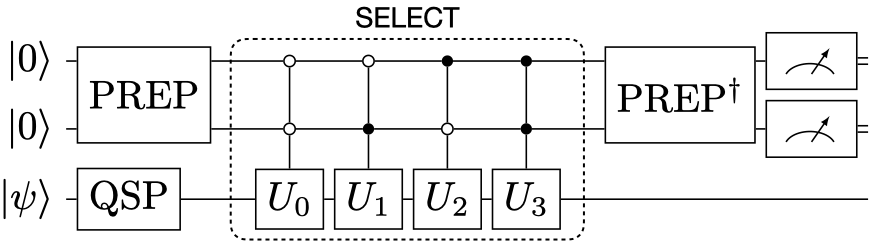}
\end{center}

\noindent
\begin{enumerate}[label={}, wide, labelwidth=!, labelindent=-5pt,]
    \item Step 1 -- Register 1 is set to $|00\rangle$, while Register 2 is initialized with the target state $|\psi\rangle$ using a Quantum State Preparation algorithm (QSP), giving the overall state,
    \begin{equation}
        |\Psi\rangle = |00\rangle\otimes|\psi\rangle.
    \end{equation}
    \item Step 2 -- Now the PREP circuit (which is also termed oracle) prepares the first register into a coherent superposition with amplitudes $\alpha_{k}$ giving,
    \begin{equation}
        (\textrm{PREP}\otimes\mathbb{I})|\Psi\rangle = \textrm{PREP}|00\rangle + \mathbb{I}|\psi\rangle = \sum_{k=0}^{k=3}\alpha_{k}|k\rangle \otimes|\psi\rangle.
    \end{equation}
    \item Step 3 -- The SELECT stage applies the unitary operators $U_{k}$ conditioned uniquely on each basis state of Register 1, which produces the state proportional to,
    \begin{equation}
        |\Psi\rangle = \sum_{k=0}^{k=3}\alpha_{k}|k\rangle \otimes U_{k}|\psi\rangle.
    \end{equation}
  \item Step 4 -- The final PREP$^{\dagger}$ circuit uncomputes the initial PREP and creates a weighted sum of the unitaries, which is applied to the target subspace probabilistically producing a state proportional to,
  \begin{equation}
|\Psi\rangle =\vert00\rangle\otimes\Big(\sum_{k}\alpha_{k}U_{k}\vert \psi\rangle\Big) + \vert\Psi\rangle_{\perp} = \vert00\rangle\otimes(A\vert \psi\rangle) + \vert\Psi\rangle_{\perp}
\label{eq:LCU1}
  \end{equation}
  To see this better, consider a potential scenario where $\alpha_i = 1/\sqrt{2}$, in which case the PREP block is simply the uniform state created by two Hadamard gates, which gives,
  \begin{equation}
    (\textrm{PREP}\otimes\mathbb{I})|\Psi\rangle = H\otimes H|00\rangle + \mathbb{I}|\psi\rangle = \sum_{k=0}^{k=3}\frac{1}{\sqrt{2}}|k\rangle \otimes|\psi\rangle.
    \end{equation}
    Now after the SELECT stage, the final PREP$^{\dagger} = H\otimes H$ creates combinations of the the operators $U_{i}$, of which the sum of operators reside in the subspace where the ancilla is set to $|00\rangle$ as written in Eq. \eqref{eq:LCU1}.
  \item Step 5 -- Now clearly the required matrix operation $A$ is applied to $|\psi\rangle$ and the result is present in ancilla's $|00\rangle$ subspace. Post-selecting the required subspace, succeeds with a probability $\|A|\psi\rangle\|$, when ancilla qubits in the computational basis yields $|00\rangle$, thus producing a post-measurement state, $A|\psi\rangle/\|A|\psi\rangle\|$.
\end{enumerate}
\end{shaded}

\section{Special problems that arise from the dynamical perspective}
\label{sec:challenges thinking quantumly}
Computational Fluid Dynamics now hosts a plethora of high-performance algorithms to solve flow problems numerically. The question is whether quantum computing can replace computationally expensive parts of these algorithms, or even the entire algorithm, by a quantum alternative. This is an open question. We can, however, ask whether some quantum algorithms are better at measuring observables that are unimagined, and inaccessible to classical algorithms? The answer requires rethinking available algorithms from a quantum physical perspective, and constructing unconventional observables especially suited to quantum capabilities. It is thus useful to examine the challenges that quantum computers face vis-a-vis classical problems.

Quantum computers are simply quantum many-particle systems that pass through a series of unitary time evolution steps as dictated by the underlying quantum mechanics. One major bottleneck arises from the linear nature of quantum mechanics, which poses a challenge for handling nonlinear problems. There are challenges to be faced in loading classical data onto the quantum system and in reading them out after the completions. We now consider these fundamental challenges.

\subsection{Data input and output}
\label{subsec:data encoding and measurments}
Quantum state preparation (data encoding) and quantum state measurements are necessary operations for communication between classical and quantum devices. The computational complexity of these input-output operations diminishes the quantum advantage of the overall algorithm and thus constitutes the first critical bottleneck. For specificity, we illustrate the problem for a velocity field $u_m$ as a discretized to $u^{(m)}_{i,j,k}$ with the grid site indices $(i,j,k)$. The input of the classical data by amplitude encoding generates a state vector 
\begin{equation}
\Phi(u_m) \equiv\sum_{i=0}^{N_x-1}\sum_{j=0}^{N_y-1}\sum_{k=0}^{N_z-1}u^{(m)}_{i,j,k} e_{i,j,k}\;
\longrightarrow\;
|\Phi(u_m)\rangle \equiv\sum_{i=0}^{N_x-1}\sum_{j=0}^{N_y-1}\sum_{k=0}^{N_z-1}u^{(m)}_{i,j,k}|i\rangle \otimes |j\rangle \otimes |k\rangle\,.
\end{equation}
The following two challenges can be immediately observed for such a task. Both of them are related to data input/output operations, as shown schematically for three possible scenarios. 
\begin{itemize} 

\item {\em Input mismatch --} 
For a 120 qubit IBM Nighthawk quantum processor (scheduled for release in November 2025), even if one used only 100 qubits to store the velocity field, the data size would correspond to about $N^{3}=(10^{10})^{3} = 10^{30}$ grid points. This is about a million times bigger than the largest classical simulation to date, requiring $\approx 10^{12}$ exabytes of classical storage---which is impossible at present. Thus the first limitation is in storing the large amounts of data that quantum computers can process in principle.  

\begin{figure}[htpb!]
    \centering
    \includegraphics[scale=0.45]{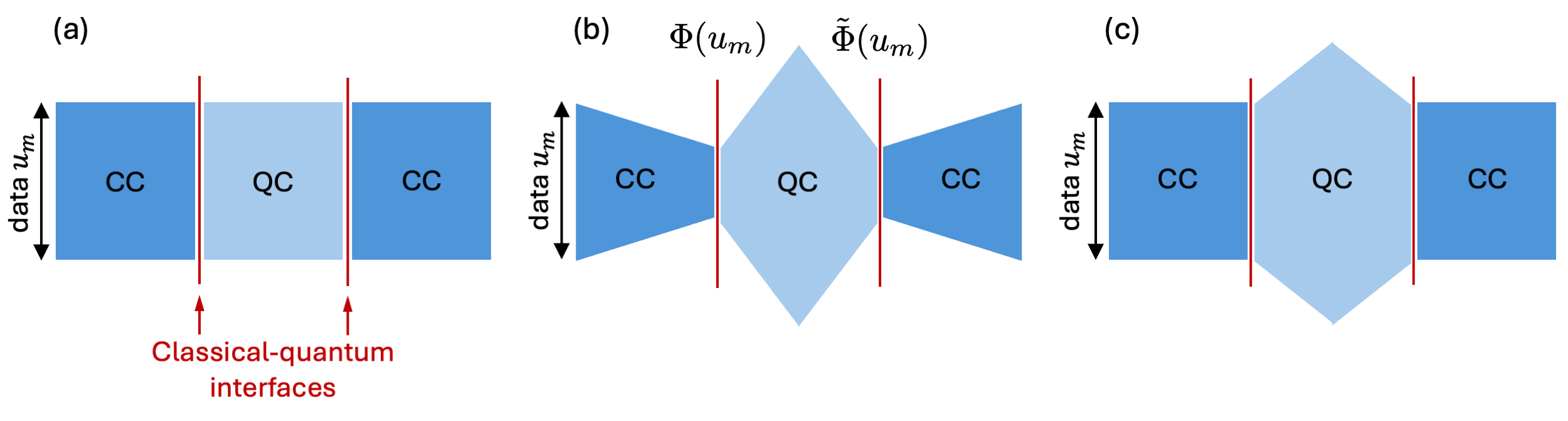}
    \caption{Different scenarios of the data flow between classical (CC) and quantum computers (QC). Interfaces between both computing platforms are indicated by red lines in all three panels. $\Phi(u_m)$ and $\tilde{\Phi}(u_m)$ denote the input and output vectors of QC. (a) Case for which the classical and quantum computers process and communicate equally sized data volumes (which is indicated by the height of the corresponding box). (b) Even though both devices process equally-sized data volumes, the data undergo compression-expansion at the communication interface between CC and QC. (c) Case for which the data volumes being communicated and processed by the classical device are always smaller than the ones being processed in QC.}
    \label{fig:input_output_flow}
\end{figure}
    
\item {\em Complexity bottlenecks --} 
Encoding a general data vector into qubits requires quantum circuits whose depth generally scales linearly with the size of the data, $\mathcal{O}(N)$. For a quantum encoded data set of size $N$, measuring the entire quantum state is also an $\mathcal{O}(N)$ operation. This is so since one would have to re-prepare the quantum state at least $\mathcal{O}(N)$ times, since the act of measuring even a single data element causes the loss of the remaining information (recalling that a quantum state is collapsed after measurement). 

\vspace{0.2cm}
The above discussion clarifies that the forms of $\Phi(u_m)$ and $\tilde{\Phi}(u_m)$ need to be chosen appropriately to obtain quantum advantage, and they should carefully consider efficient state preparation and measurement. To ensure that quantum advantage in time complexity is preserved, one needs to either choose specific forms of $\Phi(u_m)$ and $\tilde{\Phi}(u_m)$, for which there exist efficient quantum circuits, or control the amount of data at the entry and exit of the quantum device. These are perfectly matched in Fig. \ref{fig:input_output_flow}(a). Otherwise, one requires some data compressions at both input and output stages, such that the circuit complexity is kept lower than $\mathcal{O}(N)$. The data could, however, be decompressed anywhere within the classical or quantum device, except during communication, as shown in Fig. \ref{fig:input_output_flow}(b).

One further point is that to preserve quantum advantage of memory the classical device should always handle a lower data load than the quantum device, as shown in Fig. \ref{fig:input_output_flow}(c).

\item {\em Measurement errors --} The amplitudes of a given quantum state are essentially elements of a probability distribution. Its measurement implies reconstructing this function by querying and sampling it multiple times. Besides the fact that measurement operations are themselves imperfect, insufficient sampling contributes to additional statistical errors, which decays according to the Law of Large Numbers as $1/\sqrt{N_{s}}$, where $N_{s}$ is the number of samples \cite{Bharadwaj2025}. It is clearly important to control this error.

\end{itemize}
This discussion shows that the input and output of classical data need to be included while considering quantum advantage. The preferred alternative is to generate the data via a quantum device, which eliminates the data conversion problem, but that arising from measurement remains. 

\subsection{Data processing}
We now consider the actual computation of the fluid dynamical problem. Table \ref{tab:dissipation} collects some points that distinguish an ideal and real quantum computation of a turbulent flow. Ideal quantum computing systems, here characterized by the density matrix $\rho_S(t)$, are isolated without interaction with the environment (E) while evolving a unitary (or norm-preserving) state. The dynamical evolution follows the linear Schrödinger equation, so the first question is how to handle nonlinearity. 

Furthermore, any real quantum computer (as discussed in the middle column of Table \ref{tab:dissipation}) will invariably be left with some weak coupling to its environment. This interaction destroys the unitarity and time-reversibility, and causes dissipation resulting in the decoherence of qubits, gate errors during computation, and a loss of entanglement. As a consequence, the information encoded in a qubit remains stored there for only a short time of the order of a millisecond or less before getting lost.
In this respect, a classical computer is fundamentally more stable, the information in a quantum computer tends to be destroyed when being in contact with the environment. The dynamics of an open quantum system requires an extension of the Schrödinger equation formalism, which we shall discuss in the next subsection. Similar to a turbulent flow, an an open quantum system is dissipative. The entropy production rate per unit volume and unit time in a simple turbulent flow is given by $\sigma=2\mu S_{ij}S_{ij}/T$, and is directly connected with shear that can be built up due non-vanishing viscosity.
\begin{table}[t]
\centering
\caption{Comparison of dynamics and some fundamental properties of ideal and real quantum computers with those of a turbulent fluid flow. Ideal quantum computers are closed systems, real quantum devices are open. Dissipation in classical and quantum systems is manifest as a loss of information in line with a positive entropy production. Open quantum systems are additionally characterized by a loss of entanglement and decoherence of qubits.}
\label{tab:dissipation}
\small
\setlength{\tabcolsep}{4pt}
\renewcommand{\arraystretch}{1.18}
\begin{tabularx}{\textwidth}{@{}L{0.33\textwidth} L{0.33\textwidth} L{0.33\textwidth}@{}}
\toprule
Ideal quantum computer $\quad\quad\quad$ Closed quantum system &
Real quantum computer $\quad\quad\quad\;\;$ Open quantum system &
Turbulent flow \\
\midrule
Microscopic quantum system  &
Microscopic quantum system + Macroscopic bath &
Macroscopic classical system \\
Reversible in time  &
Irreversible in time &
Irreversible in time \\
Linear dynamics  &
Linear or nonlinear dynamics &
Linear or nonlinear dynamics \\
Hermitian operators  &
Non-Hermitian operators &
Non-normal operators \\
Conservation of entanglement $\quad$ Coherence  &
Loss of entanglement $\qquad$ Decoherence&
$\qquad\qquad$--- \\
Conservation of information  &
Loss of information $\qquad\qquad\qquad\qquad \rightarrow$ Dissipative system&
Loss of information $\qquad\qquad\qquad\qquad \rightarrow$ Dissipative system \\
Entropy production rate $\qquad\qquad\qquad\qquad$ $\sigma=0$&
Entropy production rate $\qquad\qquad\qquad\qquad$ $\sigma(t)=\dot{S}_{\rm vN}[\rho_s(t)]-{\dot Q}/T\ge 0$&
Entropy production rate $\qquad\qquad\qquad\qquad$ $\sigma(t)=2\mu S_{ij}S_{ij}/T\ge 0$\\

\bottomrule
\end{tabularx}
\end{table}

\subsubsection{Nonlinearity}
\label{subsec:nonlinearity}
The linearity of quantum mechanics presents another major challenge for solving fluid flow problems, which are almost nonlinear. To understand this challenge, note that any numerical scheme for solving nonlinear flow equations requires the computation of the nonlinear quantity $u^{2}$, the multiplication of the velocity with itself. This quadratic nonlinearity is present in all turbulent flow problems stemming from the nonlinear advection term ${\bm \nabla}\cdot (\rho {\bm u}\otimes {\bm u})$ in \eqref{eq:mom}. However, two consequences of quantum mechanical principles are: 
\begin{itemize}
    \item \textit{Multiplication is hard} -- Quantum circuits can only perform unitary and linear transformations on the target variable and therefore computing nonlinear transformations is non-trivial. We will come back to this point in Section 5 when discussing the quantum nonlinear processing unit.
    \item \textit{Copying data is impossible} -- Any numerical scheme would need to make at least a single copy of the variable in its original form $u$ at every time step. However, the {\em No-Cloning theorem} \cite{Nielsen2010} prohibits us from copying any information within a quantum algorithm.
\end{itemize}
These principles emphasize the need to encode and process the velocity data in ways that are more natural for a quantum processor.  

\subsubsection{Dissipation}
The time dynamics of a closed quantum system for a given Hamiltonian operator $H$ is described by the Schrödinger equation, operating on state vectors, as we outlined in Subsection 2.2. The complementary picture due to Heisenberg \cite{Nielsen2010} is concerned with the time evolution of observables that are expressed as self-adjoint operators. The {\em density matrix} $\rho$ is such a self-adjoint operator that generalizes the state vector, since it can also represent mixtures of state vectors, next in complexity to pure quantum states. For the latter case, $\rho$ is formed by the outer product of a qubit with itself, $\rho = |\psi\rangle \langle \psi|$. More generally, for a mixture of $M$ states we obtain 
\begin{equation}
\rho = \sum_{k=1}^M p_k |\psi_k\rangle \langle \psi_k|\quad \text{with}\quad \sum_{k=1}^M p_k =1\,.
\label{density1}
\end{equation}
The time evolution of $\rho(t)$ follows the relation
\begin{equation}
\rho(t) = U^{\dagger}(t) \rho(0) U(t)\,,
\label{density2}
\end{equation}
in the Heisenberg picture. When using Eq.~\eqref{eq:uni3} for $U(t)$, one gets the von Neumann equation for the density matrix of the (isolated) quantum system $\rho_S$ with a Hamiltonian $H_S$ as
\begin{equation}
\frac{d\rho_S}{dt} = - \frac{i}{\hbar} [H_S, \rho_S] \quad \text{with the commutator}\quad [H_S,\rho_S]=H_S\rho_S - \rho_S H_S\,.
\label{density3}
\end{equation}
For pure states ($M=1$), the Schrödinger equation \eqref{eq:uni2} is reproduced. The von Neumann equation is extended to the Lindblad equation when the environment $(E)$ of a quantum system $(S)$ is included to a joint composite system \cite{Mazano2020}. Density matrix and Hamiltonian then become  
\begin{equation}
\rho_{\rm tot} = \rho_S \otimes \rho_E \quad \mbox{and} \quad H_{\rm tot}(t)=H_S+H_E+H_I(t)\,,
\label{density4}
\end{equation}
where $H_I(t)$ represents an interaction Hamiltonian obeying an explicit time dependence. The whole composite quantum system is closed, such that \eqref{density2} can be written down again. However, it is important to note that $H_I(t)$ creates energy channels between the system (S) and environment (E) and thus the energy of the quantum subsystem (S) cannot be conserved. The action of an external environment, such as noise and decoherence present in quantum computers, tends to destroy the coherent superposition of a quantum state, such as $|\Psi\rangle = \sum_{i}\sqrt{p_{i}}|i\rangle$, generating a maximally mixed set of states. So the density matrix $\rho=\sum_{i}p_{i}|i\rangle\langle i|$ can now be seen as a projector in the mixed state space, which post-selects a (pure) state $|i\rangle$ with a probability $p_{i}$. More formally, there exist well defined operators $L_{j}$ (which we discuss next) that control the energy transitions in the quantum system, which in turn are controlled by the environment. To see this better, we begin by considering only the quantum system's density matrix. This is possible by taking a so-called partial trace, $\rho_S(t)={\rm Tr}_E(\rho_{\rm tot}(t))$. This operation traces out the environment. A number of assumptions are made to proceed further:
\begin{itemize}
\item One switches into the {\em interaction picture} of quantum mechanics which separates out the time-independent parts of the Hamiltonian $H_0=H_S+H_E$. From Eqs.~\eqref{density2} and \eqref{density4}, one gets
\begin{align}
\tilde{\rho}(t)&=\exp\left(\frac{i}{\hbar}H_0t\right)\rho_{\rm tot}(t)\exp\left(-\frac{i}{\hbar}H_0t\right)\\
\tilde{H}_I(t)&=\exp\left(\frac{i}{\hbar}H_0t\right)H_I(t)\exp\left(-\frac{i}{\hbar}H_0t\right)
\label{density5}
\end{align}
In the new interaction picture, density matrices evolve due to $\tilde{H}_I(t)$ only. Thus, $\tilde{H}_I$ is left in the von Neumann equation. One gets by successive reinsertion of the formal solution a Dyson series, 
\begin{equation}
\frac{d\tilde{\rho}}{dt}= -\frac{i}{\hbar} [\tilde{H}_I(t),\tilde\rho(0)] -\frac{1}{\hbar^2}\int_0^t [\tilde H_I(t),[\tilde H_I(t'),\tilde\rho(t')]]\, dt' +\dots
\label{density6}
\end{equation}
\item The {\em Born approximation} assumes a weak coupling between environment and system, such that $\tilde{\rho}(t)\approx\tilde{\rho}_S(t)\otimes \rho_E$ and thus Eq.~\eqref{density6} further simplifies to
\begin{equation}
\frac{d\tilde{\rho}_S}{dt}\approx -\frac{1}{\hbar^2}\int_0^t {\rm Tr}_E[\tilde H_I(t),[\tilde H_I(t'),\tilde\rho_S(t')\otimes \rho_E]]\, dt'\,.
\label{density7}
\end{equation}
The first term in Eq. \eqref{density6} disappears because system and environment are uncorrelated at $t=0$. The weak interaction allows also to stop the Dyson series after the second term of \eqref{density6}.
\item The {\em Markov approximation} assumes that the kernel in the integral decays rapidly enough with time. In other words, we assume the existence of a fast dynamics of the environment (or bath). To this end, we substitute $\tau=t-t'$ in the inner commutator to establish a correlation time lag. Furthermore, we change the upper integration bound $t \to \infty$ after substitution, such that Eq. \eqref{density7} becomes
\begin{equation}
\frac{d\tilde{\rho}_S}{dt}\approx -\frac{1}{\hbar^2}\int_0^\infty {\rm Tr}_E[\tilde H_I(t),[\tilde H_I(t-\tau),\tilde\rho_S(t-\tau)\otimes \rho_E]]\, d\tau\,.
\label{density8}
\end{equation}
The equation contains correlation terms of the form $H_I(t)H_I(t-\tau)$ in the integral. Environment and system do correlate (even though weakly) and we set $\tilde H_I=\sum_{j} \tilde S_j\otimes \tilde E_j$ to proceed further. The index $j$ counts the ``interaction channels'' between system and environment. 

\item The spectral expansion of these time-dependent correlations in combination with a {\em rotating wave approximation}, which neglects rapidly oscillating non-resonant terms, is the next step. This enforces positivity. Mapping back to Heisenberg picture brings us to the following equation in spectral space,
\begin{equation}
    \frac{d{\rho}_S}{dt} = -\frac{i}{\hbar}\big[H_S + H_{\mathrm{LS}},\, \rho_S\big] + \sum_{\omega}\sum_{jk}\gamma_{jk}(\omega) \left( S_{k}(\omega)\,\rho_S\,S_{j}^{\dagger}(\omega) -\frac{1}{2}\left\{S_{j}^{\dagger}(\omega)S_{k}(\omega),\,\rho_S\right\} \right),
\label{density8b}
\end{equation}
where, $\{A,B\}=AB+BA$. This spectral transformation gives rise to (i) the Lamb shift Hamiltonian $H_{\rm LS}$ and (ii) the dissipation rates $\gamma_{jk}>0$. Mapping back from spectral to physical space, we now obtain the {\em Lindblad equation} 
\begin{equation}
\frac{d\rho_S}{dt} = - \frac{i}{\hbar} [H_{S} + H_{\rm LS}, \rho_S] + \sum_{j} \gamma_j \left[L_j \rho_S L_j^{\dagger} -\frac{1}{2}\{L_j^{\dagger}L_j,\rho_S\}\right]\,,
\label{density9}
\end{equation}
where $L_j$ are the jump operators that connect the energy eigenstates (separated by $\omega$) to the bath dynamics. They capture the ``jump" or transition between energy eigenstates whose rates are determined by the bath, given by the rates $\gamma_j$.
\end{itemize}
Compare the Lindblad equation \eqref{density9} for an open quantum system with the von Neumann equation \eqref{density3} for a closed one. In essence, if one uses the open quantum system to compute flow problems, the interaction with environment can be used in a controlled manner to model energy dissipation. The price to be paid is the loss of unitarity.

The entropy production rate $\sigma$ in an open quantum system is given by (see again the comparison to closed quantum system and turbulent flow in Table \ref{tab:dissipation} and ref. \cite{Breuer2002})
\begin{equation}
\sigma(t) = \frac{d{S}_{\rm vN}[\rho_S(t)]}{dt}-\frac{\dot{Q}}{T} \ge 0 \qquad\text{with}\quad 
S_{\rm vN}[\rho_S(t)]=-k_B {\rm Tr}(\rho_S(t)\ln \rho_S(t))\,.
\end{equation}
Here, $S_{\rm vN}$ is the {\em von Neumann entropy} and $Q(t)$ is the heat that is exchanged between the quantum system S and the environment E up to time $t$. While in a classical system dissipation is characterized by entropy production due to exchanged heat $Q$, open quantum systems experience additional decoherence and loss of entanglement as two quantum-specific channels of information loss.

\section{Quantum computer hardware}
\label{subsec:challenges with real devices}

Much of quantum algorithm development proceeds by constructing quantum analogues of classical ideas. However, what is required for progress is a closer feedback in which quantum algorithms, software, and hardware design evolve together, guided by concrete performance targets rather than abstract aspirations. For this reason, this section presents a brief summary of hardware developments, and conclude with an assessment of which technologies better suit fluid dynamics. We will first discuss different quantum hardware and demonstrate how a simple quantum circuit is realized on a real quantum computer. It turns out that the connection between physics and computing is much stronger in quantum computing than in most aspects of classical digital computing. 

\subsection{Quantum computer hardware}
Currently, we identify the following physical realizations of quantum computing hardware. The four most prominent and working realizations, in our view, are listed first. The quantum annealer occupies a specific place in this connection, and is included for completeness in brief and separate subsection. This route plays a subdominant role for fluid dynamical applications. 
  
\begin{figure}[htpb!]
    \centering
    \includegraphics[scale=0.49]{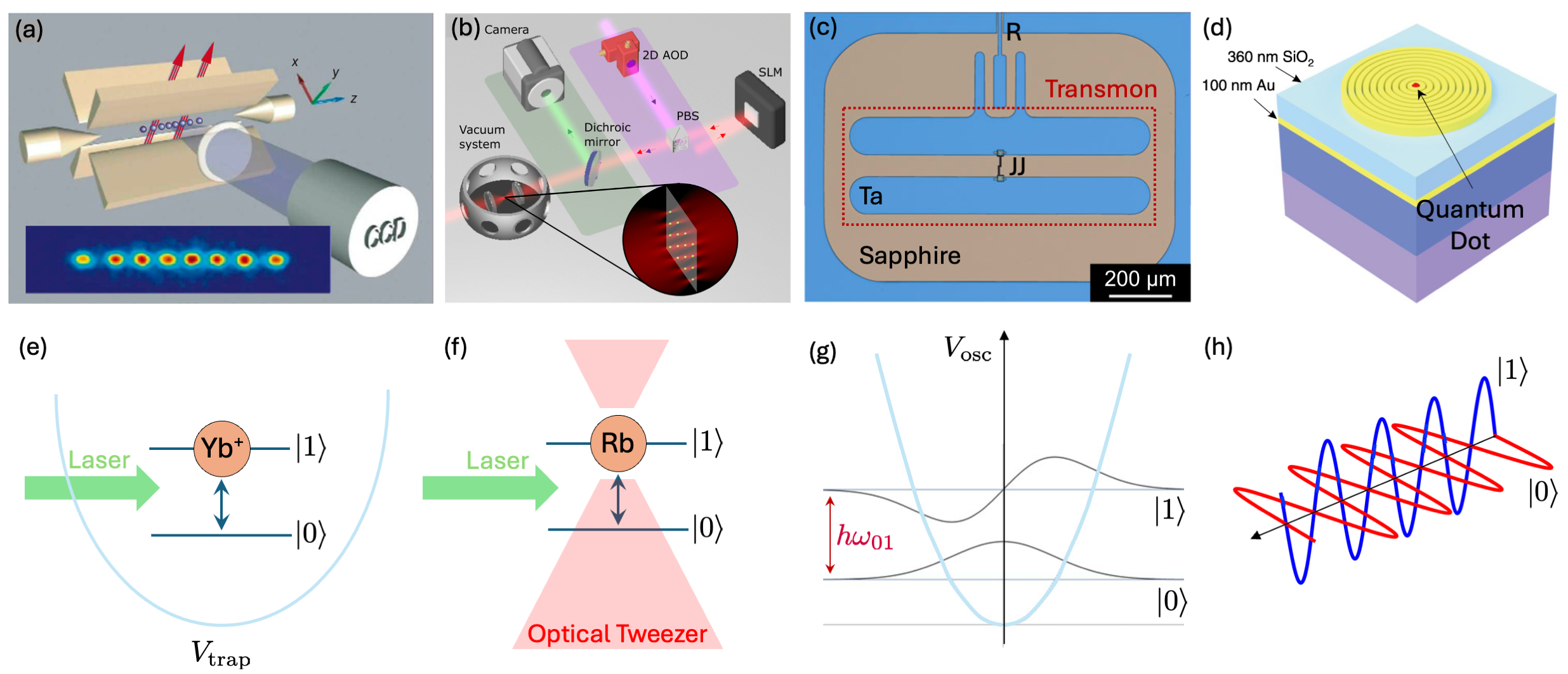}
    \caption{Quantum computing implementations on real devices. The top row shows schematics of experiments that establish qubits in the four most frequently used configurations: ion traps, neutral atom arrays, superconducting, and photonic from left to right. (a) Ions trap experiment in a figure adapted from ref. \cite{Blatt2008}. Ca$^+$ ions are held in a quadrupole trap that builds a confining trap potential $V_{\rm trap}$. They are cooled by laser beams (in red), the charge-coupled device (CCD) visualizes the sequence of 8 ions as shown at the bottom of panel (a). (b) Neutral Rydberg atoms experiment in a principal sketch adapted from ref. \cite{Henriet2020}. The atoms are held fixed in a two-dimensional array by optical tweezers, which are established by a spatial light modulator (SLM). (c) Superconducting transmon qubit which couples a Josephson junction (JJ) to a capacitance made off superconducting tantalum (Ta, blue) on sapphire substrate (brown). This oscillating circuit is connected to a second circuit, the resonator (R) at the top. The figure adapted from ref. \cite{Place2021}. (d) Single photon source in the form of a quantum dot (red dot). The figure is adapted from ref. \cite{Wang2019}. In the bottom row, we show sketches of how the two basis states of a qubit, $|0\rangle$ and $|1\rangle$, are realized in these four configurations. (e) Excited and ground state of the trapped ion. Today, mostly rare earth metal ytterbium ions Yb$^{+}$ are taken. (f) Excited and ground state of rubidium atom Rb held in an optical tweezer. Excitement into $|1\rangle$ in both cases, (e) and (f), is realized by laser light. (g) Excited and ground state are two eigenstates of the oscillator in a nearly harmonic potential $V_{\rm osc}$. Since the potential $V_{\rm trap}$ is not perfectly harmonic, the next higher excited eigenstate $|2\rangle$ follows with a bigger energy gap; thus ground and first excited states are well separated from higher order excitations. (h) Basis state $|0\rangle$ and $|1\rangle$ can be encoded as horizontally and vertically polarized single photon states, also known as single-rail encoding in one optical mode.}
    \label{fig:hardware}
\end{figure}

\begin{itemize}
\item \textbf{Trapped-ion qubits} -- Trapped-ion systems encode qubits in internal electronic states of charged atoms confined by electromagnetic fields and manipulated with lasers. They have coherence times of the order of seconds and possess high gate fidelities, especially for two-qubit gates. This longer coherence allows deeper circuits, making trapped ions attractive for fault-tolerant experiments. Compilation focuses less on connectivity constraints, more on gate scheduling. Trapped-ion platforms are a natural testbed for early logical qubits and error-correcting codes at small scale, and are well suited for algorithms needing precision, such as in quantum chemistry. A recent trapped-ion quantum processor stores 32 ions in the form of a stadium-like race track \cite{Moses2023}. The principle is sketched in Fig. \ref{fig:hardware}(a) and (e) with panel (a) adapted from \cite{Blatt2008}.  The representative players in the western hemisphere are Quantinuum, IonQ, AQT, Oxford Ionics, and Eleqtron. 

\item \textbf{Neutral-atom qubits} -- Neutral-atom platforms trap individual atoms in large optical tweezer arrays. The qubits are the excited states of the atoms, with interactions among them mediated by Rydberg excitations. This platform possesses extraordinary scalability potential, with demonstrations already involving thousands of atoms. Recent milestones include Chiu et al. \cite{Chiu2025} with arrays of more than 3,000 atoms maintained for longer than 2 hours. Manetsch et al. \cite{Manetsch2025} claim to have maintained 6,100 atoms for 12.6 seconds. The configurations possess relatively low sensitivity to stray electric fields, and are flexible and reconfigurable (2D and 3D arrays), but gate fidelities are still uneven across large arrays. 

This platform is suited for analog and digital-analog hybrid computation, involving Hamiltonian simulations and quantum many-body physics problems. The software must handle dynamic geometry, loss of atoms, and re-compile on the fly. In some sense neutral atoms bring quantum simulation software close to quantum physics. Figures \ref{fig:hardware} (b) and (f) display the basic  principle. Panel (b) of the figure is adapted from Henriet et al. \cite{Henriet2020}. Representative players are QuEra, Atom Computing, Pasqal, and Infleqtion. 

 \item \textbf{Superconducting qubits} -- Superconducting qubits are lithographically fabricated circuits—typically Josephson junctions—operated at mK temperatures in dilution refrigerators. Their strength is the maturity in the background of the microfabrication expertise in the semiconductor industry. This technology is characterized by fast gate times (10–100 ns) enabling deep circuits before the onset of decoherence, but the relatively short coherence times (tens to hundreds of microseconds) require aggressive error mitigation. The inherently high connectivity on the chips that result from wiring, cross-talk, and cryogenic control electronics complicates scaling; see e.g. \cite{Marxer2023}. Currently, it is the dominant technology for Noisy Intermediate Scale Quantum (NISQ) devices, with qubit counts in the hundreds to thousands. Two-qubit gate coherence times can reach up to 1.68 milliseconds now \cite{Bland2025}.   

Superconducting platforms have driven today’s major quantum ecosystems,  such as Qiskit (IBM) or Circ (Google), and shaped the current quantum simulation software. These developments emphasize gate compilation and error mitigation, as well as circuit optimization (see later). Because hardware noise is structured, algorithms must be shallow and noise-resilient, and progress demands strong co-design between the compiler tools and hardware topology. Panels (c) and (g) of Fig.~\ref{fig:hardware} illustrate the basic structure and functionality. We adapted panel (c) of this figure from ref.~\cite{Place2021}. Some representative players are IBM, IQM Quantum Computers, Google, Rigetti Computing, and Microsoft.

\item \textbf{Photonic qubits} -- Photonic quantum computing uses single photons as information carriers, encoded in polarization, time bins, frequency modes, or spatial paths \cite{Romero2025}. This technology operates largely at room temperature or at modest cryogenic conditions, which is a great positive attribute. Photons interact weakly with the environment leading to low decoherence. The main challenge, however, is the loss due to entangling operations. There is a strong alignment with measurement-based quantum computing and cluster-state formalisms. Simulation software, such as Quandela's Perceval \cite{Heurtel2023} or Xanadu's Strawberry Fields \cite{Killorian2019}  must manage probabilistic gates, feed-forward, and adaptive measurements. Compilation is closer to optical network synthesis than standard gate models. Error correction emphasizes loss-tolerant codes rather than dephasing noise. In Figs.~\ref{fig:hardware} (d) and (h) we illustrate one way to generate photonic qubits (in the so-called single-rail mode). Panel (d) is adapted from ref. ~\cite{Wang2019}. 
Representative players in the Western hemisphere are Xanadu, PsiQuantum, ORCA Computing, Quandela, and QuiX Quantum. World-leading photonic technology with respect to the so-called Gaussian Boson Sampling comes from the University of Science and Technology in Hefei (China)---see e.g. \cite{Deng2023} for a photonic chip with 50 photons fed into 144 modes.  

\item \textbf{Electron spin qubits} -- Spin qubits encode information on the spin states of electrons or electron holes in quantum dots or other devices, such as  complementary metal oxide semiconductors (CMOS) in silicon \cite{Xu2021}. A further pathway to realize electron spin qubits is given by the bilayer graphene technology \cite{Qin2025}. Because the qubits are small, there is a potential for large qubit footprints---thus the promise of scalable and fault-tolerant machines in the long run. The required cryogenic requirements are less extreme than for superconducting qubits, but there remain challenges in uniformity and large-scale error correction schemes. As we shall argue, there exists a strong motivation for classical-quantum integration at the chip level. Software stacks must manage heterogeneous qubits of variable fidelity. This platform shows the potential for tight coupling between classical control logic and quantum operations. Spin qubits may ultimately force quantum software to look more like systems software than physics-driven tool kits. Representative efforts are taken in Intel-related spin programs and at IBM, Google, Microsoft, Nvidia as well as various startups.

\item \textbf{Topological qubits} -- Topological qubits aim to encode information non-locally using topologically protected states (e.g. in a two-dimensional plane), such as so-called Majorana zero modes. The idea was originally developed by Kitaev in 1997 \cite{Kitaev2003}.  There exists the theoretical promise of intrinsic protection from error, but the experimental realization remains extremely challenging. A Microsoft-led report \cite{Microsoft2025} claiming first topological qubit has met with cautious skepticism. If realized, this platform would radically simplify the software-hardware interface, and the error correction could shift from continuous active correction to topology-aware logical operations. Topological qubits represent a possible future where quantum software finally decouples from hardware noise, but that future is not here yet. 
\end{itemize}

In the earlier days, quantum computing on the basis of nuclear spins, the so-called nuclear magnetic resonance (NMR) qubits, was an active area of research, given the high and mature level of NMR spectroscopy. This has recently become less prominent given the significant progress of the other technological routes, and it is mentioned only for completeness. Another quantum hardware pathway, which we will not discuss further, are qubits based on magnetic skyrmions, nanoscale, topologically protected collective swirls of spins, which are experimentally realized in nanodots \cite{Psaroudaki2026}.       

\subsection{Quantum annealer} 
The realizations of qubits, which we discussed in the last subsection, are connected with {\em digital quantum computing} where the quantum algorithm consists of a sequence of elementary single- or two-qubit states which are combined to a bigger quantum circuit that changes an $n$-qubit quantum register by a unitary transformation. Digital quantum computing algorithms will be mostly discussed in this article.  A quantum technology, which is different from the qubit devices discussed above, and particularly useful for NP-hard combinatorial optimization problems emerge from the {\em quantum annealer} \cite{McGeoch2014}. These quantum devices use the superposition principle and the tunneling effect to find global minima of optimization problems faster than classical simulated annealing methods. They belong to the group of {\em analog quantum computing} methods. 

Quantum annealer is not applicable for the evolution of partial differential equations. At the core of a quantum annealer is the adiabatic theorem of quantum mechanics, which states that if a quantum system is initialized in a ground state and evolved slowly enough --- i.e. adiabatically --- it will remain in the ground state of the evolving Hamiltonian $H(t)$. Consequently, this computation starts in some simple implementable Hamiltonian $H_0$ and $s(0)=0$ and adiabatically evolves to the problem Hamiltonian $H_p$ with its ground state (that we search for) for $s(t \to \infty)=1$. To this end, the following transverse-field Ising Hamiltonian $H(t)$ is defined;
\begin{equation}
H(t)=(1-s(t))H_0+s(t) H_p = (1-s(t)) \sum_i  X_i + s(t) \left[\sum_{i<j} J_{ij} Z_i Z_j + \sum_i h_i Z_i \right ]\,. 
\end{equation}
Here, $X_i$ and $Z_i$ stand for the elementary Pauli gates. In particular, $Z_i$ are the spin observables, which are either parallel or antiparallel to the outer magnetic field $h_i$. The coupling constant between the spin in the chain is given by $J_{ij}$. The start Hamiltonian $H_0$ stands for a strong transverse field configuration.

The notion of ``annealing" is borrowed from metallurgy, where exactly such slow processes after steel and alloy casting are applied. Any optimization problem to be solved on a quantum annealer has to be mapped into the class of Ising or (in optimization theory known as) Quadratic Unconstrained Binary Optimization (QUBO) problems. Quantum Annealer are thus highly specified and non-universal quantum computers (see again Subsection 2.4.1).  The technological realizations is nearly solely in the hands of the Canadian company D-Wave, based on superconducting flux qubit technology.    

\subsection{Decoherence in quantum devices}
While the exponential advantage in memory due to qubits seems propitious, we should note the quantum information storage (at least on THE currently available devices) is more short-lived \cite{ganjam2024surpassing} than even the classical Random Access Memory (RAM). Furthermore, qubits are highly sensitive to interactions with the classical environment, or even minor (unwanted) external fluctuations, which express themselves as \textit{decoherence} and \textit{noise} in quantum information stored in qubits, and degrade the overall accuracy of a quantum algorithm \cite{suter2016colloquium,naghiloo2019introduction}. 

\begin{figure}[htpb!]
    \centering
    \includegraphics[trim={0.1cm 0cm 0.1cm 0.2cm},clip=true,scale=0.25]{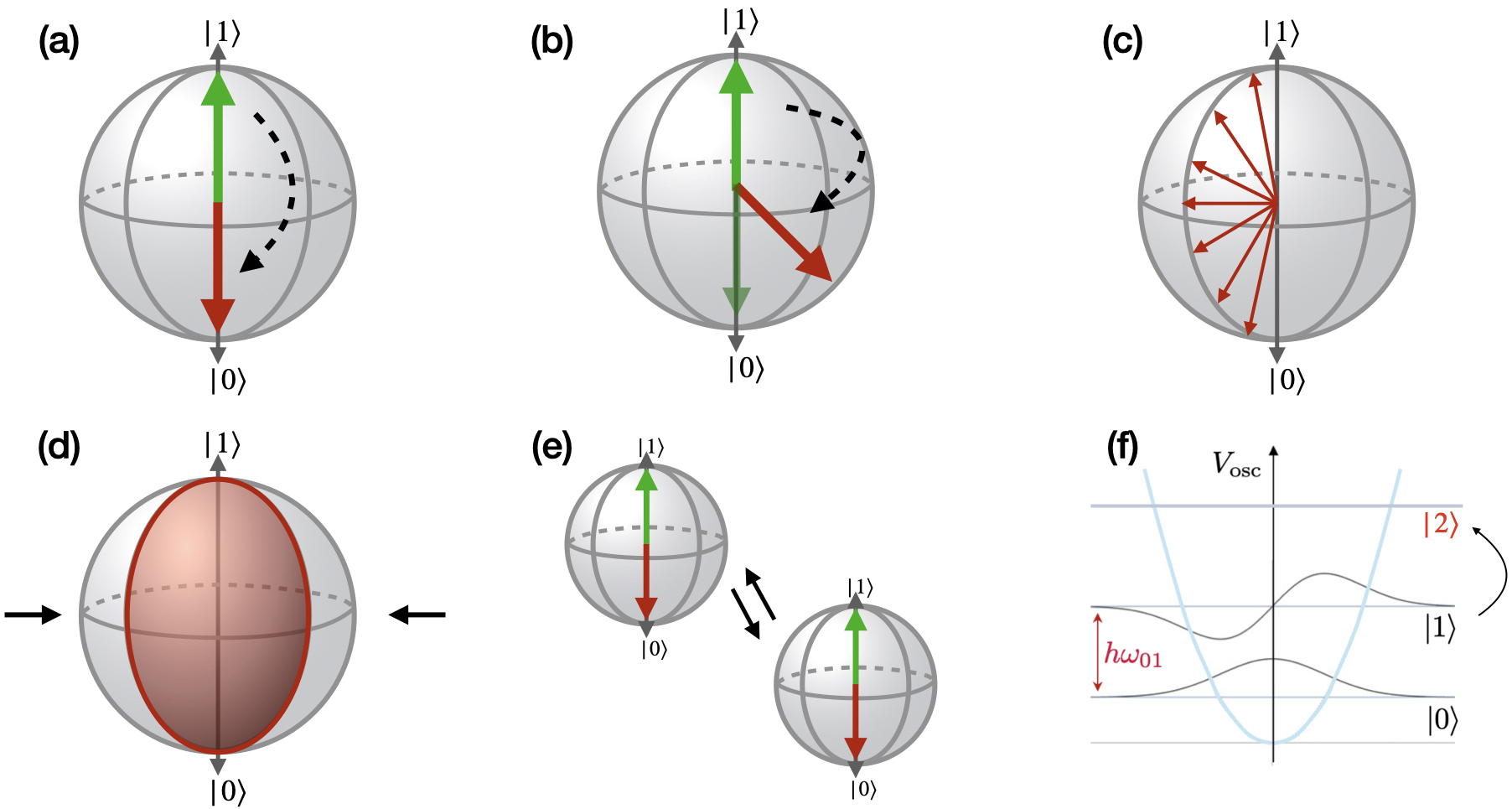}
    \caption{Schematic visualization of qubit error sources on real quantum hardware, illustrated on a Bloch sphere. (a) Bit flip noise and decoherence relaxation (time $T_{1}$). (b) Erroneous gate noise. (c) Dephasing noise (time $T_{2}$). (d) Amplitude damping. (e) Multi-qubit correlated noise. (f) Leakage to higher discrete energy levels for superconducting qubits.}
    \label{fig:T1_T2_Bloch}
\end{figure}

(a) \textit{Decoherence --}
A general quantum state, visualized as a vector on a Bloch sphere (which is the unit sphere of the infinitely many superposition states a qubit can take) shown in Fig. \ref{fig:T1_T2_Bloch}, is given by
 \begin{equation}
    |\Psi\rangle = e^{i\beta_{1}}\Big[\cos\beta_{2}|0\rangle + e^{i\beta_{3}}\sin\beta_{2}|1\rangle \Big]\label{eq:bloch state},
\end{equation}
where $\beta_{1}$ is the global phase, $\beta_{2}$ is the polar angle and $\beta_{3}$ the relative phase. Suppose a qubit is prepared in an excited state $\vert1\rangle$ as shown in the top-left panel of Fig. \ref{fig:T1_T2_Bloch}(a). Even if one isolates a qubit from external interactions and noise, given some time $\tilde{t}$, the qubit state can relax into the ground state $\vert0\rangle$ or some mixed state, thus losing the original information stored. This decoherence mechanism is called \textit{qubit relaxation}. The population of the excited state that decays exponentially into a ground/mixed state follows the relation $p(\tilde{t})=p(0)e^{-\tilde{t}/T_{1}}$. The second mechanism of data corruption, called \textit{dephasing}, is a consequence of external noise by which a qubit begins to stochastically rotate in the Bloch sphere, distorting the phase information stored in Eq.~(\ref{eq:bloch state}). This is shown in the bottom-left panel of Fig. \ref{fig:T1_T2_Bloch}(a). The dephasing is also an exponentially decaying function with a corresponding time constant $T_{2}$. In most cases these two mechanisms occur simultaneously, as shown in the bottom-right panel of Fig. \ref{fig:T1_T2_Bloch}(a). It is thus important to design short and compact quantum circuits whose total execution time is shorter than $\min\{T_{1},T_{2}\}$. Typically, these constants are of the order of $\sim 100\mu s$, while more recent experiments seem to march beyond \cite{ganjam2024surpassing}. In parallel, current experimental efforts are aimed at obtaining new physical realizations of a qubit that are more robust against these limitations. 

(b) \textit{Gate noise and error rates --}
Coherent gate errors due to miscalibration form a key contributor to quantum noise. Consider a simple X gate (NOT gate) acting on a state initially prepared as $\vert1\rangle$. In the ideal case, the outcome is $X\vert1\rangle=\vert0\rangle$. This would be represented as a full $180^{\circ}$ flip in the Bloch vector, as shown in Fig. \ref{fig:T1_T2_Bloch}(b). However, due to a faulty gate action, sometimes the state would be flipped to some point in between, producing a small error which amounts to noise in the final solution. Based on the number of gates a quantum circuit requires, such gate errors accumulate producing erroneous solutions. This is generally characterized by the \textit{error rate}, which is the probability with which a gate would fail to produce the desired result. Most commercially  accessible quantum devices currently have error rates of about $10^{-3}$. This has to be compared to a classical computer where the error rate is of the order of $10^{-18}$. Consequently, extremely compact quantum circuit designs with a sufficiently small total gate count are necessary. These numbers suggest that gate counts on current devices are limited to only about $\mathcal{O}(100)$ one- and two-qubit gates \cite{Bharadwaj2025}. 

\subsection{Bouncing qubits in a simple quantum computation --- a concrete example}
In the following, we provide an example of the hardware processes when a basic and simple quantum computation is done. In doing so, we neglect the deeper technological details. The discussion is limited to one hardware realization, the superconducting transmon qubit case. The two-step computation $U_bU_a$ for the 2-qubit example is described in Box 4. This route is known as the native C$Z$ realization of a CNOT gate. 

Box 4 describes the algorithmic steps that are required to do this computation. We did not say anything so far of how this computation is realized in the hardware. As seen in Figs. \ref{fig:hardware}(c,g), the transmon is a weakly anharmonic oscillator, which causes a growing spacing between the discrete energy levels; as a consequence ground state $|0\rangle$ and first excited state $|1\rangle$ are well separated from the next energy levels $|2\rangle$, $|3\rangle$ and so on. The Hamiltonian for each qubit is given by 
\begin{equation}
H_{1q} = \frac{\hbar}{2} (\Omega(t) \cos \phi(t) X + \Omega(t) \sin \phi(t) Y) + \frac{\hbar}{2} \Delta(t) Z \quad \text{with} \quad q=\{1,2\}\,.
\end{equation}

\begin{shaded}
\label{Box:XCNOT}
\begin{center}
{\bf Box 4: Two-qubit computation example $U_b U_a=$CNOT$(X_1\otimes I_2)$}
\end{center}
\vspace{0.2cm}

\noindent
The operation (or better unitary transformation) is done in a two-qubit register. The two qubits are denoted as $q_1$ and $q_2$. Both are initially prepared in their basis state. Thus $|\bm \Psi_0\rangle = |0\rangle \otimes |0\rangle$. The two-qubit gate CNOT has to be broken into other gates that are possible for the hardware. Here, we list one way which is based on Hadamard and controlled $Z$ gates, the so-called native C$Z$ realization. Gates $I$ are single-qubit idenity gates that leave the qubit unchanged. The circuit diagram is as follows:    

\vspace{0.1cm}
\begin{center}
\includegraphics[scale=1.2]{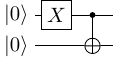}
\end{center}

\noindent
\begin{enumerate}[label={}, wide, labelwidth=!, labelindent=-5pt,]
    \item Step 1 -- Apply the qubit-flip gate $X$ to $q_1$. This leads to     \begin{equation}
        |\bm \Psi_1\rangle = (X_1 \otimes I_2) |\bm \Psi_0\rangle = |1\rangle \otimes |0\rangle.
    \end{equation}
    \item Step 2 -- The CNOT gate with control qubit $q_1$ and target qubit $q_2$ can be realized as follows:  
    \begin{equation}
        \text{CNOT}_{1\to 2} = (X_1 \otimes H_2) \,\text{C}Z_{1\to 2}\, (X_1 \otimes H_2)\,.
    \end{equation}
    The resulting intermediate steps of the CNOT gate execution are thus
    \begin{align}
        |\bm \Psi_2\rangle &=(X_1 \otimes H_2) |\bm \Psi_1\rangle = |1\rangle \otimes \frac{1}{\sqrt{2}}(|0\rangle + |1\rangle) \nonumber \\
        |\bm \Psi_3\rangle &=\text{C}Z_{1\to 2} |\bm \Psi_2\rangle = |1\rangle \otimes \frac{1}{\sqrt{2}}(|0\rangle - |1\rangle) \nonumber \\
        |\bm \Psi_4\rangle &=(X_1 \otimes H_2) |\bm \Psi_3\rangle = |1\rangle \otimes \frac{1}{2}[|0\rangle + |1\rangle -(|0\rangle -|1\rangle)] 
    \end{align} 
    The final state of this simple operation is $|\bm \Psi_4\rangle = |1\rangle \otimes |1\rangle$. We mention for completeness here that other possibilities for a CNOT gate implementation are possible, such as by so-called iSWAP gates.
\end{enumerate}
\end{shaded}
Here, $\Omega$ is an effective Rabi oscillation frequency between the two lowest energy levels, $\Delta(t)$ the detuning (difference between driving frequency and internal transition frequency), and $\phi(t)$ the microwave pulse frequency. Unitary gates are implemented by calibrated shaped microwave pulses:

\begin{itemize}
\item The single-qubit $X$ gate is realized by a rotation gate \eqref{eq:Rot} 
\begin{equation}
X=R_X(\pi) \quad\text{with}\quad \int_{t_0}^{t_1}\Omega(t) dt=\pi\,.
\end{equation}
\item The Hadamard gate is realized by a combination of two rotation gates,
\begin{equation}
H=R_Z(\pi) R_Y\left(\frac{\pi}{2}\right)\,.
\end{equation}
\item The controlled $Z$ gate (C$Z$) is a two-qubit gate which requires a strong short-time interaction between both qubits that induces a phase shift by $\pi$ at the target qubit $q_2$ if the control qubit $q_1$ is at state $|1\rangle$. This is established by microwave pulses transmitted via couplers that connect two transmon qubits in Fig. \ref{fig:hardware}(c). Again, several different realizations are possible, subject to ongoing research. See e.g. the comprehensive review on superconducting qubits \cite{Kjaergaard2020}. 
\end{itemize}
We have seen that the hardware realization of a specific computing step with 2 qubits has to be broken down into several substeps, particularly when two qubits have to interact. The same has to be done for bigger quantum registers with multiple qubits. The process of translating these multiple gate operations of the quantum algorithm into specific tasks by means of shaped pulses, that manipulate individual qubits or couple them, is called {\em transpilation}. It can be expected that complex algorithms cause deep quantum circuits, i.e., many successive elementary gates with multiple couplings which are amenable to several gate errors, that we discussed before. Quantum error correction, which we do not discuss here, becomes thus an important research field for the devices at the current technological level.

\section{How to solve fluid equations on quantum computers?}
\label{sec:Quantum algorithms}
So far we have discussed, in broad strokes, the idea of processing information in terms of quantum dynamics. In the next two sections, we review some of the core quantum algorithms proposed to solve fluid equations. Before we discuss details, we provide a short primer on basic numerical formulations to set up the governing differential equations for the quantum solver. 

\subsection{Formulation of the numerical problem}
\begingroup
\providecommand{\DIFadd}[1]{{\color{blue}#1}}
\providecommand{\DIFdel}[1]{}
\providecommand{\DIFaddbegin}{\color{blue}}
\providecommand{\DIFaddend}{\color{black}}
\providecommand{\DIFdelbegin}{}
\providecommand{\DIFdelend}{}
\providecommand{\DIFaddFL}[1]{{\color{blue}#1}}
\providecommand{\DIFdelFL}[1]{}
\providecommand{\DIFaddbeginFL}{\color{blue}}
\providecommand{\DIFaddendFL}{\color{black}}
\providecommand{\DIFdelbeginFL}{}
\providecommand{\DIFdelendFL}{}

{
The numerical solution of a partial differential equation (PDE) has several ingredients. The spatial domain must be represented by finitely many degrees of freedom, boundary and initial conditions must be imposed, derivatives must be approximated, and time must be advanced by a numerical integration scheme. These choices determine the algebraic problem that is ultimately solved and therefore its sparsity, conditioning, stability, accuracy, and classical cost. For a quantum algorithm, one further needs an efficient representation of the resulting vectors and operators as quantum states and quantum-accessible operators.

The two one-dimensional examples introduced earlier, the linear advection--diffusion equation and the viscous Burgers equation introduced in Section~1, will serve as running examples. The first exposes the linear-algebraic structure for which quantum algorithms are most mature; the second adds the quadratic advective nonlinearity that becomes the central subject of Section~6. To remain consistent with the notation of Sections~1--4, we use $\Delta x$ and $\Delta t$ for spatial and temporal increments, $N_g$ for the number of grid points in one spatial direction, $N$ for the resulting algebraic dimension, and $n$ for a generic time-level index; the total number of time steps is denoted by $N_t$, as in Section~1. Continuum vector fields retain the notation ${{\bm u}}$, whereas $\mathbf{u}$ denotes the assembled vector of discrete grid values.

\begin{figure}[htpb!]
\centering
\includegraphics[trim={0.0cm 0cm 0.0cm 0.0cm},clip=true,scale=0.25]{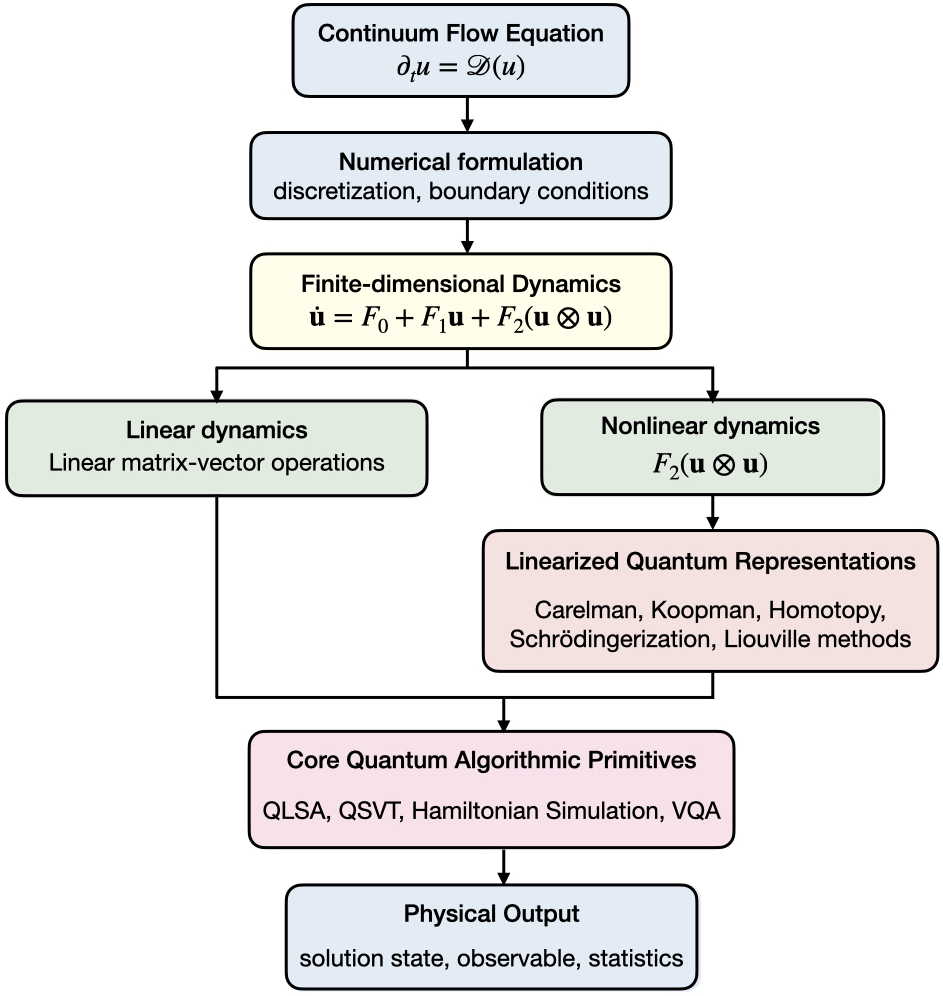}
\caption{From a continuum flow equation to the finite-dimensional objects acted on by quantum algorithms. Spatial and temporal discretization determine the algebraic operators and their numerical properties. For polynomial flow equations such as Burgers and Navier--Stokes, the semi-discrete dynamics separate naturally into linear and nonlinear contributions. The same quantum primitives can be used across different physical formulations once the required algebraic or dynamical representation is available; Section~6 reviews the principal ways of representing the nonlinear contribution.}
\label{fig:numerical_pipeline}
\end{figure}

Figure~\ref{fig:numerical_pipeline} summarizes this sequence. Thus, a statement such as ``solve Navier--Stokes on a quantum computer'' is incomplete until the numerical formulation is specified: which spatial discretization and boundary conditions are used, how is the flow advanced in time, how are nonlinear terms represented, what matrix or evolution operator utilizes the quantum algorithm, and which physical quantity is eventually extracted. These are not book-keeping details; they determine the nature of the quantum problem in substantial ways.

\subsubsection{Spatial discretization methods}

A spatial discretization replaces a continuous field by finitely many unknowns.  Different methods choose different unknowns and different ways to approximate derivatives or conservation laws.  Table~\ref{tab:spatial_methods} summarizes the main families used in CFD and scientific computing. Representative references are included for each formulation; a broad treatment can be found for example in \cite{Ferziger1999}.
\begin{table}[t]
\centering
\caption{Common spatial discretization methods. The equations shown are schematic; their role is to identify the numerical unknowns and the algebraic structure produced by the method.}
\label{tab:spatial_methods}
\small
\setlength{\tabcolsep}{4pt}
\renewcommand{\arraystretch}{1.18}
\begin{tabularx}{\textwidth}{@{}L{0.15\textwidth} L{0.27\textwidth} Y Y@{}}
\toprule
Method &
Representative equation &
Main idea &
Advantages and challenges \\
\midrule
Finite difference \cite{Lele1992}  &
$\displaystyle \partial_x u(x_i)\approx \sum_{m=-r}^{r} a_m u_{i+m}$ &
Replace derivatives at grid points by weighted combinations of neighboring nodal values. &
Simple, sparse, and transparent on structured grids; complex geometries and boundary conditions require additional care. \\
\addlinespace[0.35em]

Finite volume \cite{Harten1983} &
$\displaystyle \frac{d\bar u_i}{dt}
= -\frac{F_{i+1/2}-F_{i-1/2}}{\Delta x}+\bar s_i$ &
Integrate the conservation law over each control volume and update cell averages through numerical fluxes. &
Conservative and robust for shocks, discontinuities, and transport-dominated flows; flux reconstruction and limiters add complexity. \\
\addlinespace[0.35em]

Finite element \cite{TaylorHood1973} &
$\displaystyle \int_\Omega v\,\partial_t u\,dx
= \int_\Omega v\,\mathcal{D}(u)\,dx$ &
Approximate the solution using local basis functions and enforce the governing equation in weak form. &
Flexible for complex geometries and boundary conditions; matrix assembly, quadrature, and preconditioning are central. \\
\addlinespace[0.35em]

Spectral / pseudospectral \cite{OrszagPseudo1972} &
$\displaystyle u(x,t)\approx \sum_{|k|\le K}\hat u_k(t)e^{ikx}$ &
Represent the solution in global basis functions, often Fourier or Chebyshev modes. &
Very high accuracy for smooth problems; dense transforms, aliasing, and non-periodic boundaries require special treatment. \\
\bottomrule
\end{tabularx}
\end{table}
We use finite differences for most of the explicit derivations below because they provide the most transparent route from a differential operator to a sparse matrix. This choice is pedagogical rather than exclusive. 

Consider a one-dimensional domain $x\in[0,L]$ divided into grid points
\begin{equation}
x_i=i \Delta x,\qquad i=0,1,\ldots,N_g-1,
\qquad \Delta x=\frac{L}{N_g-1}
\label{eq:grid}
\end{equation}
when the boundary points are included. The numerical unknown at time $t=\tau \delta t$ is denoted
\begin{equation}
u^n_i\approx u(x_i,t_n),\qquad \mathbf{u}^n=(u_0^n,u_1^n,\ldots,u_{N_g-1}^n)^T.
\label{eq:grid_vector}
\end{equation}
The index $i$ labels the spatial grid point and $n$ the time level. In one dimension a scalar field has algebraic dimension $N=N_g$ (or $N=N_g-2$ if prescribed boundary values are eliminated); in $d$ dimensions, $N$ scales as $N_g^d$ per scalar degree of freedom. Finite-difference formulas follow from a Taylor expansion. For a smooth function,
\begin{align}
u(x_i+\Delta x)&=u(x_i)+\Delta x\, u'(x_i)+\frac{\Delta x^2}{2}u''(x_i)+\frac{\Delta x^3}{6}u'''(x_i)+\bigO(\Delta x^4),\label{eq:taylor_plus}\\
u(x_i-\Delta x)&=u(x_i)-\Delta x\, u'(x_i)+\frac{\Delta x^2}{2}u''(x_i)-\frac{\Delta x^3}{6}u'''(x_i)+\bigO(\Delta x^4).\label{eq:taylor_minus}
\end{align} 
Subtracting Eqs.~\eqref{eq:taylor_plus}--\eqref{eq:taylor_minus} gives the second-order central approximation of the first derivative,
\begin{equation}
\partial_xu(x_i)=\frac{u_{i+1}-u_{i-1}}{2\Delta x}+\bigO(\Delta x^2).
\label{eq:central_first}
\end{equation} 
Adding the two Taylor expansions gives the second derivative,
\begin{equation}
\partial_{xx}u(x_i)=\frac{u_{i+1}-2u_i+u_{i-1}}{\Delta x^2}+\bigO(\Delta x^2).
\label{eq:central_second}
\end{equation} 
These two formulas are the basic stencils used in many of the flow examples.
Higher-order finite differences use more points.  

\subsubsection{Boundary conditions}

Initial conditions for a PDE specify the field at the starting time, usually $u(x,t=0)=u_0(x)$.  Boundary conditions specify how the solution behaves at the domain boundary. The most common boundary conditions in one spatial dimension are
\begin{align}
\text{Dirichlet:} \quad & u(0,t)=g_L(t),\qquad u(L,t)=g_R(t),\label{eq:dirichlet}\\
\text{Neumann:} \quad & \partial_xu(0,t)=h_L(t),\qquad \partial_xu(L,t)=h_R(t),\label{eq:neumann}\\
\text{Robin:} \quad & a_Lu(0,t)+b_L\partial_xu(0,t)=r_L(t),\label{eq:robin}\\
\text{Periodic:} \quad & u(0,t)=u(L,t),\qquad \partial_xu(0,t)=\partial_xu(L,t).\label{eq:periodic}
\end{align}
Boundary conditions enter the matrix differently depending on the method.  Under periodic conditions, the point to the left of $i=0$ is $i=N_g-1$, and the point to the right of $i=N_g-1$ is $i=0$.  For the second derivative this gives a circulant matrix,
\begin{equation}
\mathbb{D}_2^{\rm per}=\frac{1}{\Delta x^2}\begin{bmatrix}
-2&1&0&\cdots&1\\
1&-2&1&\cdots&0\\
0&1&-2&\ddots&\vdots\\
\vdots&\ddots&\ddots&\ddots&1\\
1&0&\cdots&1&-2
\end{bmatrix}.
\label{eq:periodic_lap}
\end{equation} 
For Dirichlet conditions one often stores only the interior unknowns.  If $u_0=g_L$ and $u_{N_g-1}=g_R$ are known, the interior vector is $(u_1,\ldots,u_{N_g-2})^T$.  The boundary values then appear as known terms on the right-hand side.  For example, at the first interior point,
\begin{equation}
\frac{u_2-2u_1+u_0}{\Delta x^2}=\frac{u_2-2u_1}{\Delta x^2}+\frac{g_L}{\Delta x^2}.
\label{eq:dirichlet_rhs}
\end{equation} 
This simple equation is important for the later quantum formulation: prescribed boundary values may leave the matrix dimension unchanged while modifying the right-hand-side vector that must be prepared.} Neumann conditions are often imposed by ghost points.  If $\partial_xu(0,t)=h_L(t)$ and a centered difference is used, then
\begin{equation}
\frac{u_1-u_{-1}}{2\Delta x}=h_L(t)
\qquad\Longrightarrow\qquad
u_{-1}=u_1-2\Delta x\, h_L(t).
\label{eq:ghost_neumann}
\end{equation} 
The ghost value $u_{-1}$ is not a new physical unknown.  It is eliminated using the boundary condition.

\subsubsection{Derivative matrices and sparse operators}

Equations~\eqref{eq:central_first}--\eqref{eq:central_second} can be written as matrix-vector products. For second-order central differences on a periodic grid,
\begin{equation}
\mathbb{D}_1^{\rm per}=\frac{1}{2\Delta x}\begin{bmatrix}
0&1&0&\cdots&-1\\
-1&0&1&\cdots&0\\
0&-1&0&\ddots&\vdots\\
\vdots&\ddots&\ddots&\ddots&1\\
1&0&\cdots&-1&0
\end{bmatrix}.
\label{eq:D1_periodic}
\end{equation}
Both $\mathbb{D}_1$ and $\mathbb{D}_2$---see again Eq. \eqref{eq:periodic_lap}---are sparse: each row has only a few nonzero entries.  Sparsity is denoted by $s$, the maximum number of nonzero entries in any row or column.  For the second-order stencils above, $s=3$ in one dimension.  In $d$ dimensions, the standard Laplacian stencil has $s=2d+1$. Consider the one-dimensional advection--diffusion equation introduced in Section~1. For a prescribed constant advecting speed $u$ and vanishing source $q$, spatial discretization gives
\begin{equation}
\frac{d\mathbf{c}}{dt}=\mathcal{L}_h\mathbf{c},
\qquad
\mathcal{L}_h=-u\,\mathbb{D}_1+\frac{1}{{\rm Pe}}\mathbb{D}_2,
\label{eq:semi_discrete_advdiff}
\end{equation} 
where $\mathbf{c}$ is the vector of discrete concentration values. This is a \emph{semi-discrete} system: space has been discretized, but time is still continuous. The subscript $h$ emphasizes that $\mathcal{L}_h$ is a discrete spatial operator; we use this notation rather than $L$ so that $L$ continues to denote the physical/domain length introduced earlier. This spatial-first construction is the standard \emph{method of lines} viewpoint used by most of the time-integration examples below \cite{Shampine1994}.

The same derivative matrices expose the structure of the Burgers running example. The Burgers equation introduced in Section~1 becomes
\begin{equation}
\frac{d\mathbf{u}}{dt}
=-\operatorname{diag}(\mathbf{u})\,\mathbb{D}_1\mathbf{u}
+\frac{1}{\Rey}\mathbb{D}_2\mathbf{u}+\boldsymbol{\xi},
\label{eq:semi_discrete_burgers}
\end{equation} 
where $\mathbf{u}$ denotes the vector of grid values, $\boldsymbol{\xi}$ the discrete forcing vector, and $\operatorname{diag}(\mathbf{u})$ the diagonal matrix formed from the velocity values. The diffusion term is linear in $\mathbf{u}$, whereas the advective term is quadratic. More generally, a semi-discrete flow equation with at most quadratic nonlinearity can be written as
\begin{equation}
\frac{d\mathbf{u}}{dt}=F_0(t)+F_1\mathbf{u}+F_2(\mathbf{u}\otimes\mathbf{u}),
\label{eq:quadratic_flow_form}
\end{equation} 
where $F_0$ contains prescribed forcing, $F_1$ represents the linear part, and $F_2$ is the discrete bilinear interaction operator. This form will provide a common reference point across Secs.~5 and 6.

\subsubsection{Explicit and implicit time stepping}
Time stepping converts a semi-discrete system $d\mathbf{w}/dt=F(\mathbf{w},t)$ into a sequence $\mathbf{w}^0,\mathbf{w}^1,\mathbf{w}^2,\ldots$, where $t_n=n\Delta t$. 
Table~\ref{tab:time_methods} summarizes time-stepping methods together with their accuracy.
\begin{table}
\centering
\caption{{Time-stepping methods used as reference points later in this review. The order shown is the global order of convergence in time for sufficiently smooth solutions.}}
\label{tab:time_methods}
\small
\begin{tabularx}{\textwidth}{p{0.18\textwidth}p{0.34\textwidth}Y Y}
\toprule
Method & Update for $d\mathbf{w}/dt=\mathcal{L}_h\mathbf{w}$ & Order & Main computational task \\
\midrule
Forward Euler & $\mathbf{w}^{n+1}=(\mathbb{I}+\Delta t\,\mathcal{L}_h)\mathbf{w}^{n}$ & First & Sparse matrix-vector product \\
Backward Euler & $(\mathbb{I}-\Delta t\,\mathcal{L}_h)\mathbf{w}^{n+1}=\mathbf{w}^{n}$  & First & Sparse linear solve \\
Crank--Nicolson & $(\mathbb{I}-\Delta t\,\mathcal{L}_h/2)\mathbf{w}^{n+1}=(\mathbb{I}+\Delta t\,\mathcal{L}_h/2)\mathbf{w}^{n}$ & Second & Sparse linear solve \\
Runge--Kutta & Several explicit stages using $F(\mathbf{w},t)$ & Depends on scheme & Multiple residual evaluations per step \\
BDF methods & Linear combination of old solutions equals implicit future residual & Variable & Sparse linear or nonlinear solve \\
\bottomrule
\end{tabularx}
\end{table}
The Burgers case illustrates why linear solves remain relevant even for a nonlinear PDE. A simple implicit--explicit (IMEX) Euler step treats diffusion implicitly while evaluating advection explicitly; higher-order IMEX Runge--Kutta methods provide the same basic splitting idea with improved accuracy and stability \cite{AscherRuuthSpiteri1997},
\begin{equation}
\left(\mathbb{I}-\frac{\Delta t}{\Rey}\mathbb{D}_2\right)\mathbf{u}^{n+1}
=\mathbf{u}^{n}-\Delta t\,\operatorname{diag}(\mathbf{u}^{n})\mathbb{D}_1\mathbf{u}^{n}
+\Delta t\,\boldsymbol{\xi}^{n}.
\label{eq:burgers_imex}
\end{equation} 
Thus each time step contains a sparse linear solve on the left-hand side and a nonlinear residual evaluation on the right. Section~5 develops the quantum machinery relevant to the former; Section~6 reviews how the latter can be represented as a quantum algorithm without simply assuming classical evaluation of the nonlinear term.

A time-stepping method is stable if numerical errors do not grow uncontrollably as the computation advances. For a linear system $d\mathbf{w}/dt=\mathcal{L}_h\mathbf{w}$, forward Euler gives $\mathbf{w}^{n+1}=(\mathbb{I}+\Delta t\,\mathcal{L}_h)\mathbf{w}^{n}$. If $\lambda$ is an eigenvalue of $\mathcal{L}_h$, a corresponding mode is multiplied by $1+\Delta t\,\lambda$ each step. The forward-Euler stability condition is therefore
\begin{equation}
|1+\Delta t\,\lambda|\le 1
\quad\text{for all eigenvalues }\lambda\text{ of }\mathcal{L}_h.
\label{eq:euler_stability_general}
\end{equation} 
For the diffusion part of the scalar advection--diffusion example, $\mathcal{L}_h=(1/{\rm Pe})\mathbb{D}_2$ and the eigenvalues of $\mathbb{D}_2$ are real and non-positive. On a periodic grid, the largest magnitude eigenvalue is approximately $4/\Delta x^2$, giving the diffusive number $C_d=\Delta t/[{\rm Pe}(\Delta x)^2]\le 1/2$ for the one-dimensional second-order explicit scheme. This is the diffusive stability restriction. It shows that refining the grid by a factor of two forces the explicit time step to shrink by about a factor of four. Advection imposes a different restriction. Consistent with the advection--diffusion equation introduced in Section~1, a standard Courant number \begin{equation}
C_a=\frac{|u|\Delta t}{\Delta x}.
\label{eq:courant}
\end{equation}
For many explicit advection schemes, stability requires $C_a$ to be below a method-dependent constant of order one. The physical meaning is simple: information should not travel across too many grid cells in one time step.

Implicit schemes behave differently. Backward Euler applied to diffusion has amplification factor $(1-\Delta t\,\lambda)^{-1}$, whose magnitude is at most one for $\lambda\le0$. Thus it is unconditionally stable for pure diffusion. This does not mean it is automatically accurate for large $\Delta t$; stability and accuracy are different requirements. A stable method may still be inaccurate if $\Delta t$ or $\Delta x$ is too large. Stability controls growth of numerical errors, whereas accuracy controls how well the discrete equation approximates the PDE.

\subsubsection{Condition number for linear problems}

Implicit methods and steady PDE solvers lead to linear systems whose sensitivity is measured by the {\em condition number}, an equally important parameter for quantum linear-system algorithms. The condition number of a matrix $A$ is given by
\begin{equation}
\kappa(A)=\|A\|\,\|A^{-1}\|.
\label{eq:condition_number}
\end{equation}
For the semi-implicit Burgers step~\eqref{eq:burgers_imex}, the matrix is $A_B=\mathbb{I}-(\Delta t/\Rey)\mathbb{D}_2$. On a periodic second-order grid, the eigenvalues of $-\mathbb{D}_2$ lie between $0$ and approximately $4/\Delta x^2$, so
\begin{equation}
\kappa_2(A_B)\lesssim 1+\frac{4\Delta t}{\Rey\,\Delta x^2}.
\label{eq:burgers_condition_est}
\end{equation} 
This simple estimate makes the numerical connection explicit: spatial resolution and time-step choice affect not only accuracy and stability but also the conditioning seen by a quantum linear solver.

If $\kappa(A)$ is large, small perturbations in the data or arithmetic can produce large changes in the solution.  For the one-dimensional Dirichlet Laplacian, the condition number scales like $\bigO(N_g^2)$.  In $d$ dimensions, elliptic operators from Poisson or pressure equations are among the dominant costs in many CFD solvers. Classically, conditioning motivates preconditioning.  A preconditioner $P$ is an approximate inverse or approximate simplification of $A$.  Instead of solving $Ax=b$, one solves
\begin{equation}
P^{-1}Ax=P^{-1}b,
\label{eq:preconditioning}
\end{equation}
with the goal that $P^{-1}A$ has a smaller condition number or more favorable spectrum.  Quantum algorithms also depend on conditioning, either directly through $\kappa$ or indirectly through success probability and amplification overhead.  This is the reason why later quantum complexity estimates (see Box 5) explicitly keep track of $\kappa$.

\subsubsection{Nonlinear terms in classical discretizations}

Classically, nonlinear terms are straightforward to evaluate once the discrete field is stored.  For the Burgers equation introduced in Section~1, one may approximate the nonlinear term in non-conservative or conservative form as
\begin{equation}
u\frac{\partial u}{\partial x}\Big|_i\approx u_i\frac{u_{i+1}-u_{i-1}}{2\Delta x}.
\label{eq:burgers_nonconservative}
\end{equation} 
Alternatively, using product rule, one may write the conservative approximation
\begin{equation}
u\frac{\partial u}{\partial x}\Big|_i\approx \frac{1}{2}\frac{u_{i+1}^2-u_{i-1}^2}{2\Delta x}.
\label{eq:burgers_conservative}
\end{equation}
The two forms are equivalent in the continuum for smooth solutions, but can behave differently numerically.  Conservative forms are often preferred when conservation properties matter. For the Navier-Stokes case, the nonlinear term $({\bm u}\cdot {\bm \nabla}){\bm u}$ is then vector-valued.  A classical code evaluates these products pointwise, often after computing derivatives by finite differences, finite volumes, or spectral transforms.  For an explicit method this nonlinear evaluation is usually part of the residual $F(\mathbf{u}^n,t_n)$.  For an implicit nonlinear method it enters a nonlinear solve, often through Newton or fixed-point iterations.

{
This classical ease of multiplying arrays does not translate directly to amplitude-encoded quantum states. If ${\bm u}$ is stored in the amplitudes of a quantum state, the map $u_i\mapsto u_i^2$ is not itself a linear quantum operation. This is the central obstruction addressed in Section~6, where we review the different strategies proposed to represent nonlinear flow dynamics on quantum hardware.
}

\begin{shaded}
\label{Box:Example0}
\begin{center}
{\bfseries{Box 5: Parameters used in complexity estimates}}
\end{center}
\vspace{0.2cm}

\noindent
A fair comparison between classical and quantum algorithms requires a set of common parameters to estimate the complexity.  
\begin{itemize}
\item {$N_g$ is the number of grid points per spatial direction in the uniform-grid examples; the total algebraic dimension is denoted by $N$ and scales as $N\sim N_g^d$ for a scalar field on a $d$-dimensional tensor-product grid}
\item $N_t$ is the total number of time steps, with final time $T=N_t\Delta t$
\DIFaddend \item $s$ is the sparsity, i.e., the maximum number of nonzero entries per row or column in a matrix $A$
\item $p_x$ is the order of spatial accuracy, so that the leading spatial discretization error is $\bigO(\Delta x^{p_x})$
\item $p_t$ is the order of temporal accuracy, so that the leading time-stepping error is $\bigO(\Delta t^{p_t})$
\item $\kappa$ is the condition number of the matrix
\item $\varepsilon_{\rm tar}$ is the target error tolerance
\end{itemize}
\end{shaded}

\subsubsection{Quantum-aware numerical reformulations}
\label{sec:quantum_aware_numerics}

The numerical methods introduced above are normally designed for classical computation. A classical CFD solver stores the field explicitly and advances the solution from one time step to the next, solve intermediate linear systems, and repeatedly access all components of the solution. A quantum algorithm has a different input--output structure. The solution is typically stored as amplitudes of a quantum state, intermediate states should remain within the quantum device: repeated measurement and re-preparation will eliminate the computational advantage. This motivates assembling numerical formulations specifically suitable for quantum computation.

The examples below illustrate this idea mathematically. In each case the starting PDE and its discretization remain classical. What changes is the form in which the discrete evolution is presented to the quantum algorithm.

\paragraph{History states and all-at-once time integration.}

Consider first a linear semi-discrete system
\begin{equation}
\frac{d\mathbf{u}}{dt}
=
\mathcal{L}_h\mathbf{u},
\label{eq:qa_semidiscrete_linear}
\end{equation}
where $\mathbf{u}(t)\in\mathbb{R}^{N}$ contains the spatially discretized field and $\mathcal{L}_h$ is the discrete spatial operator. A conventional CFD calculation advances the solution sequentially. For forward Euler,
\begin{equation}
\mathbf{u}^{n+1}
=
M_E\mathbf{u}^{n}
\quad\mbox{with}\quad
M_E=\mathbb{I}+\Delta t\,\mathcal{L}_h,
\label{eq:qa_FE_step}
\end{equation}
so that
\begin{equation}
\mathbf{u}^{N_t}
=
M_E^{N_t}\mathbf{u}^{0}.
\label{eq:qa_FE_product}
\end{equation}
Classically, this is natural because every vector $\mathbf{u}^{n}$ is explicitly available in memory. An alternative is to regard all time levels as unknowns of one enlarged problem. Define the \emph{history vector}
\begin{equation}
\mathbf{u}_{\rm hist}
=
\begin{bmatrix}
\mathbf{u}^{0}\\
\mathbf{u}^{1}\\
\vdots\\
\mathbf{u}^{N_t}
\end{bmatrix}.
\label{eq:history_vector}
\end{equation}
The complete forward-Euler trajectory is then obtained from the single block system
\begin{equation}
\underbrace{
\begin{bmatrix}
\mathbb{I} & 0 & 0 & \cdots & 0\\
-M_E & \mathbb{I} & 0 & \cdots & 0\\
0 & -M_E & \mathbb{I} & \ddots & \vdots\\
\vdots & \ddots & \ddots & \ddots & 0\\
0 & \cdots & 0 & -M_E & \mathbb{I}
\end{bmatrix}
}_{\mathcal{H}_{E}}
\begin{bmatrix}
\mathbf{u}^{0}\\
\mathbf{u}^{1}\\
\vdots\\
\mathbf{u}^{N_t}
\end{bmatrix}
=
\begin{bmatrix}
\mathbf{u}^{0}_{\rm in}\\
0\\
\vdots\\
0
\end{bmatrix}.
\label{eq:history_matrix_FE}
\end{equation}
The first block row imposes the initial condition and every subsequent block row imposes one time step. Although $\mathcal{H}_{E}$ has dimension $(N_t+1)N$, it remains sparse whenever $M_E$ is sparse. The same construction applies to an implicit method. Backward Euler gives
\begin{equation}
M_I\mathbf{u}^{n+1}
=
\mathbf{u}^{n},
\qquad
M_I=\mathbb{I}-\Delta t\,\mathcal{L}_h,
\label{eq:qa_BE_step}
\end{equation}
and therefore
\begin{equation}
\begin{bmatrix}
\mathbb{I} & 0 & 0 & \cdots & 0\\
-\mathbb{I} & M_I & 0 & \cdots & 0\\
0 & -\mathbb{I} & M_I & \ddots & \vdots\\
\vdots & \ddots & \ddots & \ddots & 0\\
0 & \cdots & 0 & -\mathbb{I} & M_I
\end{bmatrix}
\begin{bmatrix}
\mathbf{u}^{0}\\
\mathbf{u}^{1}\\
\vdots\\
\mathbf{u}^{N_t}
\end{bmatrix}
=
\begin{bmatrix}
\mathbf{u}^{0}_{\rm in}\\
0\\
\vdots\\
0
\end{bmatrix}.
\label{eq:history_matrix_BE}
\end{equation}

Such \emph{all-at-once} or space--time systems are not uniquely quantum; related formulations are also used classically, for example, to expose parallelism in the time direction \cite{McDonald2018AllAtOnce}. They are nevertheless particularly natural for quantum algorithms. Instead of preparing, evolving, measuring, and re-preparing the solution at every time level, a quantum linear-system algorithm can act on the single sparse system and prepare a state proportional to the entire trajectory,
\begin{equation}
|\mathbf{u}_{\rm hist}\rangle
=
\frac{1}{\|\mathbf{u}_{\rm hist}\|_2}
\sum_{n=0}^{N_t}
\sum_{j=0}^{N-1}
u_j^n\,|n\rangle|j\rangle .
\label{eq:quantum_history_state}
\end{equation}
The first register labels the time level and the second labels the spatial degree of freedom. The important point is not that Eq.~\eqref{eq:quantum_history_state} makes all $N(N_t+1)$ values directly readable; measuring the state still does not return the complete classical trajectory. Rather, the full evolution is retained coherently so that a final-time state or a physical observable can be extracted without classical input--output communication after every time step. Sparse history systems of this type form the basis of several quantum differential-equation algorithms \cite{Berry2017} and of the compact time-dependent constructions discussed later in this chapter.

\subsubsection{Global high-order representations in time}

The above history systems still originate from a local time-stepping rule. A different approach is to approximate the solution over an entire time interval with a high-order basis. Consider
\begin{equation}
\dot{\mathbf{u}}(t)
=
A(t)\mathbf{u}(t)+\mathbf{f}(t).
\label{eq:qa_linear_ode}
\end{equation}
After mapping the time interval to $\tau\in[-1,1]$, the solution may be represented by a truncated Chebyshev expansion
\begin{equation}
\mathbf{u}(t)
\approx
\sum_{k=0}^{m}
\mathbf{c}_k T_k(\tau(t)),
\label{eq:qa_cheb_expansion}
\end{equation}
where $T_k$ is the $k$th Chebyshev polynomial and $\mathbf{c}_k$ is a vector of unknown coefficients. Substituting Eq.~\eqref{eq:qa_cheb_expansion} into Eq.~\eqref{eq:qa_linear_ode} and enforcing collocation points $t_\ell$ gives
\begin{equation}
\sum_{k=0}^{m}
\left[
\frac{dT_k(\tau(t_\ell))}{dt}\,\mathbb{I}
-
T_k(\tau(t_\ell))A(t_\ell)
\right]
\mathbf{c}_k
=
\mathbf{f}(t_\ell).
\label{eq:qa_cheb_collocation}
\end{equation}
All coefficient vectors can therefore be collected into another linear system
\begin{equation}
\mathcal{A}_{\rm spec}\mathbf{c}
=
\mathbf{b}_{\rm spec}.
\label{eq:qa_spectral_system}
\end{equation}

The numerical idea is familiar from spectral methods: a smooth time history may be represented to high accuracy using relatively few polynomial coefficients rather than many low-order time steps. The quantum advantage of this representation is that the unknown polynomial coefficients have already been organized into one linear-algebra problem. Childs and Liu \cite{Liu2021} used this construction to obtain quantum spectral algorithms for time-dependent initial and boundary value problems with polylogarithmic dependence on the inverse target accuracy under the smoothness assumptions of their analysis.

A related construction replaces the Chebyshev representation by a high-order Taylor approximation to the propagator. For constant $A$,
\begin{equation}
e^{A\Delta t}
\approx
\sum_{r=0}^{K}
\frac{(A\Delta t)^r}{r!}.
\label{eq:qa_taylor_propagator}
\end{equation}
Berry \textit{et al.} \cite{Berry2017} introduced auxiliary variables that convert this truncated series, together with the evolution over many time intervals, into a sparse linear system suitable for a quantum linear-system solver. The resulting algorithm achieves complexity with polylogarithmic dependence on $1/\varepsilon$ under the assumptions of that work. Thus the unusual numerical organization is purposeful: high-order approximation reduces the number of degrees of freedom required for high precision, while the enlarged linear system allows the whole approximation to be processed coherently.

\subsubsection{Quantum-compatible sequential time marching}

Global space--time systems are not the only possibility. One may retain the familiar sequential structure of a classical integrator as
\begin{equation}
\mathbf{u}^{n+1}
=
V_n\mathbf{u}^{n},
\qquad
\mathbf{u}^{N_t}
=
V_{N_t-1}\cdots V_1V_0\mathbf{u}^{0}.
\label{eq:qa_sequential_product}
\end{equation}
The difficulty is that the numerical propagator $V_n$ is generally not unitary. A quantum circuit therefore represents it as part of a larger unitary operation and obtains the desired update only on a particular ancilla outcome. If one step succeeds with probability $p_n$, a naive implementation of $N_t$ sequential steps has success probability
\begin{equation}
p_{\rm tot}
=
\prod_{n=0}^{N_t-1}p_n.
\label{eq:qa_success_product}
\end{equation}
For approximately constant $p_n=p<1$, this gives
\begin{equation}
p_{\rm tot}\sim p^{N_t},
\label{eq:qa_success_exponential}
\end{equation}
which decreases exponentially with the number of time steps even though the underlying classical integrator itself may be perfectly stable.

This is therefore a specifically quantum obstruction produced by applying a conventional numerical scheme naively on quantum hardware. Fang, Lin, and Tong \cite{Fang2023} developed a time-marching construction in which singular-value amplification and a compression procedure prevent this success probability from deteriorating multiplicatively with the number of steps. The numerical method can remain sequential, while the quantum realization is reorganized so that many nonunitary updates can be composed coherently. Their framework was applied with high-order truncated-Dyson and Magnus-series integrators. This provides a useful contrast with Eqs.~\eqref{eq:history_matrix_FE}--\eqref{eq:history_matrix_BE}: one strategy replaces sequential marching by a global linear system, whereas the other retains sequential marching but changes how each step is implemented in a quantum algorithmic way.

\subsubsection{Choosing discretization accuracy together with quantum complexity}

Quantum-aware design can also affect the spatial discretization itself. Suppose a fixed $p_x$th-order method satisfies, for sufficiently smooth solutions,
\begin{equation}
\|u-u_h^{(p_x)}\|
\lesssim
C h^{p_x},
\label{eq:qa_fixed_order_error}
\end{equation}
where $h$ denotes a representative grid spacing. To achieve error $\varepsilon$, one requires approximately a grid spacing of $h=O(\varepsilon^{1/p_x})$, so the number of spatial degrees of freedom grows algebraically with $1/\varepsilon$. For sufficiently regular problems, a high-order or spectral approximation can instead exhibit convergence of the schematic form
\begin{equation}
\|u-u_m\|
\lesssim
C\rho^{-m}
\quad\mbox{with\quad}
\rho>1, \;\;\,
m
=
O\!\left(\log\frac{1}{\varepsilon}\right)\,.
\label{eq:qa_m_vs_eps}
\end{equation}
The smaller number of basis functions $m$ thus achieves the same target error.

This distinction becomes important because the quantum algorithm acts on the \emph{discretized} system rather than directly on the continuum PDE. A discretization that requires a dimension growing rapidly with $1/\varepsilon$ can therefore erase part of the favorable precision dependence of the quantum solver. Childs, Liu, and Ostrander \cite{Liu2021} explicitly optimized the discretization together with the quantum solution procedure, using adaptive-order finite differences for Poisson problems and spectral discretization for more general second-order elliptic equations. Their resulting quantum PDE algorithms have complexity polynomial in the spatial dimension and in $\log(1/\varepsilon)$ under the assumptions of their analysis. Quantum finite-element analyses make the same broader point: discretization error, matrix conditioning, state preparation, and the particular observable requested from the solution must all be included before deciding whether an end-to-end speedup survives \cite{Montanaro2016}.

The above examples illustrate what we mean by a quantum-aware numerical formulations. The underlying finite-difference, finite-element, spectral, or time-integration methods remain a classical and physically interpretable numerical approximations. The quantum-specific step is to ask how those discrete equations should be \emph{organized}: as one sparse space--time system, as a global high-order approximation, or as a sequence of non-unitary propagators whose success probability is controlled. This numerical co-design determines which specific quantum algorithm can be applied and whether its favorable complexity survives when the complete PDE solution procedure is considered.

\subsubsection{Error budgets and convergence}

A numerical solution is useful only when its error is controlled. For a classical PDE solver the total error can be decomposed schematically as
\begin{equation}
\varepsilon_{\rm total}
\lesssim
\varepsilon_{\rm model}+\varepsilon_{\rm space}+\varepsilon_{\rm time}+\varepsilon_{\rm nonlinear}+\varepsilon_{\rm linear\ solve}+\varepsilon_{\rm roundoff}.
\label{eq:error_budget_classical}
\end{equation}
The model error is the difference between the physical system and the chosen PDE.  The spatial and time errors come from their discretization.  The nonlinear error may come from linearization, fixed-point iteration, Newton tolerance, or truncation of an embedding.  The linear-solve error comes from iterative solvers or approximate inverses. Roundoff comes from finite precision arithmetic. 

For a finite-difference method with spatial and temporal orders $p_x$ and $p_t$, respectively, a smooth-solution estimate has the form $\varepsilon_{\rm space}+\varepsilon_{\rm time}\approx C_x\Delta x^{p_x}+C_t\Delta t^{p_t}$ where $C_x$ and $C_t$ depend on derivatives of the exact solution and on the final time. This expression explains how convergence studies work: one refines $\Delta x$ and $\Delta t$ and checks whether the error decreases with the expected power law.

For a quantum PDE algorithm the budget acquires additional algorithmic and hardware contributions, schematically
\begin{equation}
\begin{aligned}
\varepsilon_{\rm end-to-end}\lesssim{}&
\varepsilon_{\rm PDE\ discretization}
+\varepsilon_{\rm nonlinear\ representation}
+\varepsilon_{\rm operator\ encoding}
+\varepsilon_{\rm quantum\ solver}\\
&+\varepsilon_{\rm state\ prep}
+\varepsilon_{\rm estimation}
+\varepsilon_{\rm hardware}.
\end{aligned}
\label{eq:quantum_error_budget}
\end{equation} 
The first terms arise from numerical formulation, while the latter terms arise from representing, solving, and measuring the problem on a quantum device. These errors should not be compared in isolation. For example, reducing the quantum-solver error far below the spatial discretization error does not improve the physical solution unless the grid is also refined. This end-to-end accounting will be used when comparing the different quantum approaches later in the chapter.


\subsection{Quantum linear-system algorithms for continuum PDEs}
\label{sec:qlsa_continuum}

Subsection~5.1 showed that standard continuum discretizations repeatedly generate linear-algebraic tasks: pressure--Poisson equations, implicit diffusion and viscous steps, linearized correction equations, and global space--time systems. Quantum linear-system algorithms (QLSAs) address one precise part of this workflow (see Box 6). Given quantum access to a matrix $A\in\mathbb{C}^{N\times N}$ and a right-hand side $b\in\mathbb{C}^{N}$, they prepare a quantum state proportional to the solution of $A x=b$. They do not by themselves construct the CFD discretization, evaluate the nonlinear Navier-Stokes term, or return all $N$ components of the solution. The significance of a QLSA therefore depends on the surrounding numerical formulation and on whether the solution can remain quantum-resident or be reduced to a compact physical observable \cite{Harrow2009,Morales2026}.

\begin{shaded}
\label{Box:QLSP}
\begin{center}
{\bf Box 6: Quantum linear-system problem and output model for QLSA}
\end{center}
\vspace{0.2cm}

\noindent
In Ax = b, let $A\in\mathbb{C}^{N\times N}$ be nonsingular and let the normalized right-hand side be
\begin{equation}
|b\rangle=\frac{1}{\|b\|_2}\sum_{j=0}^{N-1}b_j|j\rangle.
\label{eq:qlsp_b}
\end{equation}
The quantum linear-system problem is to prepare $|\widetilde{x}\rangle$ such that
\begin{equation}
\bigl\||\widetilde{x}\rangle-|x\rangle\bigr\|_2\leq\epsilon,
\qquad
|x\rangle=\frac{A^{-1}|b\rangle}{\|A^{-1}|b\rangle\|_2}.
\label{eq:qlsp_state}
\end{equation}
Thus, the natural output is a normalized state rather than a solution vector. QLSA is most useful when $|x\rangle$ is passed to later quantum operations or when the desired CFD output is a compact quantity, for example a projection, overlap, norm, modal energy, pressure drop, or observable $\langle x|M|x\rangle$. Reconstructing every component generically requires at least a linear output effort and can eliminate the state-space advantage.
\end{shaded}

\subsubsection{The QLSA landscape}

The literature on QLSA can be organized by the mechanism used to prepare the solution state \cite{Morales2026}. Figure~\ref{fig:qlsa_map} separates three fault-tolerant routes. In \emph{direct inversion}, the spectrum or singular values of $A$ are transformed so that $\lambda\mapsto1/\lambda$. Harrow-Hassidim-Lloyd (HHL), Linear Combination of Unitaries (LCU)-based inverse approximations, and Quantum Singular Value Transformation (QSVT) belong to this line. See also Box 3 for an introduction of LCU. In \emph{path-following} methods, a simple initial solution is transported along a family of operators toward the target system, using adiabatic, randomized-adiabatic, or Zeno-type ideas. In \emph{trial-state/filtering} methods, a state with nonzero overlap with the desired solution is projected onto the appropriate kernel or low-energy subspace. These categories overlap in modern algorithms: a path-following stage can provide the trial state, while a QSVT polynomial can realize the final filter. In Table \ref{tab:qlsa_progress}, we provide a compact and refined overview of all these QLSA algorithms together with the key references.

\begin{figure}[htbp!]
\centering
\includegraphics[width=0.96\columnwidth]{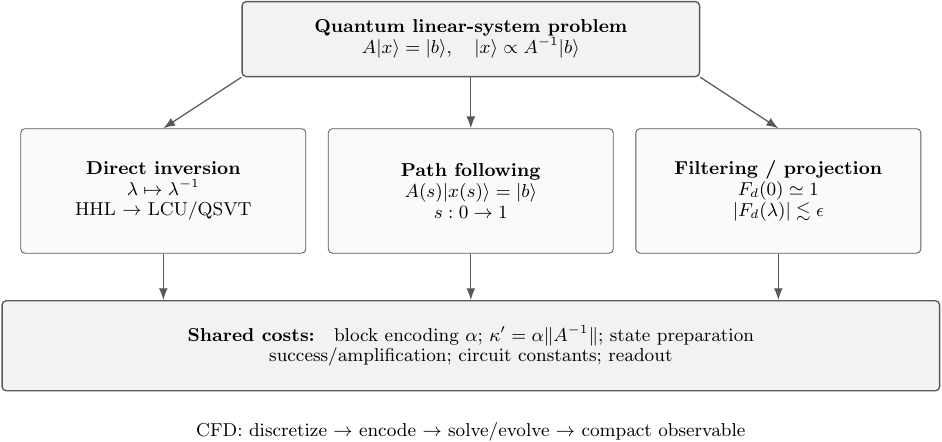}
\caption{Main solution strategies of QLSA. Direct inversion implements the spectral transform $\lambda\mapsto\lambda^{-1}$; path-following methods transport a known solution along $A(s)$; filtering methods project a trial state onto the desired solution subspace. The shared lower box collects the costs that matter when the linear solver is embedded in a CFD workflow. The organization follows the broad taxonomy reviewed in Ref.~\cite{Morales2026}; the diagram is an original synthesis.}
\label{fig:qlsa_map}
\end{figure}
\begin{table}[htbp!]
\centering
\caption{Main stages in the development of QLSA. The entries emphasize the technical advance and the limitation that remains relevant to CFD; asymptotic expressions from different oracle models are not compared as though they were directly interchangeable. These are the Harrow-Hassidim-Lloyd (HHL), Variable-time amplitude amplification (VTAA), Linear Combination of Unitaries (LCU), Quantum Singular Value Transformation (QVST), Inverse-polynomial refinements (IPR), Path-following/Filtering methods (PF), and further recent refinements. QPE stands for quantum phase estimation.}
\label{tab:qlsa_progress}
\small
\begin{tabularx}{\textwidth}{L{2.5cm}L{3.2cm}L{4.0cm}Y}
\toprule
Stage & Core mechanism & Main advance & Remaining limitation \\
\midrule
HHL \cite{Harrow2009} & QPE, controlled reciprocal rotation, uncomputation & First QLSA with logarithmic dependence on $N$ under sparse-access assumptions & Deep QPE; precision and success-probability cost; output is a state \\ \\

VTAA \cite{Ambainis2012} & Different stopping times for different spectral scales & Improves amplification/condition-number overhead & Does not remove QPE, matrix access, or input/output costs \\ \\

LCU inverse \cite{Childs2017} & Approximate $1/x$ by an efficiently implementable expansion & Exponential improvement in precision dependence; no explicit eigenvalue readout & Requires efficient LCU/block encoding and controlled normalization \\ \\

QSVT \cite{Gilyen2019} & Polynomial transformation of block-encoded singular values & Unified inversion, filtering, pseudoinversion, and non-Hermitian matrix functions & Polynomial degree and each call to the block encoding can still be costly \\ \\

IPR \cite{Gribling2024,Sunderhauf2025} & Chebyshev iteration and analytically optimized inverse polynomials & Improves finite-size constants and polynomial/phase synthesis without changing the basic inverse map & Block-encoding depth and application-level accuracy remain decisive \\ \\

PF \cite{Subasi2019,LinTong2020,AnLin2022,Costa2022} & Adiabatic/Zeno transport and eigenstate filtering & Avoids direct spectral inversion and reaches optimal/near-optimal $\kappa$ and precision scaling & Gap/schedule construction, block encoding, and constants are application dependent \\ \\

Recent refinements \cite{Jennings2025,Costa2025DiscreteAdiabatic,LowSu2026,Dalzell2024,LiResidual2026,DalzellLiSu2026} & Randomization, discrete adiabatic evolution, optimized reflections, dynamic stopping, and oracle accounting & Improves constants and separates worst-case bounds from state-preparation and instance-dependent costs & Preconditioning, repeated right-hand sides, readout, and realistic operator access become dominant \\
\bottomrule
\end{tabularx}
\end{table}

\subsubsection{Access models, block encoding, and conditioning}

The statement that QLSA scales logarithmically with $N$ is meaningful only after specifying how $A$ and $|b\rangle$ in the solution $A x=b$ are supplied. In the sparse-access model, coherent oracles return the locations and values of the at most $s$ nonzero entries in a row or column. This is a natural abstraction for finite-difference stencils and many sparse finite-volume or finite-element matrices, but the implementation cost of the oracle must still be counted.

The modern alternative is a {\em block encoding}, which we have discussed in Subsection 2.4.5. A unitary $U_A$ acting on $a$ ancillas and $n=\lceil\log_2N\rceil$ system qubits is an $(\alpha,a,\epsilon_A)$ block encoding of $A$ if
\begin{equation}
\left\|A-\alpha(\langle0^a|\otimes I)U_A(|0^a\rangle\otimes I)\right\|\leq\epsilon_A.
\label{eq:block_encoding_ch5}
\end{equation}
The normalization $\alpha\geq\|A\|$ is part of the computational cost. A useful effective condition parameter is therefore
\begin{equation}
\kappa'=\alpha\|A^{-1}\|=\kappa(A)\frac{\alpha}{\|A\|},
\label{eq:kappa_eff_ch5}
\end{equation}
so a poorly normalized block encoding can make the quantum problem substantially harder even if the classical matrix has moderate condition number $\kappa(A)$ \cite{Gilyen2019,Morales2026}.

This distinction is directly relevant to CFD. Periodic finite-difference derivatives are short sums of shift and diagonal operators and can admit compact encodings. Wide stencils, variable coefficients, nonperiodic boundaries, and unstructured meshes typically make the access problem more involved. General non-Hermitian matrices $A$ can be Hermitian-dilated as,
\begin{equation}
\widetilde A=\begin{bmatrix}0&A\\A^\dagger&0\end{bmatrix},
\label{eq:hermitian_dilation_ch5}
\end{equation}
while the Quantum Singular Value Transformation (QSVT) acts directly on the singular values of a block-encoded non-Hermitian operator.

Conditioning is equally unavoidable. Classical CFD routinely uses multigrid, incomplete factorizations, domain decomposition, and sparse approximate inverses. A quantum preconditioner must improve the spectrum without making the encoded operator more expensive. Clader \textit{et al.} \cite{Clader2013} demonstrated early quantum preconditioning for structured systems. More recently, Lapworth and S\"underhauf \cite{LapworthSunderhauf2025} studied practical CFD pressure-correction matrices and showed that the relevant objective is not merely a reduced classical condition number: the subnormalization and circuit depth of the block encoding must also improve. Their reported $1024\times1024$ test reduced the number of QSVT phase factors by about a factor of $25$ and the overall circuit depth by about a factor of $12.5$ after block-encoding-aware sparse-approximate-inverse preconditioning. This is representative of a broader shift in QLSA research from asymptotic inversion alone toward numerical co-design of the matrix representation. An end-to-end estimate should therefore keep the costs $C$ that can be separated schematically as
\begin{equation}
C_{\rm total}=C_{\rm prep}(b)+Q_A C_{U_A}+Q_b C_{U_b}+C_{\rm amp/post}+C_{\rm meas}+C_{\rm classical},
\label{eq:qlsa_total_cost_ch5}
\end{equation}
where the $Q_A$ and $Q_b$ counts address the matrix and state-preparation oracles. Low and Su \cite{LowSu2026} showed that these two query resources need not scale identically and obtained optimal input-state query complexity while retaining near-optimal matrix-query complexity. In a CFD loop this separation is important because $A$ may remain fixed over many steps while the right-hand side changes repeatedly.

\subsection{Variational quantum algorithms}
\subsubsection{Basic idea}
\label{subsec:vqa}
Variational quantum algorithms (VQA) are hybrid quantum-classical algorithm where a parameterized cost function $C$ is minimized by an optimizer \cite{Cerezo2021}. While the cost function is evaluated by a quantum circuit composed of single- and two-qubit gates, the optimization is performed classically as shown in Fig.~\ref{fig:Fig_VQA}. The initial parameter set $(\lambda_0, {\bm \lambda})_{\text{init}}$, which consists of the normalization factor $\lambda_0$ and the individual angles of the single-qubit unitary rotation gates ${\bm \lambda} = (\lambda_1, \lambda_2, \dots )$, is the input to the algorithm. Then, a cost function $C(\lambda_0, {\bm \lambda})$ is evaluated on a quantum device. The minimum of the cost function corresponds to the solution of the problem considered. This solution is modeled by a quantum ansatz function, i.e., a unitary $U({\bm \lambda})$ that is initialized with the parameter set ${\bm \lambda}$. Measurements of the quantum circuit evaluate the costs. These costs are minimized with a classical optimizer. The optimal parameter set $(\lambda_0^*,{\bm \lambda}^*)$ initializes the ansatz function such that the solution of the given problem can be observed \cite{Cerezo2021}. It can be considered a ``ground state`` of the many-qubit system, similar to the lowest energy state of molecules in quantum chemistry, which is found by variational quantum eigensolver methods. Note that VQA can also be applied straightforwardly to the solution of nonlinear equations. Examples are the Burgers equation \cite{Lubasch2020,Pool2022} or the nonlinear Schrödinger equation \cite{Koecher2025}.

\begin{figure}
    \centering 
    \includegraphics[width=0.85\textwidth]{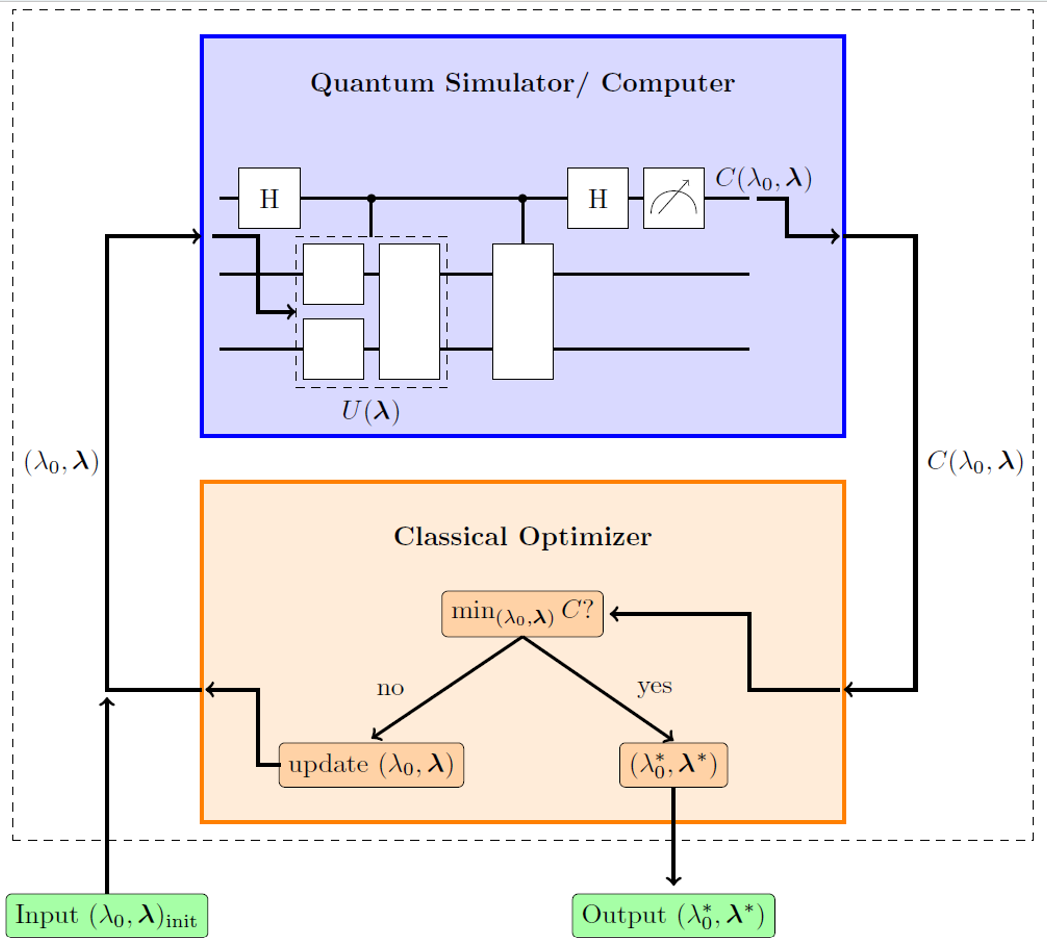}
        \caption{Workflow in a Variational Quantum Algorithm (VQA), which combines a quantum computational cost evaluation and a classical supervised parameter update. Here, $(\lambda_0,{\bm \lambda})$ is the parameter vector which is optimized, $C(\lambda_0,{\bm \lambda})$ is the cost function, $U({\bm \lambda})$ is the parametric quantum circuit and $(\lambda_0^*, {\bm \lambda}^*)$ is the optimal parameter vector, which corresponds to the minimum of the cost function, hence to the solution of the considered problem. The output of the quantum simulator results from measurements of the quantum Hadamard test circuit, which is indicated in the quantum simulator block. The figure is taken from ref. \cite{Ingelmann2024}.}
        \label{fig:Fig_VQA}
\end{figure}

We explain the basic idea in the following and apply the notation of Subsection 5.1. The VQA is discussed for a linear advection-diffusion problem as in ref. \cite{Ingelmann2024}. A forward Euler time stepping leads to the following iteration 
\begin{align}
    \label{eq:Euler-method}
    \vert {\bf c}(t+\Delta t) \rangle = (\mathbb{I}+\Delta t {\cal L}_h ) \vert {\bf c}(t) \rangle,
\end{align}
with the vector ${\bf c}(t)$ that contains the concentration profile at time $t$. Then, the corresponding cost function $C$ can be found as 
\begin{equation}
    \label{eq:Cost function}
    C(\vert {\bf c}(t+\Delta t) \rangle) = \| \vert {\bf c}(t+\Delta t) \rangle - (\mathbb{I}+\Delta t {\cal L}_h) \vert {\bf c}(t) \rangle \|_2 ^2,   
\end{equation}
where the minimum of the cost function $C$ corresponds to the solution $\vert {\bf c}(t+\Delta t) \rangle$. Following Lubasch et al.~\cite{Lubasch2020}, we define 
\begin{equation}
    \label{eq:Definition-Quantum-Ansatz1}
    \vert {\bf c}(t+\tau) \rangle = \lambda_0 \vert \psi({\bm \lambda})\rangle = \lambda_0 U({\bm \lambda}) \vert 0 \rangle \quad\mbox{and}\quad
    \vert {\bf c}(t) \rangle = \Tilde{\lambda}_0 \vert\Tilde{\psi} \rangle = \Tilde{\lambda}_0 \Tilde{U}\vert 0 \rangle,
\end{equation}
where ${\bm \lambda}$ is the parameter vector which initializes the quantum ansatz for the solution $\vert {\bf c}(t+\tau) \rangle$. The quantum states $\vert \psi \rangle$ are normalized, such that $\| \psi \|_2^2=1$, while for the concentration profile in a pure advection-diffusion problem holds: 
\begin{equation}
\int_{-L}^L c(x,t) dx = \mbox{const} \quad \Rightarrow \sum_{k=1}^{2^n} c_k =1\,.
\end{equation}
In order to fulfill both constraints, normalization parameters, $\lambda_0$ and $\tilde{\lambda}_0$ are introduced. Thus Eq.~\eqref{eq:Cost function} results in
\begin{equation}
    \label{eq:Cost function(lambda)}
    C(\lambda_0, {\bm \lambda} ) = \| \lambda_0 \vert \psi ({\bm \lambda}) \rangle - \Tilde{\lambda}_0 (\mathbb{I}+\Delta t {\cal L}_h) \vert \Tilde{\psi} \rangle \|_2^2.
\end{equation}
The norm evaluated by the scalar product is
\begin{equation}
    \label{eq:Cost function- scalar product}
    C( \lambda_0,{\bm \lambda} ) = \lambda_0^2 \underbrace{\langle \psi ({\bm \lambda}) \vert \psi ({\bm \lambda}) \rangle }_{=1}- 2 \lambda_0 \Tilde{\lambda}_0 \langle \psi ({\bm \lambda}) \vert ( \mathbb{I} + \Delta t {\cal L}_h) \Tilde{\psi} \rangle 
    + \underbrace{\Tilde{\lambda}_0^2 \langle \Tilde{\psi}| ( \mathbb{I} + \Delta t {\cal L}_h)^{\dagger} ( \mathbb{I} + \Delta t {\cal L}_h)  
    |\Tilde{\psi} \rangle}_{=\text{const.}}\,.
\end{equation}

\begin{shaded}
\label{Box:Hadamard}
\begin{center}
{\bf Box 7: Hadamard test}
\end{center}
\vspace{0.2cm}

\noindent
In the following, we have one ancilla qubit $q_0$ and one data qubit $q_1$ for simplicity only. The Hadamard test is a basic method to find the expectation value $\Re \langle \varphi \vert U \vert \varphi \rangle$. For this, a unitary gate $U$ acts on the qubit $q_1$ which is in the state $\vert \varphi \rangle$. The corresponding quantum circuit is shown in the figure. 

\vspace{0.1cm}
\begin{center}
\includegraphics[scale=0.3]{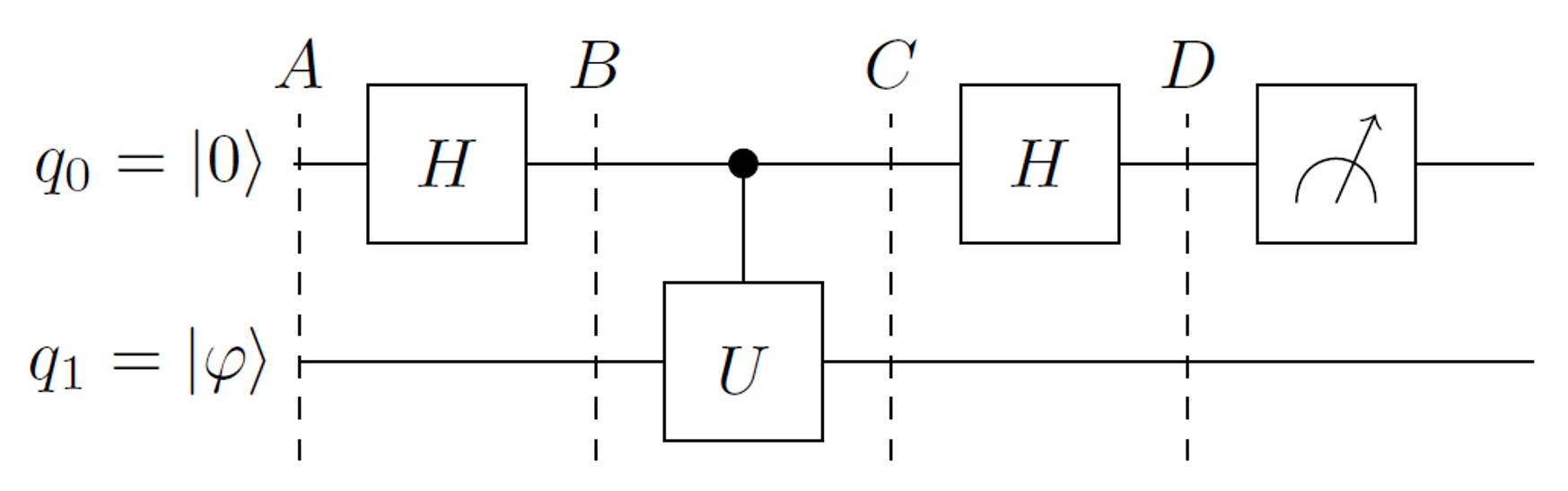}
\end{center}
First, the quantum circuit is in the state
\begin{align*}
    \vert q_1 q_0 \rangle_A = \vert \varphi \rangle \otimes \vert 0 \rangle.
\end{align*}
The first Hadamard gate acts on the zeroth qubit such that
\begin{align*}
    \vert q_1 q_0 \rangle_B &= \vert \varphi \rangle \otimes \frac{1}{\sqrt{2}} \left( \vert 0 \rangle + \vert1 \rangle\right)
    = \frac{1}{\sqrt{2}} \left( \vert \varphi \rangle \otimes\vert 0 \rangle + \vert \varphi \rangle \otimes\vert1 \rangle\right).
\end{align*}
The unitary gate is implemented on the qubit $q_1$ and is controlled to the ancilla qubit $q_0$ such that one obtains:
\begin{align*}
    \vert q_1 q_0 \rangle_C &= \frac{1}{\sqrt{2}} \left( \vert \varphi \rangle \otimes\vert 0 \rangle + U\vert \varphi \rangle \otimes\vert1 \rangle\right).
\end{align*}
From the second Hadamard gate, the state of the quantum circuit changes to the following: 
\begin{align*}
    \vert q_1 q_0 \rangle_D = \frac{1}{2} \left( \vert \varphi \rangle \otimes (\vert 0 \rangle +\vert 1 \rangle)  + U\vert \varphi \rangle \otimes (\vert 0 \rangle -\vert1 \rangle\right) 
    = \frac{1}{2} \left( (\mathbb{I} +  U) \vert \varphi \rangle \otimes\vert 0 \rangle + (\mathbb{I} - U)\vert \varphi \rangle \otimes\vert1 \rangle\right) \,.
\end{align*}
The measurement is performed in the standard $Z$ basis such that 
\begin{align*}
    p_0-p_1 &= \frac{1}{4} \langle \varphi \vert  (\mathbb{I} + U)^\dagger (\mathbb{I} + U) \vert 
    \varphi\rangle- \frac{1}{4} \langle \varphi \vert  (\mathbb{I} - U)^\dagger (\mathbb{I} - U) \vert \varphi\rangle \\ \notag
    &= \frac{1}{2} \langle \varphi \vert  U^\dagger + U \vert \varphi\rangle 
    = \Re \langle \varphi \vert  U \vert \varphi\rangle \,.
\end{align*}
This completes the Hadamard test.
\end{shaded}

The last term is constant for each time step because it depends only on $\vert \Tilde{\psi} \rangle$ and $\tilde{\lambda}_0^2$, which are fixed from the previous time step. A further decomposition of the scalar product leads to  
\begin{equation}
    \label{eq:Cost function- scalar product2}
    C(\lambda_0, {\bm \lambda}) = \lambda_0^2 - 2 \lambda_0 \Tilde{\lambda}_0 \left[ \langle \psi ({\bm \lambda}) \vert \Tilde{\psi} \rangle  +  \Delta t  \langle \psi ({\bm \lambda}) \vert {\cal L}_h \Tilde{\psi} \rangle\right] 
    + \Tilde{\lambda}_0^2 \left[ 1 + 2 \Delta t \langle \Tilde{\psi} \vert {\cal L}_h \Tilde{\psi} \rangle + \Delta t^2 \langle \Tilde{\psi} \vert {\cal L}_h^{\dagger}{\cal L}_h \Tilde{\psi} \rangle \right]\,. 
\end{equation}
The cost function is evaluated by an adaption of a fundamental quantum circuit, the so-called Hadamard test. In general, the Hadamard test provides an expectation value $\Re \langle \psi \vert U\vert \psi \rangle$ for any variable $U\vert \psi \rangle$. The test is described in Box 7. The measurement on the ancilla qubit $q_0$ delivers a measure for the manipulation on the lower qubits $q_1$ to $q_{n-1}$. This measurement is performed such that $p_0-p_1$ is evaluated, where $p_0$ and $p_1$  is the probability to measure the standard basis eigenstates $\vert 0 \rangle$ and $\vert 1 \rangle$ at the ancilla qubit $q_0$, respectively.  

\subsubsection{Variational quantum algorithm applications for fluid flows}
VQA were and are applied to several linear and nonlinear fluid flow problems. As stated in the last subsection, the basic algorithm remains the same for the linear and nonlinear cases. The nonlinearity of the equation is processed in the unitary $U$ by Quantum Nonlinear Processing Unit (QNPU) \cite{Lubasch2020}, which will be detailed in Subsection 6.4. The solution algorithms can be classified as follows:
\begin{itemize}
\item {\em Direct variational PDE solver} encode quantum-state amplitudes and perform a time stepping. Nonlinear contributions can be evaluated through quantum circuits that act on multiple copies of the amplitude-encoded state, as done in the QNPU. The specifics of this algorithm have been discussed in detail in the previous subsection and Box 6. The approach has been developed in \cite{Lubasch2020} and subsequently applied to linear and nonlinear flow problems in refs. \cite{Jaksch2023,Ingelmann2024,Sarma2024}. Over et al. \cite{Over2025} and Bengochea et al. \cite{Bengoechea2026,Bengoechea2026a} extended this class of VQA methods to problems with more complex boundary conditions and material parameter properties, which has been applied for charge transport in multilayered membranes in electrolyzers \cite{Gubaev2026,Gubaev2026a}.

\item {\em Variational quantum linear solver} (VQLS) also encodes quantum-state amplitudes and solves either a stationary problem or performs an implicit time stepping for a linear systems solve. To this end, a classical discretization or linear embedding (or linearization) produces a system of equations of the form
\[
A\mathbf u=\mathbf b.
\]
The VQLS searches for a quantum state satisfying this equation by minimizing, for example,
\[
C(\boldsymbol{\theta},\alpha)
=
\left\|
\alpha A|u(\boldsymbol{\theta})\rangle
-\mathbf b
\right\|_2^2.
\]
Applications of this class of variational algorithms include pressure Poisson equations \cite{Sato2021}, diffusion problems and two-dimensional Navier-Stokes flow dynamics \cite{Leong2022,Song2025}, colloidal transport \cite{Leong2023}, heat equation \cite{Liu2022,Guseynov2023}, and Stokes flows \cite{Liu2024}. Not specifically a publication related to fluid flows, but an original reference for the standard VQLS algorithm, is ref.~\cite{BravoPrieto2023}. Also, a recent implementation of three variational quantum Poisson solvers based on permutation operators, sparse decomposition and Fourier diagonalization is reported in ref.~\cite{Chung2026}. This publication is particularly relevant to the pressure correction step in incompressible fluid flow simulations. The VLQS can be combined with Carleman embedding of nonlinear equations, which will be discussed more detail in Section 6 \cite{Gnanasekaran2025}.  

\item {\em Feynman–Kitaev formulation} encodes space-time quantum-state amplitudes and thus has to perform a single global optimization step for the whole evolution only. Pool et al. \cite{Pool2022} investigated diffusion problems first. The most relevant publication on the Feynman–Kitaev formulation for the nonlinear one-dimensional Burgers equation, which includes a multigrid optimization strategy to mitigate barren plateaus and demonstrations of classically optimized circuits on IBMQ and Quantinuum hardware, is published in~\cite{Pool2024}. Figure \ref{fig:Fig_FeynmanK} shows corresponding simulations of the Burgers equation.

\begin{figure}
    \centering 
    \includegraphics[width=0.85\textwidth]{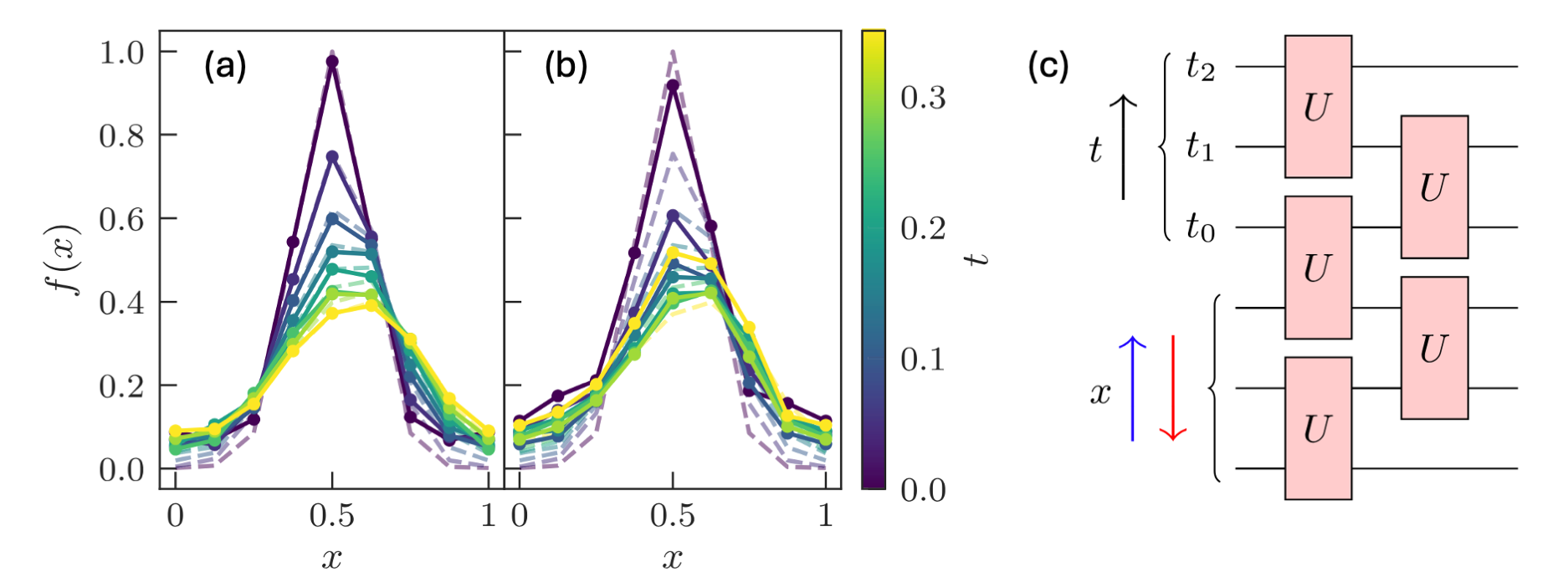}
        \caption{One-dimensional Burgers equation simulated on quantum hardware by a Feynman-Kitaev variational quantum algorithm (VQA). Periodic boundary conditions for the velocity field $f(x,t)$ are applied at the sides of the unit interval. The kinematic viscosity is $\nu=0.05$ in dimensionless units. The space-time evolution is resolved by 3+3 qubits. (a) Ion-trap quantum computer Quantinuum H1-1 with $2.5\times 10^{-4}$ shots. (b) IBMQ Ehningen with 27  superconducting qubits with a total of $2\times 10^6$ shots. (c) Sequential and reversed space ordering of parametric quantum circuits for the VQA indicated by the  blue and red arrow, respectively, in a brick wall ansatz. The figure is composed from two figures in \cite{Pool2024}.}
        \label{fig:Fig_FeynmanK}
\end{figure}

\item {\em Differentiable quantum circuits} and {\em quantum physics-informed neural networks (PINN)} encode quantum states via quantum feature maps and expectation values of an observable $O$. Time stepping is realized as a continuous space-time representation, i.e., coordinates $x$ and time $t$ are inputs. In detail, we have
\[
u_{\boldsymbol{\theta}}(x,t) = \langle 0|U^\dagger(x,t,\boldsymbol{\theta}) O U(x,t)\boldsymbol{\theta}) |0\rangle.
\]
The spatial and temporal coordinates enter through quantum feature maps with a parameter vector $\boldsymbol \theta$. For example, in case of the one-dimensional Burgers equation, the residual ${\cal R}_{\boldsymbol \theta}$ becomes
\[
\mathcal R_{\boldsymbol{\theta}}(x,t) = \partial_tu_{\boldsymbol{\theta}} +
u_{\boldsymbol{\theta}}\partial_xu_{\boldsymbol{\theta}} -
\nu\partial_x^2u_{\boldsymbol{\theta}}.
\]
The cost function is evaluated at collocation points
\[
C(\boldsymbol{\theta}) =
\frac{1}{N_c}
\sum_{i=1}^{N_c}
|\mathcal R_{\boldsymbol{\theta}}(x_i,t_i)|^2
+
C_{\mathrm{IC}}+C_{\mathrm{BC}}\,,
\]
containing additional problem-specific terms for the boundary (BC) and initial conditions (IC). Derivatives can be evaluated using analytical quantum-circuit differentiation or automatic differentiation, depending on the architecture; the method is very closely related to classical PINNs. This route was followed to solve nonlinear differential equations and quasi-one-dimensional compressible Navier–Stokes flow through a convergent–divergent nozzle in \cite{Kyriienko2021}, where velocity, density and temperature profiles were computed. A critical assessment of quantum physics-informed circuits for transport problems is found in \cite{Siegl2025}, where the authors compare quantum and classical function representations and discuss the limitations of their approach for one-dimensional linear and nonlinear fluid flow problems. Quantum feature maps will be discussed in Section 7.

\item {\em Variational quantum time evolution} encodes again quantum-state amplitudes but evolves the parameters of the variational quantum circuit $U$. The main difference from the direct variational PDE solver is that one integrates an ODE system for the variational parameter vector ${\bm \lambda}$ rather than minimizing a new discrete PDE residual at every time step. This method has been applied for the solution of one-dimensional advection-diffusion equations in \cite{Alipanah2025,Ozguler2026}. 

\item {\em Hybrid spectral–variational methods} encode the quantum state amplitude in physical- or Fourier-space. The time stepping can be done by	operator splitting methods as differential operators in physical become multiplication operators in Fourier space. The switching between physical and Fourier space is then done done by Quantum Fourier Transformations. This approach has been applied in ref. \cite{Koecher2025} to solve the nonlinear time-dependent Schrödinger equation to obtain soliton solutions. It might be particularly interesting for extensions to periodic fluid flows and pseudospectral turbulence simulations which we presented in the introduction.
\end{itemize}

 We showed that VQAs appear in a variety of specifications and are capable to solve linear and nonlinear problems of fluid dynamics. However, rigorous estimates on the query complexity are typically not possible. They are mostly prevented by the classical optimization scheme that is a major part of these hybrid algorithms. The interplay between noise and barren-plateaus, i.e., vanishing gradients in high-dimensional parameter spaces of the cost function, is endemic to VQA methods and determines the overall performance \cite{Wang2021}. Complexity estimates for the quantum part of VQA have been discussed, for example, in refs. \cite{Lubasch2020,Koecher2025}.  

\subsection{Quantum lattice Boltzmann methods}

The lattice Boltzmann (LB) method provides a particularly appealing starting point for quantum simulation of classical fluids because it replaces the nonlinear macroscopic equations by a kinetic description in which transport is linear and local interactions account for the nonlinearity \cite{Chen1998,Succi2001}. Instead of advancing the density and velocity fields directly, one evolves a set of populations $f_i(x,t)$ associated with discrete velocities $c_i$, where $i=0,\ldots,q-1$ and $q$ is the number of velocities, see again Fig. \ref{fig:Fig3} in Section 1. The D2Q9 model (for which $q=9$), for instance, consists of a rest population, four axial and four diagonal populations at each lattice site. The hydrodynamic fields are recovered from the moments $\rho=\sum_i f_i$ and $\rho {\bm u}=\sum_i {\bm c}_i f_i$. In lattice units ($\Delta x=\Delta t=1$), the single-relaxation-time LB update can be written as
\begin{equation}
\label{eq:qlbm_intro_bgk}
 f_i({\bm x}+{\bm c}_i,t+1)=f_i({\bm x},t)-\omega\left[f_i({\bm x},t)-f_i^{\rm eq}({\bm x},t)\right],
\end{equation}
where $\omega$ is the relaxation frequency and the local equilibrium is, to second order in the fluid velocity,
\begin{equation}
 f_i^{\rm eq}=w_i\rho\left[1+\frac{{\bm c}_i\cdot {\bm u}}{c_s^2}
 +\frac{({\bm c}_i\cdot {\bm u})^2}{2c_s^4}-\frac{{\bm u}\cdot {\bm u}}{2c_s^2}\right].
\end{equation}
Here $w_i$ are the lattice weights and $c_s$ is the lattice sound speed. The resulting collision step redistributes the populations locally while conserving mass and momentum; streaming then transports each population by its corresponding discrete velocity (Fig.~\ref{fig:qlbm_intro}). Todorova and Steijl \cite{Todorova2020} showed that this streaming step can be formulated as a reversible quantum walk in connection with an implementation of wall boundary conditions. Schalkers and Möller extended this work by more efficient streaming circuits and an improved velocity encoding \cite{Schalkers2024}. In the hydrodynamic, low-Mach-number limit the LB scheme \eqref{eq:qlbm_intro_bgk} recovers the Navier--Stokes (N--S) equations with kinematic viscosity $\nu=c_s^2(1/\omega-1/2)$.

\begin{figure}[!htbp]
\centering
\includegraphics[width=0.96\textwidth]{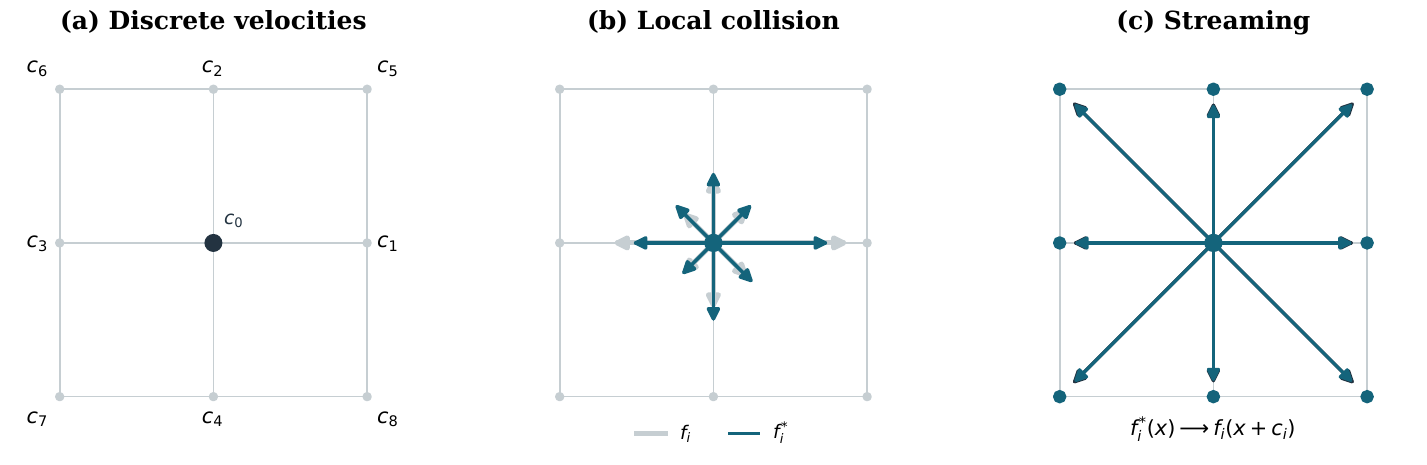}
\caption{The D2Q9 lattice Boltzmann update. (a) Nine discrete velocity
populations at each site. (b) Collision changes the populations at fixed
position; line lengths illustrate population magnitudes, not velocities.
(c) Streaming moves the post-collision populations to neighbouring sites along
their discrete velocities, with the rest population unchanged. In a quantum
amplitude representation, streaming corresponds to a velocity-controlled
spatial shift, while collision generally requires an extended quantum
representation.}
\label{fig:qlbm_intro}
\end{figure}

The antecedents of this approach include quantum lattice-gas automata \cite{Meyer1997,Boghosian1998,Yepez2001}, which use local quantum operations and transport to construct lattice dynamics. These should be distinguished from modern quantum LB algorithms, which seek to reproduce the dissipative update of a classical kinetic equation. In a common amplitude-encoding formulation, $N$ spatial sites and $q$ velocity populations can be represented as
\begin{equation}
 |f(t)\rangle=\frac{1}{\|f(t)\|_2}\sum_{{\bm x},i} f_i({\bm x},t)|{\bm x}\rangle|i\rangle,
 \qquad \hat S=\sum_i \hat S_i\otimes |i\rangle\langle i|,
\end{equation}
where $\hat S_i|{\bm x}\rangle=|{\bm x}+{\bm c}_i\rangle$ on a periodic lattice. Thus the population vector occupies $\lceil\log_2N\rceil+\lceil\log_2q\rceil$ data qubits, and streaming is a unitary permutation. The collision step, on the other hand, is generally neither unitary nor linear in the populations, owing to the relaxation and the dependence of $f_i^{\rm eq}$ on the fluid velocity. Even when collision is linear, its implementation may require a unitary dilation and postselection (e.g. via a linear combination of unitaries). This route has been recently implemented by Wang et al. \cite{Wang2025QLBM} on the node level. The latter includes a linear collision step in combination with a so-called H-step (related to Boltzmann's H-theorem), a correction step that restores statistical independence between particle occupations. At the node level, probabilities $p_n({\bm x},t)$ rather than $f_i$ are taken as variables. They quantify the probability of finding microscopic configuration $n$ out of the possible $2^q$ ones at $({\bm x},t)$, see also Table \ref{tab:qlbm_intro}. 

For nonlinear collision, additional techniques are necessary; a fixed unitary cannot in general realize the nonlinear population map on arbitrary amplitude states. Moreover, the logarithmic size of the data register alone does not imply a logarithmic overall computational cost.

The separation of collision and streaming makes linear transport a natural starting point for quantum LB: for a prescribed advecting velocity, the advection--diffusion update is linear in the transported populations. Progress has focused on reducing the circuit cost, advancing multiple time steps and accommodating nonperiodic boundaries and complex geometries (Table~\ref{tab:qlbm_intro}). These developments provide building blocks for more general fluid simulations, but do not resolve nonlinear collision.

For nonlinear flows, the objective is to retain the interactions between populations without classical reconstruction after every time step. Alongside Hamiltonian formulations and ensemble representations, one can exploit linearization in an enlarged space \cite{Itani2022,Sanavio2024c}. The resulting representations can be assessed for their ability to reproduce nonlinear flow physics by classical emulation, but establishing their computational feasibility on a quantum device is a separate matter.
\begin{table}[!htbp]
\centering
\caption{Representative quantum lattice Boltzmann (LB) and related lattice-gas formulations. ADE denotes advection--diffusion equation; N--S stands for Navier--Stokes equation, and QLG for quantum lattice gas. Numerical and hardware demonstrations are distinguished from end-to-end complexity analyses.}
\label{tab:qlbm_intro}
\footnotesize
\setlength{\tabcolsep}{3pt}
\renewcommand{\arraystretch}{1.5}
\begin{tabular}{@{}p{0.23\linewidth}p{0.15\linewidth}p{0.29\linewidth}p{0.26\linewidth}@{}}
\hline
Reference & Model & Approach & Evidence / limitation \\
\hline
Todorova and Steijl \cite{Todorova2020}; Schalkers and M{\"o}ller \cite{Schalkers2024a} & Collisionless $\quad$ Boltzmann & Quantum transport and specular reflection & Circuit simulations; no collisional relaxation \\
Budinski \cite{Budinski2021} & ADE & Quantum collision and streaming & Linear transport \\
Wawrzyniak et al. \cite{Wawrzyniak2025}; $\;\;\;$ Xu et al. \cite{Xu2025QLBM} & ADE & Modular / ancilla-free linear collision & Numerical tests; linear model \\
Wawrzyniak et al. \cite{Wawrzyniak2025a} & ADE & Dynamic circuits for multiple time steps & Mid-circuit measurements \\
Tiwari et al. \cite{Tiwari2025QLBM} & ADE & Circuit and state-preparation optimization & 2D quantum-hardware test \\
Kumar and Frankel \cite{Kumar2025QLBM}; $\;\;\;$ Liu et al. \cite{Liu2026QLBM}; $\qquad\qquad$ Xiao et al. \cite{Xiao2026QLBM} & Flow models & Linearized equilibria; unitary decomposition; mesh / boundary interpolation & Numerical benchmarks; general nonlinear cost \\
\hline
Schalkers and M{\"o}ller \cite{Schalkers2024}; Georgescu et al. \cite{Georgescu2026} & LB / QLG & Encoding-dependent unitarity; basis-state lattice-gas primitives & Encoding and observable-extraction costs \\
Budinski \cite{Budinski2022}; $\qquad\qquad$ Steijl \cite{Steijl2023} & N--S / Burgers & Streamfunction--vorticity formulation; nonlinear equilibrium circuits & Cavity-flow simulation; width--depth trade-offs \\
Itani et al. \cite{Itani2024,Itani2025} & N--S & Extended nonlinear collision formulation & Nonlinear implementation cost \\
Fonio et al. \cite{Fonio2025,Fonio2026} & QLG / Burgers-like & Collision invariants, phase estimation and nonlinear lattice-gas dynamics & Model-specific hydrodynamics; not general N--S \\
Succi et al.~\cite{Succi2024}; $\qquad\qquad$ Wang et al. \cite{Wang2025QLBM} & N--S & Ensemble formulation; node-level ensemble encoding & Vortex merging and decaying turbulence; \cite{Wang2025QLBM} is classical emulation on $4096^2$ grid \\
L{\u{a}}c{\u{a}}tu{\c s} and M{\"o}ller \cite{Lacatus2026} & LB & Learned shallow surrogate for nonlinear BGK collision in D2Q9 & Approximate relaxation; training and measurement costs \\
Zamora et al. \cite{BastidaZamora2026Hardware} & Acoustics / N--S & Simplified LB update; hybrid nonlinear feedback & $8\times8$ nonlinear flow on IBM QPU; classical feedback \\
\hline
Sanavio et al. \cite{Sanavio2025}; $\qquad\qquad$ Zamora et al. \cite{BastidaZamora2026} & N--S & Carleman lifting / local linearization & Truncation and multistep costs \\
Jennings et al. \cite{Jennings2026} & N--S & End-to-end complexity analysis & Bounded advantage under assumptions \\
\hline
\end{tabular}
\end{table}

The prospects for quantum LB depend on the costs of state preparation, successive collisions (including postselection where required), error control and observable extraction. For nonlinear flows, these costs must also be assessed as functions of Reynolds number and integration time. A compact population register and efficient streaming alone do not establish a quantum advantage.

The Carleman lattice Boltzmann method exploits the fact that, in the nearly incompressible approximation, the collision involves linear and quadratic couplings between populations. Promoting population products to independent variables yields an extended linear hierarchy, with exact unitary streaming but a generally nonunitary collision matrix. The central questions are then the cost of implementing this matrix and the accuracy of truncating the hierarchy, particularly at increasing Reynolds number. We examine these issues in the following subsection in detail.

\subsubsection{Carleman lattice Boltzmann methods}
To discuss the Carleman lattice Boltzmann (CLB) procedure, we write the continuum-time LB in mode-coupling form:
\begin{equation}
\label{LBE}
f_i({\bm x}+{\bm c}_i,t+1) =  f_i({\bm x},t) -\omega [L_{ij}f_j({\bm x},t)-\frac{1}{2} Q_{ijk} f_j({\bm x},t) f_k({\bm x},t)]\,.
\end{equation}
In the above $L_{ij}$ and $Q_{ijk}$ are constant matrices which are readily derived in terms of the discrete velocities from the expression of the local equilibrium, while $\omega$ is the relaxation frequency (time step made unity for simplicity) \cite{Sanavio2024}. By introducing the spatial shift operator 
$\hat S_i f({\bm x},t) = f({\bm x}-{\bm c}_i,t)$, the above can be rewritten in compact form as 
\begin{equation}
\label{LBC}
f_i({\bm x},t+1) =  \hat S_i (A_{ij}f_j+ B_{ijk} f_j f_k)({\bm x},t)\,,
\end{equation}
where
\begin{equation*}
A_{ij} = \delta_{ij} - \omega L_{ij}
\quad \mbox{and} \quad
B_{ijk} =  \omega Q_{ijk}.
\end{equation*}
In symbolic form, simply:
\begin{equation}
\label{LBS}
f^+  = \hat S (A f + B f^2)
\end{equation}
where superscript plus indicates $t+1$ and we use the shorter notation $f^2 := f_jf_k$ and similarly for higher orders. Note that in the limit $\omega \to 0$, $A \to I$ and $B \to 0$, the update reduces to an exact {unitary shift from ${\bm x}-{\bm c}_i$ to ${\bm x}$}, a property that plays a crucial role in lattice Boltzmann applications for classical physics.

{\em Climbing up the CLB truncation ladder.} The first-order Carleman truncation ($K=1$) posits $f^2=0$, which leads to the linear equation $f^+ = \hat{S}Af$, basically the linearized Navier-Stokes equation. To form the second-order Carleman truncation ($K=2$), we multiply Eq. \eqref{LBS} by itself, to obtain
\begin{equation}
(f^+)^2  = (\hat{S}A)^2 f^2 + (\hat{S}A\hat{S}B +\hat{S}B\hat{S}A) f^3 + (\hat{S}B)^2 f^4
\end{equation}
The truncation for $K=2$ leaves us with
\begin{equation}
(f^+)^2  = (\hat{S}A)^2 f^2 
\end{equation}
Restoring indices for the sake of clarity, the full Carleman system at $K=2$ reads as follows:
\begin{align}
f_i^+    &= \hat S_i (A_{ij} f_j + B_{ijk} f_{jk})\\
f_{ij}^+ &= \hat S_i (A_{ik} f_k \hat S_j A_{jm}f_m = \hat S_i \hat S_j A_{ik} A_{jm} f_{km} 
\end{align}
where $f_{jk} \equiv f_j f_k$ and same for $f_{km}$. Note the group property of the streaming operator, $\hat S_i \hat S_j = \hat S_{i+j} = \hat S_{j+i}$, so that the {\it bi}-streaming, and mult-streaming in general,  is also exact and unitary. {The structure of this numerical formulation is shown in Figure \ref{fig:CLBM1}.} Note that the multi-streaming operator generates non-local correlations, in the
form of Carleman pairs, triplets, and so on. The matrix structure of the CLB hierarchy is now pretty clear. At first order the CLB matrix is given by
\[
\mathrm C_1 = \hat{S}A\,,
\]
at second order it is given by
\[
\mathrm C_2=\begin{bmatrix}
    \hat{S}A & \hat{S}B\\
    0 & (\hat{S}A)^2
\end{bmatrix}\,,
\]
and at third order it follows to 
\[
\mathrm C_3=\begin{bmatrix}
    \hat{S}A & \hat{S}B & 0\\
    0 & (\hat{S}A)^2 & \hat{S}A\hat{S}B+\hat{S}B\hat{S}A\\
     0 & 0 & (\hat{S}A)^3
\end{bmatrix}
\]
and so on, corresponding Carleman arrays $f^{(1)}=f$, $f^{(2)}=[f,f^2]$, $f^{(3)}=[f,f^2,f^3]$. See Fig. \ref{fig:CLBM1}(a) for illustration. 
\begin{figure}
\centering 
\includegraphics[width=0.85\textwidth]{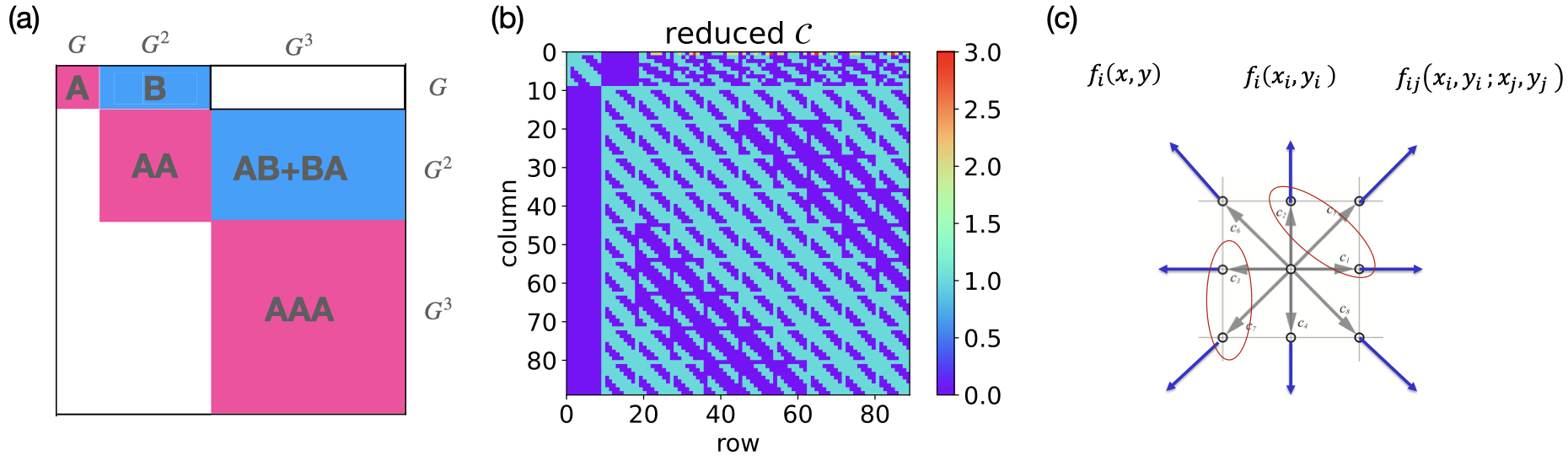}
\caption{(a) The block structure of the Carleman matrix at truncation level $K=3$. The grid size is $G$, e.g. $G=N_x N_y$ for a 2D case. Note that off-diagonal blocks vanish in the linear limit $B \to 0$. Panel (b) shows the single-site D2Q9 collision matrix for the case $K=2$. (c) The Carleman pairs described by the two-body distribution $f_{ij}(x_1,x_2)$. For instance, the slanted oval top-right in the figure describes the Carleman pair $f_{12}(x+1,y;x,y+1)$, where we have set $x \equiv x_1$ and $y \equiv x_2$. The bottom left one describes instead $f_{37}(x-1,y-1;x-1,y)$. }
\label{fig:CLBM1}
\end{figure}
By truncating the hierarchy to a given finite order $K$ (i.e., setting the $(K+1)$-th order distribution to zero), one obtains a first order linear equation of the form \cite{Itani2025,Liu2021}:
\begin{equation}
\dot f^{(k)} = \mathrm C_k f^{(k)}
\end{equation}
In the above, $f^{(k)}$ denotes the full set of $k$-body ($k=1,...,K$) Carleman distributions: 
$$
f^{(k)} = \lbrace f_{i_1} (x_1) f_{i_1,i_2} (x_1,x_2) \dots 
f_{i_1 \dots i_k}(x_1, \dots x_k) \rbrace.
$$
The Carleman state vector consists of 
$$
N_K = bG + \frac{b(b+1)}{2} G^2 + \dots \frac{b(b+1) \dots (b+K)}{K!} G^K \sim (bG)^K   
$$
variables{, where $G$ denotes the number of grid points.}
Differently stated, the original nonlinear problem in $d$ spatial dimensions
turns into a $Kd$-dimensional linear evolution equation. The formal solution of this linear problem follows as 
\begin{equation}
f^{(k)}(t) = \exp(\mathrm C_kt) f^{(k)}(0)\,,\qquad k=1,...,K.
\end{equation}

Hence, the goal of the quantum CLB algorithm is to find an efficient mapping of the time-propagators $\exp(\mathrm C_k t)$ onto a suitable quantum circuit. This is a fairly non-trivial task because the Carleman matrix $\mathrm C_K$, besides growing exponentially with $K$, is also non-unitary due to the dissipative effects of the relaxation to local equilibrium. The exponential growth of the size of the linear problem shows that Carleman linearization is only effective to the extent where it can be truncated to a sufficiently low order, usually for $K \leq 4$. 

{Numerical experiments on the Kolmogorov flow at moderate Reynolds flows with $Re \sim 100$ have shown good convergence of the CLB procedure, with errors of the order of $O(5 \times 10^{-4})$ after some hundreds of time steps. The results of these CLB-based simulations up to $K=2$ at grid sizes $32^2$ and $128^2$ are shown respectively in Figures \ref{fig:CLBM2} and \ref{fig:CLBM3}. 
\begin{figure}
\centering
\includegraphics[trim={0.2cm 0.2cm 0.2cm 0.98cm},clip=true,scale=0.5]{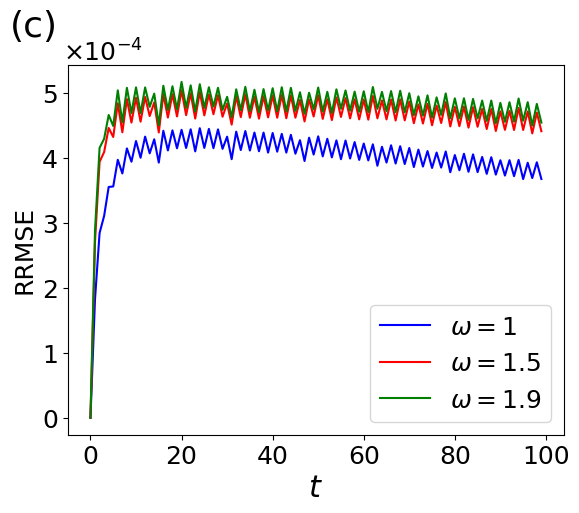}
\caption{The CLB error for the case of a Kolmogorov flow with $32^2$ lattice sites and $K=2$ Carleman levels for three different values of $\omega=\Omega \Delta t$, ($\Delta t = 1$).}
\label{fig:CLBM2}
\end{figure}
This stands in contrast with Carleman-Navier-Stokes (CNS) which shows sizable errors  after a few tens of time steps \cite{Sanavio2024}. The reasons have not been inspected in depth, but they are likely related to the different structure of the two Carleman matrices. In CLB streaming is first-order non-local, linear and exact, while only collisions are nonlinear and local. Importantly, the nonlinearity is $O(Ma^2)$ instead of $O(Re)$. In CNS, nonlinearity and non-locality are tangled within the self-advection term ${\bm u}\cdot\nabla {\bm u}$ and dissipation is represented by a second order Laplacian. Hence the nonlinearity is $O(Re)$ and non-locality grows like $K$ and $2K$ for CLB versus CNS, which is a likely reason for the better performance of the former.}

{\em Quantum CLB algorithm.}
Despite its excellent convergence in the classical case, the CLB procedure  does not translate seamlessly into an efficient quantum algorithm. To begin with, the quantum implementation of the CLB matrix $\mathrm C_K$ requires an exponential number of quantum gates, with a circuit depth scaling like  $N_K^2$, which is clearly not viable. Basically, the reason is that the CLB collision  matrix does not share the symmetries of the Pauli matrices which form the basis of current quantum circuits. It has been shown that the $n$-th coefficient in the decomposition of the CLB collision matrix onto the Pauli tensor basis decays like $1/n$, hence basically all terms must be retained, leading to a gate complexity scaling like $C_G\sim 4^n$ with $n$ being the number of qubits. 

This problem can be circumvented by building oracles which, for each row $i$ of the Carleman matrix  provide the location $j=j(i)$ of the non-zero elements, as well as their values  \cite{Sanavio2025}. This brings the depth down to a much more manageable $(2n)^2$. However, such sparse representations require $N_A = \log_2 s$  extra-qubits ("ancillas") to store the oracles, $s$ being the sparsity of the Carleman matrix, i.e. the maximum number of non-zero elements in a single row. As a result the update of the extended quantum state (Carleman state plus ancillas) from one step to another, succeeds with a probability
$$
p \le  \frac{\|\Gamma\ket{\Psi}\|^{2}_2}{N_A^2\|\Gamma_{\text{max}}\|_2^{2}}
$$ 
where $||\Gamma||_2$ is the norm of the non-unitary component of the Carleman matrix (the CLB collision matrix). Roughly speaking, the sparsity of the CLB matrix of order $K$ is $s \sim bK$, hence for a D2Q9 (nine distributions in 2 dimensions) and $K=4$ we obtain approximately $p \sim [10^{-4},10^{-5}]$, even discounting non-unitarity. According to \cite{BastidaZamora2026} a better data embedding can boost the success probability up to $p \sim 0.01$, but the matters appear to be still in flux.
 
At any rate, a $T$-step long simulation features a success probability 
$p^T$, from which it is clear that long-time simulations are completely
unfeasible unless the success probability gets extremly close to $1$. 
With $p=1-\epsilon$ the time-horizon is bound to $T<1/\epsilon$. This represents a major issue towards the development of an efficient quantum CLB algorithms. Very recently, a significant progress has been achieved by turning to a multi-time relaxation
version of the Lattice Boltzmann, to be detailed immediately below.
\begin{figure}[htpb!]
    \centering 
    \includegraphics[width=1\textwidth]{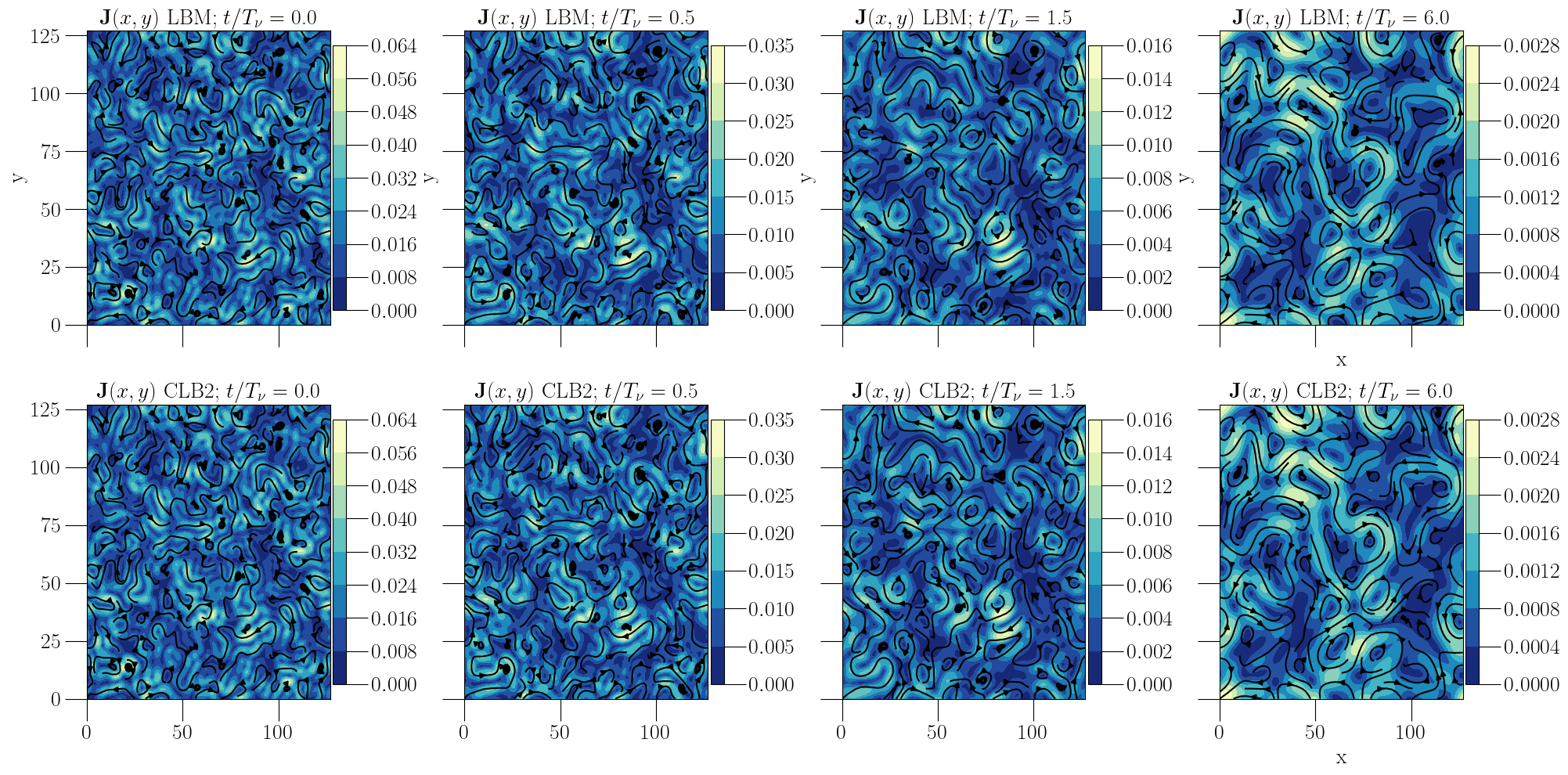}
        \caption{{The figure shows the momentum field J (line = flow lines, color = amplitude) of a Kolmogorov flow computed at different time frames on $128^2$ grid. The top row show the reference Lattice Boltzmann field, while the bottom row the field obtained from a second-order truncated Carleman lattice Boltzmann expansion at $K=2$. The initial condition is prepared in Fourier space. The condition evolves with lattice Boltzmann at Carleman truncation level $K=2$ without external forcing for 6 viscous time $T_\nu = 1/ (\nu/k_0^2)$. The viscosity is $\nu=1/9$ which corresponds in lattice Boltzmann BGK frequency of $\omega=1.2$.}}
        \label{fig:CLBM3}
\end{figure}

{\em Multi-time relaxation lattice Boltzmann method.} Now to address the obstacle of time-marching these systems, a possibility which is somewhat specific to LBM is the so-called multi-time relaxation (MTR), in which the collision operator is expressed in the space of kinetic moments, so that it acquires a quasi-diagonal form. We will briefly review the main steps of the algorithm. 

\begin{itemize}
\item Step 1 -- From distributions to kinetic moments. Define the kinetic moments $m_k$ of the discrete distribution $f_i$ for the D2Q9 case as example in the following way
\begin{equation}
m_k = \sum_{i=0}^{q-1}  H_{ki} f_i \quad \mbox{for}\quad k=0,...,b\le q=9\,,
\end{equation}
where $H_{ik}$ is the discrete analogue of the Hermite basis vector $H_k({\bm v})$ evaluated at ${\bm v}={\bm c}_i$.

\item Step 2 -- Collision in moment space. By choosing an orthonormal basis (typically via a Gram-Schmidt procedure), the collision update reads simply as
\begin{equation}
m'_k = (1-\omega_k) m_k + \omega_k m_k^{\rm eq}
\end{equation}
where $0 \le \omega_k \le 2$ is the relaxation rate of $m_k$. The Carleman linearization acts at this stage.
For the D2Q9 model, the nine kinetic moments comprise
three conserved moments,
\begin{equation}
\begin{aligned}
m_0 &= \sum_{i=0}^{q-1} f_i = \rho,\\
m_1 &= \sum_{i=0}^{q-1} f_i c_{ix} = J_x,\\
m_2 &= \sum_{i=0}^{q-1} f_i c_{iy} = J_y,
\end{aligned}
\end{equation}
three transport moments together with their equilibria,
\begin{equation}
\begin{aligned}
m_3 &= \sum_{i=0}^{q-1} f_i c_{ix}^2, \qquad
m_3^{\rm eq} = \frac{J_x^2}{\rho}+P(\rho),\\
m_4 &= \sum_{i=0}^{q-1} f_i c_{iy}^2, \qquad
m_4^{\rm eq} = \frac{J_y^2}{\rho}+P(\rho),\\
m_5 &= \sum_{i=0}^{q-1} f_i c_{ix}c_{iy}, \qquad
m_5^{\rm eq} = \frac{J_xJ_y}{\rho},
\end{aligned}
\end{equation}
and three higher-order kinetic (ghost) moments,
$m_6$, $m_7$ and $m_8$. While the conserved moments obey the identity rule $m'_k=m_k$ ($k=0,1,2$), the remaining moments relax towards their respective equilibria.

\item Step 3 -- From kinetic moments back to distributions. The post-collision state is then transformed back to kinetic space
\begin{equation}
\label{MTR}
f'_i = \sum_{k=0}^b  H_{ik} m'_k\,,
\end{equation}
where $H_{ik} = H_{ki}^{-1}$.

\item Step 4 -- Stream the collided distributions ready. This leads to
\begin{equation}
f_i({\bm x}+{\bm c}_i,t+1) = f'_i ({\bm x},t)\,.
\end{equation}
\end{itemize}

Finally, the transformations from distributions to moments, $m=Hf$ and vice versa, $f=H^{-1}m$ require an efficient quantum matrix-vector  multiplication algorithm. Since streaming remains unitary and exact while the collision operator is now quasi-diagonal, one may hope that the quantum MTR-LB may be more successful than the single-relaxation version. Indeed, this has been confirmed very recently \cite{yao2026}, showing that the MTR-CLB scheme can achieve single-step success probability up to $0.98$. Moreover, the scaling with the time-span is not exponential but only quadratic, opening up an entirely new scenario for Carleman linearization of fluid flows \cite{Itani2024}.


\subsubsection {Unitary approximation to the collision operator}

We have discussed that the quadratic (nonlinear) BGK-type collision term maps to a finite linear system through a Carleman linearization of second order (see, also, \cite{Itani2022,Itani2024}). However, the linearized system gives rise to the mapping of variables from coupled, second-order variables in the original formulation. In \cite{Itani2022}, it was concluded that this further exacerbates the demanding memory requirements of the lattice Boltzmann method on classical computers, but makes it adequate for treatment on quantum computers. Rather than using a predefined linearization, one seeks to enable the search for a linear operator that approximates the collision operator. Rather than hard-wiring a predetermined basis, as with the Carleman linearization and linear embedding approaches, by encoding the discrete density values and lattice vector indices on separate registers, one allows the search for a basis transform by including unitaries that act solely on the lattice index register. 

This work takes the following path. Since the unitaries considered constitute linear operators acting on the circuit, with their nonlinearity only appearing when considering their action on the decoded values (i.e. understanding the action of the controlled-gates on the encoded lattice indices and values), the procedure is to approximate the nonlinear collision operator in the real space by a linear operator in the finite Hilbert space. Rather than being predetermined, this ``linearization" is dependent on the dataset considered. We thus see that an appropriate range of applicability must be determined for the collision operator. Recent work has presented an alternative, more systematic way, to hard-wire the symmetries into the construction of the collision circuit.

The separate linear streaming and nonlinear collision steps of lattice Boltzmann may also make it plausible to target a function-fitting approach. The search for a collision operator is then cast as a regression problem. One would then have to train the network to function fit the collision model, which then becomes transferable to other flow configurations with the same underlying physics. This maintains exact unitary streaming by sacrificing the asymptotic exactness of the collision. This is done by empirically constructing an approximate collision operator through quantum machine learning. We assess the performance of this construction. {One such possible construction for the construction operator is proposed \cite{Lacatus2026}.}

In the same spirit, we should note another effort \cite{Itani2025} for two-dimensional cavity flows. The standard application of Carleman procedure, described in Section 5.4.1, renders the output unusably error prone, so machine learning tools (see Section 6.6) were applied to unitarize the BGK collision operator (while keeping the streaming part intact). We refer to the original paper for details, but it suffices to note that the machine learning model learns from the exact solution of the problem created by LBM methods. Result were obtained for the cavity Reynolds numbers of 10 and 40. In both cases, straightforward comparisons with the exact LBM data showed that the velocity distributions did not at all resemble the exact results. Yet, when small velocities below a set threshold were discarded, the agreement improved markedly. This result seems intuitively plausible because the accumulated errors were very large for low velocities, compared with those were high velocities. The lesson learned from this exercise is that obvious ways to unitarize the collision operator do not work in terms of improving upon the Carleman methods (which as we discussed above are limited in scope). 

\subsection{Schrödingerization of fluid flow equations} 
\label{subsec: solving schrodinger}

More recently, another approach that has emerged in context of solving flow problems is the conversion into an equivalent Schr\"odinger equation that evolves under an equivalent Hamiltonian. This can be done in two ways:

\subsubsection{Madelung transformation} 

Hundred years ago, Madelung \cite{Madelung1927} presented a hydrodynamic representation of the Schrödinger equation. A compressible, inviscid and irrotational fluid flow can be converted into a Schrödinger equation if the mass density, $\rho=|\psi|^2$ and ${\bm u}=(1/m)\nabla S$, with the phase as $S$ and mass $m$. Meng and Yang \cite{Meng2023} showed that by generalizing the original Madelung transformation, the Navier-Stokes equations can be approximated as a Nonlinear Hydrodynamic Schr\"odinger equation. These efforts have relied on tools such as Hamiltonian simulations, Quantum Fourier Transforms, phase estimations, as well as certain custom circuit designs. The nonlinearity in this case is not handled explicitly by the quantum device, but instead relegated to a prediction-correction method. This approach seems more natural for a quantum device but Madelung transforms are typically applicable for inviscid potential flows, so tighter and exact mappings to a viscous Navier-Stokes equations are still required. Also, a computational advantage of the overall algorithm still remains an open point at present. A similar approach in the framework of a relativistic Dirac equation was chosen in \cite{Zylberman2022}. 
    
\subsubsection{Schr\"odingerization of linear partial differential equations}  

More recently, refs.~\cite{Jin2023,Jin2024,Lu2024,Hu2024} have worked towards developing a more exact mapping between classical PDEs and an equivalent Schr\"odinger equation by using a technique known as the \textit{warped phase transform}. This approach is well suited for continuous-variable quantum computing where, instead of a discrete representation of qubits, one uses so-called qumodes. These qumodes encode an infinite-dimensional space of continuous values. Therefore, a $d-$dimensional discrete problem can be mapped to a $d+1$-dimensional continuous representation. The extra dimension comes from the warp-transform parameter $\xi$, given by 
\begin{equation}
\hat{u}(x,t,\xi)=e^{-\xi}u(x,t)\,.
\end{equation}
This mapping yields an exact representation of the input classical PDE as a Schr\"odinger equation with an equivalent Hamiltonian $H_{eq}$. The algorithm performs a Hamiltonian simulation by implementing operators of the form $e^{-iH_{eq}t}$.  

Given this structure, the approach enjoys certain advantages. Since a continuous variable approach is used, discretization of PDEs is no longer required, and the Hamiltonian and algorithm specific operators are more natural to a quantum devices. Both deterministic and stochastic linear PDEs can be mapped by this approach. However, in comparison to the previous methods, in the absence of a linearization method, the present approach relies on either level-set transformations (similar to Cole-Hopf methods for Burgers equation) or exact transformations. Such transformations are rare and remain elusive for general nonlinear PDEs such as the Navier-Stokes equations. For the continuous variable version, one needs to possess the hardware that is capable of handling such operations. Optical experiments with coherent states and Boson sampling methods might appear as good candidates in this regard. Finally, the complexity of this approach compared to traditional qubit and gate-based quantum algorithms does not appear to be favorable.

\section{How to embed nonlinear fluid flow problems in linear quantum frameworks?}
Our starting point is a nonlinear dynamical system, which evolves in time along a trajectory in the high-dimensional phase space $X$. The dynamics is described by a system of coupled nonlinear ordinary differential equations or a flow map $\Phi^t_{t_0}$,
\begin{equation}
\frac{d {\bm a}(t)}{dt}={\bm G}({\bm a}(t), t), \quad {\bm a}(t_0)={\bm a}_{0}\qquad\text{or}\quad \Phi^t_{t_0}:X\to X:{\bm a}_0\to {\bm a}(t)\,.   
\label{dyn0}
\end{equation}
In Box 9, we show one example of how the nonlinear PDEs of turbulent fluid motion can be converted into a form as \eqref{dyn0}. 
A nonlinear-to-linear embedding replaces a nonlinear system state ${\bm a}$ by a lifted state ${\bm z}({\bm a})$ for which the dynamics are linear or approximately linear,
\begin{equation}
\frac{d{\bm z}}{dt}=A_{\rm lift}{\bm z}+{\bm b}_{\rm lift}(t),\qquad {\bm a}=P{\bm z}\,.
\end{equation}
The projection $P$ extracts the physical field, while $A_{\rm lift}$ is the matrix supplied to a QLSA or a compact time-marching solver.  The embedding is useful only if the lifted system is sparse, efficiently accessible, well conditioned enough, and accurate at manageable lifted dimension. The three nonlinear-to-linear embedding routes are mathematically related, but operationally different. 
\begin{itemize}
\item {\em Carleman linear embedding} uses tensor powers of the state, ${\bm z}_C=({\bm a},{\bm a}^{\otimes2},\ldots,{\bm a}^{\otimes C})$. The approach is algebraic and systematic for polynomial nonlinearities. The lifted dimension grows rapidly and convergence conditions depend on matrix norms \cite{Carleman1932}.
\item {\em Koopman embedding} uses scalar or vector-valued observables $g:X\to \mathbb{C}$ of the system state ${\bm a}$, such as the kinetic energy $g({\bm a})=\frac{1}{2}a^2$ or the full-state observable ${\bm g}({\bm a})={\bm a}$. The nonlinear dynamical evolution in the finite-dimensional state space $X$ is converted into a linear and unitary time-evolution of the observable $g$ in an infinite-dimensional Hilbert space. In the applications, one has to fall back onto a finite-dimensional approximation of the Koopman dynamics that is determined sensitively by the spectral properties of the Koopman operator \cite{Koopman1931,Koopman1932}.
\item {\em Homotopy methods} map the desired solution ${\bm a}(t)$ along a deformation path starting from a simple base solution of a close linear problem ${\bm a}_{\rm lin}(t)$. The base solution can encode already some of the physics, a longer finite-time deformation-convergence window exists, and the closure is well determined. This method requires the construction of deformation equations together with a careful  convergence control. 
\end{itemize}
The rest of the section develops primarily two of these ideas, Carleman and homotopy embeddings, in the same physical setting.

The main example will be the one-dimensional viscous Burgers equation \eqref{eq:Burgers1d}, where a decreasing viscosity sharpens the nonlinear transition layer. The shock width sets a physical resolution requirement, and this requirement, as will be discussed later below, is a crucial quantity for interpreting whether a quantum Carleman or homotopy algorithm is useful.
The one-dimensional Burgers equation for the field $u(x,t)$ contains the same structural competition that appears in more complicated (turbulent) flows. Nonlinear transport steepens gradients, while finite viscosity smooths them (although it now appears that viscosity will not always win in Navier-Stokes solutions, leading to singularities). For a simple steady shock-like Burgers profile, the characteristic shock width scales as
\begin{equation}
\delta\sim \frac{\nu}{|u_+-u_-|}.
\label{eq:ch4_shock_width_scaling}
\end{equation}
If the Reynolds number $\Rey=UL/\nu$ and the velocity jump is of the order $U$, then $\delta/L=\bigO(\Rey^{-1})$.  A resolved grid must therefore satisfy
\begin{equation}
\Delta x\lesssim \delta,
\qquad
N_{\rm 1D}\gtrsim \frac{L}{\delta}=\bigO(\Rey).
\label{eq:ch4_burgers_resolution}
\end{equation}
This simple observation is the bridge between a numerical matrix norm and a physical Reynolds number.

In a standard DNS, one should not refine the grid arbitrarily and then interpret the resulting matrix norms as new physics.  The grid is a numerical representation of physical scales.  Once all relevant scales are resolved, further refinement may improve numerical constants but does not introduce new resolved dynamics.  This point becomes essential in quantum linearization because the Carleman efficiency parameter depends on derivative matrix norms, and derivative matrix norms depend on the grid spacing.

\subsection{Carleman linear embedding}
\subsubsection{Central idea of the method}
We now discuss the Carleman linear embedding or Carleman linearization method \cite{Carleman1932}. For a Burgers or Navier-Stokes equation with a quadratic nonlinearity in the velocity field, which is compactly written as $\dot u=F_1u+F_2u^{\otimes2}+F_0(t)$ with a forcing term $F_0$.  We introduce tensor powers of the velocity field and assign them to new variables, 
\begin{equation}
y_k=u^{\otimes k}\quad \mbox{with} \quad k=1,2,3,...
\end{equation}

\begin{figure}[H]
\centering
\includegraphics[width=0.45\textwidth]{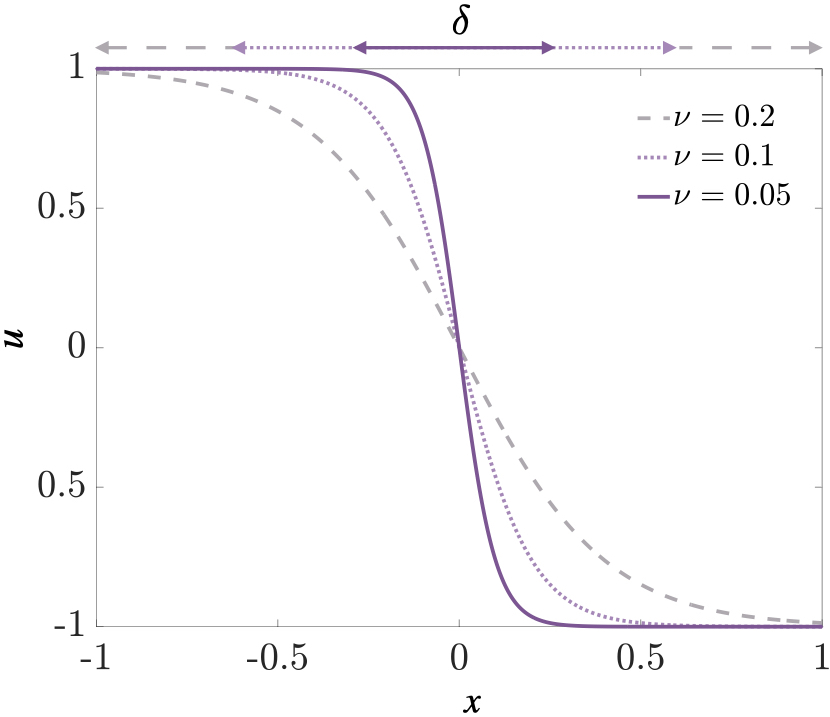}
\caption{Width of the steady Burgers shock solution $u(x)$ for different viscosity values.  Nonlinear transport steepens the profile, while viscosity spreads the shock over a finite width $\delta$ (which is indicated at the top).  Resolving this width fixes the physically meaningful grid scale.  Adapted from Ref.~\cite{Gonzalez2025}.}
\label{fig:ch4_prr_shock_width}
\end{figure}

The derivative of $y_2$ illustrates the mechanism. We obtain
\begin{align}
\dot y_2&=\dot u\otimes u+u\otimes\dot u \nonumber\\
&=(F_1u)\otimes u+u\otimes(F_1u)+(F_2u^{\otimes2})\otimes u+u\otimes(F_2u^{\otimes2})+\cdots .
\end{align}
The equation for $y_2$ is linear in $y_2$ and $y_3$.  More generally, the equation for $y_k$ couples linearly to $y_k$ and $y_{k+1}$ for a system with a quadratic nonlinearity.  If all tensor levels are retained, the original nonlinear dynamics is represented by an infinite-dimensional linear system,
\begin{equation}
\frac{d}{dt}
\begin{bmatrix}
y_1\\y_2\\y_3\\ \vdots
\end{bmatrix}
=
\begin{bmatrix}
A_{11}&A_{12}&0&\cdots\\
0&A_{22}&A_{23}&\cdots\\
0&0&A_{33}&\cdots\\
\vdots&\vdots&\vdots&\ddots
\end{bmatrix}
\begin{bmatrix}
y_1\\y_2\\y_3\\ \vdots
\end{bmatrix}
+\text{forcing terms}.
\label{eq:ch4_carleman_infinite}
\end{equation}
Any practical algorithm has to truncate this embedding at a finite level $C$,
\begin{equation}
z_C=(u,u^{\otimes2},\ldots,u^{\otimes C}),
\qquad
\dot z_C=A_Cz_C+b_C(t).
\label{eq:ch4_carleman_trunc}
\end{equation}
Box 8 demonstrates the procedure for a simple differential equation.

The truncation error is the error made by dropping tensor levels $u^{\otimes(C+1)}$ and above. For a vector system of dimension $N_g$, a full tensor Carleman lift has size
\begin{equation}
D_C^{\rm full}=\sum_{k=1}^C N_g^k.
\label{eq:ch4_full_tensor_dimension}
\end{equation}
When symmetries are exploited, one may instead count symmetric monomials 
\begin{equation}
D_C^{\rm sym}=\sum_{k=1}^C {N_g+k-1\choose k}.
\label{eq:ch4_symmetric_dimension}
\end{equation}
This quantity is smaller but still grows rapidly with both $N_g$ and $C$. Hence the central question is not whether Carleman can linearize the PDE, but whether the required $C$, $N_g$, and simulation time lead to a lifted linear system that can be solved with quantum advantage.

\begin{shaded}
\label{Box:Carleman}
\begin{center}
{\bf Box 8: A simple example for a Carleman lift}
\end{center}
\vspace{0.2cm}

\noindent
For $\dot x=-x+\alpha x^2$, define $y_k=x^k$.  Then
\begin{equation}
\dot y_k=kx^{k-1}\dot x=-k y_k+k\alpha y_{k+1}.
\end{equation}
Thus
\begin{equation}
\frac{d}{dt}
\begin{bmatrix}y_1\\y_2\\y_3\\\vdots\end{bmatrix}
=
\begin{bmatrix}
-1&\alpha&0&\cdots\\
0&-2&2\alpha&\cdots\\
0&0&-3&3\alpha\\
\vdots&\vdots&\vdots&\ddots
\end{bmatrix}
\begin{bmatrix}y_1\\y_2\\y_3\\\vdots\end{bmatrix}.
\end{equation}
This example shows why Carleman embedding is natural for quantum linear solvers: nonlinearity is moved into a larger linear matrix.  It also shows the cost -- truncating at level $C$ keeps $C$ lifted variables for one scalar, but a vector state of length $N_g$ generates tensor spaces whose naive size scales like $N_g^k$ at level $k$.
\end{shaded}

\subsubsection{Quantum Carleman algorithms}

The quantum Carleman approach became important because it gave a rigorous route from nonlinear dissipative differential equations to QLSA.  In the dissipative quadratic setting, one assumes that the linear part contracts and the nonlinear part is sufficiently weak.  A representative sufficient parameter is
\begin{equation}
R=\frac{1}{|\operatorname{Re}(\lambda_1)|}
\left(\|u(0)\|\|F_2\|+\frac{\|F_0\|}{\|u(0)\|}\right),
\label{eq:ch4_R_generic}
\end{equation}
where $\lambda_1$ is the least dissipative relevant eigenvalue of the linear operator $F_1$.  Conditions of the form $R<1$ imply that the Carleman truncation error can decay exponentially with $C$ while the resulting linear problem is solved by a QLSA.  The original quantum Carleman analysis of ref.~\cite{Liu2021} and later improvements and extensions in refs. \cite{Krovi2023,Liu2023a,Costa2025,Wu2025,Sanavio2024} form a central part of the nonlinear QLSA literature. The condition $R<1$ is a sufficient condition for a particular Carleman truncation analysis.  It is not a statement that Carleman never works when $R>1$; in any case, $R$ cannot automatically be assigned the meaning of a physically relevant Reynolds number (despite such implications in the literature).  For fluid problems, the matrix norms entering $R$ contain derivative operators; therefore, they inherit grid dependencies unless the grid is tied to the smallest physical scale requiring resolution.

\subsubsection{Flow-scaled Carleman analysis}

In ref.~\cite{Gonzalez2025}, the authors raise this question: In which physically resolved regimes can a quantum Carleman algorithm be expected to be efficient for nonlinear fluid dynamics?  The important step is to connect the numerical Carleman parameter $R$ to characteristic scales in a (turbulent) fluid flow.

As already mentioned in the Carleman embedding, the fluid equation with quadratic nonlinearity can be written as $\dot u=F_1 u+F_2U^{\otimes2}+F_0(t)$. For Navier--Stokes-type velocity fields, $F_1$ contains viscous derivative operators and $F_2$ contains nonlinear transport derivative operators (and the pressure gradient term). The norms of these matrices depend on the finite-difference spacing.  In one dimension, for example,
\begin{equation}
\|\mathbb{D}_1\|=\bigO(\Delta x^{-1}),
\qquad
\|\mathbb{D}_2\|=\bigO(\Delta x^{-2}).
\label{eq:ch4_derivative_grid_scaling}
\end{equation}
If one refines $\Delta x$ while keeping the continuous flow unchanged, the raw numerical value of $R$ can change.  This, however, signals that the measure of nonlinearity in the flow depends on refinement, which is not physical. The resolution should instead be tied to the smallest physical length scale that the flow requires.  For the Burgers shock in Fig.~\ref{fig:ch4_prr_shock_width}, that scale is the shock thickness, giving
\begin{equation}
N_{1D}\sim \Rey.
\end{equation}
For higher-dimensional turbulent flows, the standard estimates are
\begin{equation}
N_{2D}\gtrsim \Rey^{1/2},
\qquad
N_{3D}\gtrsim \Rey^{3/4}
\end{equation}
for each spatial direction. This estimate will need modifications when compressibility, passive scalar mixing, wall structure, or forcing introduces smaller physical scales.

For one-dimensional Burgers, inserting the physically required grid size into the Carleman parameter gives a physically resolved quantity, denoted in ref.~\cite{Gonzalez2025} by $R^{\rm KS}$ or $R_{\rm KS}$, schematically
\begin{equation}
R_{\rm KS}=R(N)\big|_{N\sim L/\ell_{\rm phys}}.
\label{eq:ch4_RKS_definition}
\end{equation}
Here $\ell_{\rm phys}$ is the smallest physical length that must be resolved.  For Burgers in the standard shock-resolution setting, $\ell_{\rm phys}\sim L/\Rey$.  The purpose of $R_{\rm KS}$ is remove the dependence on resolution by rescaling the matrix norms using physical scales of resolution, see the left panel of Fig. \ref{fig:ch4_prr_resolution_energy}.

The Carleman--sufficient condition $R=1$ defines an efficiency frontier in the grid-resolution/Reynolds-number plane.  The physical resolution requirement defines another frontier, for example $N\sim\Rey$ in one-dimensional Burgers. Together, they divide the plane into regions: some grids are efficient but under-resolved, some are both efficient and resolved, some are resolved but not covered by the all-time Carleman guarantee, and some are neither.

\begin{figure}[H]
\centering
\includegraphics[width=1\textwidth]{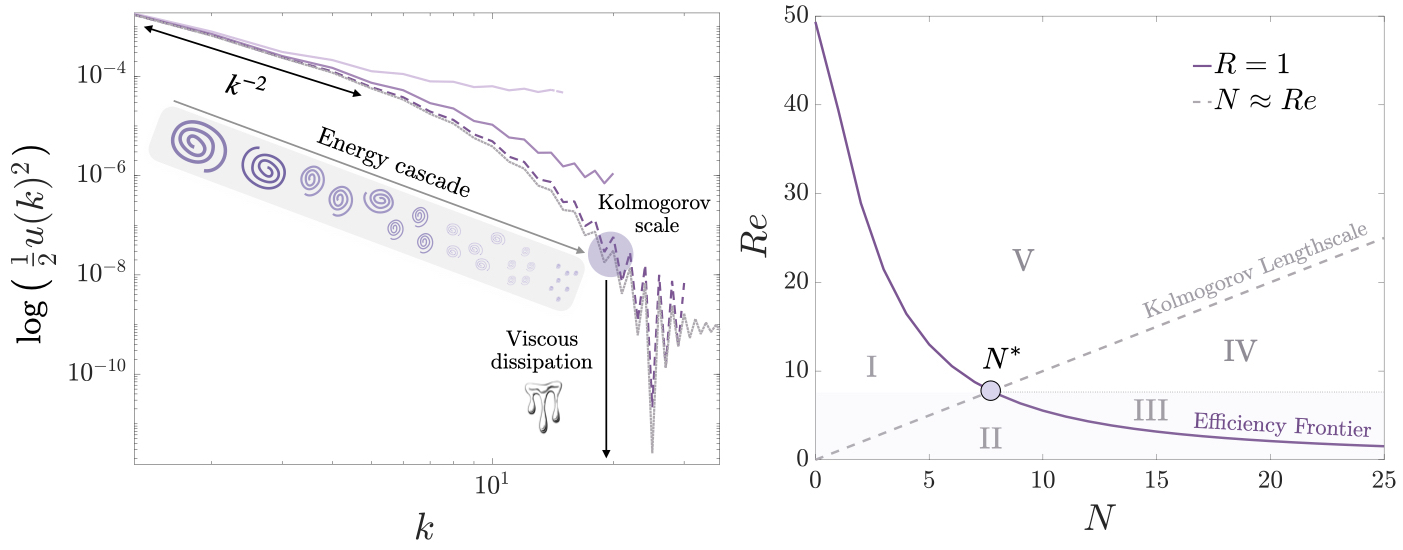}
\caption{Left: The energy cascade changes at the Kolmogorov length scale due to the fundamental nature of how energy is transferred from large scales to small scales in turbulent flows. If the grid spacing is too coarse, the dissipation of energy at these scales will not be properly represented, leading to incorrect predictions of flow dynamics. Furthermore, as the grid spacing decreases to less than the Kolmogorov length scale, there is no significant improvements. Right:  Efficiency and resolvability boundaries in the $N$--$\Rey$ plane for the Burgers flow  example.  The Carleman efficiency frontier comes from $R=1$, while the physical-resolution frontier comes from resolving the smallest relevant scale.  The meaningful quantum-advantage question lies near the intersection of algorithmic efficiency and physical resolvability. Figures are adapted from ref.~\cite{Gonzalez2025}.}
\label{fig:ch4_prr_resolution_energy}
\end{figure}

Figure \ref{fig:ch4_prr_resolution_energy} (right panel) is useful because it separates two ideas that are often conflated.  A quantum algorithm may be efficient for a coarse discretization that does not resolve the physics.  Conversely, a discretization may resolve the physics but fall outside the available all-time Carleman sufficient condition.  A useful quantum CFD algorithm must satisfy both requirements: it must solve the physically resolved problem and do so with a better end-to-end scaling than the relevant classical method.

The all-time condition $R<1$ is conservative for finite-time simulations.  Even when $R>1$, Carleman truncation can have a finite radius of convergence in time for particular systems.  A simple scalar model gives a window of the form
\begin{equation}
t_*=-\log\left(1-\frac{1}{R}\right),\qquad R>1,
\label{eq:ch4_carleman_finite_window}
\end{equation}
showing that the allowed time decreases as nonlinearity increases.  For fluid problems, the expectation is that the useful time window shrinks as $\Rey$ increases.

Gonzalez-Conde et al.~\cite{Gonzalez2025} also emphasize that the Kolmogorov or shock width is not always the smallest scale in the problem.  A forcing term can introduce a smaller physical length scale.  In that case, a grid at the Kolmogorov scale may be formally efficient but physically wrong because it misses the forcing.  This motivates considering regions where the grid is finer than the standard Kolmogorov estimate but still physically necessary.

To conclude, the Carleman parameter $R$ must be interpreted after the grid is tied to physical scales. A quantum advantage is a meaningful concept only for the physically resolved problem.

\subsection{Is Carleman route for high Reynolds number flows doomed in the lattice Boltzmann method?}

In their paper, J.P. Liu et al. \cite{Liu2021} showed that convergence is guaranteed only for $R<1$ where $R$ is a measure of the strength of the (quadratic) nonlinearity, a rough analogue of the Reynolds number as discussed in the last subsection. This statement does not rule out the possibility that Carleman linearization might converge above $R>1$ under some special conditions, but the perceived takeaway was that
this is very unlikely at best, whence the "doom" scenario.

\subsubsection{Freely decaying flow case}
Yet, numerics in \cite{Liu2021} shows clear evidence of convergent solutions far above $R>1$. More recently, Cappelli et al. \cite{cappelli2026} have simulated a variety of two-dimensional flows exhibiting pre-turbulent coherent structures and shown that, for the freely decaying case, even the lowest CLB approximation with truncation level $K=2$ captures the time-asymptotic states to a reasonable degree of accuracy. The simulations were performed on $N^2=64^2$ and later also on $128^2$ grids, the latter demanding optimized HPC implementations on GPU cluster. Clearly, assessing the scaling of the error with the Reynolds number and the truncation order by DNS becomes rapidly nonviable due to an exponential growth of the number of variables.
For instance, a simulation on a $128^2$ grid involves about $81 \times 128^4 \sim 1$ billion variables. On the other hand, a spectral analysis of the Carleman matrix under such size conditions is even more demanding \cite{cappelli2026}.

This fully exposes the major gap between theoretical estimates of the norm of the Carleman matrix $\mathrm C_K$ and the actual Carleman simulation of realistic fluids. The former has the advantage of generality, but the generality might miss special solutions of major relevance. Numerical simulations have less generality but the merit of offering concrete evidence. Under such conditions, it appears fair to state that no-go theorems should be taken with some reservation that the highest Reynolds number achievable might well be dictated by the grid size rather than theoretical convergence criteria. This cannot be taken for granted, but the present numerical evidence shows no compelling reason to rule it out either. In particular, the topic is undecided for decaying turbulence for which Carleman route should not be regarded as doomed \textit{a priori}.

\subsubsection{Forced flow case illustrated by decaying logistic equation}

Forced flows are much more difficult. Formally, the presence of a forcing term introduces an additional backward link from level $k$ to level $k-1$: the information propagates both ways along the Carleman ladder. As a result, the Carleman matrix acquires an additional lower-diagonal block structure, which has a crucial impact on its spectral properties. The eigenvalues are no longer dictated by the diagonal blocks but are strongly affected by the coupling between the nonlinearity and the forcing. Physically, this means that beyond a certain threshold, the forcing triggers local instabilities which the Navier-Stokes equation is capable of mitigating, unlike the Carleman linearization.

This pathology is best illustrated by the decaying logistic differential equation with additional forcing $f$, which is given by
\begin{equation}
\dot x = -ax+bx^2+f
\label{eq:logistic}
\end{equation}
with $a,b>0$. Equation \eqref{eq:logistic} is termed decaying because of the $-ax$ term on the right hand side. The exact solution is 
\begin{equation*}
x(t) = x_- + (x_+ - x_-) \, \tau(t)\quad \mbox{with} \quad \tau(t) = \frac{y_0e^{-\gamma t}}{1+y_0 e^{-\gamma t}}, \quad
y_0 = \frac{x_0-x_-}{x_+ - x_0}\,.
\end{equation*}
In the above equation, $x_0=x(0)$ and $x_{\pm}=\frac{c}{2}(1 \pm \gamma)$ are the stable and unstable fixed points, $c=a/b$ is the capacity, and $\gamma = a (1-4g^2)^{1/2}$ is the decay rate. Furthermore, we define
\begin{equation} 
g^2=\frac{fb}{a^2}\,.
\end{equation}
that measures the coupling of nonlinearity and forcing versus dissipation. We first note that the two fixed points become purely imaginary for $g_c>1/2$ become purely imaginary, indicating the loss of the steady state. Under the same conditions, the exponential decay turns into an oscillatory mode.
\begin{figure}
\centering
\includegraphics[trim={1.8cm 1.8cm 1.4cm 1.8cm},clip=true,scale=0.3]{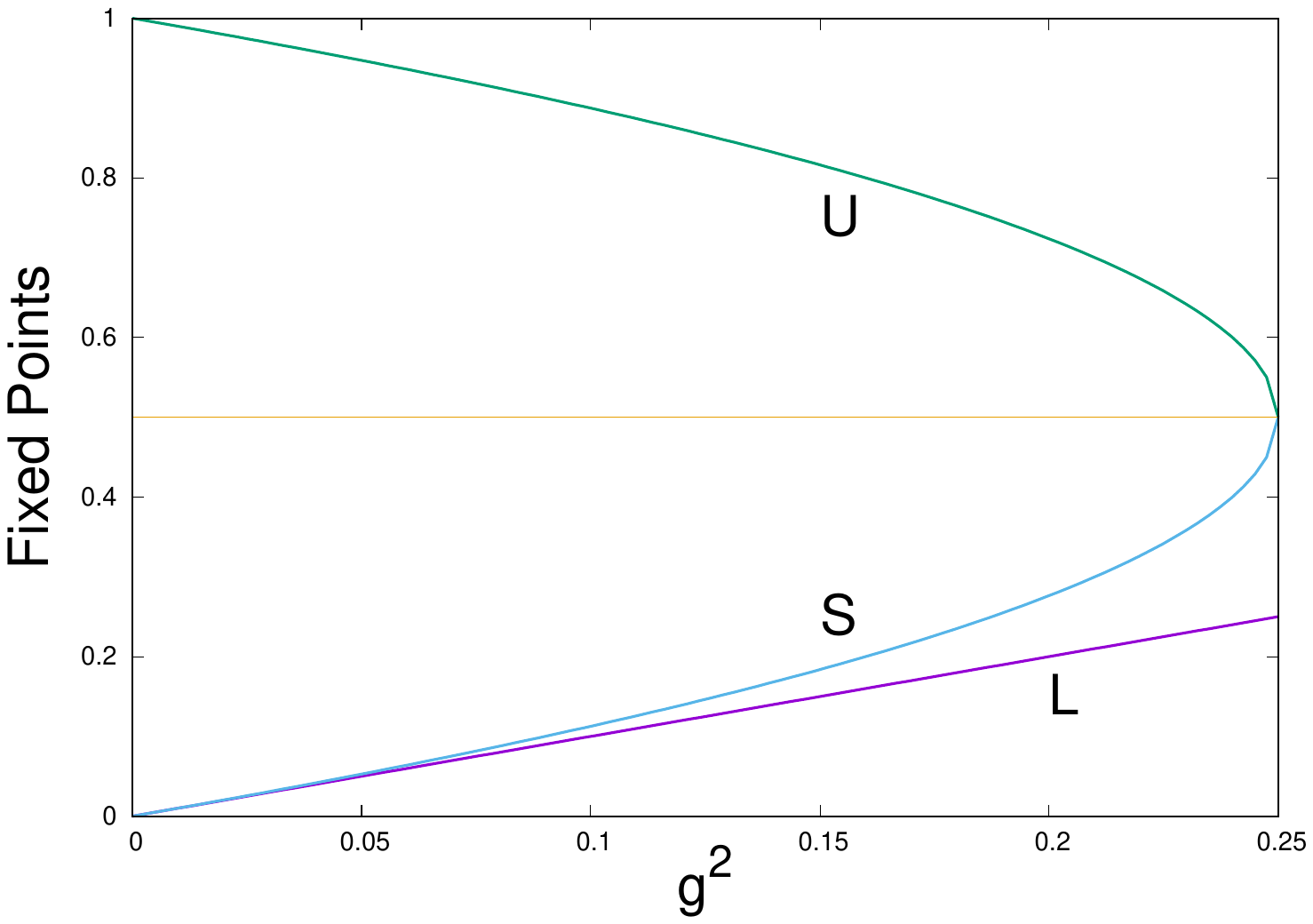}
\caption{The stable (S) and unstable (U) fixed points as a function of the coupling parameter $g^2$. The curve labeled $L$ stands for the linear steady state with $f/a=c g^2$. In the figure, we have set $c=1$.}
\end{figure}
For this specific case, the spectrum of the Carleman approximation in the
limit $K \to \infty$ can be computed analytically as
\begin{equation}
\lambda_k = -ka \gamma, \quad \mbox{with}\quad  k=1,2, \dots
\end{equation}  
This shows that above the critical value the eigenvalues become purely imaginary, again a hallmark of instability (reminiscent of the so-called frequency combs).

The Carleman truncation at $K=1$ gives $\lambda_1=-a$, which corresponds to a single-time relaxation to the linear steady state $x_{\rm lin}=f/a$; the truncation at $K=2$ gives $\lambda_{1,2}= -\frac{a}{2} (3 \pm (1+8g^2)^{1/2})$, which delivers a critical value $g_c=1$, twice as large as the exact one. This indicates that this truncation introduces extra numerical dissipation. Even so, at the level of $K=2$ this recovers the correct steady state $x\_(g)$ with an accuracy $O(g^2)$. By increasing the truncation level $K$, the critical value $g_c$ approaches the exact value of $g_c=1/2$ from above and the accuracy increases as $O(g^{k})$.

We now proceed from the logistic equation to fluid flows. Loosely speaking, one can associate $a$ with dissipation, $b$ with nonlinearity and $f$ with the pressure gradient, and show that the coupling parameter is the analogue of the ratio between the Reynolds and Mach numbers, that is $g \sim Re/Ma$.Hence, the critical condition reads as
\begin{equation}
\label{CRIT}
g<\frac{1}{2}\longrightarrow Re < \frac{Ma}{2}
\end{equation}
For nearly incompressible flows $Ma \ll 1$, this is even more stringent than $Re<1$, spelling doom for high Reynolds {\it forced} flows. However, it should be noted that the ratio $Ma/Re$ is the Knudsen number, hence the critical condition becomes $Kn>2$. However, the fluid regime holds in the limit $Kn \ll 1$, thus casting a shadow on the applicability of critical condition Eq.~\eqref{CRIT} to the fluid case, where the scalar $a,b,f$ are replaced by corresponding matrices.

Yet the coupling between forcing and nonlinearity still remains, and plays a definite role on the spectral properties of the Carleman matrix. At present, simulations have not succeeded in capturing nonlinear steady states of forced flows, indicating that a critical bound above should hold for fluids as well--although probably in far less stringent terms than given by Eq.~\eqref{CRIT}. Forced flows remain an outstanding challenge for Carleman linearization. Some form of regularization may help easing the stability constraint, but this remains an open issue at present.

\subsection{The Koopman framework}

Koopman theory provides an alternative way to obtain a linear dynamics out of a nonlinear one.  Rather than lifting the flow state ${\bm a}$, which is $u(t)$ for the Burgers case, into tensor powers in the Carleman linearization, one studies observables of the flow state $g(u)$. For a flow map $u(t)=\Phi^t_{t_0}(u_0)$, the unitary Koopman operator acts as \cite{Koopman1931,Mezic2005}
\begin{equation}
(\mathcal{K}^t g)(u_0)=g(\Phi^t_{t_0}(u_0)).
\label{eq:ch4_koopman_operator}
\end{equation}
The operator $\mathcal{K}^t$ is linear in $g$, even though $\Phi^t_{t_0}$ is nonlinear in $u_0$. This is powerful because it suggests that nonlinear dynamics can be represented as linear evolution in an infinite-dimensional function space. The Koopman operator has eigenvalues and {\em Koopman eigenfunctions},
\begin{equation}
\mathcal{K}^t \varphi_j= \lambda_j \varphi_j\qquad j=1,2,...
\label{eq:KoopmanEF}
\end{equation}
An observable $g$ can thus be expanded in Koopman eigenfunctions,
\begin{equation}
g(u)= \sum_{j=1}^{\infty}\varphi_j(u)v_j\,,
\label{eq:KoopmanEF1}
\end{equation}
where $v_j$ are termed {\em Koopman modes}. 

In Fig.~\ref{Fig_Koopman}, we illustrate the connections between the Koopman operator and the Perron-Frobenius or transfer operator, the adjoint of the Koopman operator. Furthermore, we indicate the connection to the Fokker-Planck and the Koopman-von Neumann equation \cite{Koopman1931,Neumann1932,Koopman1932}. Note that the latter arises directly from the Perron-Frobenius framework and the Liouville equation.

The linear dynamics of the observable under the action of the Koopman operator ${\cal K}^t$ comes with the price that the space of observables, a Hilbert space, is infinite-dimensional. To compute a finite-dimensional approximation of the Koopman evolution, one must truncate to a finite dictionary of observables,
\begin{equation}
\mathcal{D}=\{g_1(u),g_2(u),\ldots,g_m(u)\},
\end{equation}
that lift the dynamical system states $u$. The action of $\mathcal{K}^t$ proceeds on the basis of this dictionary and allows to extract Koopman eigenfuncions, Koopman modes, or Koopman eigenvalues to analyse, for example, principal oscillation patterns in fluid flows. If the dictionary is not invariant under the dynamics, closure errors appear.  This is analogous in spirit to Carleman truncation, but less purely algebraic. In fluid mechanics, Koopman eigenfunctions and modes have been obtained for reduced order modeling by an extended Dynamic Mode Decomposition \cite{Williams2015} for jet flows or by data-driven diffusion map-based machine learning for turbulent convection flows in closed cells \cite{Giannakis2018}. To conclude, Koopman embeddings are a conceptually elegant tool to analyse nonlinear state or phase space dynamics.

Figure \ref{Fig_Koopman} shows that the Koopman-von Neumann (KvN) equation follows from the Liouville equation for a density $\rho$ in the phase space $X$,
\begin{equation}
\frac{\partial \rho}{\partial t}+\nabla\cdot({\bm G}\rho)=0\,. 
\end{equation}
When taking $\rho=|\psi|^2$, one obtains
\begin{equation}
i \frac{\partial \psi}{\partial t}=\underbrace{-i\left[{\bm G}\cdot\nabla + \frac{1}{2}(\nabla\cdot {\bm G})\right]}_{=H_{\rm KvN}}\psi\,. 
\end{equation}
Joseph \cite{Joseph2020} showed first how this equation can be applied in a quantum simulation, followed by a critical analysis of the limitations for applications of this approach for fluid dynamical simulations \cite{Lin2022}. In ref. \cite{Higuchi2025} developed a quantum algorithm that converts nonlinear plasma flow equations, in which the fluid is coupled to electromagnetic fields, to KvN dynamics which is then solved by a quantum singular value transformation.
\begin{figure}[H]
\centering
\includegraphics[width=0.92\textwidth]{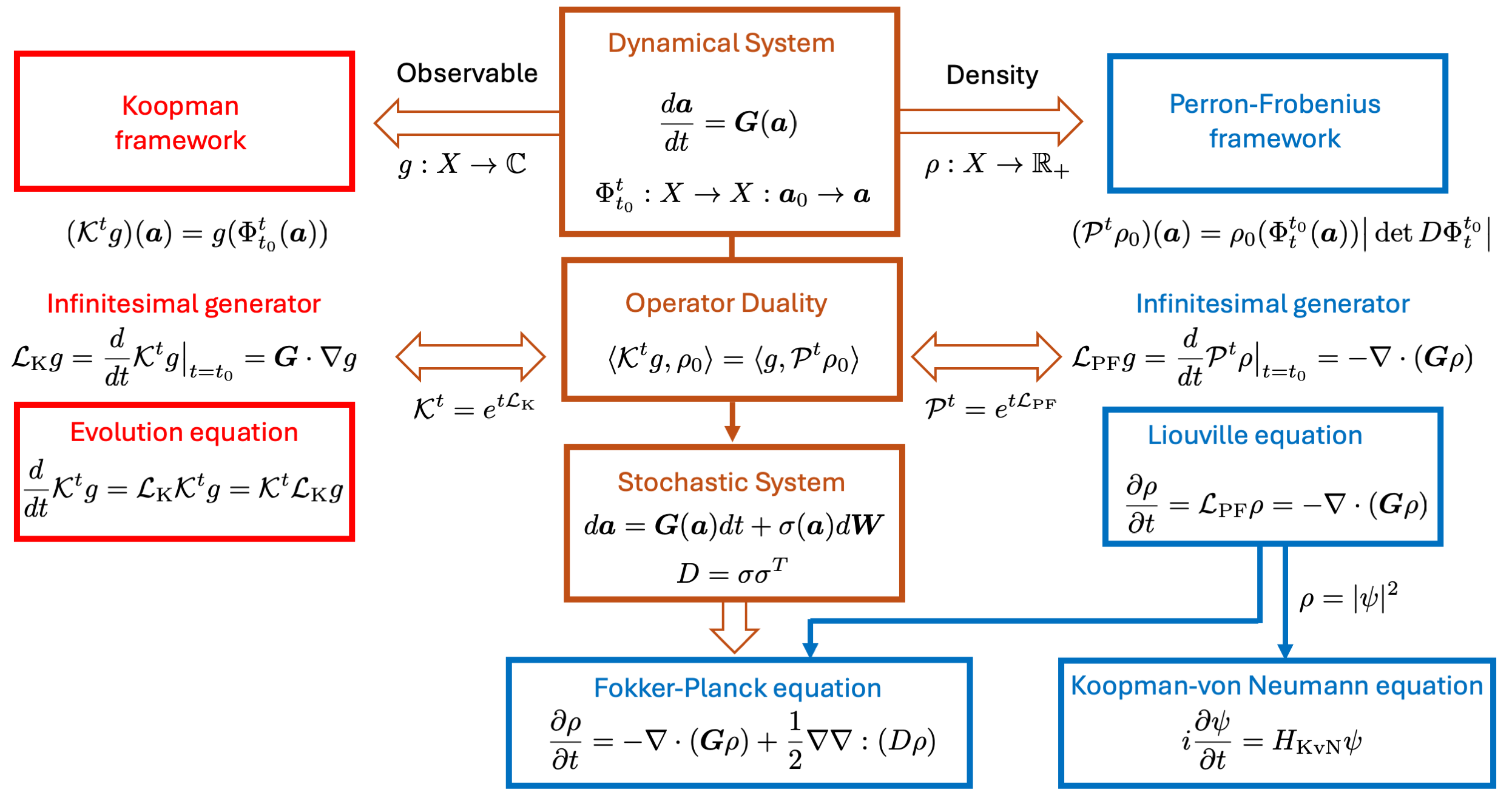}
\caption{Relation between Koopman and Perron-Frobenius frameworks for a (deterministic) dynamical system, the latter of which describes the evolution of densities in phase space $X$. The diagram indicates that both operators form one-parameter semigroups and can be traced back to their corresponding infinitesimal generators, ${\cal L}_{\rm K}$ and ${\cal L}_{\rm PF}$. The Liouville equation describes the time evolution of ${\cal L}_{\rm PF}$. For a stochastic dynamical system, the Liouville equation extends to a Fokker-Planck equation. The Koopman-von Neumann equation describes the dynamics of the complex amplitude $\psi$ which is related to the density in phase space by $\rho=|\psi|^2$. The relations in the diagram require certain mathematical properties which we have ignored in this diagram; for a rigorous mathematical formulation see e.g. \cite{Giannakis2026}.}
\label{Fig_Koopman}
\end{figure}

A rigorous operator-theoretic embedding of the classical nonlinear dynamics on a quantum computer is based on reproducing kernel Hilbert spaces and algebras \cite{Giannakis2026}. Koopman operators ${\cal K}^t$ form a one-parameter semigroup. A fundamental property is that the corresponding generator ${\cal L}_{\rm K}$ satisfies the Leibniz (or product) rule for observables $f$ and $g$. An additive group property for the eigenvalues of the Koopman generator follows as well, which opens door for an efficient implementation as a qubit-based quantum algorithm. This is satisfied for simple ergodic systems with a pure point spectrum as shown in \cite{Giannakis2022}. However, the eigenvalue spectra of the Koopman generator for simple chaotic systems, such as a Lorenz 63 model \cite{Lorenz1963}, typically combine point spectra and continuous parts. To recapture the additive group property of the eigenvalues, the Koopman generator has to be regularized and lifted into a Fock space \cite{Giannakis2026a}. We will come back to an application of the Koopman operator framework when discussing quantum machine learning algorithms in Section 8.

\subsection{Linear embedding by homotopy method}

We have seen in Subsection 6.1 that the Carleman embedding starts from algebraic powers of the unknown flow state $u$.  The linear embedding by homotopy analysis starts \cite{Bharadwaj2025_b} differently by choosing a (linear) base problem whose solution is known or easy to compute and then continuously deforms that solution into the solution of the nonlinear PDE, as shown in the left panel of Fig.~\ref{fig:ch4_homotopy_schematic}.  The deformation parameter is $q\in[0,1]$: for $q=0$ one has the (linear) base solution $u_0$, and at $q=1$ one has the nonlinear target solution $u$.

For a nonlinear PDE written schematically as
\begin{equation}
\partial_tu=\mathcal{D}(u)+f,
\end{equation}
choose a linear auxiliary operator $\mathcal{D}_L$ and a base solution $\bar u_0$ satisfying a related linear problem. To distinguish the original $u(x,t)$ from the $q$-dependent solution $u(x,t,q)$, we will denote the latter as $\bar u(x,t,q)$.  A homotopy relation can be written in the form
\begin{equation}
(1-q)\mathcal{D}_L\left[\bar u(x,t,q)-\bar u_0(x,t)\right]
=\hat h q\left[\partial_t\bar u-\mathcal{D}(\bar u)-f\right],
\label{eq:ch4_homotopy_relation}
\end{equation}
where $\hat h$ is a convergence-control parameter.  The solution is expanded as
\begin{equation}
\bar u(x,t,q)=\bar u_0(x,t)+\sum_{p=1}^{\infty}q^p\bar u_p(x,t),
\qquad
\bar u(x,t,1)=\bar u_0(x,t)+\sum_{p=1}^{\infty}\bar u_p(x,t).
\label{eq:ch4_homotopy_series}
\end{equation}
The deformation fields $\bar u_p$ are obtained by differentiating Eq.~\eqref{eq:ch4_homotopy_relation} with respect to $q$ and evaluating at $q=0$. Truncating at order $M$ gives
\begin{equation}
\bar u^{(M)}(x,t)=\bar u_0(x,t)+\sum_{p=1}^{M}\bar u_p(x,t).
\label{eq:ch4_homotopy_truncated}
\end{equation}

\begin{figure}[H]
\centering
\includegraphics[width=0.9\textwidth]{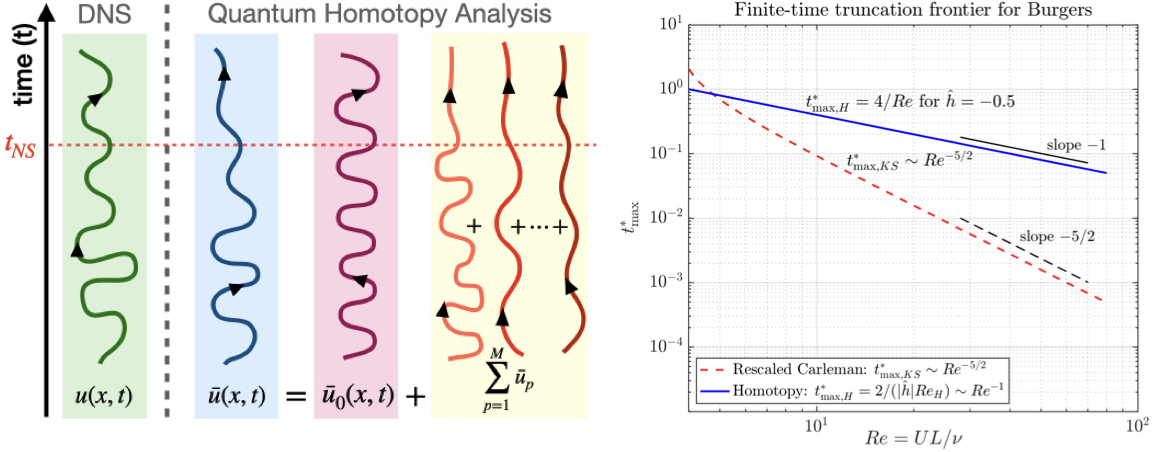}
\caption{Homotopy method for the solution of nonlinear PDEs. Left: Sketch of the idea of the homotopy mechanism. The nonlinear solution is represented as a base solution plus deformation corrections.  The base solution carries known linear physics and boundary/initial data, while the deformation terms add nonlinear corrections.  The nonlinear time scale $t_{\rm NS}$ marks the certified finite-time window. Right: Summary of the finite-time truncation frontiers. The panel on the right shows that, the convergence-nonlinearity time window (finite time) as a function of $Re$, demonstrating that, homotopy method allows relatively longer integration time windows. Figures are adapted from ref.~\cite{Bharadwaj2025_b}.}
\label{fig:ch4_homotopy_schematic}
\end{figure}

For the one-dimensional Burgers equation, the base solution can be chosen as the solution of the linear diffusion problem under the same initial and boundary conditions. Thus, the homotopy method is not expanding around zero; it is expanding around a physically meaningful dissipative flow. We describe the successive steps in the following.

\paragraph{Derivation of the sequence of deformation equations}
Starting with $\partial_tu+u\partial_xu=\nu\partial_{xx}u$, one convenient choice is $\mathcal{D}_L=\partial_t$ with a diffusion base solution $\bar u_0$.  Differentiating the homotopy relation gives deformation equations of the form:
\begin{align}
\partial_t\bar u_1&=\hat h\,\bar u_0\partial_x\bar u_0,\\
\partial_t\bar u_2&=(1+\hat h)\partial_t\bar u_1+
\hat h\left[\partial_x(\bar u_0\bar u_1)-\nu\partial_{xx}\bar u_1\right],\\
\partial_t\bar u_3&=(1+\hat h)\partial_t\bar u_2+
\hat h\left[\partial_x(\bar u_0\bar u_2)+\frac{1}{2}\partial_x(\bar u_1^2)-\nu\partial_{xx}\bar u_2\right],
\end{align}
and, more generally,
\begin{equation}
\partial_t\bar u_M=(1+\hat h)\partial_t\bar u_{M-1}
+\hat h\left[\frac{1}{2}\partial_x\sum_{k=0}^{M-1}\bar u_k\bar u_{M-1-k}-\nu\partial_{xx}\bar u_{M-1}\right].
\label{eq:ch4_general_homotopy_burgers}
\end{equation}
This equation is still recursive; computing $\bar u_M$ classically would normally require all the lower orders.  A serial quantum implementation would repeatedly prepare, solve, and measure intermediate states, which would damage the end-to-end advantage. Reference \cite{Bharadwaj2025_b} overcomes this limitation and constructs a lifted linear system that solves the retained deformation hierarchy simultaneously.

\paragraph{Derivation of the closed lifted system}
For a finite order $M$, the products generated by Eq.~\eqref{eq:ch4_general_homotopy_burgers} are represented by additional variables. For the Burgers equation example with $M=4$, the retained variables include
\begin{equation}
v_1=\bar u_1,
\quad v_2=\bar u_2,
\quad v_3=\bar u_3,
\quad v_4=\bar u_4,
\quad v_5=\bar u_1^2,
\quad v_6=\bar u_1\bar u_2,
\quad v_7=(\partial_x\bar u_1)^2,
\end{equation}
with known coefficient functions generated by the base profile,
\begin{equation}
\alpha_0=\bar u_0,
\qquad
\alpha_1=\partial_x\bar u_0,
\qquad
\alpha_3=\partial_x(\bar u_0^2),
\qquad
\alpha_4=\partial_{xx}(\bar u_0^2).
\end{equation}
The resulting discretized system has the form
\begin{equation}
\frac{dv}{dt}=Av,
\label{eq:ch4_homotopy_lifted_system}
\end{equation}
where $v=(v_0,v_1,\ldots,v_7)^T$ and $v_0=\bar u_0$.  This is the {\em linear} system passed to the compact time-marching QLSA.  The important point is that the retained system is closed by construction at the selected homotopy order.  The approximation error is the homotopy-series truncation error, not an arbitrary dropping of an unclosed term after it appears.

What is the difference from the Carleman method? The Carleman embedding retains tensor powers $u,u^{\otimes2},\ldots,u^{\otimes C}$ of the unknown state.  The homotopy framework retains deformation corrections $\bar u_p$ and only the closure variables generated by their recursion around a chosen base solution. The lifted space is therefore problem-adapted rather than the full tensor algebra of the state. This leads to improved scaling properties of the latter framework.

\paragraph{Homotopy convergence, physical nonlinearity, and complexity}

The homotopy convergence test is based on the ratio of successive deformation terms.  If, after some order, there is a $\gamma_{\hat h}$, such that
\begin{equation}
\frac{\|\bar u_{p+1}\|}{\|\bar u_p\|}\leq \gamma_{\hat h}<1,
\end{equation}
then the series is geometrically convergent.  The truncation error for order-$M$ approximation obeys an upper bound of the form
\begin{equation}
\epsilon_\gamma
\leq
\frac{\gamma_{\hat h}^{M+1}}{1-\gamma_{\hat h}}\|\bar u_0\|.
\label{eq:ch4_homotopy_truncation_bound}
\end{equation}
For the finite-difference Burgers computation, the ratio is controlled by the accumulated nonlinear deformation over the time window, which is given by
\begin{equation}
\bar\rho_{\hat h}=\bigO\left(|\hat h|\|\mathbb{D}_1\|\|\bar u_0\|t\right).
\label{eq:ch4_rho_homotopy_raw}
\end{equation}
As before, this expression contains derivative norms and therefore must be interpreted at physical resolution.  To this end, the authors in \cite{Bharadwaj2025_b} define a physically resolved homotopy Reynolds number parameter
\begin{equation}
\Rey_H:=
\frac{\|\bar u_0\|_\infty}{\bar U}
\frac{L\|\mathbb{D}_2\|_\infty}{\|\mathbb{D}_1\|_\infty}
\Bigg|_{\Delta x\sim\ell_{\rm phys}},
\label{eq:ch4_ReH}
\end{equation}
where $\bar U$ and $L$ are characteristic velocity and length scales and $\ell_{\rm phys}$ is the smallest scale that must be resolved.  For the normalized one-dimensional Burgers setting, $\ell_{\rm phys}\sim L/\Rey$, so
\begin{equation}
\Rey_H=\bigO(\Rey).
\end{equation}
The finite-time convergence condition becomes
\begin{equation}
\frac{|\hat h|}{2}\Rey_H t^*<1,
\qquad
 t^*=\frac{\bar U t}{L},
\label{eq:ch4_homotopy_finite_time_condition}
\end{equation}
or equivalently
\begin{equation}
t<t_{\rm NS},
\qquad
 t_{\rm NS}=\frac{L}{\bar U}\frac{2}{|\hat h|\Rey_H}.
\label{eq:ch4_tns}
\end{equation}
Thus the homotopy condition is not simply $\Rey_H<1$.  Larger nonlinearity can be admitted over shorter certified time windows. See also the right panel of Fig. \ref{fig:ch4_homotopy_schematic} where the scaling of this time is compared to the corresponding solution method by Carleman embedding.

After the lifted system is assembled, the compact time-marching QLSA of Section 5 is used.  With $N_g$ grid points, homotopy order $M$, time steps $\tau$, sparsity $s$, compact-LCU expansion parameter $\epsilon_{\rm LCU}$, quantum accuracy $\epsilon_Q$, and condition parameter $\kappa$, the end-to-end gate scaling stated in the homotopy paper is
\begin{equation}
\widetilde{\bigO}\left[
 s\epsilon_{\rm LCU}\log(N_gM^2\tau)
 \operatorname{polylog}\left(\frac{1}{\epsilon_Q},\kappa\right)
\right],
\label{eq:ch4_homotopy_complexity}
\end{equation}
under the stated input-access, sparsity, convergence, and postselection assumptions.  The output is an amplitude-encoded approximation to the truncated solution or selected observables, not a full classical reconstruction of all grid values.

Note finally, the most direct comparison is not between the Carleman order $C$ and the homotopy order $M$, because those variables count different objects.  A fairer finite-size comparison asks the following. For the same physical problem and a comparable lifted-dimension budget, which embedding reaches a prescribed error? For Carleman, one may count the symmetric lifted dimension
\begin{equation}
D_C^{\rm sym}=\sum_{k=1}^C {d+k-1\choose k},
\end{equation}
where $d$ is the physical state dimension.  For homotopy, the dimension is closer to
\begin{equation}
D_H\approx N_g(M+1)
\end{equation}
up to closure variables. 

\subsection{Quantum nonlinear processing unit (QNPU)}

Variational quantum algorithms offer another approach to solving nonlinear PDEs, without explicitly linearizing the governing equations. Lubasch et al.~\cite{Lubasch2020} introduced the Quantum Nonlinear Processing Unit (QNPU), which uses multiple copies of a quantum state to evaluate nonlinear functionals through quantum circuits. Consider a nonlinear evolution equation,
\begin{equation}
    \frac{\partial u}{\partial t}=Lu+\mathcal{N}(u),
\end{equation}
\begin{shaded}
\label{Box:QLSP}
\begin{center}
{\bf Box 9: Quantum linear-system problem and output model for variational methods}
\end{center}
\vspace{0.2cm}

\noindent
Let us consider again,  the one-dimensional viscous Burgers equation \eqref{eq:Burgers1d} without forcing term,
\begin{equation}
    \partial_t u+u\partial_xu=\nu\partial_{xx}u.
\end{equation}
After spatial discretization, the nonlinear convection term is
\begin{equation}
    \mathcal{N}({\bf u})
    ={\bf u}\odot(D_1{\bf u}),
    \qquad
    (D_1{\bf u})_j
    =\frac{u_{j+1}-u_{j-1}}{2\Delta x},
\end{equation}
where $\odot$ denotes elementwise multiplication. For illustration, consider four grid points, so that ${\bf u}=(u_0,u_1,u_2,u_3)^T$ with periodic boundary conditions.

\paragraph{Quantum representation and differentiation.}
A variational circuit prepares a normalized representation of the candidate solution ($\boldsymbol\theta$ is again a vector of rotation angles)
\begin{equation}
    |\psi(\boldsymbol{\theta})\rangle
    =U(\boldsymbol{\theta})|00\rangle
    =\sum_{j=0}^{3}\psi_j|j\rangle
    \quad\mbox{and}\quad
    {\bf u}=|{\bf u}|\boldsymbol{\psi}\,.
\end{equation}
Two identical copies of this state are prepared. On the second register, a quantum implementation of the discrete derivative is applied. For periodic boundaries, the derivative can be expressed using shift operators,
\begin{equation}
    D_1=\frac{S_+-S_-}{2\Delta x}
    \quad\mbox{with}\quad
    S_\pm|j\rangle=|j\mp1\bmod4\rangle\,.
\end{equation}
The linear combination of these two unitaries can be implemented probabilistically using an ancilla, producing the unnormalized successful branch
\begin{equation}
    \widetilde D_1|\psi\rangle
    =\Delta x D_1|\psi\rangle
    =\sum_j d_j|j\rangle,
    \qquad
    d_j=\frac{\psi_{j+1}-\psi_{j-1}}{2}.
\end{equation}

\paragraph{Nonlinear multiplication.}
The two 2-qubit registers now contain
$
    |\psi\rangle_A\otimes
    \widetilde D_1|\psi\rangle_B
    =\sum_{i,j}\psi_i d_j|i\rangle_A|j\rangle_B.
$
Applying bitwise CNOT gates from register $A$ (control) to $B$ (target) produces
$
    \sum_{i,j}\psi_i d_j
    |i\rangle_A|i\oplus j\rangle_B,
$
where $\oplus$ denotes bitwise addition modulo two. Conditioning on the second register being $|00\rangle_B$ at measurement retains only the terms with $i=j$:
\begin{equation}
    |\chi\rangle_A
    =\sum_j\psi_j d_j|j\rangle
    =\Delta x\sum_j\psi_j(D_1\psi)_j|j\rangle.
    \label{eq:qnpu_burgers}
\end{equation}
Here $|\chi\rangle$ denotes the unnormalized and correctly conditioned state. Its amplitudes encode now the nonlinear convection term, with $\mathcal{N}({\bf u})=(|{\bf u}|^2/\Delta x)\boldsymbol{\chi}$. The joint probability of successful derivative preparation and the measurement of $B$ in $|00\rangle_B$ gives a probability 
\begin{equation}
    p_{\mathrm{succ}}
    =\sum_j|\psi_jd_j|^2,
    \qquad
    \|\mathcal{N}({\bf u})\|^2
    =\frac{|{\bf u}|^4}{\Delta x^2}p_{\mathrm{succ}}.
\end{equation}

\paragraph{Variational solution of Burgers' equation.}
For an implicit Euler step, the candidate solution ${\bm u}_\theta$ is determined by minimizing the cost function
\begin{equation}
    C(\boldsymbol{\theta})
    =
    \|
    \underbrace{
    (I-\nu\Delta t D_2){\bf u}_\theta
    -{\bf u}^{n}
    }_{\text{linear}}
    +
    \underbrace{
    \Delta t\,\mathcal{N}({\bf u}_\theta)
    }_{\text{nonlinear}}
    \|^2.
    \label{eq:qnpu_burgers_cost}
\end{equation}
with the linear and nonlinear contributions which are marked in \eqref{eq:qnpu_burgers_cost}.
\end{shaded}
\noindent where $L$ is linear and $\mathcal{N}$ represents the nonlinear terms. In a variational solver, the solution at the next time step is represented by a parameterized quantum state,
\begin{equation}
    |u_\theta\rangle
    =\lambda_\theta U(\theta)|0\rangle^{\otimes n},
\end{equation}
where $\lambda_\theta$ accounts for the solution norm. The parameters are determined by minimizing a discretized PDE residual, for example,
\begin{equation}
    C(\theta)=
    \left\|
    \frac{u_\theta-u^n}{\Delta t}
    -Lu_\theta-\mathcal{N}(u_\theta)
    \right\|_2^2.
\end{equation}
The QNPU evaluates nonlinear contributions to variational cost functions by exploiting multiple copies of a quantum state. An example explaining the algorithm in more detail is provided in Box 9.

The QNPU construction provides the nonlinear contribution, including its norm and, through appropriate interferometric overlap measurements, its cross-terms with the linear residual. A classical optimizer updates the circuit parameters until the cost is minimized, yielding the approximate solution at the next time step.

We illustrated how nonlinear products can be handled within variational quantum PDE solvers without constructing a Carleman- or Koopman-type lifted evolution system. However, the method requires multiple state preparations, postselection, or interferometric measurements, as well as repeated classical optimization. In particular, the success probability of the nonlinear multiplication can decrease with system size, making end-to-end efficiency an important limitation. Finally, Table \ref{tab:other_linearization_methods} summarizes further complementary approaches at the end of this section.

\begin{table}[htbp!]
\centering
\caption{The main text discusses representative routes to treat nonlinear partial differential equation through linearization via Carleman, Koopman, and homotopy methods. This table summarizes complementary directions that have been explored in the literature towards the same end. We briefly outline the core mechanism, representative mathematical formulation and their main limitation.}
\label{tab:other_linearization_methods}
\small
\begin{tabularx}{\textwidth}{L{3.0cm}L{5.5cm}L{7cm}}
\toprule
Method & Core mechanism & Representative equation \\
\midrule
Newton--Kantorovich / quasilinearization
& Linearize the nonlinear residual about the current iterate using the Jacobian $J$; solve a linear correction problem at each iteration
& For a general problem $\mathcal{F}(u)=0$,
\[
\mathcal{F}(u_k+\delta u)\approx \mathcal{F}(u_k)+J(u_k)\,\delta u\,,\;\;
J(u_k)\,\delta u =-\mathcal{F}(u_k).
\]
\\ \\

Picard / fixed-point linearization
& Freeze the nonlinear coefficients using the previous iterate so that the next iterate solves a linear PDE
& For Burgers equation,
\[
\partial_t u^{(k+1)} + u^{(k)}\,\partial_x u^{(k+1)}
= \nu\,\partial_{xx}u^{(k+1)}.
\]
\\ \\

Perturbation / decomposition methods
& Expand the solution as a series and obtain a hierarchy of linear problems for successive corrections
& Write $u=\sum_{m=0}^{\infty} u_m$ such that each correction satisfies a linear problem of the form
\[
(\partial_t-L)u_m=S_m(u_0,\dots,u_{m-1}).
\]
\\

Exact nonlinear transformations
& Apply a particular change of variables to convert nonlinear PDE exactly into linear PDE; powerful but problem-specific
& For viscous Burgers equation this is the Cole-Hopf transsform
\[
u=-2\nu\,\partial_x \ln \phi
\quad \Longrightarrow \quad
\partial_t\phi=\nu\,\partial_{xx}\phi.
\]
\\

Normal-form / conjugacy transformations
& Seek new coordinates in which the dynamics are simpler or locally linear, typically near a fixed or bifurcation point
& With a near-identity change of variables $u=\Phi(v)$,
\[
\dot{v}=Av+\text{higher-order simplified terms},
\]
or, in the ideal local case,
\[
\dot{v}=Av.
\]
\\

Data-driven linearization
& Learn coordinates/observables in which the dynamics are approximately linear over the training regime
& With a lifting map $\Psi$,
\[
z=\Psi(u),
\qquad
\partial_t z \approx K z,
\]
or in discrete time
\[
z_{n+1}\approx K z_n.
\]
\\
\bottomrule
\end{tabularx}
\end{table}

\subsection{Quantum machine learning (QML)}
In this Subsection, we make some generic comments on quantum machine learning \cite{Biamonte2017}, while relegating more technical comments and details to Section 8. QML is at the intersection of quantum computing, machine learning and information science. Its simplest attribute is the use of quantum computers to accelerate or improve specific computational tasks in an otherwise classical learning algorithm. Examples include quantum linear algebra, quantum optimization, and quantum-assisted sampling. However, the central objective of QML is to exploit quantum-mechanical principles to develop algorithms for learning nonlinear correlations in data, classification, optimization tasks, pattern recognition, and the development of surrogate models for nonlinear dynamics (including fluid flows). 

At present, there is no convincing demonstration that QML universally outperforms classical machine learning on {\em practically relevant} datasets. A provable quantum advantage was, however, shown for a supervised classification task in \cite{Liu2021a}. QML faces the same obstacles we have discussed earlier, related to data loading, noise and decoherence, measurement problem, etc. Yet, among the likely advantages is the high-dimensional Hilbert spaces, potentially allowing more expressive representations of data. Because of the enormous size of the Hilbert space, the hope is to be able to identify patterns that are difficult to identify using conventional methods. Quantum systems may efficiently sample from certain probability distributions or solve particular optimization problems that are difficult for classical computers.

Among the most actively investigated approaches of QML is a hybrid quantum-classical learning architecture: a parameterized quantum circuit produces a quantum state whose parameters are adjusted through a classical optimization procedure to minimize a cost function. The quantum computer evaluates the cost function, while a classical computer updates the parameters. The quantum neural networks seek to construct quantum analogues of neural networks, using quantum circuits as trainable computational layers. They are potentially powerful but, because of the linearity of quantum mechanics,  they face challenges involving biases and weights, potentially limiting trainability and scalability. Entanglement can in principle generate correlations that cannot be represented by separable quantum states, providing useful computational resources for certain learning tasks, but this property remains to be exploited for any classical problem (see again Section 2). 

A further central point is, similar to classical machine learning (ML), the generalization property (or out-of-distribution learning) of a data-driven algorithm \cite{Taira2025}. Gil-Fuster et al. \cite{GilFuster2024} show that conventional statistical learning theory cannot satisfactorily explain the generalization properties of quantum neural networks, to give one specific example. 

Classical machine learning has achieved remarkable success because of advances in algorithms, data availability, and massively parallel GPU computing. This is in particular the case for fluid mechanics and turbulence \cite{Brunton2020}. Quantum machine learning is not expected to replace classical machine learning in the foreseeable future. Rather, it is more likely to develop as a complementary computational paradigm, potentially offering advantages for selected classes of problems.

From a physics perspective, the most interesting aspect of QML is that it treats quantum states not merely as physical objects to be simulated, but as computational representations in their own right.

There is also a deeper conceptual question: can the structure of quantum mechanics provide more efficient representations of certain classes of complex information than classical computation? This question remains open and is one of the principal motivations for ongoing research in this field. 

\subsection{QFlowS and other software packages} 

Beside the theoretical foundations of new quantum algorithms their actual implementation is important, addressing details to verify an algorithm's correctness and performance. They reveal the true capacity of the algorithm and the actual amount of resources needed in practical applications. Therefore, in the absence of fault-tolerant quantum devices that can simulate large problem sizes, classical simulators of quantum algorithms become extremely important. To this end, one of us has built a high performance parallel Quantum Flow Simulator called QFlowS~\cite{Bharadwaj2023}, which is a versatile tool that can be used to design, build and test new quantum algorithms by either constructing new quantum circuits from the gate level, or using a library of in-built quantum algorithms. Designed with a matrix-free approach, QFlowS can simulate circuits with up to 30 qubits and a few million gates. This is complemented with an in-built library of classical, computational fluid dynamics tools that can be readily used in conjunction with the quantum algorithms. Thus, QFlowS forms a useful test-bed for QCFD simulations and algorithm development. 

Freely available widespread quantum simulation software packages are IBM's Qiskit \cite{Qiskit2024}, Google's Cirq \cite{Cirq2026}, and Xanadu's  photonic quantum simulation software package Strawberry Fields \cite{Killorian2019}. In case of Qiskit and Circ, the Python source files can be transpiled for an implementation on real quantum devices.

\begin{figure}[htbp]
\centering
\includegraphics[keepaspectratio=true,width=1\columnwidth]{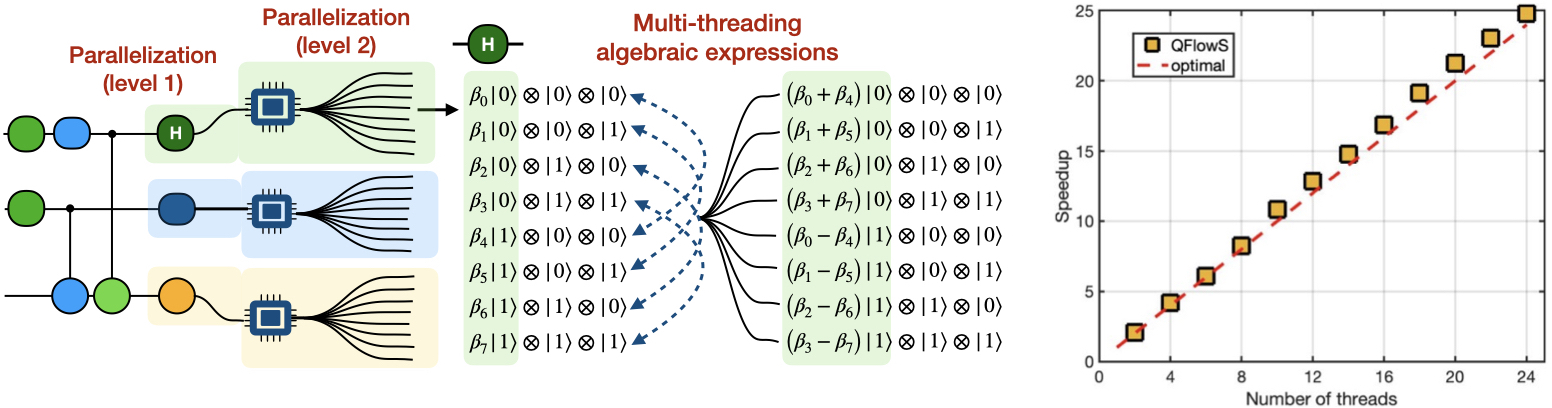}
\caption{(a) Represents the multi-level parallelization used by QFlowS for scalability. The quantum gates and circuits are treated as algebraic rules that are executed in parallel to update the quantum state. (b) depicts the corresponding OpenMP scaling performance of a 15-qubit QFT-inverse QFT circuit simulated
on NYU Greene, reproduced here from Ref.\cite{Bharadwaj2023,BharadwajQFlowS2024} for completeness. The data are
averaged over $Ns=8000$ shots and parallelized with 24 working threads. The size
of standard deviation lies within the ($\Box$) symbols.} 
\label{Fig_TNGeometry}
\end{figure}


\section{Lessons from quantum-inspired methods}

Quantum-inspired algorithms are classical computational algorithms which borrow concepts and frameworks from quantum states, quantum dynamics, or quantum algorithms. The algorithms are run on classical hardware. In view to fluid mechanics, these algorithms can be grouped into the following major approaches:
\begin{itemize}
\item {\em Tensor networks.} This method, which is borrowed from quantum many-particle physics \cite{Schollwoeck2011}, allows for a reduced representation of vector or scalar fields to solve partial differential equations \cite{Lubasch2018}. We will focus our discussion in this section on this point and discuss applications of tensor networks (TN) to fluid-mechanical problems \cite{Lubasch2020,Gourianov2022}. 
\item {\em Quantum-inspired optimization dynamics.} These methods translate quantum annealing processes into classical stochastic or deterministic dynamics, inspired for example by the dynamics of an Ising model, see also Subsection 4.2. The algorithms are typically NP-hard in terms of the complexity. One concrete example is the use of path-integral Monte Carlo to implement quantum annealing on a classical computer in ref. \cite{Martonak2002}. 
\item {\em Quantum-inspired machine learning models.} These algorithms apply fundamental concepts of quantum mechanics in classical computations, such as the Born rule, matrix product states and quantum feature constructions to learn distributions in generative and classify data in discriminative machine learning, respectively, see e.g. refs. \cite{Stoudenmire2016,Reyes2021}. We will discuss quantum machine learning models for fluid mechanical problems in Section 8. 
\end{itemize}
In the following, we limit our discussion to the first of the three points, tensor network and their application for fluid flow problems. 

\begin{figure}[htbp]
\centering
\includegraphics[keepaspectratio=true,width=0.75\columnwidth]{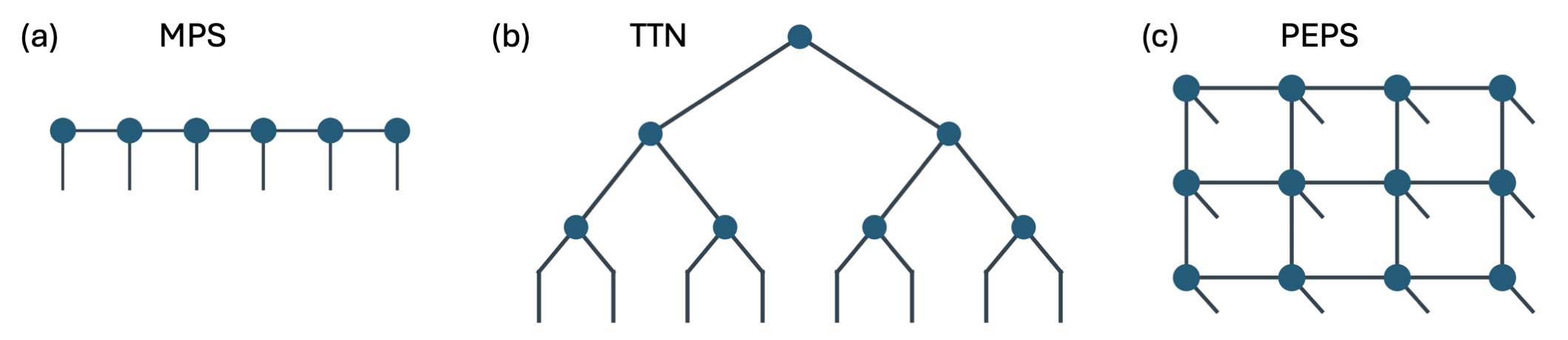}
\caption{Different tensor network geometries. Circles represent tensors, lines with open end free indices; lines connecting circles stand for index cntractions. (a) Matrix Product State (MPS). (b) Tree tensor network (TTN). (c) Projected entangled pair states (PEPS).}
\label{Fig_TNGeometry}
\end{figure}

\subsection{Tensor networks}
\subsubsection{Different tensor network configurations}
Instead of storing every single entry of a giant multi-dimensional array—which would require memory that grows exponentially with the size of the array, tensor networks factor the data into smaller tensor that are contracted. Several different configurations of the tensor network are possible. The most important ones are the following:
\begin{itemize}
\item {\em Matrix product states} (MPS) which are also known as tensor trains in applied mathematics. Arrange tensors along a one-dimensional chain. They allow efficient contraction and systematic SVD-based compression. Their indices can represent spatial locations, variables, or resolution levels. If the ends of an MPS are connected to form a closed loop then they are termed periodic MPS. 

\item {\em Tree tensor networks} (TTN) which are also known as hierarchical Tucker representations in mathematics. Organize tensors in a branching hierarchy without loops. They efficiently represent hierarchical correlations and support recursive decomposition and contraction.

\item {\em Projected entangled pair states} (PEPS). Connect tensors on two- or higher-dimensional lattices. They naturally represent correlations in several spatial directions, but tensor contraction is generally much more demanding than for chains or trees.

\item {\em Multiscale entanglement renormalization ansatz} (MERA). Combine hierarchical coarse-graining with disentangling transformations between neighboring regions. They capture correlations across multiple scales and allow efficient local calculations through their isometric structure.
\end{itemize}
Note that the network geometry describes the tensor connectivity, which need not match the physical geometry of the underlying field. Figure \ref{Fig_TNGeometry} summarizes the three most important ones, MPS, TTN, and PEPS. More practical details on TNs are found in ref. \cite{Orus2014}.

\subsubsection{Matrix product states for velocity field representations}
The majority of tensor network applications to (turbulent) fluid flows use MPS. The restructuring of a velocity field on a grid is explained in Box 10 in detail for a simple two-dimensional example. Here, the MPS indices will represent different resolution levels. 

\begin{shaded}
\label{Box:ExampleMPS}
\begin{center}
{\bf Box 10: Matrix product state expansion of a velocity field}
\end{center}
\vspace{0.2cm}

\noindent
The basic idea of an MPS expansion of a discretized velocity field $u(x,y)=u_{jk}$ for $j,k=1,...,8$ is explained in the following. The first step is to rearrange the two-dimensional $8\times 8$ grid into nested $4\times 4\times 4$ grid blocks at different grid resolutions. The three different resolution levels are seen in panel (a) of the figure below. Write the indices $j$ and $k$
\[j=4a_1+2a_2+a_3,\qquad k=4b_1+2b_2+b_3, \]
and define for $n=1,2,3$
\[
\omega_n=a_n+2b_n,\qquad \omega_n\in\{0,1,2,3\}.
\]
\begin{center}
\includegraphics[keepaspectratio=true,width=0.9\columnwidth]{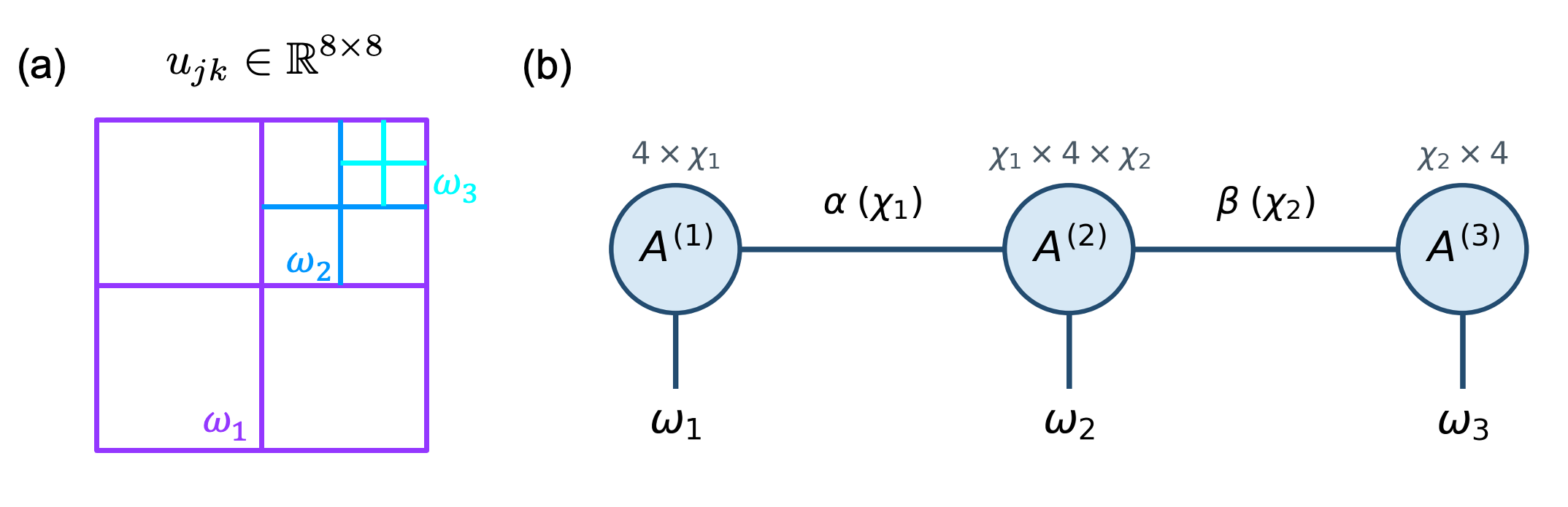}
\end{center}
\vspace{0.2cm}
The indices $a_1$, $a_2$, and $a_3$ select the $4\times 4$ block, the $2\times 2$ block, and the point inside that block with respect to the $x$--coordinate. The same holds for $b_1$, $b_2$, and $b_3$ in $y$--direction. Thus, we reshape in two steps
\[ u_{jk}=T_{\omega_1\omega_2\omega_3}=M^{[1]}_{\omega_1(\omega_2\omega_3)} \in \mathbb{R}^{4\times 16}\,.\]
Compute the singular value decomposition (SVD) of the matrix, $M^{[1]}=P_1\Sigma_1 Q_1^T$ to obtain 
\[ M^{[1]}_{\omega_1(\omega_2,\omega_3)}\approx\sum_{\alpha=1}^{\chi_1} A^{[1]}_{\omega_1 \alpha} B_{\alpha\omega_2\omega_3} \qquad\mbox{with}\quad A^{[1]}=P_1,\;B=(\Sigma_1 Q_1^T)\,.\]
A single cut through a tensor, i.e., a bi-partition, is also denoted as a {\em Schmidt decomposition}. We continue with a further cut. To this end, a subsequent SVD is done for $B\in \mathbb{R}^{4\times \chi_1\times 4}$, which is reshaped to $M^{[2]}\in \mathbb{R}^{4\chi_1\times 4}$ first. This gives $M^{[2]}=P_2\Sigma_2 Q_2^T$ to obtain finally
\begin{equation} 
u_{jk}\approx M^{[2]}_{\alpha(\omega_2 \omega_3)}\approx\sum_{\alpha=1}^{\chi_1} \sum_{\beta=1}^{\chi_2}A^{[1]}_{\omega_1 \alpha} A^{[2]}_{\alpha \omega_2 \beta} A^{[3]}_{\beta \omega_3} \qquad\mbox{with}\quad A^{[2]}=P_2,\;A^{[3]}=(\Sigma_2 Q_2^T)\,.
\end{equation}
This is the MPS expansion of the velocity field. The dimensionalities of the three lower-rank tensors are $A^{[1]}\in \mathbb{R}^{4\times \chi_1}$, $A^{[2]}\in \mathbb{R}^{\chi_1\times 4\times \chi_2}$, and $A^{[3]}\in \mathbb{R}^{\chi_2\times 4}$ as graphically illustrated in panel (b) of the figure. With the {\em bond dimensions} $\chi_1=\chi_2=4$ the decomposition is exact. When singular values in the diagonal matrices $\Sigma_1$ and $\Sigma_2$ are close to zero, and can thus be neglected, the bond dimensions get smaller than 4. With $\chi_i\le 3$ the number of stored velocity field values is $N_{\rm MPS}=4\chi_1+4\chi_1\chi_2+4\chi_2 < 64$, thus giving a sparser representation of velocity $u_{jk}$. It is also seen that the MPS could be further refined if we would include further refinement levels of the computational mesh.   
\end{shaded}
Gourianov et al. \cite{Gourianov2022} considered a specific MPS expansion for the free decay of a three-dimensional Taylor-Green vortex (TGV) in a cubic domain with periodic boundary conditions on all faces. Differently to what we explained in Box 10, the successive grid refinement stopped at the first level which is known as a bipartition or Schmidt decomposition. The components of a three-dimensional velocity field on a grid with $2^N$ points in each space direction are re-written as follows,
\begin{equation}
{\bm u}({\bm r}_q,t) = \sum_{i=1}^3 u_i({\bm r}_q,t) {\bm e}_i \quad\rightarrow\quad u_i({\bm r}_q,t)\approx \sum_{\alpha=1}^{d(n)} \lambda_{\alpha}R_\alpha({\bm X}_k,t)f_\alpha({\bm x}_l,t)
\label{eq:schmidt}
\end{equation}
with ${\bm r}_q={\bm X}_k+{\bm x}_l$. Here, ${\bm X}_k$ represents the coarse grid with $2^n$ and ${\bm x}_l$ the fine grid with $2^{N-n}$ points in each space direction. The expansion fields $R_\alpha$ and $f_\alpha$ are orthonormal with respect to index $\alpha$. The expansion coefficients $\lambda_1\ge \lambda_2 \ge \lambda_3 \ge... \ge\lambda_{d(n)}$ are ordered up to the {\em Schmidt number} $d(n)$, the truncation threshold which should be considered as a measure of the strength of the interscale correlations. Equation \eqref{eq:schmidt} approximates thus the velocity field components in an orthonormal and time-dependent basis that is capable to include the correlated coherent flow structures. This implies a time-dependent Schmidt number $d(n,t)$ which equals a bond dimension $\chi_n(t)$, see again Box 10. For the TGV, the authors reported a data compression by a factor of 25 for a DNS with $256^3$ grid points which gave an approximation $L_2$ error of 3.8\% in comparison to an under-resolved DNS at same resolution that led to 15\%. This clearly underlines the potential of sparse MPS representations for fluid flow simulations.   

\begin{figure}[htbp]
\centering
\includegraphics[keepaspectratio=true,width=0.95\columnwidth]{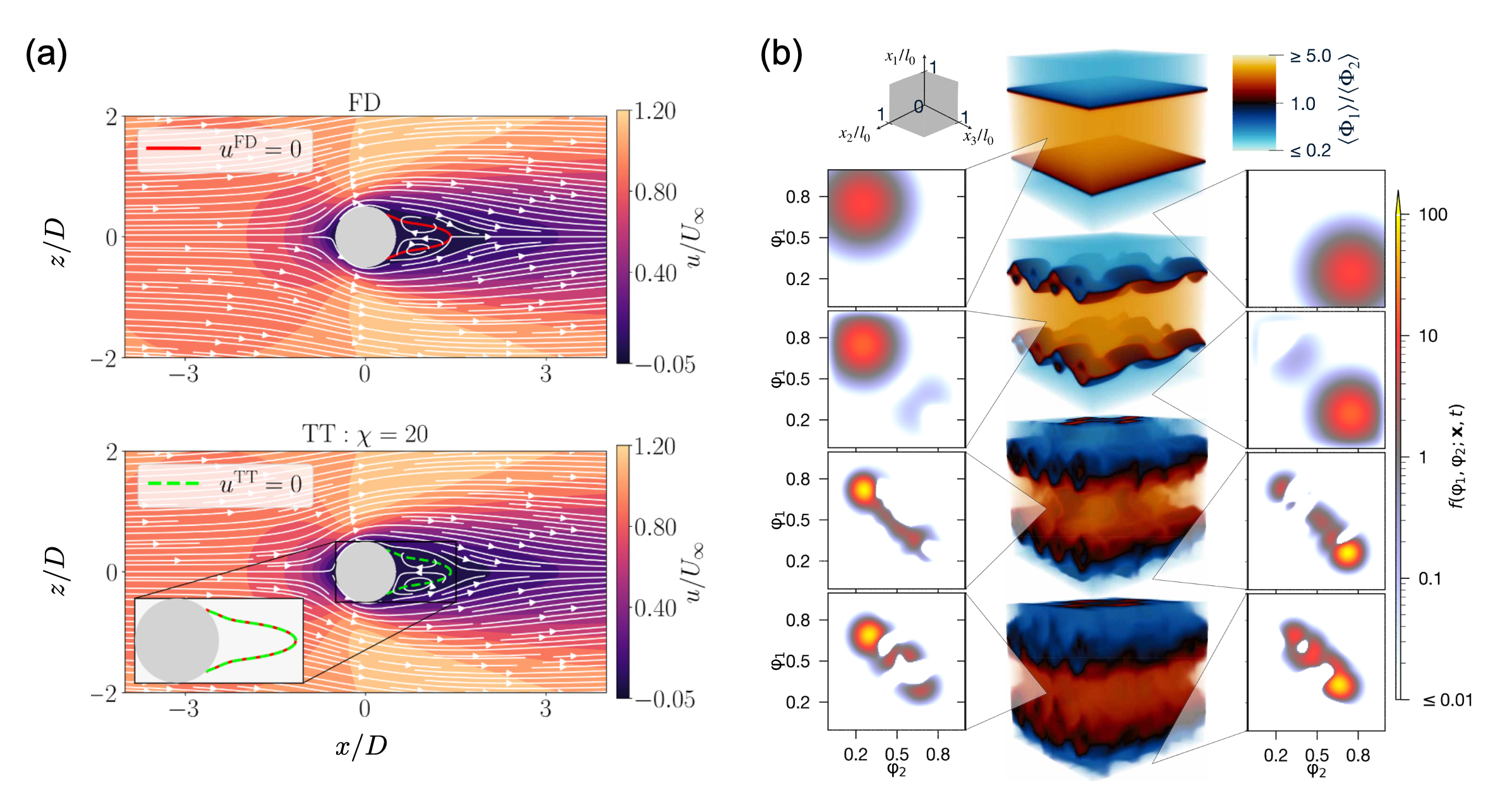}
\caption{Applications of quantum-inspired methods for fluid flow simulations. (a) Flow past a cylinder of diameter $D$. The top panel shows the result of a finite-difference method, the bottom panel that of a tensor train (TT) or MPS method with a bond dimension of up to $\chi=20$. The zero velocity line is highlighted in the top figure as solid red line, and compared with the dashed green line in the quantum-inspired method. This figure is adapted from ref. \cite{Vanhulst2026}. (b) Turbulent mixing layer simulated by a TN. The midcolumn of (b) shows the mixing of two scalar species $\varphi_1$ and $\varphi_2$ progressing with time from top to bottom. The contour plots to the left and right show the corresponding joint probability density function $p(\varphi_1,\varphi_2,{\bm x}_0;t)$ at two different spatial points ${\bm x}_0$ which are indicated. The figure is adapted from ref. \cite{Gourianov2025}.}
\label{Fig_TNApp}
\end{figure}

\subsection{Fluid turbulence application cases}
Quantum-inspired TN-based fluid flow simulations have been also applied to use cases which are more complex than a decaying TGV. In this subsection, we will provide a few further examples. The extend the application to problems in higher-dimensional spaces, such as for so-called PDF methods in turbulent mixing and combustion, and to more complex geometries, such as steady and transient flows past cylinders. Figure \ref{Fig_TNApp}(a) shows a comparison of the flow past a cylinder at a Reynolds number $Re=UD/\nu$ with inflow velocity $U$ and cylinder diameter $D$. The two panels compare a standard finite-difference method with a quantum-inspired simulation. The MPS expansion has to be extended to the curvilinear coordinates to accurately model the no-slip boundary at the cylinder surface and to resolve the formation and detachment of the boundary layers. The accuracy reported in ref. \cite{Vanhulst2026} was 0.3\% for the fields compressed by a factor of 20 and the discretized differential operators up to a factor of 1000.  

Panel (b) of Fig. \ref{Fig_TNApp} displays results from an application of MPS-based simulations to a turbulent mixing problem in a 3D layer. The problem is solved by a Fokker-Planck equation for the 5+1-dimensional PDF $p(\varphi_1,\varphi_2,x,y,z;t)$ that characterizes the spatio-temporal evolution of the distributions of two scalar species. A 6-dimensional problem would not be solvable by a classical algorithm. It is the significant compression by a factor of to $10^6$ that opens door for a numerical treatment of the turbulent process. Both examples underline the necessity of sparse representations of the involved flow fields, which are obtainable with this class of quantum-inspired algorithms.


\section{How to learn flow dynamics with quantum computers?}
In the last section, we presented quantum algorithms that solve fluid flow problems, including turbulent flows. In the following, we will shift our perspective by turning to QML, machine learning based on quantum systems \cite{Biamonte2017}. Similarly to classical ML, these algorithms are developed to classify data, approximate high-dimensional nonlinear functions in regression tasks, predict dynamical evolutions from sequential data or generate new synthetic data from learned distributions \cite{Hinton2012,LeCun2015,Jordan2015}. Generally, we can distinguish between {\em discriminative} and {\em generative} ML. Machine learning can also be classified into unsupervised, semi-supervised, and supervised methods, where the latter two require (typically large amounts of) training data \cite{Brunton2020}. They have found their way into many fluid dynamical applications \cite{Pandey2020a}, in particular turbulence modeling and flow control, as discussed in refs. \cite{Duraisamy2019,Brunton2020,Beck2021}. Machine learning has become a ``part of a regular tool box to study fluid mechanics`` as quoted in ref. \cite{Taira2025}. 

In the meantime, almost each of the classical ML methods has its counterpart on the quantum algorithm side, which we will not review in full depth in the present work, see e.g. \cite{Delgado2025}. The deep convolutional neural networks, that are used in the majority of classical ML methods, are then replaced by parametric quantum circuits in QML. They can obtain a remarkable expressive power \cite{Benedetti2019}. Here, our focus is on a few specific QML application routes to fluid turbulence. This will include (i) quantum kernel methods to solve partial differential equations, (ii) time series prediction by quantum reservoir computing and (iii) quantum generative methods. It will be seen that some of the chosen QML algorithms are still in their infancy; nevertheless, we will discuss these methods as we see application potential in the near future.

Before moving on into a detailed discussion, it should be mentioned here that several quantum computing applications to fluid flows exist, which are inspired by supervised ML or unsupervised classical data reduction techniques: This includes for example a recent coherent vortex detection method from quantum simulation of fluid flows without the need to reconstruct the whole velocity field; it is termed quantum vortex detection (QVD) \cite{Williams2025}. Their approach is based on a sliding window and quantum Fourier analysis for quantum feature extraction in a stream of data with a specified quantum circuit that is inspired by convolutional neural networks.      
\subsection{Quantum kernel methods}
Kernel methods map inputs ${\bm a}$ into a higher-dimensional feature space by a feature map $\varphi({\bm a})$ to compare or classify the data. This is done by a kernel which is based on a scalar product in the feature space, e.g. as
\begin{equation}
k({\bm a},{\bm a}')= \langle \varphi({\bm a}), \varphi({\bm a}')\rangle\,.
\label{kerneltrick}
\end{equation}
The evaluation of this scalar product in the high-dimensional feature space would be very costly; however, it is not necessary, since the evaluation of the kernel, the left hand side of \eqref{kerneltrick}, can be done with the original lower-dimensional data with the kernel. This is known as the {\em kernel trick} \cite{Scholkopf2001}. The quantum version of the kernel method generates a feature vector of the original data ${\bm a}$ as follows,
\begin{equation}
\varphi({\bm a})= U({\bm a})|0\rangle\,,
\end{equation}
such that
\begin{align} 
k({\bm a},{\bm a}')= \big |\langle \varphi({\bm a})|\varphi({\bm a}')\rangle\big |^2 &= \big |\langle 0|U^{\dagger}({\bm a}) U({\bm a}')|0\rangle\big |^2\nonumber\\
&=\langle 0|U^{\dagger}({\bm a}') U({\bm a})|0\rangle\langle 0|U^{\dagger}({\bm a}) U({\bm a}')|0\rangle\,.
\label{kerneltrick1}
\end{align}
We have used the unitarity and $|0\rangle\langle 0|=\mathbb{I}$. Again the kernel probes the similarity between the feature vectors. Now it is done by determining the overlap of both feature vectors, which is defined by the squared magnitude of the scalar product \cite{Schuld2019}. The vectors $\varphi({\bm a})$ are now elements of a high-dimensional Hilbert space ${\cal H}$, the quantum feature Hilbert space. The last term in \eqref{kerneltrick1} states that the evaluation becomes a Hadamard test, which we discussed already in Subsection 5.3.2. 

Let us illustrate the application by one example. The quantum kernel method was used to solve nonlinear (ordinary) differential equations as a regression task \cite{Paine2023}. Their concrete example was a one-dimensional nonlinear Duffing oscillator, which is used as a reduced order model for fluid structure interactions, such as flow-induced vibrations. The model can compactly written as $u''(t)={\cal N}[u(t),t]$ with a second-order derivative, a nonlinear functional ${\cal N}$ of the solution $u(t)$ and the initial conditions $u(t_0)$ and $u'(t_0)$. The unknown solution $u(t)$ is approximated by an expansion of the kernel,
\begin{equation}
u(t)\approx a k(t_0,t)+ b \frac{\partial k(t_0,t)}{\partial t}+ \sum_j c_j \frac{\partial^2 k(t_j,t)}{\partial t^2} + \sum_j d_j k(t_j,t) + e\,,
\label{kerneltrick2}
\end{equation}
where $a, b, c_j, d_j$ and e are weights to be selected from a training process, such that the right hand side ${\cal N}$ matches $u''(t)$. Here, $t_0$ is the initial time and $\{t_j\}>t_0$ is a set of collocation (or training) points. The first and second term of $\eqref{kerneltrick2}$ enforce the two initial conditions $u(t_0)$ and $u'(t_0)$. Following from \eqref{kerneltrick1}, we calculate the first-order derivative of the kernel by product rule as follows,
\begin{align} 
\frac{\partial k(t,t')}{\partial t} =
\langle 0|U^{\dagger}(t') \frac{d}{dt}U(t)|0\rangle\langle 0|U^{\dagger}(t) U(t')|0\rangle+
\langle 0|U^{\dagger}(t')U(t)|0\rangle\langle 0|\frac{d}{dt}U^{\dagger}(t) U(t')|0\rangle
\label{kerneltrick3}
\end{align}
The generalization to higher-order derivatives is straight forward. All the kernel derivative terms can again be evaluated by modified Hadamard tests. The weight coefficients in \eqref{kerneltrick2} are then classically optimized to minimize the residual $R=u''(t)-{\cal N}[u(t),t]$. The nonlinearity of the dynamical system generates a nonconvex optimization problem. The learning task is a {\em support vector regression} algorithm, i.e., in the same family as support vector machines for finding a decision hyperplane for classification in a high-dimensional feature space \cite{Scholkopf2001}.   

\subsection{Quantum reservoir computing}
\subsubsection{Basics of reservoir computing models}
Reservoir computing (RC) is a ML framework to process sequential data without knowing or solving the underlying equations of motion. RC models treat input-output problems \citep{Jaeger2004,Tanaka2019,Pandey2020a}. From a machine learning perspective, RC models belong to the class of {\em recurrent neural networks} and typically consist of three fundamental building blocks. The {\em input layer} with the external input data ${\bm a}^{\rm in}\in \mathbb{R}^{N_{\rm in}}$ is mapped into the reservoir with state vector ${\bm r}\in \mathbb{R}^{N_r}$; the central element is the {\em reservoir network}, a high-dimensional black box with an internal iteration dynamics. In the {\em output layer}, the updated reservoir state is mapped back to external data ${\bm a}^{\rm out}\in \mathbb{R}^{N_{\rm out}}$. The three essential building blocks of RC models are sketched in Fig. \ref{Fig_RC}.
\begin{figure}[htbp]
\centering
\includegraphics[keepaspectratio=true,width=0.75\columnwidth]{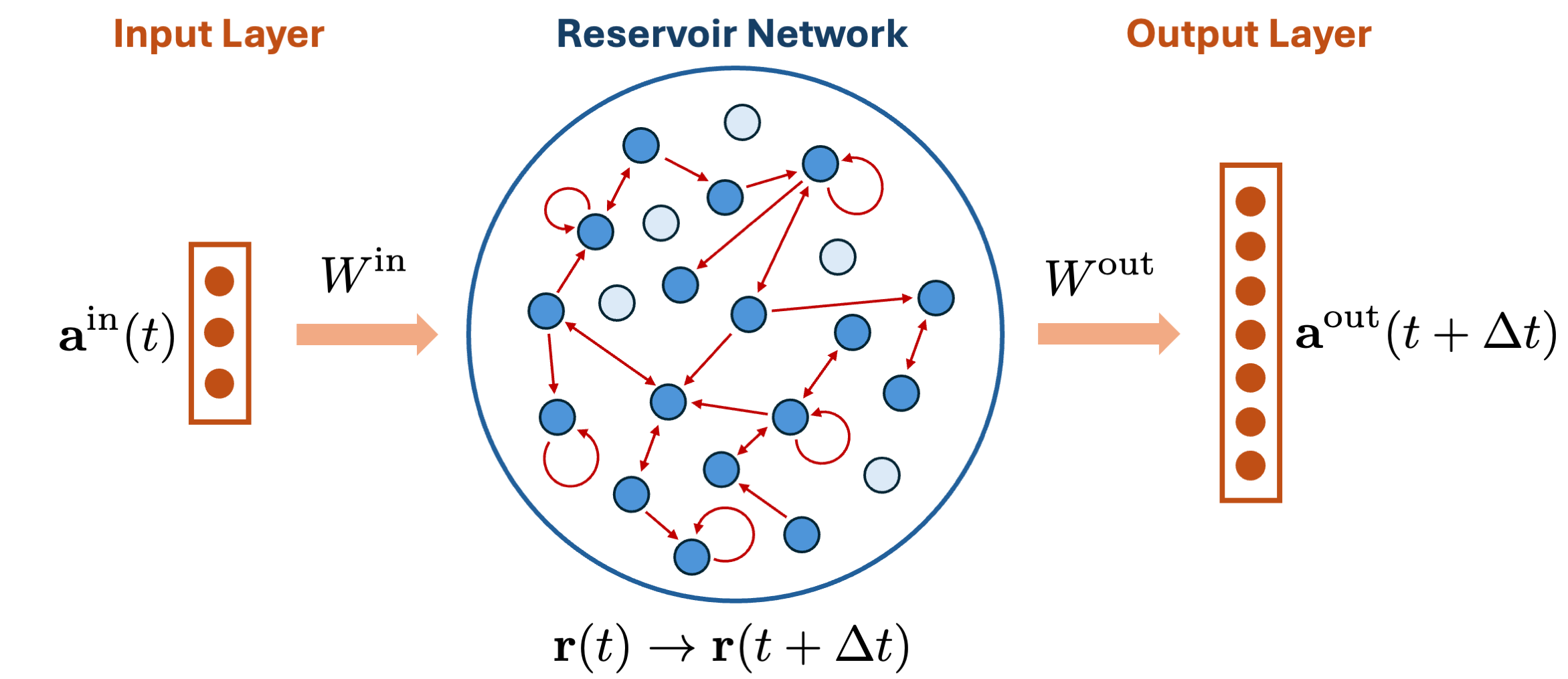}
\caption{Basic composition of a (classical) reservoir computing model. The vector ${\bm a}^{\rm in}\in \mathbb{R}^{N}$ of the input layer is mapped to the reservoir state ${\bm r}\in \mathbb{R}^{N_r}$ by an input matrix $W^{\rm in}\in \mathbb{R}^{N_r\times N_{\rm in}}$. The reservoir state ${\bm r}$ is updated by an internal dynamics and then mapped back to the vector ${\bm a}^{\rm out}\in \mathbb{R}^{N_{\rm out}}$ of the output layer by the (optimized) output matrix $W^{\rm out}\in \mathbb{R}^{N_{\rm out}\times N_r}$. The reservoir is a sparse network with differently connected nodes. Active nodes are colored in deeper blue. The node connections in the reservoir are characterized by the reservoir matrix $W^r\in \mathbb{R}^{N_r \times N_r}$.}
\label{Fig_RC}
\end{figure}

\begin{shaded}
\label{Box:ExampleNSE}
\begin{center}
{\bf Box 11: Navier-Stokes equations in Fourier space}
\end{center}
\vspace{0.2cm}

\noindent
The three-dimensional Navier-Stokes equations in a periodic domain $[0,L]^3$ can be converted into a system of coupled ordinary differential equations (ODE) with a quadratic nonlinearity when applying an expansion into discrete Fourier modes and truncating at a finite maximum wavenumber subsequently. The latter is the typical form of a dynamical system. We start from Eq. \eqref{eq:incompressibility} together with the incompressibility condition in Section 1. The admissible wavevectors are
\begin{equation*}
    \bm{k}=\frac{2\pi}{L}\bm{n},
    \qquad
    \bm{n}\in\mathbb{Z}^3.
\end{equation*}
We expand velocity, pressure, and forcing in Fourier series:
\begin{align*}
    \bm{u}(\bm{x},t) =\sum_{\bm{k}}{\bm{u}}({\bm k},t)
    e^{i\bm{k}\cdot\bm{x}},
    \quad
    p(\bm{x},t) =\sum_{\bm{k}}p({\bm{k}},t)
    e^{i\bm{k}\cdot\bm{x}},
    \quad \text{and}\quad 
    \bm{f}(\bm{x},t)
    =\sum_{\bm{k}}{\bm{f}}({\bm{k}},t)
    e^{i\bm{k}\cdot\bm{x}}.
\end{align*}
Since the velocity field \(\bm{u}\) is real-valued, ${\bm{u}}({-\bm{k},t)=\bm{u}}^*(\bm{k},t)$. Spatially derivatives act diagonally in Fourier space and the incompressibility condition becomes an algebraic relation, ${\bm k}\cdot {\bm u}({\bm k},t)=0$. The Fourier modes of the pressure field are eliminated by the solution of the Poisson equation, which turns into an algebraic problem for the given setup. The nonlinear convection term ${\bm u}\cdot {\bm \nabla}{\bm u}$ and the pressure gradient term are summarized in a convolution sum that couples Fourier modes which satisfy the triad condition   
\begin{equation*}
    \bm{p}+\bm{q}=\bm{k}\,.
\end{equation*}
We introduce the Fourier-space Leray projector
\begin{equation*}
    P(\bm{k})
    =\mathbb{I}-\frac{\bm{k}\bm{k}^{\mathsf{T}}}{k^2}\,,
    \label{eq:leray_projector}
\end{equation*}
which satisfies $P(\bm{k})\bm{k}=0$ and $P(\bm{k}){\bm{u}}({\bm{k}})={\bm{u}}({\bm{k}})$ and thus re-establishes incompressibility. The resulting system of ODEs is given 
\begin{equation}
    \frac{d{\bm{u}}({\bm{k}},t)}{dt}
    =-\nu k^2 {\bm{u}}({\bm{k}},t)
    -i\bm{P}(\bm{k})
    \sum_{\bm{p}+\bm{q}=\bm{k}}
    \left(\bm{k}\cdot {\bm{u}}({\bm{p}},t)\right)
    {\bm{u}}({\bm{q}},t)
    +\bm{P}(\bm{k}){\bm{f}}({\bm{k}},t).
    \label{eq:projected_NS}
\end{equation}
These are the Navier-Stokes equations reformulated as a nonlinear dynamical system \eqref{dyn1}. Each Fourier mode for a given ${\bm k}$ of each field component is a degree of freedom. If we truncate, the discrete Fourier transformation to $k_i\in [-\frac{N}{2},\frac{N}{2}]$ then we obtain a number of degrees of freedom of $N_{\rm dof}=6N^3$ for the three velocity and forcing fields. They are summarized in the vector ${\bm a}$ (see main text).      
\end{shaded}

Any reservoir should satisfy some essential properties, as discussed for example in \citep{Mujal2021}. These are:
\begin{itemize}
\item {\em Rich spatial or temporal behavior} of the reservoir. This property is, for example, obtained by high-dimensional reservoir networks with neuron numbers $N_r\gg \{N_{\rm in}, N_{\rm out}\}$. While the spatial behavior relates to large neuron networks and multi-qubit parametric quantum circuits in the quantum case, the temporal behavior is connected to time-multiplexed RC models.
\item Contraction property of the reservoir. This property guaranties a {\em fading memory} that is required to learn sequential data.
\item Fading memory is connected to the {\em echo state property}, which guaranties that the RC model forgets the initial conditions in the limit of an infinite input sequence \cite{Yildiz2012}. RC models with this property are thus often termed echo state networks (ESN).
\item {\em Nonlinearity} of the reservoir computing model. For a nontrivial data processing, the reservoir dynamics should contain a nonlinear activation. We will come back to this point in the quantum reservoir computing case, since the dynamics of a closed quantum system is intrinsically linear and unitary, as we have discussed before.
\item {\em Universality} stands for the ability of the RC model to approximate the (nonlinear) dynamics of a broad class of systems with arbritrary precision \cite{Sannia2024}.
\end{itemize}
In view of the applications in fluid mechanics, the task of reservoir computing models is to predict or reconstruct the time evolution of a nonlinear fluid dynamical system with $N_{\rm dof}$ degrees of freedom (dof). This can be a (turbulent) fluid flow or a Galerkin model that approximates a (turbulent) fluid flow. It is generally described by a set of coupled nonlinear ordinary differential equations. A prominent example is the truncated set of nonlinear ordinary differential equations for the individual Fourier modes of a (turbulent) velocity field, ${\bm u}({\bm k},t)$ with wavevector ${\bm k}$, which is obtained from the Navier-Stokes equations after a Fourier transformation, see Box 11. These Fourier modes form then the $N_{\rm dof}$-dimensional vector ${\bm a}(t)$; the dynamical systems is then given in time-continuous form by
\begin{equation}
\frac{d {\bm a}(t)}{dt}={\bm G}({\bm a}(t), t, R_1, R_2, ...), \quad {\bm a}(0)={\bm a}_{0}\,,  
\label{dyn1}
\end{equation}
with system parameters $R_1$, $R_2$, such as the Reynolds or Rayleigh number, $Re$ and $Ra$. In time-discrete form the system reads 
\begin{equation}
{\bm a}(t+\delta t)={\bm a}(t)+\delta t\, {\bm G}({\bm a}(t),t, R_1,R_2, ...)\quad \mbox{with}\quad  t = 0, \delta t,2 \delta t,... 
\end{equation}
See again Fig. \ref{Fig_RC}. The processing of time series data requires a recurrence of the reservoir, i.e., the reservoir state vector should satisfy 
\begin{equation}
{\bm r}_{\rm ESN}(t+\Delta t)={\bm F}({\bm r}_{\rm ESN}(t), {\bm a}^{\rm in}(t)) \quad \mbox{with}\quad {\bm r}_{\rm ESN}\in \mathbb{R}^{N_r}, \; {\bm a}^{\rm in}\in \mathbb{R}^{N_{\rm in}}\,, 
\end{equation}
with a short-term memory that is connected to the echo state property. This is a fundamental difference to the information processing in so-called {\em Extreme Learning Machines} (ELM), see e.g. \cite{Mujal2021}, which satisfy the simpler relation
\begin{equation}
{\bm r}_{\rm ELM}(t)={\bm F}({\bm a}(t))\,. 
\end{equation}
Extreme Learning Machines are solely driven by the input, which can be used for classification and regression tasks, but also for dynamics prediction tasks. In other words, ELMs are the memoryless limit of ESNs. Note that $\Delta t\ge \delta t$; while the latter is the numerical integration time step of the dynamical system, the former is a prediction time step of the RC model. We will come back to this point when discussing open-loop and closed-loop scenarios of RC.

The input ${\bm a}^{\rm in}(t)\in \mathbb{R}^{\rm N_{\rm in} }$ at a time instant $t$ is passed to the reservoir via the input weight matrix $W^{\rm in}\in \mathbb{R}^{\rm N_r\times \rm N_{\rm in}}$, which is an initially fixed, random matrix.
The update rule for the reservoir is given by
\begin{align}
	\label{eq:rcm_activation}
	{\bm r}(t+\Delta t)= \underbrace{(1-\varepsilon){\bm r}(t)}_{\rm Linear\; Memory} + \underbrace{\varepsilon\tanh\left[W^{ \rm in}{\bm a}^{\rm in}(t) + W^{\rm r} {\bm r}(t)+{\bm b}\right]}_{\rm Nonlinear\; Activation}\,.
\end{align}
This relation holds for the training phase. At each iteration of this phase, we insert the training data vector ${\bm a}^{\rm in}(t)$.  The right hand side of the time-discrete update rule comprises two terms, a linear memory term and a nonlinear activation term with an additional bias vector ${\bm b}$ (which breaks symmetries). Both terms are blended by a leaking rate $0\le \varepsilon \le 1$. The leaking rate, the tanh($\cdot$), and the initial conditions assure that the state is confined to $\left[-1,1\right]^{N_{\rm r}}$. Frequently ${\bm a}^{\rm in}(t+\Delta t)$ used in the nonlinear activation term of Eq. \eqref{eq:rcm_activation}. This update rule includes an  external forcing by the inputs ${\bm a}^{\rm in}(t)$ as well as a self-interaction with the past instance ${\bm r}(t)$. The quadratic reservoir weight matrix $W^{\rm r}\in \mathbb{R}^{\rm N_{\rm r}\times \rm N_{\rm r}}$ blends the state dimensions, while the nonlinear hyperbolic tangent $\tanh\left(\cdot\right)$, applied to each component of its argument vector.  The reservoir weight matrix $W^{\rm r}$ is again a random matrix and fixed during the training and testing. 

Finally, the updated reservoir state ${\bm r}(t+\Delta t)$ is mapped via the output matrix $W^{\rm out}\in \mathbb{R}^{\rm N_{\rm out}\times N_{\rm r}}$ to the output ${\bm a}^{\rm out}(t+\Delta t)\in \mathbb{R}^{\rm N_{\rm out}}$
\begin{equation}
	\label{eq:rcm_out}
	{\bm a}^{\rm out}(t+\Delta t)=W^{ \rm out} {\bm r}(t+\Delta t).
\end{equation}
RC models are trained with respect to the output layer only. The optimal output matrix $W^{\ast {\rm out}}$ is obtained by a ridge regression (rr) applying a Tikhonov regularization with a parameter $\gamma_{\rm rr}$, see e.g. \cite{Pfeffer2022}. Even though the training does not require costly backpropagation, the hyperparameters of the RC model have to optimized, either by a grid search or by Bayesian optimization. The hyperparameters are: (i) the number of neurons $N_r$, (ii) the reservoir density, i.e., the number of active nodes, $D_r$, (iii) the spectral radius $\rho(W^r)$, (iv) the leaking rate $\varepsilon$, and (v) the Tikhonov regularization parameter $\gamma_{\rm rr}$. Furthermore, each learning task should be realized over several independent realizations of $W^r$ \cite{Viehweg2023}. 

RC models can be run in different operation modes \citep{Lukosevicius2023}. As we state earlier, the goal is to predict the dynamics of a classical or quantum system without explicitly solving the underlying equations of motion (as discussed in Section 5). These are:
\begin{itemize}
\item {\em Open-loop mode}:  The input dimension is typically $N_{\rm in}< N_{\rm dof}$, i.e., a reduced number of degrees of freedom (dof) ${\bm a}^{\rm in}$ are fed into the reservoir, while the full state vector ${\bm a}^{\rm out}$ is reconstructed with $N_{\rm out}=N_{\rm dof}$. Thus ${\bm a}^{\rm in}(t)\to {\bm a}^{\rm out}(t+\Delta t)$. The standard validation or performance measure for the $N_{\rm test}$ prediction steps in the open-loop scenario is {\em mean squared error} (MSE), sometimes taken with an additional root and normalization to a normalized root mean squared error (NRMSE). The MSE is given by 
\begin{align}
	{\rm MSE}
	= \frac{1}{N_{\rm test}} \sum\limits_{t = 0}^{N_{\rm test}}{\rm mse}(t) \quad\text{with}\quad
	{\rm mse}(t)=\frac{1}{N_{\rm dof}} \sum\limits_{i = 1}^{N_{\rm dof}} \left[a_i^{\rm out}(t)-a^{\rm GT}_i(t) \right]^2\,.
	\label{eq:mse}
\end{align}
Here, ${\bm a}^{\rm GT}(t)$ is the ground truth state vector for the validation. Following ref. \cite{Rathor2026}, the prediction of components $a_i$ that are contained in ${\bm a}^{\rm in}$ and ${\bm a}^{\rm out}$ is termed direct-prediction task. Components that have to be reconstructed at output follow from a cross-prediction task. ELMs and ESNs are run in the open-loop scenario.

\item {\em Closed-loop mode}:  The input dimension $N_{\rm in} = N_{\rm out} = N_{\rm dof}$. In this case, the RC model runs as an autonomous dynamical system. Thus, cf. \eqref{eq:rcm_activation}, 
\begin{align}
	\label{eq:rcm_activation1}
	{\bm r}(t+\Delta t)= (1-\varepsilon){\bm r}(t) + \varepsilon\tanh\left[W^{ \rm in}(W^{\ast {\rm out}}{\bm r}(t)) + W^{\rm r} {\bm r}(t)+{\bm b}\right]\,.
\end{align}
The performance measure, which is then typically used, is the {\em prediction horizon} $T_p$, the (first) time when a certain error threshold is exceeded in the dynamical evolution,
\begin{align}
	T_p
	= \min_{t>0}\{\text{mse}(t)\ge C,\; C\in \mathbb{R} \}\,.
	\label{eq:pred_hor}
\end{align}
ESNs are typically run in the closed-loop scenario. 
\end{itemize} 
Next to MSE or $T_p$, one can take the physically relevant normalized average relative error (NARE). This is in particular the case for fluid mechanical applications where an RC is run as a reduced-order model and mean or turbulent fluctuation profiles of hydrodynamic fields have to be reproduced rather than particular trajectories of the flow in the high-dimensional state space \citep{Srinivasan2019,Heyder2021,Heyder2022}. For example, the NARE of the mean profile of a three-dimensional temperature field $T({\bm x},t)$ averaged with respect to the horizontal directions $x$, $y$ and time $t$, which is denoted as $\langle T(z)\rangle_{x,y,t}$ would be given in this framework by
\begin{align}
	E\left[\langle T\rangle_{x,y,t}\right] = \frac{1}{C_{\max}}\int\limits_0^H \Big|\langle T\rangle_{x,y,t}^{\rm RCM}(z) -\langle T\rangle_{x,y,t}^{\rm val}(z)\Big|dz
    \quad\text{with}\quad
	C_{\max}=\frac{1}{2 \max_{z\in [0,H]}(|\langle T\rangle_{x,y,t}^{\rm val}|)}.
	\label{eq:nare}
\end{align}
$H$ is the vertical height of the domain (e.g., channel or convection layer) in this concrete example. So far, our whole discussion is based on spatially extended reservoirs in the form of sparse neuron networks. 

There is an alternative reservoir computing architecture that is based on a single nonlinear node and additional virtual nodes, see e.g. refs. \cite{Appeltant2011,Huelser2022}. Quantum reservoir computing with a single nonlinear quantum oscillator was discussed in Govia et al. \cite{Govia2021}.  

\subsubsection{From classical to quantum reservoir computing}
In the classical case, we used a sparse spatially extended network as the reservoir which has to satisfy several fundamental properties, as discussed in Subsection 6.3.2. Quantum reservoir computing (QRC) implies that the reservoir is a many-particle quantum system. In most cases, the quantum system consists of $n_r$ quantum particles that can exist in typically two states (spin-up versus spin-down or ground state versus first excited state) such that the quantum system spans  a $2^{n_r}$-dimensional Hilbert space ${\cal H}$. In other words, the $n_r$-qubit quantum register is the reservoir and the dimension of this finite-dimensional Hilbert space  corresponds to the reservoir dimension $N_r$,
\begin{equation}
{\bm r}_{\rm ELM\,,ESN}(t) \longrightarrow |{\bm \Psi}(t)\rangle=\sum_{k=1}^{2^{n_r}} c_k(t) |k\rangle\,,  
\label{trans}
\end{equation}
with $c_k(t)\in \mathbb{C}$, see Eq. \eqref{eq:state}. The dynamics of an interacting and closed many-particle quantum system -- our quantum reservoir -- is described by the Schrödinger equation \citep{Nielsen2010} which determines the unitary and norm-preserving time evolution of the many particle quantum state $|{\bm \Psi}(t)\rangle = U(t) |{\bm \Psi}(0)\rangle$, see also again Eqs. \eqref{eq:uni1}--\eqref{eq:uni3}. Frequently, the density matrix $\rho(t)$, which we introduced in Subsection 3.2.2., is used instead of quantum state vector $|{\bm \Psi}(t)\rangle$.  In correspondence with time evolution from $t$ to $t+\Delta t$ given by the Schrödinger equation, one obtains
\begin{equation}
\rho(t+\Delta t)=U(\Delta t)\rho(t) U^{\dagger}(\Delta t) \,.
\label{evolution2}
\end{equation}
One important property of the density matrix is that its trace is conserved to one, ${\rm Tr}(\rho(t))=\sum_{i=1}^{2^{n_r}} \rho_{ii}(t)=1$ for all times $t$.  The diagonal elements of $\rho(t)$ are $\rho_{kk}=|c_k|^2= \langle k|\rho(t)| k\rangle$. They have to sum up to 1 due to the normalization constraint, see Eq. \eqref{trans}. 

The operator $U$ is a quantum circuit that evolves the $n_r$-qubit quantum state. While the classical RC uses a sparse, high-dimensional random network for time advancement, the quantum RC case is typically based on a quantum circuit for a moderate number of qubits ($n_r\sim 10$) which, however, generates a dynamics in a exponentially high-dimensional state space (dim $=2^{n_r}\sim 10^3$). In contrast to the classical reservoir matrix, the unitary is not sparse.  Importantly, the reservoir state should also be highly entangled. These are essential differences between classical and quantum case.   

How do we introduce a nonlinearity into the linear reservoir evolution? This is one of the three requirements which we outlined at the beginning of 6.3.1. In refs. \cite{Fujii2017,Chen2020}, a {\em completely positive trace preserving map} (CPTP) for the quantum reservoir evolution was suggested, which changes Eq. \eqref{evolution2} to
\begin{equation}
\rho(t+\Delta t)=U(\Delta t)A_1[\rho(t)] U^{\dagger}(\Delta t) \,,
\label{evolution3}
\end{equation}
by including a so-called super-operator $A_1$. The operator encodes the input time series ${\bm a}^{\rm in}(t)$ at time step $t$ at the first qubits of $|{\bm \Psi}\rangle$ into the reservoir. For the one-dimensional case, this gives (see also \cite{Goetting2023})
\begin{equation}
A_1[\rho(t)] = |\psi_1[a^{\rm in}(t)]\rangle \langle\psi_1[a^{\rm in}(t)]| \otimes {\rm Tr}_1[\rho(t)] \,,
\label{evolution4}
\end{equation}
with the amplitude-encoded classical data input 
\begin{equation}
|\psi_1[a^{\rm in}(t)]\rangle=\sqrt{1-a^{\rm in}(t)}\, |0\rangle + \sqrt{a^{\rm in}(t)}\,|1\rangle \,.
\label{evolution4}
\end{equation}
The partial trace with respect to the first qubit, which is taken in Eq. \eqref{evolution4}, leaves a density matrix of quibits 2 to $n_r$. To summarize, the substitution of the first qubit by $|\psi[a_i(t)]\rangle$ is a nonlinear transformation which we required for ESNs and ELMs. For multi-dimensional input, the components $a^{\rm in}_k(t)$ can be written into the quantum reservoir subsequently or by means of several input qubits. The trace operation has to be successively applied for the updated qubits. 

The input of a whole classical data vector ${\bm a}^{\rm in}(t)\in \mathbb{R}^{N_{}\rm in}$ can be established by a sequence of simultaneously applied rotation gates \citep{Pfeffer2022,Pfeffer2023,Ahmed2024}. A block of unitary linear transformations for the first $N_{\rm in}\le N_r=2^{n_r}$ qubits leads to an intermediate reservoir state
\begin{equation}
|\bm \Psi(t+\Delta t)\rangle= \bigotimes_{k=1}^{N_{\rm in}} R_Y(4\pi a_k(t))\, |0\rangle \,.
\label{unitary}
\end{equation}
The prefactor $4\pi$ in the argument is caused by the specific form of the $R_Y$ rotation gates with the half-angle argument. In this way, one covers the whole range between 0 and $2\pi$ when the input vector components are rescaled, $a^{\rm in}_i(t)\in [0,1]$.  The sine and cosine functions in $R_Y$ cause again a nonlinear input of the classical data into the reservoir. Further versions of nonlinear input are possible, see e.g. \cite{Pfeffer2023,Govia2022}.  

The quantum reservoir state is obtained by a measurement as in all other quantum algorithms. If not stated otherwise, the standard observable for a measurement in a quantum computer is again the Pauli $Z$ matrix with $Z |0\rangle = \lambda_0|0\rangle=+1\, |0\rangle$ and $Z |1\rangle = \lambda_1|1\rangle=-1\, |1\rangle$ where $\lambda_0$ and $\lambda_1$ are the eigenvalues. If we conduct one measurement of the full quantum register (or reservoir state), we consequently project randomly on one of the $2^{n_r}$ eigenvectors of the observable $Z^{\otimes n_r}$. To probe the full reservoir state $|{\bm \Psi}\rangle$, the iteration from $t$ to $t+\Delta t$ has to be repeated at least $N_r= 2^{n_r}$ times with an identically prepared quantum state to probe all eigenvectors. In practice, the number of shots should be $N_s\gg N_r$ as the measurement noise decreases with $1/\sqrt{N_s}$. Recall that we do not obtain the complex components of the quantum reservoir state vector, but the probabilities $p_i$ of finding the quantum register in the eigenstate that corresponds to the eigenvalue $\lambda_i$ of $Z{\otimes n_r}$. In other words, we will rather detect a vector ${\bm p}\in \mathbb{R}^{N_r}$ with probabilities $p_i=|\Psi_i|^2$ (which have to sum up to 1) than the complex components of $|{\bm \Psi}(t+\Delta t)\rangle$,
\begin{equation}
{\bm a}^{\rm out}(t+\Delta t) = W^{\rm out} {\bm p}(t+\Delta t)\,.
\label{QRC_out}
\end{equation}
This is a major difference to the classical RCM output layer, cf. Eq. \eqref{eq:rcm_out} in Subsection 6.3.1.  

\begin{figure}[htbp]
\centering
\includegraphics[keepaspectratio=true,width=0.99\columnwidth]{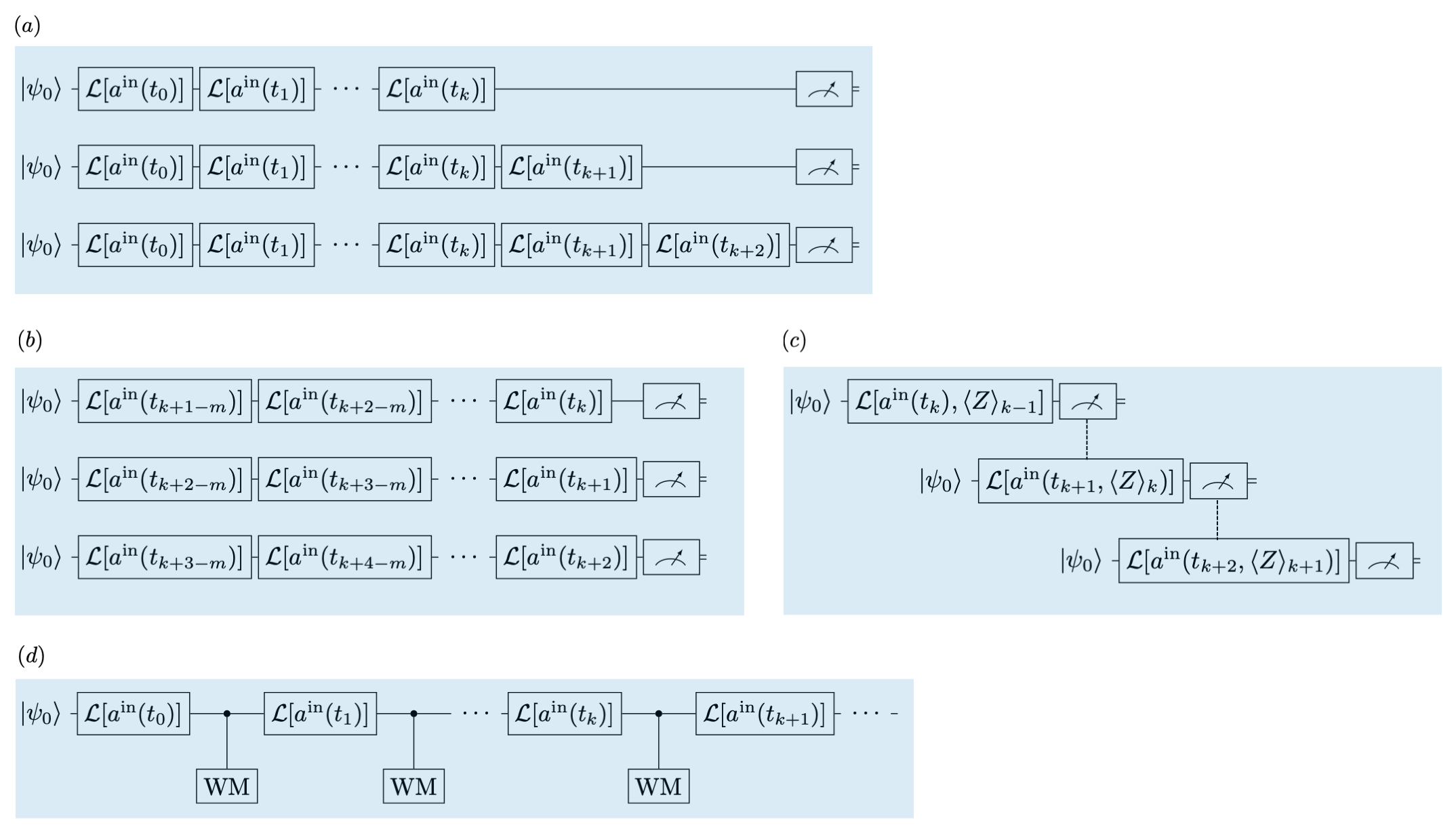}
\caption{Different time protocols for quantum reservoir computing models. (a) Restarting protocol. (b) Linear restarting protocol. (c) Online feedback protocol. (d) Online protocol. WM stands for weak measurement. The designation follows \cite{Kobayashi2024}.}
\label{Fig_RC1}
\end{figure}

Figure \ref{Fig_RC1} illustrates different time protocols of how to run quantum reservoir computing models. These differences to the classical RC models are caused by the specifics of the data output, that we just discussed in the last subsection. We denote by ${\cal L}[a^{\rm in}(t_k)]$ the QRC step at time $t_k$. In detail, the following 4 different time protocols have been discussed in the literature for quantum reservoir computing applications. The designation of these protocols follows ref. \cite{Kobayashi2024}:
\begin{itemize}
\item {\em Restarting protocol.} This protocol is sketched in Fig. \ref{Fig_RC1}(a) and was for example used in \cite{Chen2020}. The QRC model is iterated from the initial state to time $t_k$ where the measurement is done. Then it is restarted at the initial state and iterated up to time $t_{k+1}=t_k+\Delta t$ and so on. For $M$ time iterations of the QRC this requires ${\cal O}(M^2)$ input operations.  
\item {\em Linear restarting protocol.} This protocol is sketched in Fig. \ref{Fig_RC1}(b), suggested in ref. \cite{Cindrak2024}. Motivated by the fading memory property, which should exist for a reservoir, the restart protocol reaches back $m\ll M$ steps in the past only. The time complexity is then reduced to ${\cal O}(M)$. In ref. \cite{Mujal2023}, this protocol is termed rewinding protocol.
\item {\em Online protocol.} This protocol is sketched in Fig. \ref{Fig_RC1}(d) and was suggested in ref. \cite{Mujal2023}. The time evolution is steadily monitored by a so-called weak measurement. Weak measurements interfere the quantum reservoir very little at the price of receiving very limited information. They are not considered projective measurements and can be interpreted as ensemble measurements. Weak measurements were discussed first in NMR-based quantum computing \cite{Fujii2017}. They do not destroy the superposition state and thus typically require very big reservoirs (or large qubit numbers).
\item {\em Online feedback protocol.} This protocol is sketched in Fig. \ref{Fig_RC1}(c). It was first suggested in refs. \cite{Pfeffer2022,Pfeffer2023} and later in \cite{Kobayashi2024}. Here, a measurement at time step $t_k$ determines the next step $t_{k+1}$. In this case, the short-term memory is destroyed (since we apply a projective measurement), but information from the past iteration step is fed back into the QRC cycle in a reduced way. 
\end{itemize}
Compared to the restarting and linear restarting protocols, the online protocols obey a reduced time complexity. In case of the online feedback protocol, this requires a hybrid quantum-classical reservoir computing approach as a measurement result has to be re-inserted into the quantum circuit.   

\subsubsection{Quantum reservoir computing as reduced order model for turbulent flows}
QRC is almost solely applied to two fluid flow problems: (1) two-dimensional (turbulent) plane-layer Rayleigh-B\'{e}nard convection with stress-free boundary conditions for the velocity field at the top and bottom boundaries and (2) three-dimensional minimal shear flow (MSF) with stress-free boundary conditions for the velocity field at the top and bottom boundary planes. Fluid motion in the first case is driven by buoyancy forces, the layer is heated from below and cooled from above \cite{Chilla2012}. The fluid motion in the second case is driven by an additional volume force that sustains a sinusoidal laminar shear flow profile \cite{Moehlis2004}. 
In both cases, velocity and temperature fields, ${\bm u}$ and $\theta$ are subject to mode expansions and subsequent truncations. To this end 
\begin{equation}
f({\bm x},t)=\sum_{l=1}^{N_{\rm dof}} a_l(t) \Phi({\bm x}) \quad \text{with} \quad f=\{u_i,\theta\}\,,   
\label{Galerkin}
\end{equation}
and ${\bm x}\in \mathbb{R}^2$ or ${\bm x}\in \mathbb{R}^3$. The spatial functions $\Phi({\bm x})$ satisfy the boundary conditions and are either Fourier modes or modes obtained from a Proper Orthogonal Decomposition (POD) \cite{Sirovich1987}. A Galerkin truncation is performed, the expansion series is stopped at $N_{\rm dof}$ modes, see again Subsection 6.3.1. and the resulting dynamical system \eqref{dyn1}. Recall also how a Galerkin model can be obtained by Fourier mode expansion and truncation in Box 11.
\begin{figure}[htbp]
\centering
\includegraphics[keepaspectratio=true,width=0.85\columnwidth]{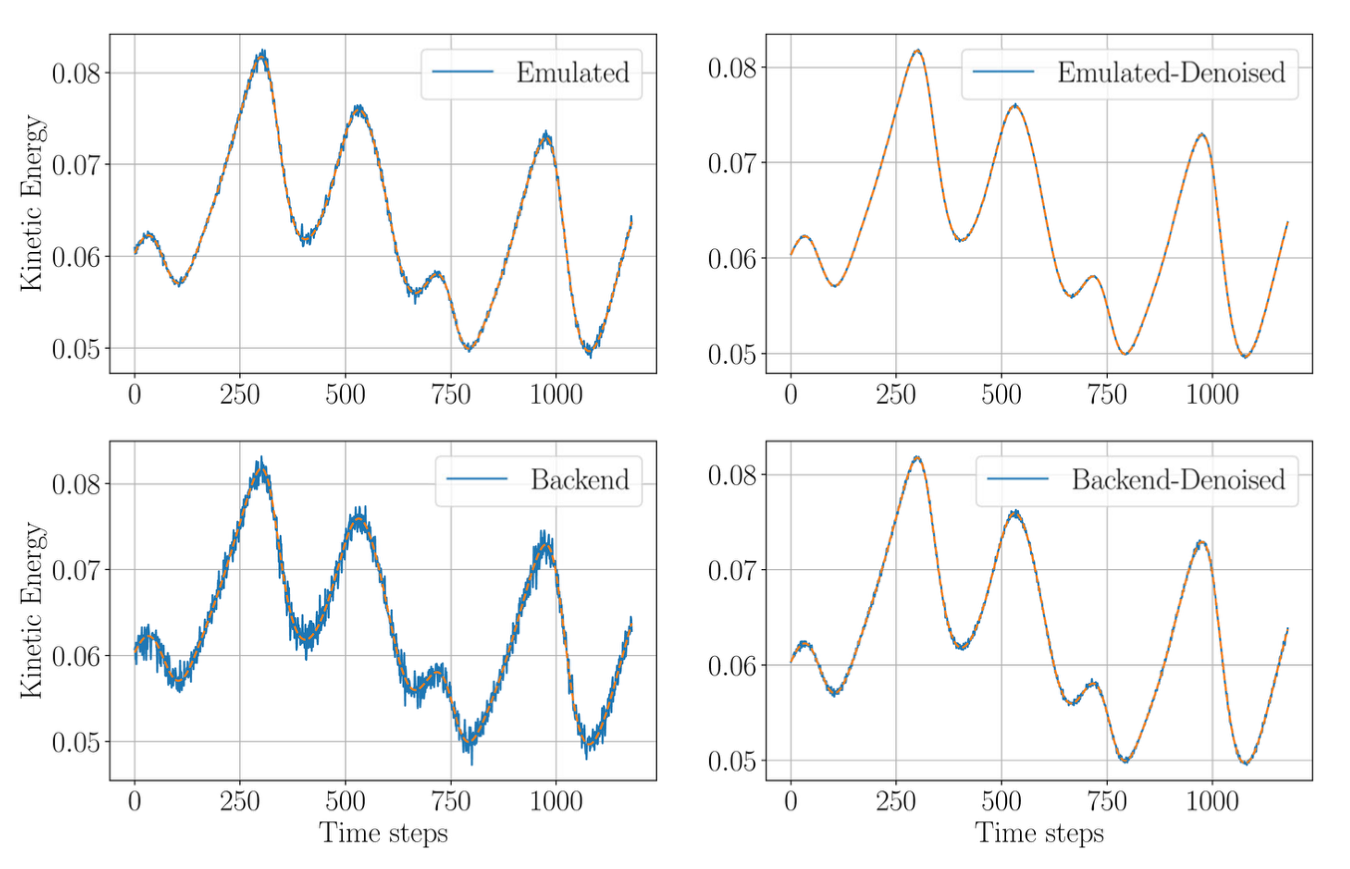}
\caption{Prediction of the kinetic energy $E_{\rm kin}(t)$ of the minimal shear flow model at a Reynolds number ${\rm Re}=400$ with 10 qubits. Four different runs are compared. Upper left: Quantum simulator with sampling noise (Emulated). Upper right: Quantum simulator with additional denoising by either singular value decomposition or smoothing (Emulated-Denoised). Lower left: IBM-Q quantum device (Backend). Lower right: Backend with denoising. The figure is taken from \cite{Ahmed2025}.}
\label{Fig_RC2}
\end{figure}

Figure \ref{Fig_RC2} shows open-loop prediction results with a QRC algorithm by Ahmed et al. \cite{Ahmed2024,Ahmed2025} for the MSF model with $N_{\rm dof}=9$ at a Reynolds number ${\rm Re}=U_0 d/(2\nu)=400$ with the amplitude of the laminar sinusoidal shear flow $U_0$ and the distance between the impermeable walls $d$, see ref. \cite{Moehlis2004} for a detailed description of the model, which is derived from the incompressible three-dimensional Navier-Stokes equations \eqref{eq:incompressibility}. Time series of the kinetic energy $E_{\rm kin}(t)=\frac{1}{2}\sum_{i=1}^9 a_i^2(t)$ are displayed for ideal quantum simulations and runs on an IBM Q backend using up to 10 qubits. The results have been compared with a classical RC with $N_r=1024$. The authors could show that the QRC approach gives results comparable to the classical RC approach on the basis of the standard performance measures, such as MSE, see Eq. \eqref{eq:mse}. 

\begin{figure}[htbp]
\centering
\includegraphics[keepaspectratio=true,width=0.8\columnwidth]{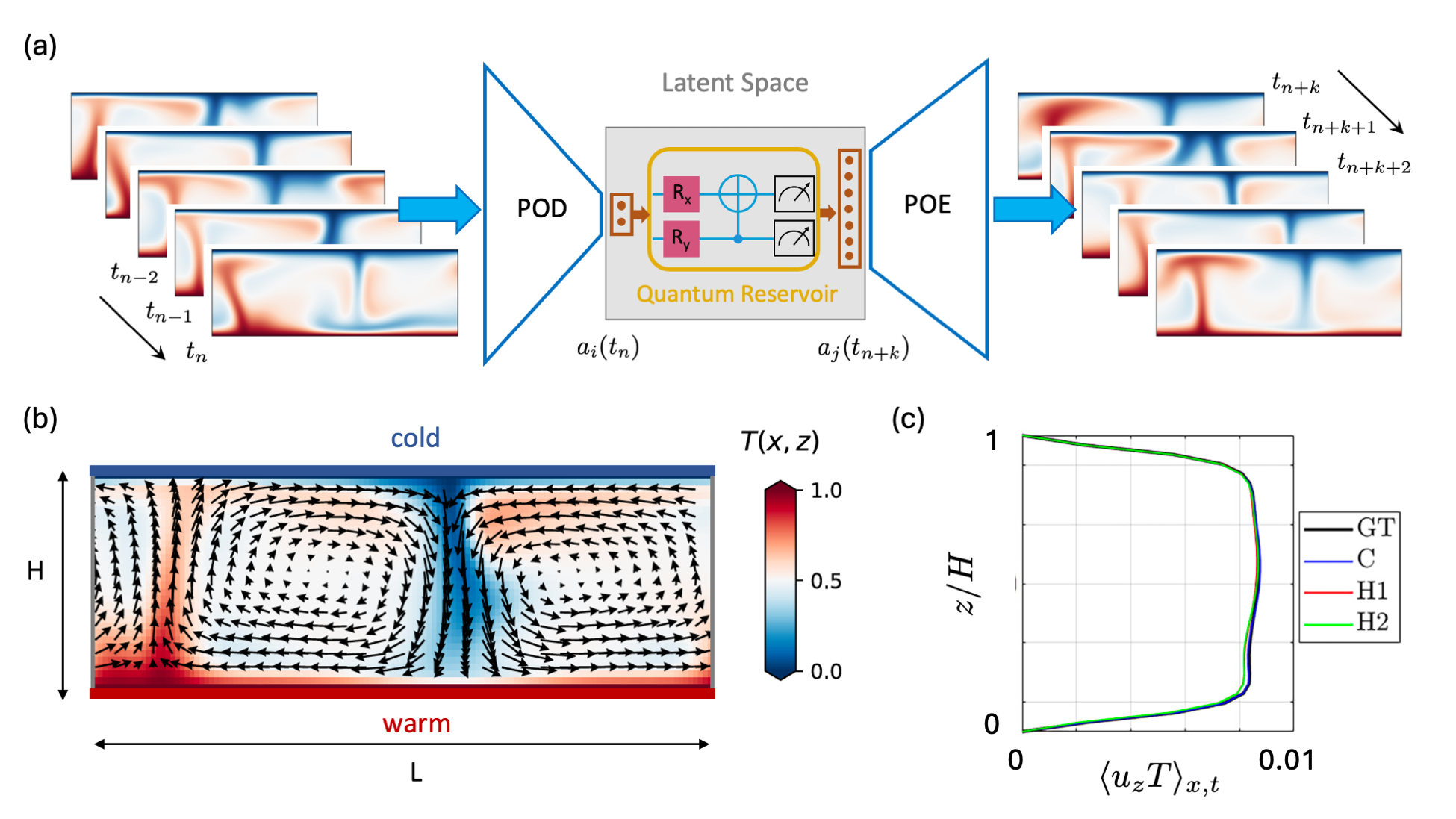}
\caption{(a) Data processing pipeline for a reduced-order model of a 2d turbulent Rayleigh-B\'enard convection flow at ${\rm Pr}=10$ and ${\rm Ra}=10^5$ based on quantum reservoir computing. The slice snapshots are subject to a snapshot Proper Orthogonal Decomposition (POD) which reduces the high-dimensional data. The QRC model is run in the latent space. The 2d slices are reconstructed by a Proper Orthogonal Expansion (POE). (b) Sketch of a two-dimensional Rayleigh-B\'enard convection flow. The flow snapshot displays the velocity field as a vector plot and the temperature field as background contours. The aspect ratio is $L/H$. (c) Mean vertical profile of the convective heat flux (averaged along horizontal direction $x$ and with respect to time $t$). The ground truth (GT) is compared with a classical RC (C), and two configuration of the QRC (H1 taken from \cite{Pfeffer2022}, H2 from \cite{Pfeffer2023}). The figure is composed of figures and panels taken from ref. \cite{Pfeffer2023}.}
\label{Fig_RC3}
\end{figure}

The second prominent application case are Galerkin models, which result from two-dimensional Rayleigh-B\'enard convection as sketched in Fig. \ref{Fig_RC3}(b). The truncation of the mode expansion of the Boussinesq equations, which couple the incompressible Navier-Stokes equations \eqref{eq:incompressibility}  with an advection-diffusion  equation for the temperature field of the form of Eq. \eqref{eq:ade}. Here, ${\bm \xi}=T{\bm e}_z$ as well as $1/{\rm Re}\to \sqrt{\rm Pr/Ra}$ and $1/{\rm Pe}\to 1/\sqrt{\rm Ra Pr}$. The Rayleigh number $\rm Ra$ determines the strength of thermal driving, the Prandtl number $\rm Pr$ characterizes momentum in relation to temperature diffusion in the working fluid. In two dimensions, the incompressible velocity field ${\bm u}=(u_x, u_z)$ can be expressed by a scalar stream function $\zeta$ by $u_x=-\partial \zeta/\partial z$ and $u_z=\partial \zeta/\partial x$. The Galerkin truncation \eqref{Galerkin} can be performed different stages:
\begin{itemize}
\item The Lorenz 63 model \cite{Lorenz1963} has $N_{\rm dof}=3$ with one mode for the stream function $\zeta$ and two modes for temperature deviation field $\theta=T-T_{\rm lin}(z)$. The diffusive equilibrium $T_{\rm lin}(z)=1-z$. This system is one of the most-used benchmarks for classical and quantum RC models. 
\item The extended Lorenz model \cite{Gluhovsky2002,Rathor2026} has $N_{\rm dof}=8$ with four modes for $\zeta$ and four for $\theta$. This model conserves kinetic energy and vorticity.
\item For a fully turbulent convection flow, the truncation of the series expansions \eqref{Galerkin} has to be done at higher mode numbers to include small-scale features of the flow, particularly near the top and bottom walls \cite{Chilla2012}. Since $N_{\rm dof}\gg 1$, a data reduction has to be inserted. The RC model is run in a latent low-dimensional space. This pipeline, which is also necessary for classical RC approaches, is sketched in Fig. \ref{Fig_RC3}(a), where a POD and a Proper Orthogonal Expansion (POE) are applied. In \cite{Pfeffer2023}, we took the 16 most energetic degrees of freedom. Other data reduction strategies, such as convolutional autoencoders, are possible and have been compared to each other, e.g. in \cite{Heyder2022}.     
\end{itemize}  

Finally, we want to discuss in more detail how the update rule for $\rho(t)$, see Eq. \eqref{evolution2}, is altered in the online feedback protocol, which was taken in  ref. \cite{Pfeffer2023} for the application case of a two-dimensional turbulent convection flow, see again Fig. \ref{Fig_RC3}(a). The first goal is to include the leaking rate $\varepsilon$ into the quantum computing block. The quantum reservoir state will be updated for $\varepsilon\ne 0$ only. Secondly, the full reservoir state is not rebuilt by the measurement here, but partial information only, see again Fig. \ref{Fig_RC1}(c). The diagram in Fig. \ref{Fig_RC4} illustrates more details of the hybrid quantum-classical approach.  
\begin{itemize}
\item First, the dynamics is updated by three blocks of unitary linear transformations
\begin{equation}
\tilde{\rho}(t)= U^{\varepsilon}_{a,\beta} U^{\varepsilon}_{\beta}\,  (|0\rangle\langle 0|)^{\otimes {n_r}}\,
(U^{\varepsilon}_{a,\beta})^{\dagger} (U^{\varepsilon}_{\beta})^{\dagger}, \label{unitary1}
\end{equation}
with the unitary operators 
\begin{align*}
U^{\varepsilon}_{a,\beta}=U(4\pi\varepsilon {\bm a}(t-1), \varepsilon {\bm \beta})\quad\mbox{and}\quad U^{\varepsilon}_{\beta}=U(\varepsilon{\bm \beta})\,.
\end{align*}
Here, the random rotation angles are ${\bm \beta}=(\beta_1, ..., \beta_{n_r})$ and the past system state vector is ${\bm a}(t-1)$. For $\varepsilon=0$, the unitaries become identity matrices, $U^0_{a,\beta}=U^0_{\beta}=\mathbb{I}$ and thus the whole update step leaves the input unchanged. The parameter $d$ indicates the number of layers of rotation gates $R_Y$ with interconnecting CNOT gates in the following.

\begin{figure}[htbp]
\centering
\includegraphics[keepaspectratio=true,width=0.8\columnwidth]{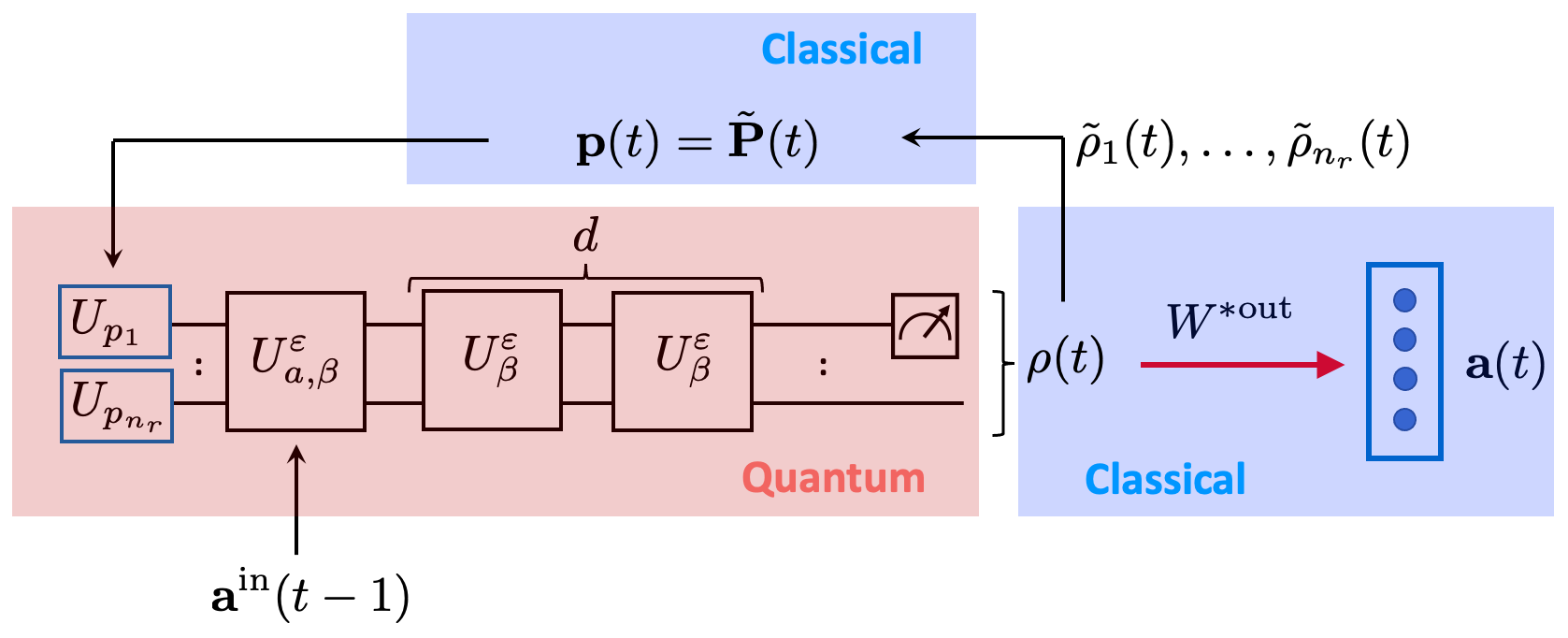}
\caption{Circuit diagram for the online feedback protocol-based QRC used in \cite{Pfeffer2023}.}
\label{Fig_RC4}
\end{figure}

\item A repeated measurement is done on each individual qubit to obtain the $n_r$ $2\times 2$ density matrices $\tilde{\rho}_1(t)$ to $\tilde{\rho}_{n_r}(t)$. A single qubit measurement implies that all remaining qubits of the register are traced out, i.e., 
\begin{align*}
\tilde{\rho}_i(t)={\rm Tr}_{1,2,...,i-1,i+1,...,n_r}\rho(t)\,.
\end{align*}
The two diagonal elements of each $\tilde{\rho}_i(t)$ give the probabilites $P_i^{|0\rangle}(t)$ and $P_i^{|1\rangle}(t)$ to find the whole reservoir either in basis states 
\begin{align*}
|0\rangle \otimes ... \otimes \underbrace{|0\rangle}_{i}\otimes ... \otimes |0\rangle \quad \mbox{and} \quad |0\rangle \otimes ... \otimes \underbrace{|1\rangle}_{i}\otimes ... \otimes |0\rangle\,,
\end{align*}
respectively. The following column vector $\tilde{\bm P}(t)=(P_1^{|1\rangle}(t),...,P_{n_r}^{|1\rangle}(t))^T \in \mathbb{R}^{n_r}$ can be formed. Note that this vector is not normalized to one. These probabilities $P_{i}^{|1\rangle}(t)$ and $P_{i}^{|0\rangle}(t)=1-P_{i}^{|1\rangle}(t)$ are amplitude encoded for qubits $i=1,...,n_r$ as a separable state at the next iteration. Readout and new input are thus done with partial information only.

\item Finally, it should be mentioned that the entanglement operations -- the CNOT gates which connect the qubits -- have to be set mirror-symmetric such that
\begin{equation*} 
\mathrm{CNOT}\; [R_Y(\varepsilon \theta_1)\otimes R_Y(\varepsilon \theta_2)]\; \mathrm{CNOT}^{\dagger} = \mathbb{I}\otimes \mathbb{I} \quad \mbox{iff} \quad \varepsilon =0\,.  
\end{equation*}
\end{itemize}
This is just one example of a concrete implementation of a QRC algorithm. It is run as a reduced order model for the nonlinear fluid flow dynamics and capable to reconstruct essential statistical properties of the turbulent convection flow. Figure \ref{Fig_RC3}(c) shows the vertical mean profile of the convective heat flux across the layer, $\langle u_zT\rangle_{x,t}(z)$. This correlation between vertical velocity and temperature is the essential quantity for determining turbulent heat transfer. It is seen that the QRC output agrees well with the ground truth, the classical RC and two architectures of the QRC (H2 is the one that we discussed just before). 

\subsubsection{Open quantum systems as quantum reservoirs}
Practical implementations of quantum reservoir computing still suffer from gate errors and decoherence as most other quantum  algorithms. These losses destroy the unitary time evolution of the quantum system; they are a channel of dissipation that exists in open quantum systems, see Subsection 3.2.2. In the following, we discuss this point in brief since it might be particularly interesting for practical implementations of QRC, e.g., in arrays of neutral atoms \cite{Bravo2022,Gyurik2025}. 

The idea of using dissipation to use dissipation in a positive way goes back to Verstraete et al. \cite{Verstraete2009}, who discussed to coupling to an environment as a way to engineer strongly correlated many-particle states. This idea was adapted in Sannia et al. \cite{Sannia2024} to quantum reservoir computing. They considered the following Ising Hamiltonian of $N$ spins at a discrete time step $k$
\begin{equation}
H_k=\sum_{i<j}^N J_{ij} X_i X_j + h\sum_{i=1}^N Z_i + (1+a_k^{\rm in})h\sum_{i=1}^N X_i\,,
\label{dissQRC1}
\end{equation}
where $a_k^{\rm in}$ is a time series input (one-dimensional signal for simplicity) at time step $k\Delta t$. The coupling constants $J_{ij} \sim {\cal U}([-J_s,J_s])$. Defining $\sigma_i^{\pm}=\frac{1}{2}(X_i\pm iY_j)$, we get the jump operator $L_i=\sigma_i^{-}$ and its adjoint $L_i^{\dagger}=\sigma_i^{+}$, see again Eq. \eqref{density9}. This translates to the following Lindblad master equation
\begin{equation}
\frac{d\rho}{dt}=-i [H_k,\rho]+\gamma \sum_{i=1}^N \left(\sigma_i^-\rho \sigma_i^+ -\frac{1}{2}\{\sigma_i^+\sigma_i^-,\rho\}\right)\,.
\label{dissQRC2}
\end{equation}
This model has been compared with a standard QRC implementation of Fujii and Nakajima (FN) \cite{Fujii2017} for a nonlinear time series with $N_{\rm dof}=1$ that is generated by a nonlinear auto-regressive moving average (NARMA) model, $a^{\rm out}_k=0.3 a^{\rm out}_{k-1}+0.05 \sum_{j=1}^n a^{\rm out}_{k-j}+1.5 a_k^{\rm in} a_{k-1}^{\rm in}+0.1$. The short-term memory dates back up to $n$ iteration steps into the past. A measure to quantify the memory effects in the QRC is the following memory capacity
\begin{equation}
C = \frac{{\rm cov}({\bm a}^{\rm out},{\bm a}^{\rm GT})}{\sigma^2({\bm a}^{\rm out})\sigma^2({\bm a}^{\rm GT})}\,,
\label{dissQRC3}
\end{equation}
which is based on the covariance between ground truth (GT) time series and QRC output, normalized by squares of the corresponding standard deviations. Figure \ref{Fig_TimeSeries}(a) shows a comparison of the memory capacity $C$ versus the regression parameter $n$ for the NARMA model. A 5 qubit-quantum reservoir is considered. The comparison clearly underlines the larger memory capacity of the QRC with continuous dissipation. A larger value of $C$ improves the learning performance of the RC model.  

\begin{figure}[htbp]
\centering
\includegraphics[keepaspectratio=true,width=0.8\columnwidth]{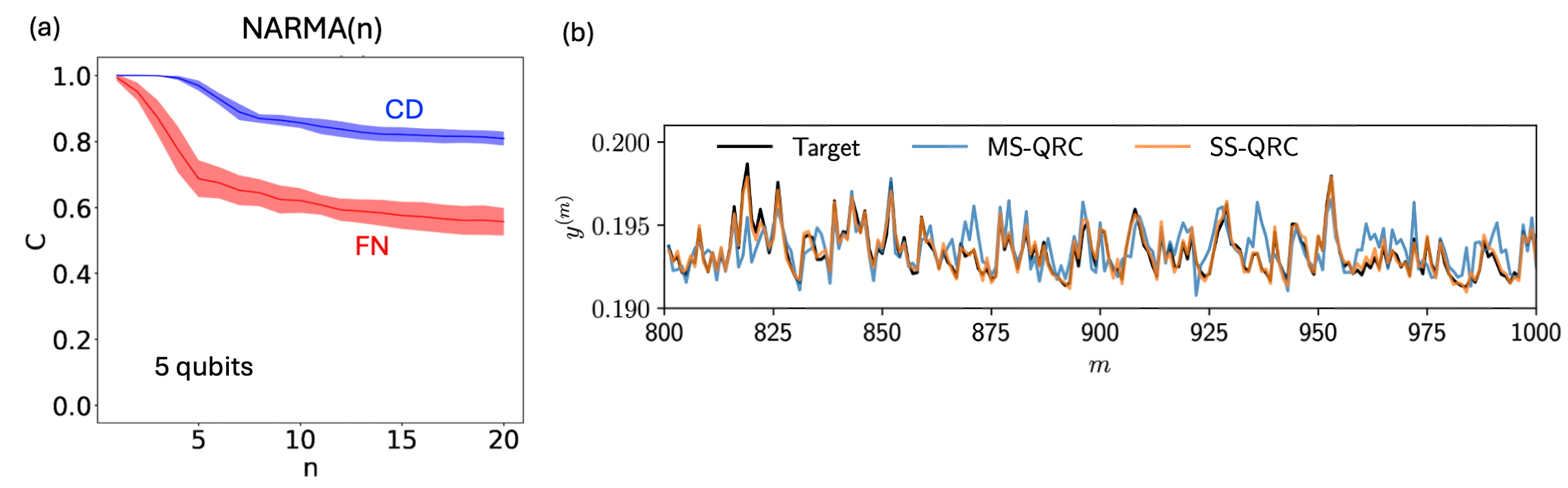}
\caption{Quantum reservoir computing in open quantum systems. (a) Memory capacity $C$ versus regression parameter $n$ for a QRC with continuous dissipation (CD) and without (FN). The panel is adapted from \cite{Sannia2024}. (b) NARMA time series prediction with a Rydberg atom array consisting of 5 atoms, $m$ is the discrete time step. The panel with the simulation results in two different configurations, single-step QRC and multiple-step QRC is taken from ref. \cite{Liu2026}.}
\label{Fig_TimeSeries}
\end{figure}

Quantum reservoirs with controlled dissipation can be implemented in the form of arrays of neutral Rydberg atoms \cite{Wurtz2023}, see again Fig. \ref{fig:hardware}(b,f). This has been investigated for example in refs.\cite{Bravo2022,Kornjaca2024,Liu2026}. Figure \ref{Fig_TimeSeries}(b) displays results from an ideal quantum simulation of a neutral Rydberg atom array (consisting of 5 atoms). The NARMA time series prediction task was accomplished in two different configurations, single-step and multiple-step prediction tasks (SS-QRC, MS-QRC) \cite{Liu2026}. QRC implementations on real hardware that performed similar learning tasks are reported in \cite{Kornjaca2024}. As already said at the beginning of this subsection, the studies suggest that the neutral atom-based quantum computers as a promising hardware for QRC models.       

Finally, we would like to mention that several directions of the research in QRC have not detailed here, since they are not yet connected to the fluid mechanical applications of this class of reduced order models. This comprises for example: quantum ELMs \cite{Innocenti2023}, based on photonic \cite{Rausell2025} or Bose-Einstein condensate-based platforms \cite{Hans2024}, or further quantum-based performance measures for QRCs, such as information processing capacities and Krylov space-based expressivity and observability \cite{Cindrak2025}.

\subsection{Generative quantum machine learning}

Unlike the ML algorithms that we have discussed so far, generative machine learning does not learn a predictive rule ${\bm y}={\bm h}({\bm a})$ or a short-term dynamics ${\bm a}(t)$. Generative machine learning algorithms learn a probability density function (PDF) or distribution $p_{\bm \theta}({\bm a})$ from the training data to generate new data by drawing samples from this learned PDF. Here, ${\bm \theta}$ is a parameter vector. Formally, the training data come from a target distribution $p_{\rm tar}({\bm a})$ that is unknown in most cases. Differently said, the generative model learns $p_{\bm \theta}({\bm a})$, such that a divergence measure, for example, the Kullback-Leibler divergence which is given by
\begin{equation}
D_{\rm KL}(p_{\rm tar}\| p_{\bm \theta})= \sum_{\bm a} p_{\rm tar}({\bm a}) \log \frac{p_{\rm tar}({\bm a})}{p_{\bm\theta}({\bm a})}\,,
\end{equation}
becomes minimal for an optimal parameter set, ${\bm \theta}={\bm \theta}^*$. 

Two classes of generative ML methods exist: (1) unconditional generation, which simply learns $p_{\bm \theta}({\bm a})$, and (2) conditional generation, which generates new data in correspondence with a learned conditional PDF $p_{\bm \theta}({\bm a}|{\bm c})$. Generative quantum machine learning (GQML) samples new data from trained parametric quantum circuits. GQML thus leverages the intrinsically probabilistic nature of quantum physics to learn the distributions. 

\subsubsection{Major quantum generative machine learning algorithms}
In the following, we will briefly list the major quantum generative algorithm families with a short explanation. Use cases for fluid dynamical problems, in particular turbulent flows, are still rare. These are the following ones:

\begin{itemize}[leftmargin=*]
\item {\em Quantum Circuit Born Machine} (QCBM) --
This GQML method uses a parameterized quantum circuit to define a PDF via measurement outcomes. Following the {\em Born rule} (which connects the quantum state measurement result with a probability), we obtain the learned distribution from
\begin{equation}
p_{\bm\theta}({\bm a})=|\langle {\bm a} | {\bm \psi}_{\bm \theta}\rangle|^2\quad \mbox{with} \quad | {\bm \psi}_{\bm \theta}\rangle=U({\bm \theta}) |0\rangle^{\otimes n},
\label{eq:born}
\end{equation}
where ${\bm a} \in \mathbb{R}^{2n}$ and $|\psi_{\bm \theta}\rangle$ is a parametrized quantum state to be measured. QCBMs are among the most established quantum-native generative models \cite{Liu2018}. They are a specific and prominent example of the broader class of {\em Direct Variational Generators} \cite{Rudolph2022,Ingelmann2025}. Figure \ref{Fig_DVG} illustrates the principle of QCBM. The target PDF in panel (b) is constructed by a 6-qubit parametric quantum circuit. Panel (a) of the figure sketches the optimization loop that is similar to variational algorithms. This particular circuit was used for a stochastic model of the Lagrangian tracer advection model in a homogeneous shear flow \cite{Ingelmann2025}.

\begin{figure}[htbp]
\centering
\includegraphics[keepaspectratio=true,width=0.85\columnwidth]{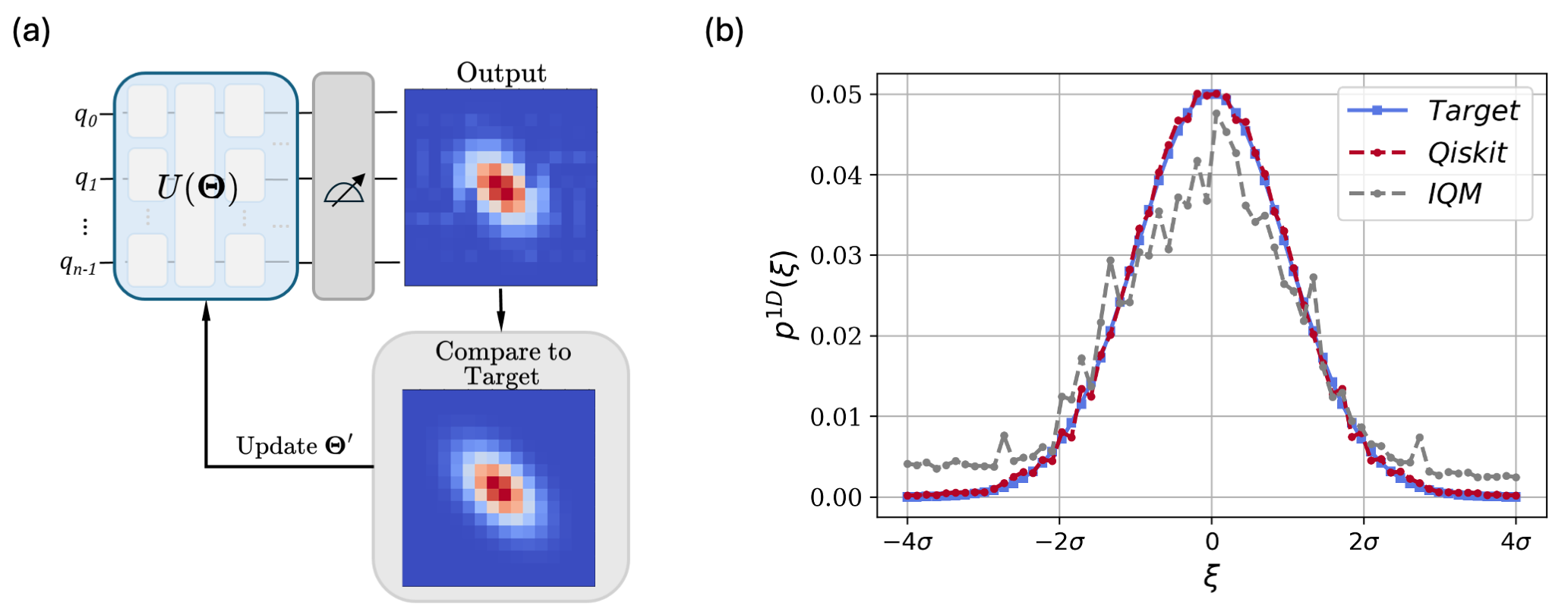}
\caption{Principle of a quantum circuit Born machine (QCBM). (a) Data flow in QCBM. Optimization is done classically, such that the algorithm as a whole is hybrid. (b) Reconstruction of a Gaussian-type PDF with the simulation software Qiskit and on a real 20-qubit IQM Resonance device. In both cases the number of qubits is $n=6$ and the number of shots is $N_s=2\times 10^4$. Figures are adapted from ref. \cite{Ingelmann2025}.}
\label{Fig_DVG}
\end{figure}
\item {\em Quantum Boltzmann Machine} (QBM) -- 
These algorithms are quantum versions of models with a Boltzmann equilibrium distribution for the energy (canonical ensemble), known as Boltzmann machines in classical machine learning \cite{Amin2018}. They typically use an Ising model formulation, similar to those in Eq. \eqref{dissQRC1}. The spins $Z_i=\{-1,+1\}$ are divided into hidden and visible categories, $Z_i=\{Z_i^{(v)},Z_i^{(h)}\}$. Visible spins are the variables we wish to model, and correspond to the (classical) data. Hidden spins are latent degrees of freedom that can generate complex correlations and entanglement in the data. The Hamiltonian is given by 
\begin{equation}
H({\bm Z})=-\sum_{i,j} J_{ij} Z_i Z_j - \sum_i h_i Z_i\,,
\end{equation}
where $J_{ij}$ and $h_i$ are weights that will be optimized during training. Following Amin et al.~\cite{Amin2018}, the probability of observing a visible state of the system, denoted as marginal distribution, is given by 
\begin{equation}
p({\bm Z}^{(v)})=\frac{1}{\cal Z} \sum_{{\bm Z}^{(h)}} e^{-H({\bm Z})} \quad \mbox{with}\quad {\cal Z}=\sum_{\bm Z} e^{-H({\bm Z})}\,.
\end{equation}
Note that the summation in the partition sum ${\cal Z}$ runs over both visible ($v$) and hidden ($h$) spin configurations. The goal of this machine learning process is to determine the weights of the Hamiltonian $H$, such that the equilibrium distribution $p({\bm Z}^{(v)})$ comes closest to a distribution $p^{\rm data}({\bm Z}^{(v)})$, the latter of which results from the training set. This can be done by minimization of a log-likelihood (ll),
\begin{equation}
{\cal L}_{\rm ll} = - \sum_{{\bm Z}^{(v)}} p^{\rm data}({\bm Z}^{(v)}) \,\log \left[p({\bm Z}^{(v)})\right]\,,
\end{equation}
e.g., by a gradient decent. In ref.~\cite{Amin2018}, the application of a quantum annealer was discussed for this task. A real application of a D-Wave quantum annealer for medical data classification with 5000 qubits was reported in \cite{Schuman2025}, applying a parallel annealing technique to accelerate the demanding training computations \cite{Noe2024}.

 \item {\em Quantum Generative Adversarial Network} (QGAN) --
These GQML methods adapt the original idea of classical GANs in the quantum setup \cite{Dallaire2018}. Typically, a quantum or hybrid generator competes against a discriminator. The latter is for most cases classical, but can be quantum, or hybrid. The adversarial training is finished once the GAN or QGAN has reached the Nash equilbrium \cite{Nash1950}, i.e. the discriminator is unable to distinguish between real and generated fake data, see also Fig. \ref{Fig_QGAN}. The training can be accelerated by applying loss functions with a Wasserstein metrics \cite{Arjovsky2017}. This is one of the earliest and best-known quantum generative machine learning algorithms.
\begin{figure}[htbp]
\centering
\includegraphics[keepaspectratio=true,width=0.99\columnwidth]{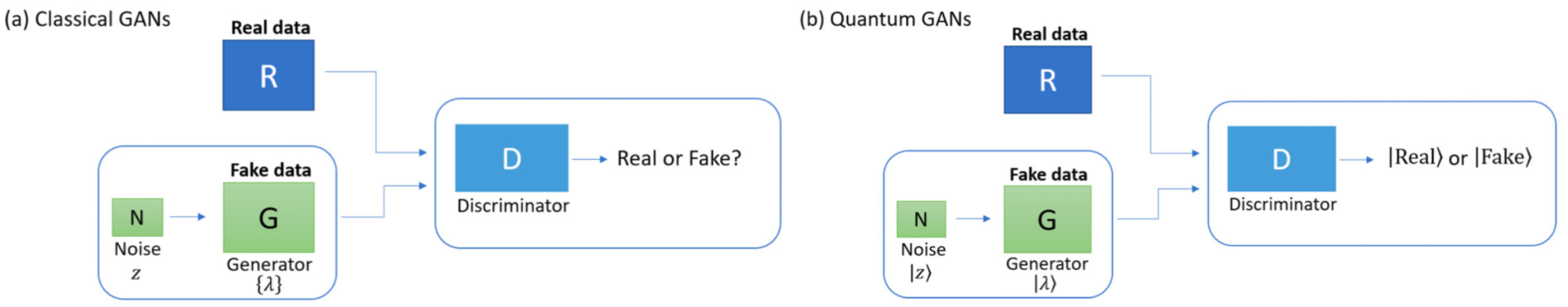}
\caption{Principal sketch of classical (a) and quantum (b) GAN. The variables $\lambda$ define the parameters of the generator in both cases. The generator is a quantum algorithm while the discriminator is classically in panel (b). The figure is adapted from ref. \cite{Dallaire2018}.}
\label{Fig_QGAN}
\end{figure}

\item {\em Quantum Variational Autoencoder} (QVAE) -- 
These algorithms translate the classical VAE framework into a quantum algorithm. Data are compressed (or encoded) into a smaller latent representation and subsequently expanded (or decoded) for reconstruction or generation of new data, typically of the same size as the original ones \cite{Goodfellow2016,Pandey2022c}. Encoder and decoder can use quantum circuits or the algorithm works in hybrid mode. The distribution of the data in the latent space, the {\em latent prior}, can be modeled for example by a QBM. An application of a QVAE to a pattern recognition task is reported in ref. \cite{Khoshaman2019}, and to a flow past a cylinder in ref.~\cite{Hsain2025}.

\item {\em Quantum Diffusion Model} (QDM) -- The last group of GQML algorithms is the quantum analogue to the classical diffusion models \cite{Ho2020}. The basic principle remains the same: (1) a forward (noising) process starts from structured states (or images) and successively adds noise, such that terminal featureless noisy states result which are considered as samples from a Gaussian distribution. (2) a learned backward (denoising) process reconstructs the structured states to a good approximation from the terminal noisy ones of step (1). (3) The learned reverse process allows us to generate new structured states starting with new noisy terminal samples from the Gaussian distribution. In QDMs steps (1) or (2) or both are implemented by parametric quantum circuits. We discuss QDM in more detail in one of the subsequent subsections.
\end{itemize}

\subsubsection{Quantum-informed machine learning}
Wang et al.~\cite{Wang2026} employed a quantum circuit Born machine within a hybrid quantum--classical machine-learning framework, termed quantum-informed machine learning, to predict the dynamics of fluid flows. The generative quantum component is trained offline to learn the statistical distribution of turbulent flow fields, which serves as a {\em quantum prior}. A compact parameterized quantum circuit with $n\le 15$ qubits and approximately 300 trainable rotation angles $\bm\theta$ was found to compress the high-resolution simulation data more efficiently than a classical variational autoencoder. The authors interpret this result as a form of practical quantum advantage, although it does not imply a computational speedup.

Temporal forecasting is subsequently performed by a classical Koopman-based model through three steps: (i) encoding the flow fields into a latent representation, (ii) evolving the latent state in time, and (iii) decoding it back into the original data space. The quantum prior enters the loss function of this classical forecasting model, thereby constraining the predicted dynamics to remain close to the learned data distribution. The resulting hybrid model outperformed its fully classical counterpart. In particular, for three-dimensional turbulent channel flow---the most complex test case considered---the hybrid approach was the only model that remained stable during long-term prediction.

\subsubsection{Diffusion models and their extension to the quantum case}
Song et al. state in ref. \cite{Song2021} that {\em "Creating noise from data is easy; creating data from noise is generative modeling."} Even though, translations of diffusion models into quantum algorithms are still rare, they open our mind to promising new perspectives for GQML applications to classical physics problems including fluid mechanics, because of their inherently stochastic nature. This is the reason why we will take a closer look at them in the following. Two classical approaches, which we briefly review now, are: 

\begin{itemize}
\item {\em Denoising Diffusion Probabilistic Model} (DDPM) -- In this classical generative ML algorithm by Ho et al. \cite{Ho2020}, the forward noising process is determined by a multivariate conditional Gaussian distribution
\begin{equation}
q({\bm a}_t | {\bm a}_{t-1}) \sim {\cal N}\left({\bm a}_t; \sqrt{1-\beta_t} {\bm a}_{t-1}, \beta_t\mathbb{I}\right)\,.
\label{DDPM1}
\end{equation}
This generates, starting from a ``clean" initial data set or image ${\bm a}_0 \in \mathbb{R}^N$, which is a sample of a data distribution (${\bm a}_0\sim p_{\rm data}$), a sequence of successively noisier data sets or images $\{{\bm a}_1, ..., {\bm a}_T\}$ with ${\bm a}_T\sim {\cal N}(0,\mathbb{I})$. When taking $\alpha_t=1-\beta_t$, the noising process can be rewritten to 
\begin{equation}
{\bm a}_t = \sqrt{\overline{\alpha}_t}\, {\bm a}_0 + \sqrt{1-\overline{\alpha}_t}\, {\bm \varepsilon} \quad \mbox{with} \quad {\bm \varepsilon}\sim {\cal N}(0,\mathbb{I}), \quad  \overline{\alpha}_t=\prod_{i=1}^t \alpha_i\,.
\label{DDPM2}
\end{equation}
The latter implies that at every step $t$ of the forward process (which is a Markov chain), one can sample from the noise-free ${\bm a}_0$; note that the schedule of variances $\{\beta_t\}$ is predetermined \cite{Higham2025}. The reverse denoising process is again a Markov chain, which is given by
\begin{align}
p_{\bm \theta}({\bm a}_{0:T}) = p({\bm a}_T) \prod_{t=1}^T  p_{\bm \theta}({\bm a}_{t-1} | {\bm a}_t)
\label{DDPM3}
\end{align}
with 
\begin{align}
p({\bm a}_T) = {\cal N}(0,\mathbb{I}) \quad \mbox{and} \quad 
p_{\bm \theta}({\bm a}_{t-1} | {\bm a}_t) = {\cal N}\left({\bm a}_{t-1}
{\bm \mu}_{\bm \theta}({\bm a}_t,t), \Sigma_{\bm \theta}({\bm a}_t,t)\right),
\label{DDPM4}
\end{align}
and the mean and variance are given by
\begin{align}
{\bm \mu}_{\bm \theta}({\bm a}_t,t)&=\frac{\sqrt{\overline{\alpha}_{t-1}}(1-\alpha_t)}{1-\overline{\alpha}_t}{\bm a}_0 +\frac{\sqrt{\alpha_{t}}(1-\overline{\alpha}_{t-1})}{1-\overline{\alpha}_t}{\bm a}_t
\label{DDPM4c}\\
\Sigma_{\bm\theta}({\bm a}_t,t) &= \frac{(1-\alpha_t)(1-\overline{\alpha}_{t-1})}{1-\overline{\alpha}_t} \mathbb{I}\,.
\end{align}
We have to determine now the reverse mean ${\bm \mu}_{\bm \theta}$; see Eq.~\eqref{DDPM4c}. In DDPM, this is done by learning the predicted noise and using the information from the forward process to successively denoise backwards. From \eqref{DDPM2}, one obtains the following prediction for ${\bm a}_0$, given a trained neural network ${\bm \varepsilon}_{\bm \theta}({\bm a}_t,t)$ with weights ${\bm \theta}$ exists, such that
\begin{equation}
\hat{\bm a}_0 = \frac{{\bm a}_t - \sqrt{1-\overline{\alpha}_t}\, {\bm \varepsilon}_{\bm \theta}({\bm a}_t,t)}{\sqrt{\overline{\alpha}_t}}\,. 
\label{DDPM5}
\end{equation}
Eventually, $\hat{\bm a}_0$ can be plugged into \eqref{DDPM4c} and the whole reverse process is determined. The loss function for training has mostly a simple structure \cite{Ho2020}. The reverse learning problem is converted into a supervised regression problem with a simple target, Gaussian noise ${\bm \varepsilon}$. The principle is illustrated in Fig. \ref{Fig_DM}.
\begin{figure}[htbp]
\centering
\includegraphics[keepaspectratio=true,width=0.93\columnwidth]{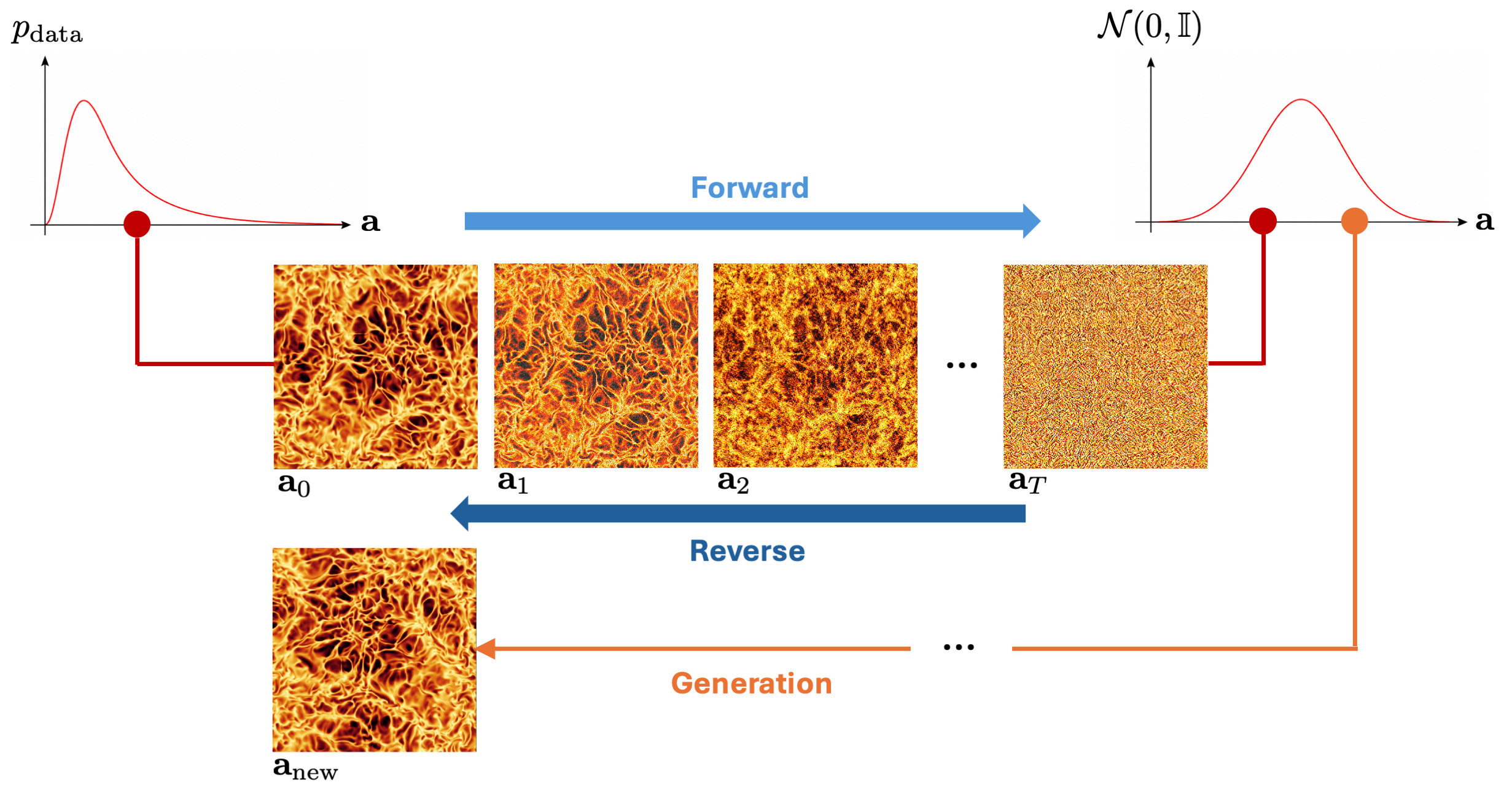}
\caption{The principle of the denoising diffusion probabilistic model (DDPM). The forward process successively adds noise to the initial clean data set (in this case a temperature image of a convection flow). In the backward process, the noise for the denoising process is learned by a neural network. The trained DDPM can generate new data sets, ${\bm a}_{\rm new}$, from new samples drawn from ${\cal N}(0,\mathbb{I})$. }
\label{Fig_DM}
\end{figure}

\item {\em Score-based stochastic model} (SBSM) -- Classical transport of one distribution into another with respect to time, the forward noising and backward denoising processes, can be formulated either as a standard Langevin SDE or a corresponding Fokker-Planck equations as discussed in \cite{Song2021}. Moving forward, we transform $p_0({\bm a})=p_{\rm data}$ at time $t=0$ into a multivariate Gaussian $p_T({\bm a})={\cal N}(0,\mathbb{I})$ at $t=T$, determined by
\begin{equation}
d{\bm A}_t = {\bm f}({\bm A}_t,t)dt + G({\bm A}_t,t) d{\bm W}_t \quad \leftrightarrow \quad \frac{\partial p_t({\bm a})}{\partial t} + {\bm \nabla}\cdot [{\bm f}({\bm a},t) p_t({\bm a})] = \frac{1}{2} {\bm \nabla}^2 [G({\bm a},t) G^T({\bm a},t) p_t({\bm a})]\,. 
\label{FPE1}
\end{equation}
Here, ${\bm a}$ is again a data vector, ${\bm A}_t$ the corresponding stochastic process, ${\bm A}_t\sim p_t({\bm a})$. The diffusion matrix generally follows by ${\cal D}({\bm a},t)=G({\bm a},t)G^T({\bm a},t)$. The corresponding model for the reverse diffusion process should not just reverse the drift term, but also compensate the spreading of $p_t$; regions with high $p_t$ are favored in reverse drift. This can be established by a {\em score term} of the form ${\bm \nabla} \log(p_t({\bm a}))$ which leads to a modified drift for the reverse process \cite{Anderson1982},
\begin{equation}
{\bm f}_{\rm rev}({\bm a},t) = {\bm f}({\bm a},t) - {\cal D}({\bm a},t) {\bm \nabla} \log(p_t({\bm a})) = {\bm f}({\bm a},t) - g(t)^2 {\bm \nabla} \log(p_t({\bm a}))\,, 
\end{equation}
if we choose an isotropic diffusion by ${\cal D}=g^2 \mathbb{I}$ (here $\mathbb{I}$ is the unity matrix) \cite{Song2021}. Compared to \eqref{FPE1}, this leads with the substitutions $\tau=T-t$ and $q_{\tau}({\bm a})=p_{T-\tau}({\bm a})$ to the following Fokker-Planck equation for the reversed process 
\begin{align}
\frac{\partial q_{\tau}({\bm a})}{\partial \tau} - {\bm \nabla}\cdot [{\bm f}({\bm a},T-\tau) - g(T-\tau)^2 q_\tau({\bm a})] = \frac{1}{2} {\bm \nabla}^2 [g({\bm a},T-\tau)^2 q_\tau({\bm a})]\,. 
\label{FPE2}
\end{align}
The corresponding score-based SDE for the backward diffusion in the generative diffusion model becomes
\begin{align}
d{\bm A}_t & = \left[{\bm f}({\bm A}_t,t) - g(t)^2 {\bm s}_{\bm \theta}({\bm A}_t,t)\right] dt + G({\bm A}_t,t) d\overline{\bm W}_t\,. 
\label{FPE3}
\end{align}
Note that Eq. \eqref{FPE3} contains the (trained) neural network ${\bm s}_{\theta}$ with the parameter or weight vector ${\bm \theta}$ for the backward diffusion \cite{Song2021}. 
\end{itemize}
While DDPM perturbs the original clean data set or image with a finite number of noise scales, the SBSM generalizes this approach to an infinite number of noise scales. This latter process is then modeled by an SDE, as we have discussed. In Box 12 we discuss in brief the concept of bridge diffusion that was originally developed by Erwin Schrödinger in 1931 and known today as the {\em Schrödinger bridge} \cite{Schroedinger1931,Schroedinger1932}. It is the unifying concept for the modeling by generative AI, which appears in several further flavors next to those presented here. The connection between the two is as follows: SBSM can be considered as a first iteration of the Schrödinger bridge when the reference process is of the diffusion type. 

\begin{shaded}
\label{Box:Schrödinger}
\begin{center}
{\bf Box 12: Schrödinger bridge}
\end{center}
\vspace{0.2cm}

\noindent
There are many ways of transforming an initial distribution $p_0({\bm a})$ into a target or final distribution $p_T({\bm a})$ at time $T$. The Schrödinger bridge is the most likely stochastic evolution that connects both distributions at the endpoints (indicated by the envelope of the paths). It is a generalization of the Brownian bridge, which is the most likely stochastic path between two fixed endpoints. 

\vspace{0.2cm}
\begin{center}
\includegraphics[keepaspectratio=true,width=0.7\columnwidth]{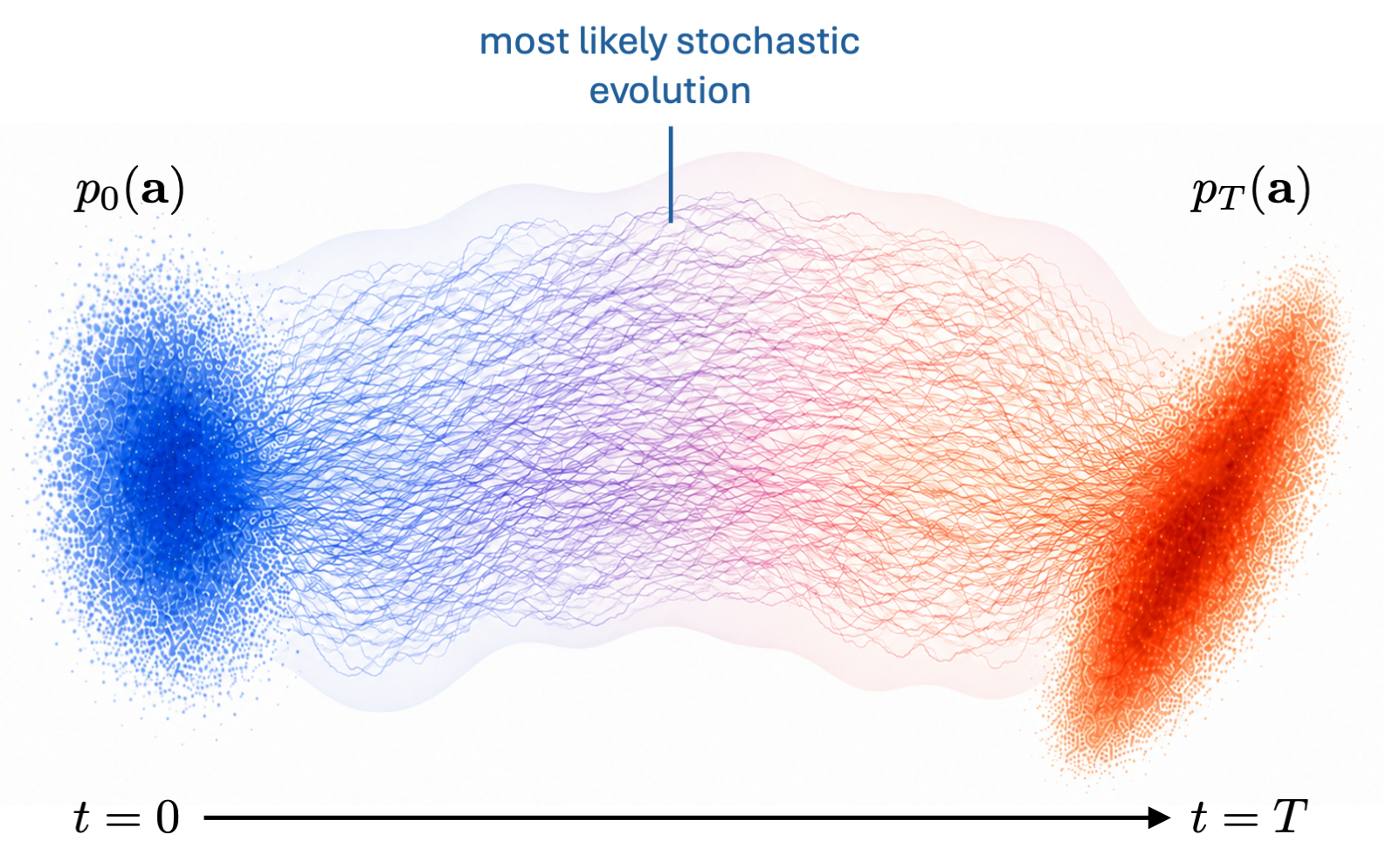}
\end{center}
\vspace{0.2cm}

\noindent
Mathematically, a Schrödinger bridge $P^*$ is the entropy-minimizing path measured between two prescribed endpoint distributions, which is determined relative to a given reference diffusion $R$ by minimizing the Kullback-Leibler divergence $D_{\rm KL}$.  
\begin{equation}
P^*= \arg \min_{P:P_0=p_0({\bm a}),P_T=p_T({\bm a})} D_{\rm KL}(R\parallel P)\,.
\label{eq:SBridge}
\end{equation}
$R$ is a probability law in the path space; $P$ is a candidate of a probability law in a path space. We seek the optimal transport in path space, which is $P^*$. 
\end{shaded}

Quantum diffusion or better diffusion in a quantum system is connected to the {\em stochastic Schrödinger equation} (SSE); as we have already seen, diffusion causes a non-unitary evolution. Here, we show that the SSE is equivalent to the Lindblad master equation discussed in Subsection 3.2.2 on dissipation. The basic physical idea behind this equivalence is that the mean of an ensemble of individual stochastic quantum state trajectories leads to a deterministic dynamics for the density matrix. The SSE in It\^{o} calculus is given by 
\begin{equation}
d|\bm \Psi\rangle = - \left(\frac{i}{\hbar} H + \frac{1}{2}\sum_{j=1}^N \gamma_j L_j^{\dagger} L_j \right) |\bm \Psi\rangle dt + \sum_{j=1}^N \sqrt{\gamma_j} L_j |\bm \Psi\rangle \odot d{\bm W}_j(t)\,.
\label{density9b}
\end{equation}
Here, $\odot$ is a component-wise product. Furthermore, $|\bm \Psi\rangle \in \mathbb{C}^N$ and $H$ and the Lindblad jump operators $L_j, L_j^{\dagger} \in \mathbb{C}^{N\times N}$. The density matrix is defined as an expectation value
\begin{equation}
\rho(t) = \mathbb{E}[|\bm \Psi(t)\rangle \langle \bm \Psi(t)|] = \langle |\bm \Psi(t)\rangle \langle \bm \Psi(t)| \rangle\,.
\label{density9c}
\end{equation}
This equivalence is shown as follows: 
\begin{itemize}
\item Write the adjoint of \eqref{density9b},
\begin{equation}
d\langle \bm \Psi| =  \left(\frac{i}{\hbar} H - \frac{1}{2}\sum_{j=1}^N \gamma_j L_j L_j^{\dagger} \right) \langle\bm \Psi| dt + \sum_{j=1}^N \sqrt{\gamma_j} \langle \bm \Psi| L_j^{\dagger} \odot d{\bm W}^T_j(t)\,.
\label{density9d}
\end{equation}
\item Use the It\^{o} product rule $d(|\bm \Psi\rangle \langle \bm \Psi|)=d(|\bm \Psi\rangle) \langle \bm \Psi|+|\bm \Psi\rangle d(\langle \bm \Psi|)+d(|\bm \Psi\rangle)d( \langle \bm \Psi|)$
with the important second order term on the right hand side. 
\item Take this product rule and insert \eqref{density9b} and \eqref{density9d} to obtain  
\begin{align}
d(|\bm \Psi\rangle) \langle\bm \Psi| + |\bm \Psi\rangle d(\langle\bm \Psi|) =& - \frac{i}{\hbar} [H, |\bm \Psi\rangle \langle \bm \Psi|]dt -\frac{1}{2} \sum_{j=1}^N \gamma_j (L_j^{\dagger}L_j + L_j L^{\rm \dagger}_j)|\bm \Psi\rangle \langle \bm \Psi|dt  \nonumber\\
& + \sum_{j=1}^N \gamma_j |\bm \Psi\rangle \langle \bm \Psi| L_j^{\dagger} \odot d{\bm W}_j(t) + \sum_{j=1}^N \gamma_j L_j |\bm \Psi\rangle \langle \bm \Psi| \odot d{\bm W}^T_j(t)\nonumber\\
& + \sum_{j,k=1}^N \gamma_j L_j |\bm \Psi\rangle \langle \bm \Psi| L_k^{\dagger} d\bm W_j(t) d\bm W^T_k(t) + {\rm h.o.t.}\,.
\label{density9e}
\end{align}
With $\mathbb{E}[d\bm W_j]=0$ and $\mathbb{E}[d\bm W_j(t) d\bm W^T_k(t)]=\delta_{jk} dt$ one returns to the Lindblad master equation \eqref{density9},
\begin{equation}
\frac{d}{dt} \langle |\bm \Psi\rangle \langle \bm \Psi| \rangle= - \frac{i}{\hbar} [H, \langle |\bm \Psi\rangle \langle \bm \Psi| \rangle] + \sum_{j=1}^N \gamma_j \left[L_j \langle |\bm \Psi\rangle \langle \bm \Psi| \rangle L_j^{\dagger} -\frac{1}{2}\{L_j^{\dagger}L_j,\langle |\bm \Psi\rangle \langle \bm \Psi| \rangle\}\right]\,,
\label{density9f}
\end{equation} 
which we discussed in Subsection 3.2.2. 
\end{itemize}
This suggests that quantum systems with diffusion or quantum simulations of classical systems with diffusion can be treated by Lindblad master equations, developed for open quantum systems. 

Only a few quantum algorithmic implementations of diffusion models have been discussed so far. The Quantum Generative Diffusion Model (QGDM) by Chen et al.~\cite{Chen2024} is a full quantum analog of classical diffusion models. It is designed to generate quantum state ensembles, i.e., target density matrices $\rho_t\in B({\cal H}_A)$ (with $\dim {\cal H}_A=2^n$ ) rather than classical samples. To this end, a target quantum state is gradually “diffused” into the completely mixed state by a non-unitary forward process. Similar to the classical scheme, this is established by a noising channel which performs iterations $\rho_t=(1-\beta_t)\rho_{t-1}+\beta_t \mathbb{I}/d$ for a density matrix $\rho_t$ of a $n$-qubit register, $\beta\in [0,1]$. For several successive iteration steps, one gets
\begin{equation}
\rho_t=\overline{\alpha}_t \rho_0 + (1-\overline{\alpha}_t)\frac{\mathbb{I}}{d} 
\label{forward_QC}
\end{equation}
with $d=2^n$ for $n$ qubits, $\rho_0, \rho_t \in \mathbb{C}^{2^n\times 2^n}$, and $\overline{\alpha}_t$ defined in \eqref{DDPM2}. A trainable backward quantum process learns to reconstruct the target state that corresponds to $\rho_t$ from this maximally noisy state. This backward denoising process is implemented by parametric quantum circuits. Since the forward process is non-unitary, the reverse process must be a trainable non-unitary quantum map. To this end, at each time step $t$, $\rho_t$ is embedded into a larger composite state by the tensor product with $\rho_t^{\rm emb}\in B({\cal H}_B)$. This state is then fed into a trainable parametric unitary circuit $U({\bm \Theta})$ in the larger Hilbert space (${\bm \Theta}$ being a parameter vector). Chen et al.~\cite{Chen2024} enforce non-unitarity subsequently by using a partial trace operation, i.e. by the discarding $2^m$-dimensional part of an enlarged and entangled quantum system with ${\rm tr}_B$, leaving a non-unitary reduced map, 
\begin{equation}
\hat{\rho}_{t-1} = f_{\bm \Theta}(\rho_t)= {\rm tr}_{B} [U(\bm \Theta)) (\rho_t\otimes \rho^{\rm emb}_t) U^{\dagger}(\bm \Theta)] \quad\mbox{with}\quad \rho^{\rm emb}_t = U_{\bm \phi}(t) |0\rangle \langle 0| U^{\dagger}_{\bm \phi}(t)\,,
\label{backward_QC}
\end{equation}
where $\rho_t^{\rm emb} \in \mathbb{C}^{2^m\times 2^m}$. Note that the index ${\bm \phi}$ in \eqref{backward_QC} is a second parameter vector for the parametric circuit $U_{\bm \phi}$ and its adjoint. The parameter sets ${\bm \Theta}$ and ${\bm \phi}$ are trained jointly to minimize the loss 
\begin{equation}
{\cal L}=1-F[\rho_{t-1},\hat{\rho}_{t-1}({\bm \Theta},{\bm \phi},t)]
\end{equation}
with fidelity $F$. The remainder after the partial trace operation is interpreted as a cleaner predicted density matrix $\hat{\rho}_{t-1}$. The evidence of an advantage is still numerical and small-scale even though a resource efficient version of the algorithm was suggested. Applications to fluid mechanics and turbulence have not yet been discovered, but will likely emerge given the frequent applications of the classical counterpart.

\begin{figure}[htbp]
\centering
\includegraphics[keepaspectratio=true,width=0.9\columnwidth]{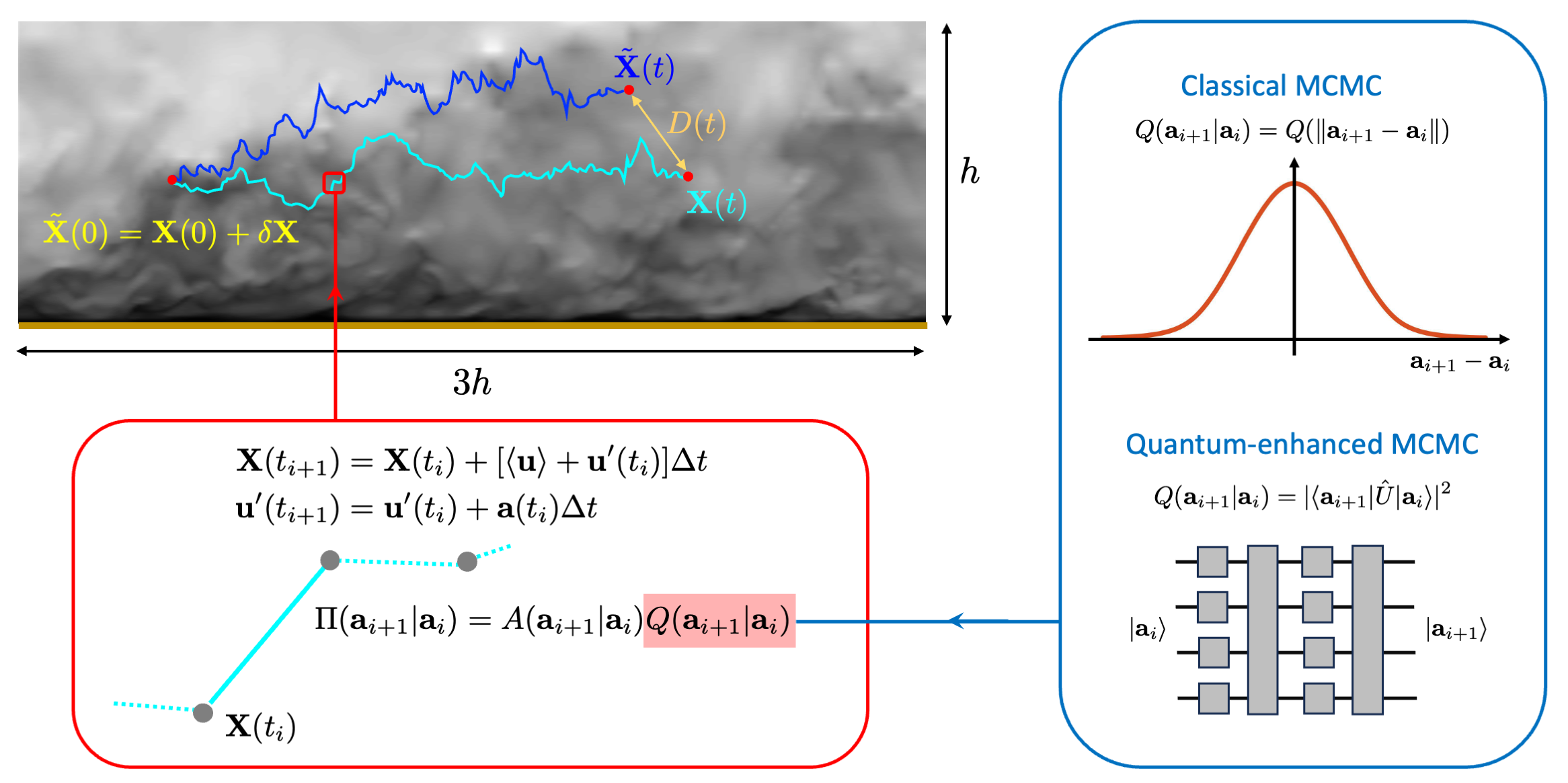}
\caption{Principal sketch of the workflow of the Quantum-enhanced MCMC method for the synthetic generation of Lagrangian tracer trajectories in a turbulent boundary layer. The velocity fluctuations $\mathbf{u}'(\mathbf{x},t)$ about a mean turbulent shear flow $\langle \mathbf{u}\rangle$ are used to construct the target distribution of the acceleration $p(\mathbf{a})$ for the sampling. Two initially very close tracer tracks are sketched. Their distance grows with time due to turbulent mixing. The red box below illustrates the stochastic particle advection method. The proposal distribution is either obtained classically or by the quantum algorithm, see blue box to the right. The figure is taken from \cite{Schindler2026}.}
\label{Fig_QEMCMC}
\end{figure}

\subsubsection{Quantum-enhanced Markov chain Monte Carlo sampling}
In many applications, one has to sample from a complex probability density function $p({\bm a})$, where the data vector ${\bm a} \in \mathbb{R}^d$ with $d\gg 1$, such as in a multivariate normal distribution with a potentially complex covariance matrix. Direct sampling may be computationally infeasible or analytically intractable. To address this challenge, Markov Chain Monte Carlo (MCMC) methods provide a powerful framework for generating approximate samples from distributions \cite{Metropolis1953,Hastings1970}. The method consists basically of two steps; in a first step a new sample ${\bm a}'$ is created by a proposal distribution $Q({\bm a}'|{\bm a})$ and in a second step this new sample is accepted or rejected following an acceptance probability $A({\bm a}'|{\bm a})$. The latter is computed as 
\begin{align}
    A({\bm a}'|{\bm a}) = \min\left\{1,\,\frac{p({\bm a}')}{p({\bm a})} \frac{Q({\bm a}|{\bm a}')}{Q({\bm a}'|{\bm a})} \right\} = \min\left\{1,\,\frac{p({\bm a}')}{p({\bm a})} \right\}
\label{eq:class_symm}
\end{align}
where the last step in \eqref{eq:class_symm} uses the symmetry $Q({\bm v}|{\bm a}) = Q({\bm a}|{\bm v})$. This is the case when $Q$ is a Gaussian, as sketched in Fig. \ref{Fig_QEMCMC}. The transition probability $\Pi$ for the Markov chain step from ${\bm a}$ to ${\bm a}'$ is given by
\begin{equation}
    \Pi({\bm a}'|{\bm a})=Q({\bm a}'|{\bm a}) A({\bm a}'|{\bm a}) \quad \forall\; {\bm a}'\ne {\bm a}\,.
    \label{eq:Pi}
\end{equation}
The acceptance step works as follows: a uniform random number ${\cal U}$ is drawn. The proposed new sample ${\bm a}^{(n+1)}$ in the Markov chain is accepted if ${\cal U} \leq A({\bm a}' | {\bm a}^{(n)})$, and rejected otherwise,
\begin{align}
    {\bm a}^{(n+1)} = \begin{cases} 
        {\bm a}' & :\,\text{if\; } {\cal U} \leq A({\bm a}' | {\bm a}^{(n)}) \\ {\bm a}^{(n)} &  :\, \text{otherwise}.
    \end{cases}
\end{align}
This accept–reject rule ensures that the Markov chain converges to the correct equilibrium distribution, and therefore enables accurate sampling from the target distribution $p(\mathbf{a})$.

Recently, the MCMC method was extended to a {\em quantum-enhanced MCMC} (QE-MCMC) algorithm by Layden et al. \cite{Layden2023} and applied to a 1D spin glass model. QE-MCMC is a hybrid quantum-classical algorithm that operates on  classical data. The new sample ${\bm a}'$ is suggested by a parametric quantum circuit $U$ in an unitary evolution step,
\begin{equation}
    Q({\bm a}'|{\bm a})=|\langle {\bm a}'|U|{\bm a}\rangle|^2\,.
\label{eq:q_quantum}    
\end{equation}
That means that the proposal step is quantum while the acceptance remains classical. The QE-MCMC gave the biggest spectral gap $\delta=1-|\lambda_2|$ between the first, $\lambda_1=1$, and second eigenvalue, $\lambda_2<\lambda_1$, of the Markov transition matrix $\Pi({\bm a}'|{\bm a})$ compared to the classical MCMC method. This spectral gap is the central quantity that determines the convergence rate of the Markov chain to $p({\bm a})$. The wider the gap, the faster the convergence.  

\begin{figure}[htbp]
\centering
\includegraphics[keepaspectratio=true,width=0.9\columnwidth]{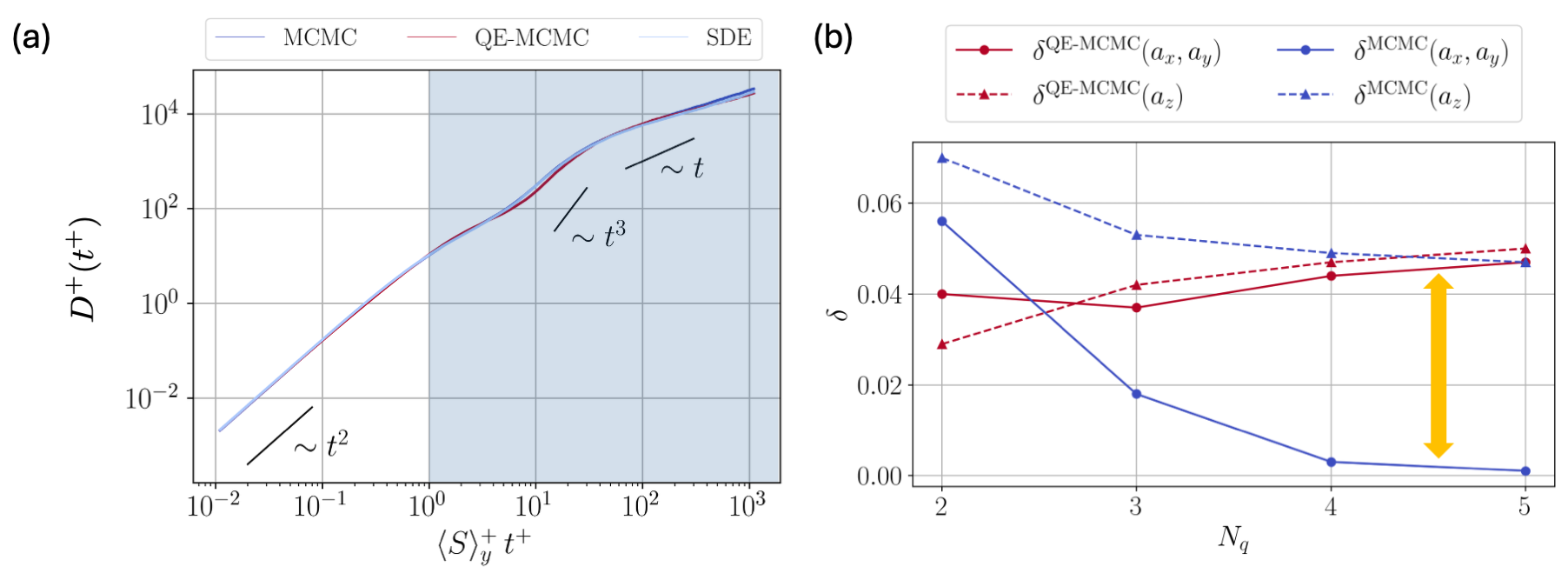}
\caption{QE-MCMC algorithm applied to tracer dispersion in the turbulent boundary layer of a channel flow. (a) Tracer particle pair dispersion versus rescaled time. All quantities are given in inner wall units. Quantum-enhanced and classical MCMC are compared with a stochastic differential equation system (SDE). The different scalings, ballistic with $D\sim t^2$, Richardson-like with $D\sim t^3$, and Taylor-like diffusive scaling with $D\sim t$, are indicated. Times larger than an effective shear time are shaded. (b) Spectral gaps versus qubit number per dimension $N_q$. Here, $p({\bm a})=p_{\rm 2D}(a_x, a_y)\otimes p_{\rm 1D}(a_z)$. The range of each component of the tracer acceleration $a_i$ is resolved by $N_q$ qubits. The latter is what convert the sampling problem into a high-dimensional one. The difference in the spectral gap for $p_{\rm 2D}$ is indicated by the arrow. The figure is adapted from \cite{Schindler2026}.}
\label{Fig_SG}
\end{figure}
Schindler et al.~\cite{Schindler2026} applied quantum-enhanced Markov chain Monte Carlo (QE-MCMC) to sample particle accelerations for modeling Lagrangian material transport and dispersion in turbulent channel flow (TCF). The method generates synthetic trajectories of massless tracer particles that perfectly follow the fluid motion according to
\begin{equation}
\dot{\bm X}(t)={\bm u}({\bm X}(t),t)\,.
\end{equation}
The resulting temporal scaling laws of the particle-pair dispersion,
\begin{equation}
D(t)=\left\langle ({\bm R}(t)-{\bm R}(0))^2\right\rangle_L \sim t^{\alpha},
\qquad
{\bm R}(t)={\bm X}_1(t)-{\bm X}_2(t),
\end{equation}
provide a central Lagrangian measure of turbulent mixing. They agree with both a stochastic transport model based on coupled Langevin equations and the corresponding classical MCMC approach. The resulting power-law scalings with the (anomalous) exponent $\alpha$ are also consistent with those obtained when tracer particles are advanced directly together with the turbulent flow field; see Fig.~\ref{Fig_SG}(a).

In contrast to the classical sampling scheme, QE-MCMC employs a tempered Gaussian proposal distribution (Q), resulting in a somewhat broader sampling distribution. Because the mean shear rate in TCF varies with wall-normal position, an effective, height-weighted spectral gap $\delta$ has also to be introduced. For sufficiently complex target distributions, corresponding to the largest qubit numbers and thus the highest resolutions considered, this effective spectral gap is found to significantly exceed that of classical MCMC; see Fig.~\ref{Fig_SG}(b). These results support the use of such one-shot quantum sampling as a generative Lagrangian module that could, in principle, be embedded into the simulation of complex fluid flows within a quantum-centric high-performance computing framework. Notably, reliable performance was already obtained with relatively small quantum registers of $N_q\le 6$ qubits per spatial dimension.

\subsection{Hamiltonian learning}
Hamiltonian learning is a further recent direction in quantum machine learning that aims to infer the Hamiltonian $H$ governing the unitary dynamics
$U(t)=\exp(-iHt)$ of a quantum system from experimental data, such as prepared states, their time evolution, and measurement outcomes~\cite{Granade2012,Wiebe2014,Wiebe2014a}. The unknown Hamiltonian is commonly parameterized as
\begin{equation}
    H(\boldsymbol{\theta}) = \sum_{k=1}^M \theta_k H_k,
\end{equation}
where the operators $H_k$ represent candidate interaction terms and the coefficients $\theta_k$ are inferred from the data. In this sense, Hamiltonian learning can be viewed as the quantum analogue of system identification: rather than reconstructing the full dynamics, one seeks to identify the effective generator of a quantum many-body system. Existing approaches include Bayesian inference, sequential Monte Carlo, compressed sensing, gradient-based optimization, classical machine learning, and quantum-assisted methods in which a trusted quantum simulator is used to compare candidate dynamics with those of the unknown system. Experimental realizations are discussed, for example, by Wang et al.~\cite{Wang2017}.

A central advantage of Hamiltonian learning is that it can make quantum devices more readily characterizable, calibratable, and certifiable. In contrast to full quantum process tomography, which attempts to reconstruct the complete dynamical map, Hamiltonian learning targets its physically meaningful generator. This representation can be substantially more compact when the Hamiltonian is local, sparse, or otherwise structured. Current research therefore focuses particularly on scalability, robustness to noise, and compatibility with experimentally accessible measurements~\cite{Yu2023,Hangleiter2024}.

\subsection{Quantum Koopman framework}
The hybrid quantum-classical algorithm by Zhang et al. \cite{Zhang2026} combines classical encoder/decoder neural networks in the form of a U-net to reduce the dimensionality of fluid flow data in a latent data space. They are trained offline. In the latent space, the evolution of a nonlinear dynamical system, ${\bm a}(t)$ is learned by a Koopman representation with shallow quantum circuits, see Subsection 6.3. for details on Koopman framework. The Koopman state ${\bm u}$ in the latent space follows in linear, but non-unitary dynamics
\[
\dot{{\bm u}}=A{\bm u} \qquad \mbox{and thus} \quad {\bm u}(t)=e^{At}{\bm u}(0)\,.
\]
The data processing pipeline is shown in Fig. \ref{Fig_QKoopman}. The Koopman propagator $e^{At}$ cannot be implemented directly as quantum time evolution. The authors use a linear combination of Hamiltonian simulations (LCHS). Writing
$A=L+iH$ with $L_1=(A+A^\dagger)/2$ and $L_2=(A-A^\dagger)/(2i)$ with Hermitian operators $L_1$, $L_2$ the propagator can be represented as
\begin{equation}
e^{At} = \int_{-\infty}^{\infty} \frac{1}{\pi(1+k^2)} e^{i(L_2+kL_1)t}\,dk.
\end{equation}
For every fixed $k$, the operator $L_2+k L_1$ is Hermitian, such that $U_k(t)=e^{i(L_2+kL_1)t}$ is unitary. After discretization, one obtains a linear combination of $h$ {\em unitary channels} as seen in Fig. \ref{Fig_QKoopman},
\begin{equation}
 e^{At}\approx \sum_{j=1}^{h} w_j U_{k_j}(t) \quad \mbox{with} \quad w_j=\frac{\Delta k}{\pi(1+k^2)}\,.
\end{equation}
Along each channel a unitary evolution is performed with shallow quantum circuits, which is gathered before a final decoding step to get from ${\bm a}(t)$ to ${\bm a}(t+\Delta t)$.  
\begin{figure}[htbp]
\centering
\includegraphics[keepaspectratio=true,width=0.95\columnwidth]{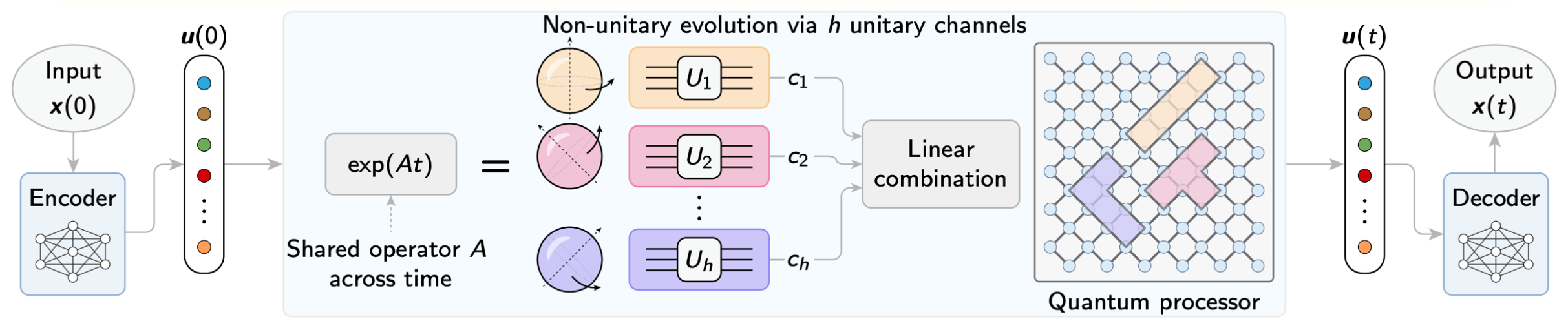}
\caption{Sketch of the hybrid quantum-classical data processing pipeline of the quantum Koopman algorithm of Zhang et al. \cite{Zhang2026}. The figure is adapted from their Fig. 1(d). The algorithm was implemented on the 72-qubit superconducting quantum processor Yudu.}
\label{Fig_QKoopman}
\end{figure}

The number of channels determines the accuracy of the method; the authors show that the error bound scales with $h^{-1/3}$. An increase of the number of channels also increases the gate complexity, ${\cal O}(hn)$ where $n$ is the number of qubits per channel. Zhang et al. \cite{Zhang2026} considered three flow problems: (i) a three-dimensional reaction-diffusion problem, (ii) the shallow water equations on a sphere, (iii) the evolution of two-dimensional Gulf stream observation data.  

A quantum speedup was not demonstrated for these examples. The important advance is not to have quantum-algorithm-computed turbulence cases, but the demonstration on real quantum hardware a Koopman-based route for compressing moderately nonlinear, high-dimensional dynamics into shallow unitary circuits; also the identification of spectral compressibility as the criterion determining the cases for which such an approach can or cannot yield quantum advantage.

\section{Prospects on quantum computing of fluid flows}
\label{sec: veracity of advantage}
Can quantum algorithms on real quantum hardware provide a faster and more energy efficient way to process fluid dynamical problems in the near future---or in the long run? This has been our focus in this review. In earlier sections, we have reviewed a variety of quantum computing approaches to fluid dynamics and turbulence. Here, we will pull together in a bird's perspective on where we stand in terms of addressing the central question above.

Our discussion has demonstrated a number of active directions in which quantum computing is being explored, and those in which fruitful results have been obtained. The central difficulties of the subject are the strong nonlinearity and highly dissipative nature of high-Reynolds-number flows. One has to fit them into the linear and unitary framework of quantum mechanics. There are no general recipes for doing this, which has thus required the mastery of a variety of ingenious tools. These tools work mostly on the margins at present, and concern mostly with one-dimensional Burgers equation and advection diffusion equation, or quantum-inspired methods that do not use actual quantum computing. Most of these tools have not yet matured for solving high-Reynolds-number turbulence, but we should keep in mind that, as a recognized subject, quantum computing is quite young \cite{Feynman1982}. In the same spirit, quantum computers are still in the so-called NISQ (Noisy Intermediate-Scale Quantum) era and do not allow the full blown discovery methods. Nevertheless, an amazing array of tools, including machine learning, has been brought to bear in a short time on advancing both the hardware and algorithmic aspects of quantum computing.

In part of this section, we consider important metrics such as quantum advantage, energy efficiency, fault-tolerant computing by which the above question will be considered, primarily as a snapshot in the present time. We also provide a discussion of quantum-centric high-performance digital computing, before closing the section with an overall perspective on our central question.  

\subsection{Quantum advantage}
Quantum advantage refers to the scenario in which a quantum computer can accurately solve a problem more efficiently than a classical computer. A given quantum algorithm performing a task with a known accuracy should, in other respects, be better than a classical algorithm admitting the same accuracy. By efficiency, one does not merely mean comparing the wall-clock times; in the context of fluid dynamics simulations, one measure would be given by how the computational resources scale with increasing problem size, a point that we discussed in Section 1.

A conservative view is that quantum advantage is truly achieved only when the entire quantum algorithm is considered. This concerns all steps beginning with quantum state preparation via quantum state evolution all the way to repeated measurements as well as effects of noise and decoherence on actual devices. Several algorithms proposed so far claim quantum advantage, but they rely on intermediate black-boxes and oracles that do not necessarily have efficient circuit implementations. Furthermore, the many caveats of quantum algorithms tend to get brushed aside, obscuring the true challenges that lie with the actual implementations of a quantum algorithm, let alone achieving quantum advantage.

This view is not shared by everyone. For example, Schuld and Killorian \cite{Schuld2022} presented a critical perspective by questioning whether outperforming classical ML should be the primary objective of research on QML. In this paper, the authors advocate a broader perspective that emphasizes novel learning models, inductive biases and practically relevant applications rather than computational advantage alone. As we discussed for some concrete case in the last section, can an improved sampling capability of a quantum generative ML algorithm, or a longer prediction horizon of a quantum surrogate model, be already considered as a quantum advantage despite the absence of an exponential speedup?

\subsection{Quantum efficiency} Closely connected to quantum advantage is the energy efficiency of quantum computations. Here, one can distinguish the following directions of research:
\begin{itemize}
\item {\em System-level energy efficiency.} The total energy consumption, including cryogenics, control electronics, readout and classical computing infrastructure needs to be investigated \cite{Auffeves2022}.

\item {\em Energetics-based quantum advantage.} This route explores conditions under which a quantum algorithm consumes less energy than its classical counterpart for the same computational task and accuracy. In Jaschke and Montangero \cite{Jaschke2023} two decisive factors are identified: (1) the fidelity of the elementary quantum gates and (2) degree of entanglement generated during the quantum computation. Their work is particularly interesting in the context of quantum-inspired tensor network algorithms. Meier and Yamasaki \cite{Meier2025} establish a rigorous mathematical framework connecting computational complexity and physical energy consumption for the example of the Simon's algorithm. They prove an exponential energetic quantum advantage for this fundamental algorithm within their computational framework. Thus, an energetics-based quantum advantage can be established theoretically, independent of a specific existing hardware implementation. This does, however, not imply a corresponding advantage for arbitrary scientific computing problems.

\item {\em Fault-tolerant quantum computing.} This is based on a few elementary discrete single- and two-qubit gates as the building blocks for all quantum circuits \cite{Terhal2015,Fowler2012}. The following four gates are examples: Hadamard gate $H$, Phase gate $S$ with $S|0\rangle=|0\rangle$ and $S|1\rangle =i|1\rangle$, C-NOT gate, and Phase gate $T$ with $T|0\rangle=|0\rangle $ and $T|1\rangle=e^{i\pi/4}|1\rangle$. While error correction is relatively easy for $H$, $S$, and C-NOT, the so-called Clifford gates, it is more expensive for $T$. This point has to be kept in mind because, for the near future, several hundred physical qubits will be required for error correction algorithms to obtain a single stable logical qubit, which is the quantum information unit that enters all quantum costs associated with error correction. Thus, the energy costs associated with quantum error correction and logical qubit operations have to be considered.

\item {\em Quantum thermodynamics.} This route discusses fundamental energetic limits of quantum gates, measurements and information processing. The resources required for reversible operations are discussed, for example, in \cite{Chiribella2021}.

\item {\em Hardware-dependent energy efficiency.} This aspect compares the energy efficiency between superconducting, photonic, trapped-ion, neutral-atom, and other quantum computing platforms. For example, photonic devices operate at room temperature and the platforms that are based on this technology do not need cooling. See \cite{CarrascoCodina2026} for a recent comparison.
\end{itemize}
The different aspects of energy efficiency that we just discussed underline the complexity of this topic and demonstrate that several technological challenges have yet to be resolved. Quantum advantage is primarily connected to the performance of quantum algorithms, while energy efficiency is mainly related to hardware technology. At present, it is not clear which one or two technologies, among those discussed in Section 4, will prove themselves superior in important respects to others, and might eventually overtake in commercial respects.  

Beyond this, one should also recall that the final solution is always present as a probabilistic state. By this we mean that to actually reconstruct even a single qubit state, one would need to repeat the circuit execution multiple times, followed by measurements, in order to construct a statistics of the probability distribution of the quantum state amplitudes. These repeated runs are called shots ($N_{s}$), or also the query complexity. The overall time complexity of an algorithm is the gate complexity multiplied by $N_{s}$. Methods such as Richardson extrapolation proposed in ref.~\cite{Bharadwaj2025} can be used to lower the required shot counts. In practice, we require this overall time complexity to fare better than a classical algorithm.

\subsection{Quantum-centric high performance computing} 
It is highly likely that certain tasks connected to the solution of nonlinear and dissipative PDEs will be performed efficiently by quantum algorithms. They include inversion of large matrices, Fourier transforms, and data storage. But the problem of feeding large digital databases to a quantum computer will remain very expensive for the foreseeable future. Likewise, reading the data frequently is untenable because of the quantum measurement problem (see Subsection 2.4.3). Quantum-centric high-performance computing (QCHPC) is an emerging computational paradigm in which quantum processing units (QPUs) are integrated as specialized accelerators of classical supercomputing infrastructures comprising CPUs and GPUs \cite{Seelam2026}. Rather than replacing classical computers, quantum processors are intended to execute selected computational or machine learning tasks within hybrid quantum–classical workflows, potentially exploiting quantum advantages in computational complexity, memory requirements, or energy consumption. This is likely to be the direction in which quantum computing will be adapted for practical computations including fluid dynamics.

Current efforts focus primarily on the integration of quantum hardware, the development of hybrid programming environments, resource management, and the identification of suitable application-specific algorithms. However, practical quantum advantages over the state-of-the-art classical HPC methods remain to be established.

\subsection{Perspective on fluid dynamics}

Quantum computing has given rise to amazingly new hardware technologies. Progress will certainly occur and one or two of the present technologies will come to dominate in due course. Even then, for them to be a resource for solving practical problems, new algorithms have to develop hand in hand with hardware development. Such developments have to understand how nonunitarity and nonlinearity can be handled. That progress will certainly have an impact on fluid dynamics. In this regard, the usefulness of lattice Boltzmann methods should be noted because of the linearity of the streaming operator. The future of the Carleman procedure remains uncertain for problems with strong nonlinearity (and thus large Reynolds numbers).

Whatever the details, it appears that the emergence of scalable fault-tolerant quantum processors could make QCHPC a relevant paradigm for future scientific computing, particularly for computationally demanding problems involving high-dimensional systems, linear algebra, optimization, and statistical sampling. System-level energy efficiency and energetic quantum advantage, which we discussed in the last subsection, are two further relevant points for the success of this new computing paradigm. It is clear that much effort has to be invested on the interface between classical digital hardware and quantum hardware, as discussed in Section 3.

Returning to fluid dynamics, we have highlighted several important QCFD algorithms that have been proposed so far, their core strategies, strengths, weaknesses as well as some remedies proposed for handling nonlinearity. We discussed the veracity of quantum advantage, its several caveats and the need for end-to-end algorithms to actually realize a full fledged quantum simulation. We remark here that the present paper is by no means a detailed study of all algorithms mentioned but presents essential highlights.

For demonstrating the utility of quantum computing in applied fields such as fluid dynamics, it is critical that the algorithms be actually implemented as quantum circuits starting at the gate level, to ascertain their correctness. The gap between theoretical proposals and actual implementations is wider than is apparent. See also a recent discussion in ref. \cite{Babbush2026}. Bridging this gap is as important a task as designing new algorithms, which includes QML applications. Besides the challenges of quantum state preparation and measurements, the one of nonlinearity is the most severe. Even among the attempts made so far, it is unclear whether there is an obvious leader. Quantum computers operate on vector spaces that grow exponentially, which is a result of quantum entanglement that exists in a nonlinear many-body interacting system. Quantum computers are \textit{nonlinear} in this sense, although the units of their operations are linear. Thus, it is possible that the issue of nonlinearity may be surmountable in some sense that is still undefined. (The measurement problem of Subsection 2.1.3 endows quantum mechanics with another source of nonlinearity, but it is not obvious how one might take advantage of it.) Even if nonlinearity remains a bottleneck, quantum computers might in fact accelerate simulations of nonlinear PDEs in some auxiliary sense. In any case, it is important for the community to focus on either improving existing approaches or discovering novel strategies to efficiently and accurately encode nonlinearity. This includes algorithms that can compute nonlinear functions of the resulting velocity solutions or make use of the sampling capabilities connected to the measurement.

Designing quantum algorithms for fault-tolerant quantum devices is critical. At the same time, in order to make progress in the near-term, one needs to begin designing and simulating quantum circuits by posing constraints on circuit depths, gate and shot counts, noise and decoherence, using specifications of current quantum devices. This inverse approach is critical in discovering efficient near-term strategies, which depend on the quantum computer realization that one aims to work with \cite{Tennie2025}. For instance, such an exercise could lead to the exploration of noise to our advantage \cite{Bharadwaj2025}. This should always be complemented by an end-to-end approach, where every step of the overall classical-quantum algorithm is accounted for and implemented in such a way that quantum advantage is not compromised along the way.

QCHPC in the context of solving PDEs was addressed in \cite{Beck2024}. A recent discussion outlining three evolutionary stages of quantum-centric supercomputing, ranging from quantum processors as independent accelerators to fully co-designed quantum–classical computing architectures, can be found in \cite{Seelam2026}. QCHPC has not yet been considered for fluid turbulence problems. Nevertheless, one could imagine that specific subtasks, which are linear or require sparse data exchange with the classical computing part are solved on the QPU while the core of the computation proceeds on a CPU/GPU platform. Such problems could, for example, be Lagrangian tracer advection, reaction kinetics or radiative transfer processes coupled to turbulent fluid motion or combustion, either as solution algorithms for equations or machine learning and sampling tasks for parametrizations of turbulence.
Building suitable interfaces between classical and quantum computers is a critical task.

\section*{Acknowledgements}
The work of S.S.B. and K.R.S. is supported by the US National Science Foundation, via the Trailblazer Award 2534977 under the title TRAILBLAZER Quantum Computing and Machine Learning for Fluid Dynamics Research. The work of J.S. is supported by the European Union (ERC, MesoComp, 101052786). However, the views and opinions expressed here are those of the authors and do not necessarily reflect those of the US National Science Foundation or European Union or the European Research Council. S.S. thanks New York University for the hospitality while the article was being completed. 

\section*{Disclosure}
\noindent
The authors declare no competing interests.

\section*{Usage of AI}
\noindent
We used ChatGPT for literature search and the generation of the figure in Box 10.

\section*{Data availability}
\noindent
No new data were generated for this review article. The data availability thus corresponds to the one in the referenced literature.


\bibliographystyle{elsarticle-num-names} 
\bibliography{2025_refs_qcml,2025_refs_turb}
\end{document}